\documentclass[11pt]{article}
\usepackage{iftex}
\ifPDFTeX\pdfoutput=1\relax\fi

\usepackage{graphics, color,soul}
\usepackage{graphicx}
\usepackage{amssymb}

\usepackage[normalem]{ulem} 

\usepackage{caption}
\usepackage{subcaption}

\usepackage{lmodern,mathtools}

\usepackage{booktabs}
\usepackage[english]{babel}
\usepackage{amsmath,amssymb,amsbsy,amstext, amsthm, simplewick}
\usepackage{hyperref}

\usepackage{tikz}
\usepackage{cite}

\usetikzlibrary{decorations.pathmorphing,shapes.misc}
\tikzset{snake it/.style={decorate, decoration=snake}}
\tikzset{cross/.style={cross out, draw=black, minimum size=2*(#1-\pgflinewidth), inner sep=0pt, outer sep=0pt},
	cross/.default={1pt}}

\usepackage{amsfonts}
\usepackage{amssymb}
\usepackage{upgreek}
\usepackage{simplewick}
\usepackage{exscale,relsize}
\usepackage{mathtools}
\usepackage{comment}

\usepackage{colortbl}
\definecolor{lightgreen}{cmyk}{0.2, 0, 0.2, 0.2}
\definecolor{lightgray}{cmyk}{0.1,0.2,0,0.1}
\definecolor{lightgray2}{cmyk}{0.1,0.1,0,0.1}

\makeatletter
\newlength{\apb@width}
\newcommand{\autoparbox}[2][c]{\settowidth{\apb@width}{#2}\parbox[#1]{\apb@width}{#2}}

\makeatother

\numberwithin{equation}{section}

\def\beq{\begin{equation}}
	\def\eeq{\end{equation}}

\def\bea{\begin{eqnarray}}
	\def\eea{\end{eqnarray}}

\newtheorem{thm}{Theorem} 

\def\dd{{\rm d}}
\def\Tr{{\rm Tr}}

\def\beq{\begin{equation}}
	\def\eeq{\end{equation}}
\def\be{\begin{equation}}
	\def\ee{\end{equation}}
\def\bea{\begin{eqnarray}}
	\def\eea{\end{eqnarray}}

\def\dd{{\rm d}}
\def\Tr{{\rm Tr}}

\def\0{{\vec{0}}}

\let\OMringaccent\r %
\def\r{{\boldsymbol{r}}}

\DeclareRobustCommand{\SkipTocEntry}[4]{}

\def\beq{\begin{equation}}
	\def\eeq{\end{equation}}

\def\r{\right)}

\def\ba#1\ea{\begin{align}#1\end{align}}
\def\bg#1\eg{\begin{gather}#1\end{gather}}
\newcommand{\bseq}{\begin{subequations}}
	\newcommand{\eseq}{\end{subequations}}

\newcommand{\tr}{{\text {tr}}}

\DeclareSymbolFont{extraup}{U}{zavm}{m}{n}
\DeclareMathSymbol{\varheart}{\mathalpha}{extraup}{86}
\DeclareMathSymbol{\vardiamond}{\mathalpha}{extraup}{87}

\def\({\left(}
\def\){\right)}
\def\[{\left[}
\def\]{\right]}

\newcommand{\vol}{\operatorname{Vol}}
\newcommand{\avg}[1]{\left\langle #1\right\rangle}

\newcommand{\lp}{\ell_{11}}

\newcommand{\geff}{g_{\mathrm{eff}}}

\begin{document}

	\hypersetup{pageanchor=false}\begin{titlepage}
		
		\setcounter{page}{1} \baselineskip=15.5pt \thispagestyle{empty}
		
		\vbox{\baselineskip14pt
		}
		{~~~~~~~~~~~~~~~~~~~~~~~~~~~~~~~~~~~~
			~~~~~~~~~~~~~~~~~~~~~~~~~~~~~~~~~~
			~~~~~~~~~~~ }

		\begin{center}
			{\fontsize{19}{36}\selectfont  
				{
					A Frontier de Sitter model in M theory 
				}
			}
		\end{center}
		
		\vspace{0.6cm}
		
		\begin{center}
			G. Bruno De Luca$^1$, Eva Silverstein$^{2, 3}$, Gonzalo Torroba$^4$
		\end{center}

		\begin{center}
			\vskip 8pt
			
			\textsl{\emph{$^1$LAPTh, Univ.~Savoie Mont Blanc, CNRS, F-74000 Annecy, France}}
			\vskip 7pt
			\textsl{$^2$OpenAI}
			\vskip 7pt
			\textsl{\emph{$^3$Leinweber Institute for Theoretical Physics, Stanford University, Stanford, CA 94305, USA}}
			\vskip 7pt
			\textsl{ \emph{$^4$Centro At\'omico Bariloche and CONICET, Bariloche, Argentina}}
			
		\end{center}

		\vspace{0.5cm}
		\hrule \vspace{0.1cm}
		\vspace{0.2cm}
		{ \noindent \textbf{Abstract}
			\vspace{0.3cm}
			
We present an explicit de Sitter model in M theory developed with a frontier OpenAI model.  It incorporates key contributions to the human literature from multiple research groups, put together cleanly in a novel way by AI.  Stabilization is two-tiered, working throughout with internal fields matched consistently to local sources. First the negative tension of OM5 planes nearly cancels the positive energies of a negatively curved twisted torus and the flux required by the localized OM5 charge. Additional flux, negative Casimir energy and $E_8$ wall magnetic energy then compete with the small remainder.  Using standard EFT -- power counting and assumptions on local source matching and response -- we find a metastable de Sitter minimum at large radius, with cosmological constant $\Lambda/M_4^2\simeq 7\times10^{-35}$.  Curvatures and field strengths are weak outside the OM5 cores, which are governed by local supersymmetry. To analyze the stability in KK directions, we developed strategies for simplifying the Hessian analysis incorporating the necessary warp-factor constraint, eliciting physically rigorous reasoning from the mathematically rigorous AI model. It used these strategies to bound residual forces and Hessian components through a KK scale $0.12/\ell_{11}$, finding stability: ``Under the stated assumptions on local source matching and M-theory EFT power counting, we show that the four-dimensional effective potential has a positive local minimum. After solving the warp-factor constraint and allowing the inhomogeneous fields to relax, the estimated corrections are small enough to preserve the energy well.''  We provide simpler by-hand estimates of residual forces and systematically analyze the model's insensitivity to irrelevant operators, finding robustness for a wide range of Wilson coefficients. We supply Python code for numerics and Lean verification of wall vector bundle properties.

			\medskip

			\vspace{0.4cm}
			
			\hrule
			
			\vspace{0.6cm}}
	\end{titlepage}\hypersetup{pageanchor=true}
	
	\tableofcontents

	\section{Introduction and summary of results}\label{sec:intro}

In a compactification of string/M theory to four dimensions, the geometry of
the extra dimensions, along with internal components of gauge fields, yield four dimensional scalars and pseudoscalars. Their potential
determines both whether the compact space is stable and, at a minimum,
the resulting vacuum energy in four dimensions. We seek a local minimum at
positive energy, giving de Sitter spacetime.

A useful way to organize the search for such a minimum is to start with the necessary problem of stabilizing the overall volume at large radius (similarly for the string coupling in perturbative string theory models).   Order the terms in the
potential by how fast they fall off at large radius (or weak string
coupling) \cite{DineSeibergWeakCoupling,SilversteinTASI,SnowmassCosmo}. Consider three terms
with signs $+,-,+$ in order of increasing inverse powers of a radius.
The first favors expansion. The negative middle term can reverse
this tendency at intermediate radius, and the last term resists
further contraction. With suitable coefficients the minimum lies
above zero, separated by a barrier from infinite radius.   
For early de Sitter constructions incorporating this structure in various ways see e.g.
\cite{SilversteinAsym,MaloneyDS,KKLT,SaltmanScaling,SaltmanHandle,BalasubramanianLVS}, and for more recent developments see
\cite{KachruKimMcAllisterZimet,DeLuca:2021pej,McAllisterCandidateDS,CompagninMillionDS,McAllisterSchachnerTASI,
SilversteinStrings2013, CDTClassicalDS,CDTOrientifoldDS}. 
(For interesting de Sitter saddle points on Riemann-flat manifolds see
\cite{BentoMontero,ApariciBentoMontero}.)\footnote{%
At fixed shape, the volume potential in the Riemann flat examples has only two
terms, positive $G_4$ flux energy and negative Casimir energy
\cite[Eq.~(5.1)]{BentoMontero}, \cite[Eq.~(3.1)]{ApariciBentoMontero}.
It does not contain the third term of the $+,-,+$ structure above; its de Sitter
extremum is a maximum along the volume direction.}

Here we present a compactification of M theory to four dimensional de Sitter spacetime which draws widely from the literature in a new way particularly amenable to precise analysis. We work on a seven-dimensional twisted torus ~\cite{KachruSchulzTripathyTrivedi,CardosoIwasawa,GranaTwisted,SilversteinNil,GurAriNil}  with $E_8$ boundary~\cite{HWString,HWBoundary1996}, with
all lengths large in eleven-dimensional Planck units. We encounter the three-term
$+,-,+$ balance twice, in a two-tiered stabilization mechanism (c.f. \cite{Dong:2010pm}). When we vary the overall size at fixed shape,
the negative middle term comes from the tension of four orientifold
five-planes (OM5 planes)~\cite{DasguptaMukhi,WittenFive,OM5Matrix,OM5Probe,OM5Hori,OM5TwoLoops,HananyKol,OM5BPSIndex}, which source varying internal fields that we explicitly incorporate.
Our first balance between the OM5 energy, flux and Nilmanifold (twisted torus) curvature fixes a relation between the overall size and one shape modulus.  The remaining moduli can
change while respecting this relation. Along one such
direction, specified below in \eqref{eq:minimum-rhoscaling}, a second three-term structure appears in which  \emph{Casimir energy} supplies the negative middle term, an ingredient introduced in de Sitter model building in ~\cite[Eq.~(2.3)]{DeLuca:2021pej}. It plays off of additional fluxes and $E_8$ wall field strength energy.
{Additional moduli are stabilized by pairwise balances between fluxes threading different components of the compact space.
In the leading theory (\S\ref{subsec:residual-hessian}), we vary the mean fields together with all allowed scalar and pseudoscalar Kaluza--Klein modes up to a proper momentum of $12\%$ of the eleven-dimensional Planck scale $1/\lp$.
The residual forces are small compared with the restoring forces determined by the coupled Hessian, so the fields readjust very little.}

Altogether we find a metastable de Sitter minimum in an explicit M-theory compactification, using standard effective field theory methods and specified assumptions about the matching and response of localized sources. The small curvatures, weak field strengths and hierarchy of scales suppress corrections to the stabilization mechanism. The degree of control is numerical rather than parametric.

This paper is organized as follows.
{In the rest of \S\ref{sec:intro}, we outline our compactification (\S\ref{subsec:intro-mechanism}) and summarize the use of (and lessons about) AI (\S\ref{subsec:role-of-ai}).
\S\ref{sec:setup} provides the setup, \S\ref{sec:sourced-fields} details the internally varying fields sourced by localized stress energy, and \S\ref{sec:homogeneous} unpacks the stabilization of the twisted torus' radii and shear modes and axions.
Section~\ref{sec:inhomogeneous} gives two complementary arguments for stability including shorter (KK) modes.
Section~\ref{subsec:residual-hessian} treats the coupled variations directly.
Sections~\ref{subsec:two-step}--\ref{sec:eftchange} and Appendix~\ref{app:eftnumbers} use two-step minimization to establish that the positive minimum persists under the stated EFT assumptions.}
We use the standard OM5 charge and tension, the wall matching data and ordinary EFT power counting as specified in Sec.~\ref{sec:eftchange}.  In Sec.~\ref{sec:WilsonBarrier} we vary individual higher dimension operators and calculate how much they change the potential barrier toward larger volume.
{Section~\ref{sec:future-directions} discusses future directions.}

This model features significant hierarchies of scales.  At the minimum, even the lowest nonzero bosonic Kaluza--Klein
(KK) momentum is about $4\times10^4$ times the Hubble scale. The shorter
internal directions set the scale of bulk supersymmetry breaking, which
we estimate from the lowest momentum available to the gravitino.
The table gives the leading values derived in Sec.~\ref{subsec:weakfields},
where $M_4$ is the reduced four-dimensional Planck mass and $\lp$ is the
eleven-dimensional Planck length. At this order the cosmological constant
is $\Lambda/M_4^2\simeq7\times10^{-35}$. In Sec.~\ref{sec:eftchange}
we bound both the vacuum energy and the Hubble scale after including
corrections.
\begin{center}
\begin{tabular}{@{}lcc@{}}
\toprule
Scale $m$ & $m/M_4$ & $m\lp$ \\
\midrule
Eleven-dimensional Planck scale $1/\lp$ & $5.2\times10^{-8}$ & $1$ \\
Bulk supersymmetry breaking $M_{\rm SUSY}$ & $1.4\times10^{-9}$ & $2.8\times10^{-2}$ \\
Lowest nonzero bosonic KK momentum $k_x$ & $1.9\times10^{-13}$ & $3.7\times10^{-6}$ \\
Hubble scale $H_4$ & $5\times10^{-18}$ & $9\times10^{-11}$ \\
\bottomrule
\end{tabular}
\end{center}

The essential properties of this model are relatively straightforward to verify using traditional methods. This includes first of all Sections~\ref{sec:setup}--\ref{sec:homogeneous} on the setup and stabilization of the zero-mode moduli.  The analysis of stability along all directions, including KK modes, can be anticipated fairly simply using the results of Sections~\ref{sec:setup}--\ref{sec:homogeneous}, as in Section 5.1. The insensitivity to higher dimension operators derived in Sec.~\ref{sec:WilsonBarrier} similarly follows relatively simply from the scales, approximate symmetries and structure of the internal sourced fields.  

To further help readers reproduce the detailed calculations in the paper, we make supplementary
materials available in the public GitHub repository \href{https://github.com/gbdl/ds-frontier}{https://github.com/gbdl/ds-frontier}. We provide three Python
packages. \texttt{Stability12} reproduces the residual force and Hessian
calculations of \S5.1 for KK modes up to $0.12/\ell_{11}$.
\texttt{section5} gives the numerical checks for the complementary
stability argument in \S\S5.2--5.5 and Appendices~\ref{app:warpresponse}
and~\ref{app:eftnumbers}. \texttt{VolumeBarrier} checks the lowest barrier
at fixed flux in the reference potential and computes its sensitivity
to higher dimension operators (\S\ref{sec:WilsonBarrier}).

\subsection{Introduction to the mechanism}\label{subsec:intro-mechanism}
At the de Sitter minimum we will find below, the contribution of the internal curvature to the four-dimensional potential is about 1200 times the magnitude of the Casimir energy (see \eqref{eq:meanfluxsquares} and \eqref{eq:minimum-numericalpoint}).\footnote{In our earlier hyperbolic construction \cite{DeLuca:2021pej}, warp gradients reduce the net curvature contribution sufficiently for Casimir energy to compete with it and with seven-form flux at large radius.
In the Riemann-flat examples \cite{BentoMontero,ApariciBentoMontero,ApariciAdS}, the curvature term is absent.
For the latter, under contraction, the magnitude of the Casimir energy grows faster than the four-form flux energy in \cite{BentoMontero,ApariciBentoMontero}, giving a de Sitter maximum along the volume direction, and more slowly than the seven-form flux energy in \cite{ApariciAdS}, giving an AdS minimum along the volume direction.} How then can the Casimir energy play a leading role in stabilizing the compactification?
And, since it is negative, what prevents the space from contracting further as the cycles responsible for this energy get shorter?

We can understand both features of the construction by following two different variations of the internal volume, first at fixed shape and then allowing the shape to change.

We work throughout with the four-dimensional Einstein-frame effective potential $V_{\rm eff}$, defined by solving the warp-factor constraint at fixed internal fields and fixed four-dimensional Planck mass, following Douglas~\cite{Douglas:2009zn}. We will describe the mechanism in terms of the mean lengths of the compactification.
For each choice of these lengths we construct spatially varying fields incorporating the leading solution of the constraint and matching onto the known local solutions near the five-planes. We denote the leading potential for the mean fields by $V_{\rm ref}$.

\subsubsection*{\mdseries\itshape The first balance --- varying the volume at fixed shape}

Three of our seven internal dimensions form a nilmanifold, a geometry studied in early flux compactifications \cite{KachruSchulzTripathyTrivedi,CardosoIwasawa,GranaTwisted}. As we go around a circle with coordinate $x$, a two-torus with coordinates $y,t$ shears and returns to itself up to a modular transformation. Equivalently, we have a circle $t$ fibred over the $(x,y)$ torus, with four units of twist in our example.

We take a discrete quotient of the product of this space with four more circles. The quotient gives us four negative-tension OM5 planes, each wrapping the twisted circle and one other internal circle, and a Ho\v{r}ava--Witten boundary \cite{HWString,HWBoundary1996} carrying an $E_8$ gauge field.

The twist does two things for us. It gives the internal space negative scalar curvature, contributing positively to the potential. It also allows magnetic four-form flux to balance the net charge of the OM5 planes in the integrated Bianchi identity.

To see how these effects enter stabilization, let $L=\mathrm{Vol}_7^{1/7}/\lp$ measure the overall size in eleven-dimensional Planck units. At fixed shape the curvature falls in magnitude as $1/L^2$.
The five-planes wrap two internal directions, giving a tension energy per unit internal volume proportional to $L^2/L^7=1/L^5$. The magnetic flux density falls as $1/L^4$, and hence its energy density as $1/L^8$. Including the common inverse-volume factor in the four-dimensional Einstein-frame potential, we obtain
\begin{equation} \underbrace{\frac{A}{L^9}}_{\text{curvature}} -\underbrace{\frac{2\sqrt{AB}}{L^{12}}}_{\text{OM5 tension}} +\underbrace{\frac{B}{L^{15}}}_{\text{OM5-sourced flux}} = \frac{1}{L^7} \left(\frac{\sqrt A}{L}-\frac{\sqrt B}{L^4}\right)^2 . \label{eq:intro-om5-square} \end{equation}
Here $A$ and $B$ are positive shape-dependent coefficients. We have suppressed small displacements of the metric shears from the values favored by the fluxes.

Why is the coefficient of the negative term precisely the one needed to complete the square? The Bianchi identity relates the product of the twist and the flux to the total five-plane charge. Local supersymmetry in turn relates the charge of each plane to its tension. This cancellation is dual to the familiar one in type IIB flux compactifications.\footnote{See \cite{GiddingsKachruPolchinski,KSTFlux,FreyPolchinski,KachruSchulzTripathyTrivedi,SchulzO5}.
The use of nilmanifolds to provide the leading positive term in the potential for de Sitter stabilization was introduced in \cite{SilversteinNil}, although that particular construction contained a mistake uncovered in Gur-Ari's analysis \cite{GurAriNil} of discrete Wilson lines.
Our present model realizes this idea, together with the other ingredients from earlier work described above, without that problem. Here the Chern--Simons invariant of a flat connection on the $E_8$ wall fixes the fractional part of an allowed bulk flux. The energy comes from the bulk four-form and the magnetic field strength on the wall (Sec.~\ref{subsec:HW}).}

The square alone would fix $L^3=\sqrt{B/A}$. At our de Sitter minimum less than one part in a million of the curvature energy remains in the square. This answers our first question. The Casimir energy can compete with the remaining classical contributions even at large radius.

\subsubsection*{\mdseries\itshape The second balance --- varying the volume and shape together}

Since $B/A$ depends on shape, the compactification can expand or contract while maintaining the cancellation in \eqref{eq:intro-om5-square}. What stabilizes the volume along such a direction?

It is useful to make the dependence on the individual lengths explicit. Denote the lengths of the base directions by $X,Y$, that of the twisted circle by $F$, and the remaining four lengths by $U,V,W,Z$. The curvature scale of the fibration and the magnitude of the magnetic flux entering \eqref{eq:intro-om5-square}, expressed in an orthonormal frame, are respectively
\begin{equation}\label{eq:intro-curvature-flux-scales} a=\frac{4F}{XY}, \qquad \ell_B=\frac{8q}{UVFZ}, \qquad q=(2\pi)^3\lp^3, \end{equation}
where $q$ is one unit of M5 magnetic flux. Up to a common normalization the square is $(a-\ell_B)^2$.

Suppose we scale the five lengths $U,V,F,W,Z$ by a factor $\rho$. The flux density $\ell_B$ then scales as $\rho^{-4}$. For the curvature scale $a$ to vary in the same way we need $XY$ to scale as $\rho^5$. Holding $X/Y$ fixed for the moment, this gives
\begin{equation}\label{eq:intro-shape-scaling} \begin{aligned} (X,Y)&\propto \rho^{5/2},\\ (U,V,F,W,Z)&\propto \rho. \end{aligned} \end{equation}

In our solution $X,Y$ are much longer than the other five lengths. Under the above variation, flux threading either of these long directions dilutes particularly rapidly as the space expands. Each replacement of a short direction by a long one in the four-form flux contributes an additional factor of $\rho^{-3}$ to its energy.

Meanwhile, the quotient includes a translation under which bosons are periodic and fermions antiperiodic. This breaks supersymmetry and gives a negative Casimir energy, the shift in the quantum vacuum energy due to the finite size of the space.
The dominant winding paths involve only the five shorter directions, so their lengths scale as $\rho$. At the minimum the shortest of these paths have proper length approximately $187\lp$, still quite large in eleven-dimensional Planck units.

At fixed shape the Casimir contribution to the potential scales as $-1/L^{18}$ \cite[Eq.~(2.3)]{DeLuca:2021pej}, growing faster under contraction than the three additional bulk flux energies, each of which scales as $1/L^{15}$. \emph{The change of shape alters this ordering.} Including the Einstein-frame factor, which now scales as $\rho^{-10}$, and setting the small shear displacements and the wall amplitude $b$ to zero, we obtain a second $+,-,+$ balance,
\begin{equation} V_{\rm ref}\simeq \underbrace{V_{\rm rem}+V_{\rm wall}}_{\propto\,+\rho^{-18}} +\underbrace{\bigl(V_1+V_2-|V_{\rm Cas}|\bigr)} _{\propto\,-\rho^{-21}} +\underbrace{V_3}_{\propto\,+\rho^{-24}} . \label{eq:intro-casimir-balance} \end{equation}

The first term combines the small remainder of the square with the magnetic energy of the $E_8$ wall gauge field. In the middle term the Casimir energy outweighs the energies of two additional fluxes, each threading one long direction. The last flux threads both long directions. As the space contracts, its energy grows faster than the magnitude of the Casimir energy and turns the potential back up.

For suitable coefficients this gives a positive minimum separated by a barrier from infinite volume. Section~\ref{subsec:reference-minimum} derives the powers in \eqref{eq:intro-casimir-balance} (see \eqref{eq:minimum-rhoscaling}--\eqref{eq:minimum-abc}), determines the range of coefficients giving such a minimum and exhibits a choice of quantized fluxes realizing it.
Related two-tier mechanisms appear in \cite{PolchinskiSilverstein,Dong:2010pm} and in our earlier hyperbolic compactification \cite{DeLuca:2021pej}.\footnote{In our earlier construction the need to reduce the net curvature energy sufficiently for Casimir energy to compete at large radius motivated the regime with significant warp factor gradients in the filled cusps of the hyperbolic manifold \cite[\S\S2, 4.1]{DeLuca:2021pej}.
For the earlier unwarped potential and curvature constraints see \cite[\S3.1]{Douglas:2009zn} and \cite[\S\S2.2, 3.2]{DouglasKallosh}.
\'Alvarez-Garc\'ia et al.~\cite[\S2, footnote~3]{AlvarezCasimir} later considered this balance --- without warping or any two-tiered mechanism as normally used in dS model building --- and give quantitative bounds recovering the need for such elements in the settings they consider. Here OM5 tension provides the cancellation even with weak warping.}

\subsubsection*{\mdseries\itshape What determines the shape?}

The differing dependence of the flux energies on the individual lengths also stabilizes shape moduli. As an example, we can understand why the two long directions are themselves so different in size.

Consider stretching one while contracting the other,
\begin{equation}\label{eq:intro-base-shear} X\longrightarrow Xe^\eta,\qquad Y\longrightarrow Ye^{-\eta}. \end{equation}
This leaves the volume, the curvature--flux square and the energy of the flux threading both long directions unchanged. The dominant Casimir windings are unaffected as well.

Neglecting the small shear displacements and setting the additional wall gauge field amplitude $b$ to zero, the entire dependence on $\eta$ is thus
\begin{equation}\label{eq:intro-aspect-potential} V_{\rm ref}(\eta)=V_{\rm fixed} +(V_{\rm wall}+V_1)e^{-2\eta} +V_2e^{2\eta}, \end{equation}
where the coefficients on the right are evaluated at $\eta=0$. The wall magnetic field and the first flux favor increasing $X$, while the second flux favors increasing $Y$.

At the minimum of this approximate potential, $V_2=V_{\rm wall}+V_1$. With $n_1=n_2=2/3$ in \eqref{eq:meanfluxsquares}, this gives
\begin{equation}\label{eq:intro-aspect-balance} \frac{X^2}{Y^2} =\frac{6W^2Z}{q}+\frac{U^2}{V^2}. \end{equation}
The first term comes from the magnetic field on the wall. Since $W$ and $Z$ are large in Planck units, it produces a substantial hierarchy. Using the other lengths at our numerical minimum gives $X/Y\simeq203$, in excellent agreement with the full minimization.

For the shorter directions the stabilization also involves the dependence of the Casimir energy on the individual winding lengths. In Sec.~\ref{sec:homogeneous} we find a positive minimum of the reference potential in all seven lengths, three metric shears and the wall gauge field amplitude $b$ along the twisted circle.
Varying $b$ costs magnetic energy because the one-form along the twisted circle is not closed. Two bulk axions and a wall Wilson angle $\theta_s$ remain flat at this order (Sec.~\ref{subsec:reference-minimum}). We denote these three compact angles together with the eleven fields above by $\phi$.

\subsubsection*{\mdseries\itshape How much energy does localization cost?}

The very cancellation that allows the Casimir energy to compete makes it important to understand the energetics of the spatially varying fields. A correction of even one thousandth of the original curvature energy would be comparable to the entire Casimir contribution.

A small surface linking any one of the five-planes must carry its magnetic charge. Near the plane the magnetic field and metric gradients grow rapidly. In Sec.~\ref{sec:sourced-fields} we match onto the known exterior solution of an isolated supersymmetric five-plane, in which the transverse magnetic flux, internal metric and external warping are all determined by a single function $K$.
We join these solutions on the compact space using the Bianchi identity. Thus the starting configuration for our stabilization analysis already incorporates the localized sources and their fields, without smearing.

There is a useful cancellation. The additional negative energy from concentrating the tension at the five-planes cancels the energy of their transverse magnetic fields and the corresponding metric gradients. The remaining tension supplies the cross term in \eqref{eq:intro-om5-square}.

We can use the same physics to improve the starting configuration further. In the presence of warping, the square combining the flux and the curvature of the circle fibration carries a spatially varying weight $1/K$. It costs less energy to carry a given mismatch between flux and curvature where $K$ is larger.
Completing the square at the level of the fields tells us how to redistribute both quantities to take advantage of this, keeping the flux periods and total twist fixed. We make a corresponding adjustment of the magnetic field on the wall.

This gives us an explicit configuration for each choice of $\phi$, already close to solving the local equations of motion. The curvatures and field strengths are weak outside the five-plane cores (Sec.~\ref{subsec:weakfields}). For the cores we use the charge, tension and local stability of the supersymmetric sources, together with effective field theory matching to the weak fields incident from the rest of the compactification.

\subsubsection*{\mdseries\itshape Stability under general field variations}

Does the positive minimum survive when we allow all the physical fields to relax?

Denote the additional internal field variations, including the Kaluza--Klein modes, by $\chi$. In computing their effect on $V_{\rm eff}$ we account both for the residual correction to the warp factor on our starting configuration and for its response to variations of the internal fields.

In Sec.~\ref{subsec:residual-hessian} we address this question directly in the two-derivative bulk and boundary theory with the leading Casimir energy evaluated on the mean geometry. We bound the residual forces from above and the Hessian from below for simultaneous variations of the eleven stabilized mean fields and all allowed scalar and pseudoscalar Kaluza--Klein modes up to total proper momentum $0.12/\lp$.
The forces tell us how strongly the fields are driven away from the starting configuration, and the Hessian how much they resist this displacement. Together these bounds establish a nearby positive local minimum at this resolution.

We also give a complementary argument particularly useful for incorporating higher-derivative and subleading quantum effects. For each choice of $\phi$ in the well we establish a nearby minimum $\chi_*(\phi)$ in the profile directions. We then follow the energy
\begin{equation}\label{eq:valley-effective-energy} V_{\rm eff}\bigl(\phi,\chi_*(\phi)\bigr) \end{equation}
over a finite neighborhood of the minimum of the reference potential.

Here it suffices to establish two properties. The energy stays positive throughout the neighborhood, and every configuration on its boundary has a competitor of lower energy in the interior. The minimum therefore lies in the interior and has positive energy. Since the profiles already minimize the energy locally at each $\phi$, no simultaneous variation of the mean fields and profiles can lower the energy at this minimum.

The estimates in Sec.~\ref{sec:eftchange} extend over the full periods of the three compact angles. We can therefore minimize over these as well, whether or not corrections lift their degeneracy. An angle that remains exactly flat simply labels a family of degenerate minima.
We find that the positive minimum persists under the source matching assumptions and standard M-theory EFT power counting specified in Sec.~\ref{sec:inhomogeneous} and Appendix~\ref{app:eftnumbers}.

Two aspects of this result are particularly useful to check by hand. The first is how much the internal fields can lower the energy by readjusting. In Sec.~\hyperlink{subsubsection.5.1.1}{\ref*{sec:inhomogeneous}.1.1} we estimate the residual forces on the spatially varying fields and compare them with the restoring forces determined by the Hessian.
Already from the scales and field profiles obtained in Secs.~\ref{sec:sourced-fields}--\ref{sec:homogeneous}, one can see why the resulting shifts should be very small, even for the longest wavelength modes.

The second is the insensitivity of the minimum to unknown higher dimension operators in the M-theory action. Taking their dimensionless Wilson coefficients to be of order one suffices within our EFT argument (given the standard matching assumptions and power counting we specify). How much larger could they be?
In Sec.~\ref{sec:WilsonBarrier} we give simple estimates of their effects on the potential barrier toward larger volume, followed by more detailed calculations. For the two representative interactions for which we follow the minimum to its disappearance, this requires coefficients many orders of magnitude larger than unity, extrapolating each correction individually.

We have included these estimates so that the reader can check the physical origin and size of both effects independently of the Python code we supply for the more extensive calculations.

{Appendix~\ref{app:HWlocal} establishes the consistency of the $E_8$ gauge bundle over the full wall (see also \texttt{Sector.md}, \S1).} We provide Lean proofs of the gluing relations on two wall cycles, their Chern--Simons periods and the resulting quantization condition on the bulk flux coefficient $p^{\prime}_3$ (Appendix~\ref{app:lean-wall}).

{\interlinepenalty=10000\relax The $E_8$ wall suggests a natural home for a particle physics sector. We describe some progress in this direction in the conclusion. Obtaining realistic hierarchies and field content together with explicit de Sitter stabilization remains an interesting challenge. The combination of reasoning, search and numerical calculations involved makes this problem particularly well suited to investigation with modern AI models, and we anticipate rapid progress.\par}
\penalty0
\subsection{Role of AI}\label{subsec:role-of-ai}

This model and its EFT stability derivation were generated in several steps that used a combination of frontier AI generation and experienced human input. 

An initial prompt requested a physically rigorous explicit de Sitter model from an OpenAI model that has reliably generated highly significant mathematics and theoretical computer science results.
In that prompt we asked for a quantitatively controlled metastable de Sitter vacuum in M theory, suggesting as a starting point the mechanism involving negative curvature, Casimir energy and quantized flux developed in our earlier work \cite{DeLuca:2021pej}. It explicitly allowed timelike boundaries and invited other approaches, including those reviewed in the Snowmass white paper \cite{SnowmassCosmo}. In other prompts we asked for de Sitter vacua along the lines of KKLT~\cite{KKLT}.

Among the responses was a variant of the present construction, with twist $N=24$. Interestingly, the AI model combined the simplest elements of both approaches, along with many other insights and ingredients from the literature. The perfect square in \eqref{eq:intro-om5-square} is dual to the flux square of Giddings, Kachru and Polchinski (GKP)~\cite{GiddingsKachruPolchinski} in the type IIB compactifications underlying KKLT. In our hyperbolic construction~\cite{DeLuca:2021pej}, we used warp gradients to reduce the net curvature energy enough for Casimir energy and quantized flux to compete with it at large radius. The present model also features negative curvature, flux and Casimir, but the near cancellation in the dual-GKP square is what plays the role of enabling Casimir to compete consistently with curvature.  The negative curvature arises here from a twisted torus explored in \cite{SilversteinNil} and work by Gur-Ari~\cite{GurAriNil} . A Ho\v{r}ava--Witten boundary~\cite{HWString,HWBoundary1996} plays an important role as well.

The AI model described its stability result as conditional, with an exposition that was difficult for the authors to parse directly. 
{The initial $N=24$ construction already included spatially varying fields
and gave a conditional argument for stability under simultaneous variations
of all the physical fields. We verified the main stabilization mechanism.
What remained unclear to us was how to justify the quantitative bounds
on which the stability argument depended.}

 We emphasized that one could take the known local physics of the isolated sources as input and use EFT to compute the effects of compactification and the interactions among the sources.
We contributed specific strategies for this analysis. Examples included solving for the warp factor as a functional of the other fields near the $\phi$ minimum, expanding about a field configuration matched to the localized sources as in~\cite{Dong:2010pm}, and using approximate momentum conservation to limit mode mixing and bound the forces on the KK modes $\chi$. We also stressed the tractability of bounding the full Hessian up to a high KK level. Through further sampling with these and related inputs, we elicited a physically rigorous EFT argument from an AI model adept at rigorous mathematics.

Further sampling yielded a simpler construction with twist $N=4$.
A subsequent run chose the fluxes used here and derived stability under standard EFT
assumptions, drawing in particular on our suggestions to use the known
locally supersymmetric solutions near the sources and to solve the warp factor
constraint, exploiting the weakness of warping in the bulk.  In a further run, a closely related internal model independently checked the argument, confirmed stability under those assumptions, and obtained the tighter estimate of the energy corrections used in Sec.~\ref{sec:eftchange}.

Together with various AI models including Astra, we developed the argument further, working through the model setup and $\phi$ stabilization. In addition to the original stability argument, presented in \S\S5.2--5.5, we developed the more direct calculation in \S5.1. There we bound the residual forces and the Hessian for simultaneous variations of the mean fields and KK modes up to total momentum $0.12/\ell_{11}$, using the homogeneous Casimir energy (a good approximation).
We also went beyond the original derivation by quantifying the insensitivity of the minimum to higher dimension operators. As expected from the weakness of the curvatures and field strengths, the operators we examine in Sec.~\ref{sec:WilsonBarrier} have very little effect on the volume barrier for standard Wilsonian coefficients. 

Having established by hand the basic hierarchies that underlie the model's stability, we used AI to generate code for numerical verification, {as well as Lean proofs of the gluing relations on two wall cycles, their Chern--Simons periods and the resulting flux quantization condition. We give the argument for global consistency of the wall bundle in {Appendix~\ref{app:HWlocal} (see also \texttt{Sector.md}, \S1).}}  
In addition to the extensive feedback and iteration with the models discussed above, we audited the calculations reported here and in the accompanying files. We used a blind AI review to cross-check the Python calculations and assess their reproducibility. We also inspected a sample by hand and cross-checked results against calculations in Wolfram Mathematica. In particular, we manually reproduced the calculations in Sec.~\ref{sec:homogeneous} using Mathematica. The Lean formalization of the gauge bundle calculation was AI-generated (see Appendix~\ref{app:lean-wall} for details).

This new model neatly combines existing elements from the human literature to a remarkable extent. Many of the individual ingredients were familiar, yet they had not been put together in this way. In this loose sense, the example illustrates the possibility of generating genuinely new research within the ``convex hull'' of existing human output. This observation of course places no limit on the creativity of AI models beyond that.

We were particularly amused by the AI model's emphatic insistence on the
principles of effective field theory, in both directions, in its own writeup. For example, in
assessing the short proper-time contributions to a loop integral in the $N=4$ model, it admonished
itself, ``\textbf{Important:} not labelling the effects of short times
`analytic matching hence OK'.'' It proceeded to estimate the effects of the
corresponding local terms on stability. Conversely, in addressing
nonperturbative (NP) corrections, it remarked, ``Needn't establish, e.g.,
existence/absence of a membrane saddle in each torsion class, explicitly
calculate the first nonzero breaking of any continuous shift, or assert
precision of the instanton expansion. But check it's robust to the powers
of \textbf{expected} NP corrections.''

Perhaps most eloquently, it
summarized its approach in the introduction to its revised manuscript,
``I'll give numerical bounds \textbf{at power-counting accuracy}, e.g. on
loop, omitted-operator and high-frequency projection effects, as well as
some ordinary inequalities on the leading action. Inequalities on EFT
remainders are in this sense --- NOT mathematical bounds on Wilson
coefficients or precision bounds on loops. It's important to check there's
room in the power counting for the argument to work.''

We leave the last word to the frontier AI model that independently reviewed the argument.
On matching the bulk solution to the known physics near the localized
sources, it advised, ``Covariant regulated reasoning here is
\textbf{matched}. Don't smear away a physical defect, solve into a naked
singularity, or demand a small linearized derivative at its position.''
In its summary it asked, ``Is the positive energy well stable?'' Its answer was
``\textbf{My verdict: supported at the stated EFT accuracy.}''

	\section{M-theory setup}\label{sec:setup}

\subsection{M-theory and supergravity ingredients}
\label{subsec:ingredients}

We first specify the bulk, five-plane and wall terms in the action
and the origin of the quantum vacuum energy. We display only the
bosonic fields. In $(-+\ldots+)$ signature the bulk supergravity
action is \cite{CJS}
\begin{equation}
	S_{\rm bulk}=\frac{1}{2\kappa_{11}^2}
	\left[\int d^{11}x\,\sqrt{-g}\left(R_{11}-\frac12 |G_4|^2\right)
	-\frac16\int C_3\wedge G_4\wedge G_4\right]\,,
	\label{eq:convbulk}
\end{equation}
where $|G_4|^2=G_{MNPQ}G^{MNPQ}/24$, the indices $M, N=0,\ldots, 10$ and $ 2\kappa_{11}^2=(2\pi)^8\lp^9$. Our construction will use various  ingredients that we will explain next, leading to a total action
\begin{equation}
	S_{\rm eff}=S_{\rm bulk}+S_{\rm Cas}
	+S_{\rm OM, tens}+S_{\rm mag}+S_{\rm HW}
	\,.
	\label{eq:convtotal}
\end{equation}

The quantum term $S_{\rm Cas}$ arises because fermions acquire a
minus sign under a translation, denoted by $\lambda$ in
Sec.~\ref{subsec:geometry}, that acts periodically on the bosons
\cite{ScherkSchwarz,Rohm,DeLuca:2021pej}. For paths that close by this translation
the 128 bosonic and 128 fermionic polarizations of eleven-dimensional
supergravity contribute with the same sign to the one-loop energy.
We compute it in Sec.~\ref{subsec:Casimir}. Its stress tensor is
\begin{equation}
	T^{\rm Cas}_{MN}=-\frac2{\sqrt{-g_{11}}}
	\frac{\delta S_{\rm Cas}}{\delta g^{MN}}.
	\label{eq:convCasstress}
\end{equation}

The next ingredient is negative tension orientifold 5-planes, wrapping the four space-time directions and two internal dimensions. Denoting by $\Sigma_a$ the orientifold worldvolume, and the induced metric by $h^{(a)}$, the orientifold tension contribution to the action reads
\begin{equation}
	S_{\rm OM,tens}=-\sum_a\mu_a\int_{\Sigma_a}\dd^6\xi
	\sqrt{-h^{(a)}},\qquad
	\mu_a=-\frac{T_5}{2},\qquad q_a=2\kappa_{11}^2\mu_a=-\frac q2.
	\label{eq:convOMaction}\,,
\end{equation}
where $T_5$ is the M5-brane tension, and $q$
is one unit of magnetic M5 flux \cite{WittenQuant,ConradM},
\be
T_5=\frac1{(2\pi)^5\lp^6},\qquad
q=2\kappa_{11}^2T_5=(2\pi)^3\lp^3.
\label{eq:M5fluxunit}
\ee
The OM5 plane has a magnetic coupling $\mu_a\int_{\Sigma_a}C_6$, contributing 
$\dd G_4=\sum_a q_a\delta_5(\Sigma_a)$ to the flux equation. This is taken into account by the term $S_{\rm mag}$.

The compactification has a timelike boundary, a Ho\v{r}ava--Witten
(HW) wall \cite{HWString,HWBoundary1996}. Anomaly cancellation ties
the boundary condition on $C_3$ to the $E_8$ gauge field and the
spin connection on the wall. Through two derivatives the bosonic wall action is
\begin{equation}
 S_{\rm HW}=\int_{\partial M_{11}} d^{10}x\,\sqrt{-h}\,
 \left[\frac{\mathcal K}{\kappa_{11}^2}
 -\frac{1}{4\lambda_b^2}\tr(F_{ab}F^{ab})\right],
 \label{eq:HWtwoDeriv}
\end{equation}
where $\lambda_b^2=2(2\pi)^7\ell_{11}^6$ and $F_{ab}$ is the
$E_8$ field strength. We integrate once over the physical wall with
induced metric $h_{ab}$. With $n$ the outward unit normal,
$\mathcal K_{ab}=\tfrac12(\mathcal L_n h)_{ab}$ is the extrinsic
curvature and $\mathcal K=h^{ab}\mathcal K_{ab}$ its trace.
The first term is the Gibbons--Hawking--York term
$S_{\rm GHY}$~\cite{YorkSurface,GibbonsHawkingAction}.
Varying the induced metric freely gives
\begin{equation}\label{eq:HW-junction-condition}
 \mathcal K_{ab}-\mathcal K h_{ab}=\kappa_{11}^2 T^{\rm YM}_{ab},
\end{equation}
where $T^{\rm YM}_{ab}$ is the wall gauge stress tensor.
See Moss~\cite[Sec.~II]{MossBoundary} and Appendix~\ref{app:GHY}.
We treat the wall curvature-squared interaction in
Secs.~\ref{sec:eftchange} and~\ref{sec:WilsonBarrier}.

The resulting equations of motion, which we will be studying in detail in coming sections, are\footnote{For our purely internal magnetic background $G_4\wedge G_4=0$
	by internal dimension, although this term must be retained in the
	general fluctuation equations.}
\begin{align}
	R_{MN}-\frac12g_{MN}R
	&=\frac1{12}\left(G_{MPQR}G_N{}^{PQR}
	-\frac18g_{MN}G_{PQRS}G^{PQRS}\right)
	+\kappa_{11}^2T_{MN},\notag\\
	\dd *_{11}G_4+\frac12G_4\wedge G_4&=0,
	\label{eq:convEOM}
\end{align}
and the general Bianchi identity is
\begin{equation}
	\dd G_4=\sum_{a}q_{ a}
	\delta_5(\Sigma_{a})
	+2g_b\sum_w s_w\delta_w\wedge I_4.
		\label{eq:convsourceBI}
\end{equation}
Here the wall term is written on the doubled space. The one-form $\delta_w$ is localized at wall image $w$, $s_w$ gives its orientation, and $g_b=\kappa_{11}^2/\lambda_b^2=q/(16\pi^2)$. The wall characteristic form $I_4$ is normalized so that $g_b I_4$ is the tangential $G_4$ on the $z=0$ side, as given in \eqref{eq:HWwallcurvature}. For the homogeneous metric and magnetic gauge field used below, the internal part of $I_4$ vanishes. The Bianchi identity for the internal flux then specializes to
\begin{equation}
	\dd G_4=\sum_a q_a\delta_5(\Sigma_a)\,.
	\label{eq:convsourceBIspecialized}
\end{equation}

\subsection{Geometry}
\label{subsec:geometry}

We will obtain solutions where the 11d metric is a warped compactification to $dS_4$, of the form
\begin{equation}
	\dd s_{11}^2=e^{2A(y)}\dd s_{dS_4}^2+g_{ij}(y)\dd y^i\dd y^j,
	\quad u\equiv e^{2A}\,,
	\label{eq:Einstein}
\end{equation}
with the warp factor related to the 4d Planck scale via
\be\label{eq:warped-planck-mass}
M_4^2=\frac1{\kappa_{11}^2}\int\dd^7y\sqrt{g_7}\,u\,.
\ee

Let us first discuss the internal geometry before including sources and their backreaction. The 7d internal space will contain a Nil manifold (with coordinates $(x,y,t)$) that will provide negative internal curvature, three circles (with coordinates $(u,v,s)$) and an interval (with coordinate $z$).

The Nil manifold, denoted $\mathcal N_N$, is obtained by identifying points of  $(x,y,t)\in\mathbb R^3$ under the group $\Gamma_N$ generated by
\begin{align}
	\mathsf T_x:(x,y,t)&\mapsto(x+1,y,t-Ny),\notag\\
	\mathsf T_y:(x,y,t)&\mapsto(x,y+1,t),\notag\\
	\mathsf T_t:(x,y,t)&\mapsto(x,y,t+1),\qquad N\in\mathbb Z.
	\label{eq:generaldeck}
\end{align}
We can view this as a $t$ circle fibred
over the $(x,y)$ torus, with the fiber gluing across $x \to x+1$ depending on the $y$ position. Equivalently, holding $x$ fixed we can regard $(t,y)$
as a two-torus. One circuit of the $x$ circle shears its lattice by
$N$ periods. This torus bundle appeared in M theory in
\cite{HullMassive,HullTwists,LoweTwisted}. The same geometry arises
by T-duality from a three-torus with $N$ units of three-form flux
\cite[\S2.2]{KachruSchulzTripathyTrivedi},
\cite{BouwknegtTDual}. For explicit descriptions of the nilmanifold
see also \cite[\S3.3.2]{HullReidEdwards} and
\cite[App.~A.1]{MarchesanoTorsion}.\footnote{%
For the general reduction on twisted tori see
\cite{ScherkSchwarz,KaloperMyers}. For flux vacua on nilmanifolds
and related torus fibrations see
\cite{CardosoIwasawa,SchulzO5,GranaTwisted}. For moduli stabilization
on twisted tori see \cite{SilversteinNil,GurAriNil}.
For potentials and gaugings with twist and flux in M theory and
type IIA see \cite{DallAgataFerrara,DAuriaTwist,DallAgataPrezas,
VilladoroFlux,CamaraFlux}.}
We will often use the invariant one-form
\begin{equation}
	f_N=\dd t+Nx\,\dd y\,.
	\label{eq:generalnil}
\end{equation}
A simple globally well-defined metric is
\begin{equation}
	\dd s_{\rm Nil}^2=X^2\dd x^2+Y^2\dd y^2+F^2f_N^2\,,
	\label{eq:simplenilmetric}
\end{equation}
with 
$X,Y, F$ constant length scales. Its Ricci scalar is
\begin{equation}
 R_{\rm Nil}=-\frac12\left(\frac{NF}{XY}\right)^2.
	\label{eq:nilR}
\end{equation}

Next we add four circle directions, $S_u^1\times S_v^1\times S_s^1 \times S_z^1$, each with unit period. We consider the following family of discrete identifications,
\begin{align}
	\mathsf A_N:&\quad (x,y,u,v,t,s,z) \to 
	(-x,y+\tfrac12,-u,v,-t+c_N,-s+\tfrac12,z),\notag\\
	\mathsf B_N:&\quad (x,y,u,v,t,s,z) \to
	(x+\tfrac12,-y,u,-v,-t+\tfrac N2y,-s,z),\notag\\
	\mathsf P:&\quad (x,y,u,v,t,s,z) \to (x,y,u,v,t,s,-z),\notag\\
	\mathsf\Omega:&\quad (x,y,u,v,t,s,z) \to
	(x,y,u+\tfrac12,v+\tfrac12,t+\tfrac12,s+\tfrac12,\tfrac12-z)\,,
	\label{eq:generalmaps}
\end{align}
with 
\begin{equation}
	N=4k,\qquad k\in\mathbb Z_{>0},\qquad
	c_N=\frac N8+\frac12.
	\label{eq:allowedN}
\end{equation}
The freely acting $(A_N, B_N)$ will be important for projecting out some of the metric deformations. Indeed, arranging six of the internal dimensions into pairs $(dx, du),\,(dy, dv),\,(f_N, ds)$, we see that cross-terms within each pair are invariant, while cross-terms between different pairs are projected out. Note also that the product $A_N B_N$ reverses $(x,y,u,v)$; this will be combined with $\Omega$ in order to obtain orientifold planes.

The reflection $P$ transforms the $z$ circle into an interval $I=[0,1/2]$. Then $\Omega$ exchanges the endpoints, leaving one physical $E_8$ wall. The fixed points of
$\mathsf\Omega\mathsf A_N\mathsf B_N$ are
\begin{equation}
	x,y,u,v\in\{1/4,3/4\},\qquad z=1/4,
	\qquad t,s\ \text{arbitrary}.
	\label{eq:generalcentres}
\end{equation}
The sixteen covering sheets give four physical two-tori; their local
transverse geometry is $\mathbb R^5/\mathbb Z_2$.  This reflection of the corresponding 5 internal directions, together with a parity transformation $C_3 \to - C_3$, and a compatible spin lift, gives 4 OM5$^-$ planes wrapping $(t,s)$, with charge $-q/2$ and tension $-T_5/2$ \cite{DasguptaMukhi,WittenFive,HananyKol}.
The OM5 planes distinguish six tangential directions from five transverse directions. A useful fiducial
ansatz that we will use below is 
\begin{equation}
	\dd s_{11}^2=K^{-1/3}\dd s_{6,0}^2
	+K^{2/3}\dd s_{5,0}^2,
	\label{eq:Kmetric}
\end{equation}
where the tension and magnetic charge of each five-plane fix $K$ and its accompanying four-form field. Section~\ref{sec:sourced-fields} constructs these fields and derives their contribution to the energy.

\begin{figure}[htbp]
 \centering\includegraphics[width=\linewidth]{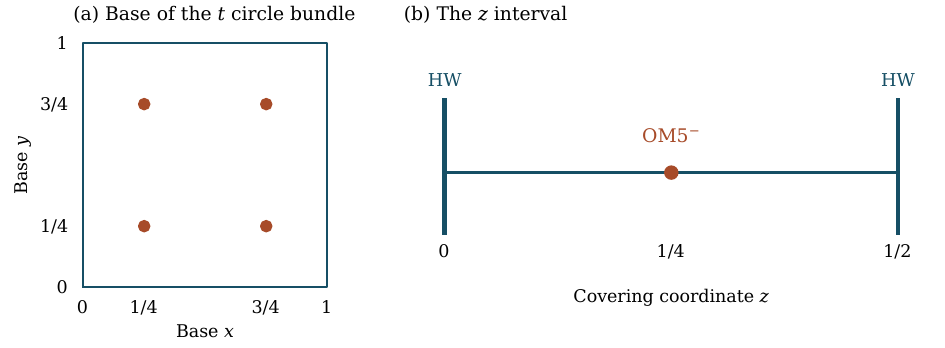}
 \caption{The OM5 planes wrap $(t,s)$. At each marked point of the
 $(x,y)$ base there are four choices of $(u,v)$, giving sixteen tori
 on the interval cover. The identifications group them into four
 physical tori. All lie at $z=1/4$. The two ends of the interval are
 images of the same HW wall.}
 \label{fig:om5locations}
\end{figure}

Figure~\ref{fig:om5locations} shows the source positions on the interval cover.

Finally, under $\lambda= \Omega P$, which produces a simultaneous $1/2$ translation of $(u, v, t, s, z)$, we take bosons to be periodic and fermions to be antiperiodic. This breaks supersymmetry and is the source of the Casimir energy contribution.

Having defined the quotients, we can now determine the most
general homogeneous invariant metric:
\begin{align}
	\dd s_{7,0}^2={}&X^2\dd x^2+Y^2\dd y^2
	+U^2(\dd u+3\alpha\,\dd x)^2
	+V^2(\dd v-3\beta\,\dd y)^2\notag\\
	&+F^2(f_N+\gamma w)^2+W^2w^2+Z^2\dd z^2.
	\label{eq:generalmetric}
\end{align}
Here $w=\dd s$, and $\alpha,\beta,\gamma$ are continuous dimensionless shear
parameters, and the factors of $3$ are chosen for future convenience. The volume and scalar curvature are
Therefore
\begin{equation}
	\vol_7=\frac{XYUVFWZ}{16},\qquad
	R_{7,0}=-\frac12\left(\frac{NF}{XY}\right)^2.
	\label{eq:generalvolumeR}
\end{equation}

\subsection{Fluxes and structure of $G_4$}
\label{subsec:fluxes}

There are different contributions to the 4-form field strength $G_4$. The first ones come from quantized fluxes, associated to closed non-trivial 4-forms. In units of the magnetic charge $q$, these are
\begin{align}
	G_{4,\rm{flux}}={}&q
	\bigl[p'_1\,\dd x\wedge\dd v\wedge f_N+p'_2\,\dd y\wedge\dd u\wedge f_N
	+g\,\dd x\wedge\dd y\wedge f_N\notag\\
	&\hspace{1.7em}
	+p'_3\,\dd u\wedge \dd v\wedge \dd s
	+p_1\,\dd x \wedge \dd v \wedge \dd s+p_2\,\dd y \wedge \dd u \wedge\dd s\bigr]\wedge\dd z
	\label{eq:generalflux}\,.
\end{align}
The allowed coefficients depend on the cycles of the quotient. In particular, the wall gauge field fixes the fractional part of a period involving $p'_3$, as we derive in Sec.~\ref{subsec:HW}. These fluxes contribute to the stabilizing potential through the energy density proportional to $|G_4|^2$.

The next contribution to $G_4$ comes from a scalar (from the point of view of the 4d spacetime) contribution from $C_3 \supset b_{\rm bulk}(x) \omega_3$ with $\omega_3=f_N \wedge \dd s \wedge \dd z$; this 3-form is globally well-defined and not exact. It gives $G_4 \supset \dd b_{\rm bulk} \wedge \omega_3+ N b_{\rm bulk}(x) \dd x \wedge \dd y \wedge \dd s \wedge \dd z$. For a space-time independent profile, the second term, when combined with other terms in $G_4$ and replaced in the flux energy density, contributes a potential that stabilizes $b_{\rm bulk}$. We will denote this contribution by $G_4/q \supset \lambda_{\rm ex} \dd x \wedge \dd y \wedge \dd s \wedge \dd z$.

The magnetic flux surrounding an OM5 plane is a four-form $Y_4$ in the
five transverse directions $(x,y,u,v,z)$. Near a plane its monopole
part is proportional to the angular volume form on the surrounding
$S^4$ on the cover, just as the flux of an ordinary monopole is proportional to the
area form on $S^2$. On the compact space a second component, with one
leg along the twisted fibre, accounts for the mean OM5 charge. Together they give
\begin{equation}
	G_{4,OM}=Y_4+q c_0\,\dd u \wedge \dd v \wedge  f_N \wedge \dd z.
	\label{eq:c0Ysplit}
\end{equation}
Since $\dd f_N=N\,\dd x\wedge\dd y$, the derivative of the second
term is $qNc_0\nu_5$, where
$\nu_5=\dd u\wedge\dd v\wedge\dd x\wedge\dd y\wedge\dd z$.
Writing $\rho=\tfrac1{32}\sum_{a=1}^{16}\delta^{(5)}_a$ for the
sum of coordinate delta functions at the planes normalized to unit mean, the
transverse Bianchi identity is
\begin{equation}
	\dd Y_4=\bigl(\underbrace{-32q\rho}_{\text{OM5 planes}}
	                  +\underbrace{(-qNc_0)}_{\text{twist times flux}}\bigr)\nu_5,
	\qquad \avg{\rho}=1.
	\label{eq:c0Yconstraint}
\end{equation}
On the interval cover $\int\nu_5=1/2$, and the sixteen sheets carry
total charge $-16q$. The periodic faces cancel in $\int\dd Y_4$ and
$Y_4$ pulls back to zero at the interval ends. Gauss' law therefore
gives $0=-16q-qNc_0/2$, or
\begin{equation}
	Nc_0=-32,\qquad
	\dd Y_4=32q(1-\rho)\nu_5.
	\label{eq:c0Yresult}
\end{equation}
For $N=4$ this fixes $c_0=-8$. The twist times flux balances the
mean charge, and the local excess or deficit sources $Y_4$.

This is the dual of the IIB charge balance in which $H_3\wedge F_3$
cancels the net localized D3 charge, including that of the O3 planes
\cite[Eqs.~(2.23)--(2.24)]{GiddingsKachruPolchinski}. To see the
map for this sector, reduce on $s$ and T-dualize the fibre $t$ on
the cover. The twist $N$ gives NS flux along $(x,y,\tilde t)$, where
$\tilde t$ is the dual circle, and the $c_0$ component gives RR flux
along $(u,v,z)$. Their product is the IIB flux charge
\cite[Sec.~2.2]{KachruSchulzTripathyTrivedi}. For the
flux/geometry map see also \cite{SchulzO5,SheltonDual}, and
for the earlier M and F theory flux constructions see
\cite{BeckerFlux,DRSFlux,GVWFlux}.

In summary, the total $G_4$ strength that we will use is
\begin{align}\label{eq:G4total}
G_4&= q
\bigl[p'_1\,\dd x\wedge\dd v\wedge f_N+p'_2\,\dd y\wedge\dd u\wedge f_N
+g\,\dd x\wedge\dd y\wedge f_N\notag\\
&\qquad
+p'_3\,\dd u\wedge \dd v\wedge \dd s
+p_1\,\dd x \wedge \dd v \wedge \dd s+p_2\,\dd y \wedge \dd u \wedge\dd s\bigr]\wedge\dd z\notag\\
&\qquad+q \lambda_{\rm ex} \dd x \wedge \dd y \wedge \dd s \wedge \dd z+Y_4+q c_0\,\dd u \wedge \dd v \wedge  f_N \wedge \dd z.
\end{align}

\subsection{How the wall gauge field fixes a fractional four-form flux}
\label{subsec:HW}

At $N=4$, the five-plane charge fixes $c_0=-8$ by
\eqref{eq:c0Yresult}. This is the coefficient of
$\dd u\wedge\dd v\wedge f_4\wedge\dd z$ in $G_4/q$.
We now determine the allowed coefficient $p'_3$ of the term with
$\dd s$ in place of $f_4$. Both terms contain $\dd z$, so we measure
them by integrating $G_4$ across the interval. The wall gauge field
fixes the fractional part of this integral. We apply this condition on
two cycles of the projected space. The first gives the fractional flux
shift from the flat wall connection. The second determines which integer
shifts are compatible with the same wall bundle.

\paragraph{The flux integral and its boundary.}
Choose a generic point $(x_0,y_0)$ in the $x,y$ base. This means that
$\mathsf A_4$, $\mathsf B_4$ and $\mathsf A_4\mathsf B_4$ each move
the point, even after accounting for lattice translations.
Throughout the first flux integral and its wall Chern--Simons calculation
we hold $x=x_0$ and $y=y_0$ fixed. We want to sweep a three-torus
across the interval whose two ends are identified by $\mathsf\Omega$.
The $u,v,s$ torus at fixed $t$ is sent to a different torus at
$t+1/2$. Instead let the third circle go once around both $t$ and $s$,
writing $t=s=\sigma$. Their simultaneous half-shift now preserves
the circle. The glides identify this torus with tori over other base
points, and $\mathsf\Omega$ exchanges the two wall images.
Thus one copy of the unit-period torus
at $z=0$ maps one-to-one onto the physical wall cycle $\Sigma$.
We can compute the Wilson lines on this copy. Sweeping it across the
interval and identifying the two ends gives the four-chain
\begin{equation}
 B=\big(\Sigma\times[0,\tfrac12]_z\big)/\langle\mathsf\Omega\rangle,
 \qquad \mathsf\Omega:(u,v,\sigma,z)\mapsto
 (u+\tfrac12,v+\tfrac12,\sigma+\tfrac12,\tfrac12-z).
 \label{eq:HWchain}
\end{equation}
On $B$, $\dd x=\dd y=0$ and $f_4=\dd t+4x\,\dd y=\dd s=\dd\sigma$.
Thus only the two terms of interest survive and their coefficients add.
Integrating over the half interval and dividing by the order of the
endpoint exchange gives
\begin{equation}
 \int_B G_4/q
 =\underbrace{\tfrac12}_{z\ {\rm interval}}\,
  \underbrace{\tfrac12}_{\mathsf\Omega\ {\rm quotient}}\,(c_0+p'_3)
 =\frac{-8+p'_3}{4}.
 \label{eq:HWgenericperiod}
\end{equation}

We can measure the same flux at the boundary. A membrane wrapping
$\Sigma$ has phase $\exp(2\pi i\int_\Sigma C_3/q)$, so its period is
defined modulo one. Stokes' theorem and the Ho\v{r}ava--Witten wall
condition at $z=0$ give, with our orientation,
\begin{equation}
 \int_B G_4/q\equiv\int_\Sigma C_3/q
 \equiv {\rm CS}_{E_8}(A;\Sigma)-\tfrac12{\rm CS}_{\rm grav}(\omega;\Sigma)
 \pmod 1 .
 \label{eq:HWwallperiod}
\end{equation}
Here $A$ is the wall gauge connection, $\omega$ the Levi--Civita
connection, and $\mathrm{CS}$ their Chern--Simons periods
\cite{HWBoundary1996,DFMThreeForm}. The gravitational term vanishes
on this torus. In the homogeneous wall frame the connection along
$u$ and $v$ is zero, so its restriction to $\Sigma$ is proportional
to $\dd\sigma$. Every term in its CS form then contains a repeated
$\dd\sigma$, and the frame is preserved by all three translations.
Appendix~\ref{app:HWlocal} gives the frame check and the local form
of the wall condition.

\paragraph{The wall bundle on $\Sigma$.}
The two factors of $(SU(3)_m\times E_6)/\mathbb Z_3\subset E_8$
play different roles. {Appendix~\ref{app:HWlocal} shows that the magnetic and flat fields glue to a single $E_8$ connection over the full wall.} The $SU(3)_m$ field supplies the wall magnetic
energy. At the reference configuration its potential and curvature are
\begin{equation}
 V_m=\tfrac13\operatorname{diag}(1,1,-2),\qquad
 A_m=2\pi x V_m\,\dd u,\qquad F_m=2\pi V_m\,\dd x\wedge\dd u .
 \label{eq:HWmagneticconnection}
\end{equation}
Since $x$ is fixed on $\Sigma$, this restriction is flat. Its three
Wilson lines (parallel transports around the three circles) are diagonal
in a common basis, so they can be represented by a constant diagonal
potential on the torus. Both its derivative and its wedge square vanish.
Its CS period on $\Sigma$ is therefore zero. We will also need the
specific magnetic identification around $v$, $k_v=\operatorname{diag}(-1,-1,1)$,
when we measure a smaller cycle below.

The nonzero period comes from the flat $E_6$ field. A flat field on
a torus is specified by its Wilson lines. Here they take values in
$H=SU(3)^3/\mathbb Z_3^{\rm diag}$. Put $\zeta=e^{2\pi i/3}$. On a
basis $e_0,e_1,e_2$, the clock $D$ acts by $D e_j=\zeta^j e_j$ and
the shift $S$ by $S e_j=e_{j+1}$ (indices modulo three). We identify
the $u$ faces by $(D,D,D)$ and the $v$ faces by $(S,S,S)$, with one
matrix in each factor of $H$. The commutator in each factor is
$DSD^{-1}S^{-1}=\zeta\mathbf1$. The three phases together are the
identity in $H$, so the two identifications commute there.

Around $\sigma$ take the Wilson line ${W_\sigma^{\rm flat}=(W_\sigma^{(1)},1,1)}$, with
\begin{equation}
 Q=\tfrac13\operatorname{diag}(1,1,-2),\qquad
 {W_\sigma^{(1)}}(a)=e^{2\pi iaQ}
 =\operatorname{diag}(e^{2\pi ia/3},e^{2\pi ia/3},e^{-4\pi ia/3}).
 \label{eq-WL-sigma}
\end{equation}
Flatness requires that going around $\sigma$ and $v$ in either order
give the same transport. Since the last two entries of ${W_\sigma^{\rm flat}}$
are fixed, this requires $S {W_\sigma^{(1)}} S^{-1}={W_\sigma^{(1)}}$ in the first
factor. The shift cycles its diagonal entries, so they must be equal.
Thus $a=0,1,2$ modulo three. For our wall bundle used here we choose $a=1$,
giving ${W_\sigma^{(1)}}=\zeta\mathbf1$. Equivalently, the $s$ faces are glued
by ${g_s}=(\zeta^{-1}\mathbf1,1,1)$ and the $t$ faces by the identity.
{The return holonomy around $t=s=\sigma$ is $W_\sigma^{\rm flat}=g_s^{-1}$.}

\paragraph{Computing the period of the flat field.}
To compute the CS period, we will write the flat potential
$A=-i(\dd U)U^{-1}$ explicitly. Following Selivanov and Smilga
\cite[Eqs.~(5)--(9)]{SelivanovSmilga}, let $U(u,v,\sigma)$ transport
a gauge vector in the first $SU(3)$ factor from $0$ to $\sigma$ at
fixed $(u,v)$. Choose $A_\sigma$ independent of $\sigma$ and write
$A_\sigma=2\pi T(u,v)$. The transport equation
$\partial_\sigma U=iA_\sigma U$, with $U(u,v,0)=\mathbf1$, then gives
$U(u,v,\sigma)=e^{2\pi i\sigma T(u,v)}$.

On the $\sigma$ circle alone we used $T=Q$ in \eqref{eq-WL-sigma}.
On the torus, crossing the $u$ face must conjugate $T$ by $D$, and
crossing the $v$ face must conjugate it by $S$. A fixed diagonal $Q$
cannot obey the second condition because $S$ moves its $-2/3$ entry
to another gauge direction. We therefore let $T(u,v)$ be a rotated
copy of $Q$. To specify $T$, we need to say which combination of the
three gauge components has eigenvalue $-2/3$ at each $(u,v)$. Let
$n(u,v)$ be a unit vector in that direction. Then $Tn=-\tfrac23 n$,
and $T$ acts by $1/3$ on every vector perpendicular to $n$. Only the
complex line spanned by $n$ matters, so its overall phase is arbitrary.
Both eigenvalues give $\zeta$ after a full turn, so rotating this line
preserves ${W_\sigma^{(1)}}=\zeta\mathbf1$.

Choose $n(u,0)=e_0$. At $v=1$ the line it spans must lie along
$S e_0=e_1$. A smooth rotation between the two directions has amplitudes
$\cos f(v)$ and $\sin f(v)$, where $f$ is zero near $v=0$ and
$\pi/2$ near $v=1$. Under $u\to u+1$, the clock leaves $e_0$ fixed
and multiplies $e_1$ by $\zeta$. We implement this with the phase
$e^{2\pi i u/3}$ on the second amplitude. Writing $\Pi$ for the
projector onto the line spanned by $n$, we obtain
\begin{equation}
 n(u,v)=\cos f(v)\,e_0+e^{2\pi i u/3}\sin f(v)\,e_1,\qquad
 \Pi=nn^\dagger,\qquad T=\tfrac13\mathbf1-\Pi .
 \label{eq:HWclockshiftline}
\end{equation}
At $v=1$ the overall phase of $n$ drops out of the projector, so
$\Pi(u,1)=S\Pi(u,0)S^{-1}$. The $u$ faces likewise glue by $D$.
With this projector the transport matrix is explicit,
\begin{equation}
 U=e^{2\pi i\sigma T}
   =e^{2\pi i\sigma/3}\big[(\mathbf1-\Pi)+e^{-2\pi i\sigma}\Pi\big].
 \label{eq:HWflatU}
\end{equation}
Differentiating $U$ along $\sigma$ recovers $A_\sigma=2\pi T$.
Differentiating its projector along $u$ and $v$ gives $A_u$ and $A_v$,
the other two components entering the CS form. The potential is flat
because its transport on a patch, $U_{\rm end}U_{\rm start}^{-1}$,
depends only on the endpoints.

With our Hermitian potential, $F=\dd A-iA\wedge A$, and the CS form is
\begin{equation}
 \omega_3(A)=\frac{1}{16\pi^2}\tr\!\left(A\wedge\dd A
                          -\frac{2i}{3}A\wedge A\wedge A\right),
 \qquad \tr=\Tr_{\bf248}/30 .
 \label{eq:HWCSloc}
\end{equation}
Flatness gives $\dd A=iA\wedge A$, so the two terms combine to
$i\,\tr(A^3)/(48\pi^2)$, with exterior products understood.
Using $\tr=2\Tr_{\bf3}$ in the first factor and substituting
\eqref{eq:HWflatU} gives the Selivanov--Smilga formula
\cite[Eqs.~(23)--(26)]{SelivanovSmilga}. Write $L_j=U^{-1}\partial_j U$.
In the orientation $\dd u\wedge\dd v\wedge\dd\sigma$, the cube of the
one-form picks out all three derivatives and gives
\begin{equation}
 {\rm CS}\equiv-\frac{1}{24\pi^2}\int_\Sigma\Tr_{\bf3}[(U^{-1}\dd U)^3]
 =-\frac{1}{8\pi^2}\int_{[0,1]^3}
           \Tr_{\bf3}\!\big(L_\sigma[L_u,L_v]\big)\,
           \dd u\,\dd v\,\dd\sigma\pmod 1 .
 \label{eq:HWflatCSU}
\end{equation}
The $\sigma$ derivative gives $L_\sigma=2\pi i T$. The $u,v$
derivatives act only on its projector. For $\Pi=nn^\dagger$ this gives
\begin{equation}\label{eq:clock-shift-trace}
 \Tr_{\bf3}\!\big(L_\sigma[L_u,L_v]\big)
 =8\pi i\sin^2(\pi\sigma)
 \left[\partial_u(n^\dagger\partial_v n)-\partial_v(n^\dagger\partial_u n)\right].
\end{equation}
Appendix~\ref{app:HWmatrix} works out this trace and the passage to a
single periodic frame. Here $n^\dagger\partial_v n=0$ because $v$
rotates the line with real amplitudes. {The $u$ derivative acts only on the phase of the coefficient
multiplying $e_1$ in $n$. This coefficient has squared magnitude $\sin^2 f(v)$.}
Hence $n^\dagger\partial_u n=(2\pi i/3)\sin^2 f(v)$. Substitution gives
\begin{equation}
 {\rm CS}_{E_8}(A;\Sigma)
 \equiv-\frac23\,
 \underbrace{\int_0^1\dd u}_{1}\,
 \underbrace{\int_0^1\partial_v\!\big(\sin^2 f(v)\big)\,\dd v}_{1}\,
 \underbrace{\int_0^1\sin^2(\pi\sigma)\,\dd\sigma}_{1/2}
 =-\frac13\pmod 1 .
 \label{eq:HWthird}
\end{equation}
The sign comes from $-\partial_v(n^\dagger\partial_u n)$, and the
$v$ integral uses only the endpoints of the smooth rotation. For
flat connections on a three-torus see
\cite{KacSmilga,KeurentjesTriples,BFMTriples,deBoerTriples}, and
for the heterotic analogue of the fractional flux shift see
\cite{GukovFractionalCS}.
Gauge bundles also enter the quantization of bulk flux in the KKLT
examples of Compagnin et al.~\cite{CompagninMillionDS}, who use
$\mathrm{PSO}(8)$ compensator bundles on D7-branes to cancel the signs
from odd three-form flux quanta on the orientifold cover.

An earlier proposal to use discrete holonomies for stabilization on
nilmanifolds \cite{SilversteinNil} motivated Gur-Ari's analysis
\cite[\S6]{GurAriNil}. In massive type IIA, he showed that gauge
invariance rules out the proposed contribution of discrete $B_2$
Wilson surfaces to the energy of the Ramond--Ramond two-form field
strength. Here the flat $E_6$ connection carries no local Yang--Mills
energy. Its Chern--Simons invariant fixes the fractional part of the
bulk flux through $B$ by \eqref{eq:HWwallperiod}. The energy comes
from the field strengths $G_4$ in the bulk and $F_m$ on the wall.

\paragraph{The allowed values of $p'_3$.}
The five-plane charge has fixed $c_0=-8$. The flat $E_6$ connection
has now given the wall period $-1/3$ on the generic torus $\Sigma$.
Equating this period modulo one to the bulk integral
\eqref{eq:HWgenericperiod}, as required by \eqref{eq:HWwallperiod}, gives
\begin{equation}\label{eq:torus-allowed-flux}
 \frac{-8+p'_3}{4}=-\frac13+m,\qquad
 p'_3=\frac{20}{3}+4m,\qquad m\in\mathbb Z .
\end{equation}
Every integer $m$ passes this first test at the generic point $(x_0,y_0)$.
The bulk flux must also match the wall period at $(x,y)=(1/4,1/4)$.
Here $\mathsf A_4\mathsf B_4$ takes the fibre to itself and identifies
$(u,v,\sigma)$ with $(-u,-v,\sigma+1/2)$. Half the $\sigma$ range
therefore covers the wall cycle once. Sweeping this cycle across the
same $z$ interval gives half the first bulk integral, $-1/6+m/2$.

Our wall bundle has Chern--Simons period $-1/6$ modulo one on this
smaller cycle ${\Sigma_{\rm small}}$ (Appendix~\ref{app:HWsmall} computes it using the magnetic
gluing $k_v$). To see what goes wrong for odd $m$, take $m=1$. The bulk
gives $1/3$, half a unit away from the required $-1/6$. For any $m$ the
mismatch is $m/2$, and matching modulo one requires this to be an integer:
\begin{equation}
 \frac{-8+p'_3}{8}=-\frac16+\frac m2\equiv-\frac16\pmod1
 \quad\Longrightarrow\quad m=2m_3,\qquad m_3\in\mathbb Z .
 \label{eq:HWselectedflux}
\end{equation}
Thus $p'_3=20/3+8m_3$, or $Q_s\equiv p'_3/2=10/3+4m_3$.
The remaining integer $m_3$ is a choice of bulk flux. Increasing it
by one adds an integral flux quantum at fixed five-plane
charge and fixed wall bundle (Appendix~\ref{app:HWsmall}). We choose
$m_3=0$, hence $p'_3=20/3$, for the stabilization analysis. The two homogeneous
terms measured by $B$ then contribute
\begin{equation}
 \frac{G_4^{\rm pair}}q
 =\dd u\wedge\dd v\wedge\left(-8f_4+\tfrac{20}{3}\dd s\right)\wedge\dd z
 =-8\,\dd u\wedge\dd v\wedge\left(f_4-\tfrac56\dd s\right)\wedge\dd z .
 \label{eq:HWpairedflux}
\end{equation}
This is the combination that enters the bulk magnetic energy through
$|G_4|^2$.
Appendix~\ref{app:lean-wall} states the corresponding Lean result and
explains which statements and definitions a reader should inspect.

\subsection{Casimir energy}
\label{subsec:Casimir}

We now compute the negative Casimir term needed for stabilization,
following the mechanism of \cite{DeLuca:2021pej}. For other uses
of Casimir energy in compactification see
\cite{FabingerHorava,ArkaniHamed:2007gg,ParameswaranSerra} and,
for recent results on extrema and their stability on flat spaces,
\cite{BentoMontero,ApariciCasimir,ApariciBentoMontero,ApariciAdS}.

We will introduce hats to denote how the geometric identifications act on spinors; so if  $\mathsf G$ is a geometric identification, $\psi(\mathsf G y)=\widehat{\mathsf G}\,\psi(y)$. The geometric action of $\mathsf A$ before reverses $(x,u,f,s)$ (where $f$ denotes the tangent direction associated to the one form of the same name); similarly, $\mathsf B$ reverses $(y,v,f,s)$. We choose the spinor actions in terms of products of gamma matrices
$
\widehat{\mathsf A}=\Gamma_x \Gamma_u\Gamma_f \Gamma_s \,,\,
\widehat{\mathsf B}=-\Gamma_y \Gamma_v\Gamma_f \Gamma_s
$.
The reflection $\mathsf P$ is represented as $ \widehat{\mathsf P}=\Gamma_z$, and $\widehat{\mathsf\Omega}=-\Gamma_z$.  Geometrically, $\lambda=\mathsf\Omega\mathsf P$ is a simultaneous half-translation in $(u,v,t,s,z)$. Since $\widehat\lambda
=\widehat{\mathsf\Omega}\widehat{\mathsf P}
=-1$, spinors acquire a minus sign. 
This is the Scherk–Schwarz supersymmetry-breaking condition.

We focus now on the calculation of the one-loop vacuum energy per
proper ten-dimensional spatial volume in the flat space limit, $\rho_\textrm{Cas}$. Section~\ref{sec:eftchange} estimates the corrections to this energy. The one-loop correction to the effective action is proportional to the trace of the logarithm of the appropriate Laplacian operator, which can be computed in terms of the heat kernel \cite{HeatKernel} and the image method in the covering space. Taking into account the 128 massless bosons in the supergravity multiplet and their fermion superpartners, this gives
\begin{align}
	\rho_{\rm Cas}
	&=-\frac{256}{2(4\pi)^{11/2}}
	\sum_{j\in(\mathbb Z+1/2)^5}
	\int_0^\infty\dd\tau\,
	\tau^{-1-11/2}e^{-|b_j|^2/(4\tau)}\notag\\
	&=-\frac{256\,\Gamma(11/2)}{2\pi^{11/2}}
	\sum_{j\in(\mathbb Z+1/2)^5}|b_j|^{-11}\,,
	\label{eq:CasDensityDerivation}
\end{align}
where
\begin{equation}
	b_j=\left(Uj_u,Vj_v,
	F(j_t-\tfrac56j_s)+d_wWj_s,Wj_s,Zj_z\right).
	\label{eq:images}
\end{equation}

The approximation uses the leading short-cycle images in the
flat geometry. Below we will quantify additional corrections, such as from subleading quantum effects.

\section{Starting configuration accounting for localized sources and sourced fields}\label{sec:sourced-fields}

Fix the mean radii and shears in \eqref{eq:generalmetric} and the flux
sector of Sec.~\ref{subsec:HW}. What fields should we insert in the
action at these values? A constant flux density could account for
the total five-plane charge in the Bianchi identity but could not
reproduce the flux through a small surface surrounding just one plane.
We first build in the field required near each plane, then join these
fields on the compact space. This gives a starting configuration for
each choice of the mean fields.  We note that as such, the configuration is never reduced to a 'smeared' approximation in our analysis; this procedure of starting with internally varying fields that match the appropriate configuration near each localized source is as in \cite[Sec.~4.5]{Dong:2010pm}.

\paragraph{The field around one five-plane.}
The plane extends along spacetime and the two fibres $(t,s)$. Its
five transverse coordinates are $(x,y,u,v,z)$. Let $\dd s_{6,0}^2$
and $\dd s_{5,0}^2$ be the tangential and transverse pieces of the
unwarped metric in the coframe of \eqref{eq:generalmetric}, and let
$*_5$ be the Hodge star of $\dd s_{5,0}^2$. The local supersymmetric
charge--tension relation \cite{GuvenBrane,WittenFive} fixes the metric and the transverse four-form
$Y_4$ of \eqref{eq:c0Ysplit} in terms of one function,
\begin{equation}
 \dd s_{11}^2=K^{-1/3}\dd s_{6,0}^2+K^{2/3}\dd s_{5,0}^2,\qquad
 Y_4=-*_5\dd K,\qquad K=K_{\rm reg}-\frac{\pi\lp^3}{r^3}.
 \label{eq:fiducialmonopole}
\end{equation}
Here $r$ is proper distance in the unwarped transverse metric, and
$K_{\rm reg}$ is regular at the plane. One can check the coefficient
on a small covering $S^4$. The pole gives
$\int_{S^4}Y_4=-3\pi\lp^3(8\pi^2/3)=-q$, hence $-q/2$ on the
physical link, as required by \eqref{eq:convOMaction}.

How close to the plane can we use this metric? For an isolated
plane with $K_{\rm reg}=1$, extrapolating \eqref{eq:fiducialmonopole}
inward gives $K=0$ at $r=\pi^{1/3}\lp\simeq 1.46\lp$. At these
distances supergravity is no longer reliable. We never integrate
the classical metric through this zero.%
\footnote{A probe illustrates the breakdown of the classical
description. Reducing along a circle parallel to the OM5$^-$ gives
an O4$^-$ plane. For a D0 probe moving transversely, the coefficient
of its velocity squared is proportional to $K$. In a supersymmetric
toroidal compactification the probe has a dual description with a
positive metric on $K3\times\widetilde S^1$
\cite[Secs.~4--5]{OM5Probe}. The duality changes the probe variables
and gives no continuation of the eleven-dimensional $K(r)$ through
the core. In fact, the surface surrounding an isolated OM5 is
$\mathbb{RP}^4$. It cannot be the sole boundary of a smooth compact
five-manifold. Such a boundary has even Euler characteristic, whereas
$\chi(\mathbb{RP}^4)=1$ \cite{OM5FreedHopkins,OM5Bordism}.
Appendix~\ref{app:om5probes} summarizes some lessons in the literature on probes
of this and other orientifold planes.}

We match the exterior field to the plane's known magnetic charge and
tension \cite{WittenFive,OM5Hori,OM5Matrix,OM5TwoLoops} at a radius
where the field is still weak. The pole lowers $K$ by $0.0092$ at
$7\lp$ and by $0.00077$ at $16\lp$. We can choose the matching
radius in this range without knowing precisely where quantum effects
become important. In Sec.~\ref{sec:eftchange} we check how little
the classical energy changes with this choice.

Subtracting the plane's own pole leaves the regular field
incident on that plane. Second derivatives of this regular part give
the warp contribution to the tidal field from the compactification.
In Sec.~\ref{sec:eftchange} and Appendix~\ref{app:eftnumbers} we
explain how we use effective field theory to estimate the response
of the plane to these incident fields. For introductions to EFT
matching and power counting see \cite{BurgessEFT,ManoharEFT}.
For matching in the presence of branes see \cite[Sec.~2]{BraneEFT}.

\paragraph{Joining the local fields on the compact space.}
The integrated Bianchi identity has already fixed $4c_0=-32$.
The term proportional to $c_0$ supplies the uniform part of the source
in that identity. The transverse flux must supply the difference
between the actual array of planes and its mean. To find it, let
$\dd V_{5,0}=XYUVZ\,\nu_5$ be the unwarped transverse volume form
and $\Delta_5=\nabla^i\nabla_i$ the scalar Laplacian of the same
metric. Substituting $Y_4=-*_5\dd K$ in \eqref{eq:c0Yresult} gives
\begin{equation}
 K=1+h,\qquad \Delta_5 h=\frac{32q}{XYUVZ}(\rho-1),
 \qquad \avg{h}=0 .
 \label{eq:fiducialpoisson}
\end{equation}
The brackets denote the unwarped volume average. The subtraction of
one makes the source integrate to zero, as a compact Poisson equation
requires. The zero mean of $h$ maintains the mean lengths in the reference
metric. We take the periodic solution with the quotient symmetries,
including even reflection of $K$ at the HW wall.

To isolate the variation along the long $x$ circle, average $h$ over
$y,u,v,z$ at fixed $x$. This gives $h_x(x)=\avg{h}_{y,u,v,z}$, the
zero mode on the four shorter transverse directions. The Poisson equation weights each source
harmonic of momentum $k$ by $1/|k|^2$. The longest waves along $x$
therefore dominate the mean-square warp variation over the compact space. Near each
plane we use the full $h$, since the harmonics removed by the average
reconstruct its localized $r^{-3}$ field.

In the averaged equation half the source weight lies at each of
$x=1/4$ and $3/4$. Between these slices
only the uniform subtraction remains, so $h_x''=-32qX^2/(XYUVZ)$.
Thus $h_x$ is a parabola between slices, with a jump in slope at each
slice. At the homogeneous minimum that we will derive below, the root-mean-square value of
$h_x$ is $0.00337$.\footnote{Writing $C=32qX^2/(XYUVZ)$ and measuring
$\xi$ from the midpoint between successive slices, the even, mean-zero
solution is $h_x=C(1/96-\xi^2/2)$ for $|\xi|\leq1/4$, repeated with
period $1/2$. Its root-mean-square value is $C/\sqrt{11520}$.}
The plane's total magnetic charge and BPS tension fix its exterior
monopole field. To regulate the classical energy integrals, we use
a uniform weight of unit integral in a ball of radius $16\lp$ for
both charge and tension. We need no information about the density
profile, size or metric of the quantum core. With this regulator
the root-mean-square value of $h-h_x$ is below $4.0\times10^{-5}$
over the neighborhood used for stabilization.
A related use of weak exterior warping to accommodate
localized stress appears in \cite[Sec.~4.5]{Dong:2010pm}.

\begin{figure}[htbp]
 \centering\includegraphics[width=\linewidth]{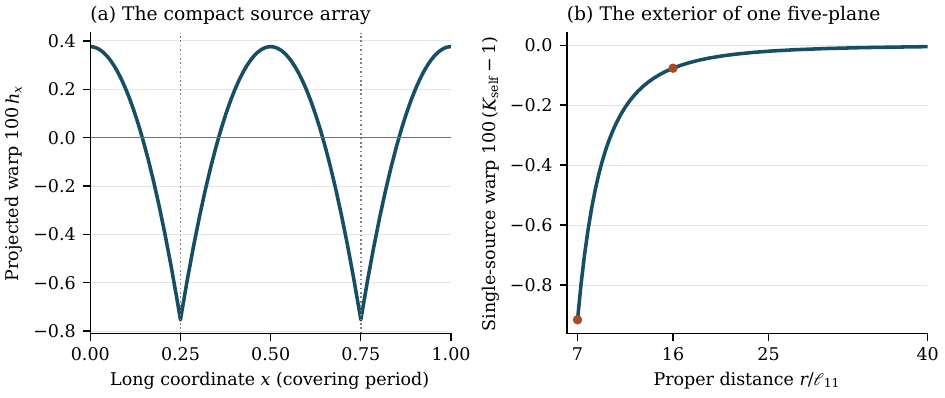}
 \caption{Left, the fractional warp variation averaged over $y,u,v,z$.
 Its slope changes where the $x$ slice passes through sources. Right,
 the exterior field of one plane, with the regular part of $K$ set to
 one. The dots at $7\lp$ and $16\lp$ lie on the same known monopole
 profile. Moving the matching surface changes how much of that profile
 is described by the exterior solution. Both vertical axes show percent.}
 \label{fig:om5matchedwarp}
\end{figure}

Figure~\ref{fig:om5matchedwarp} compares the long wave with the near
field that determines the matching at each plane.

We now ask what energy the localized planes and their fields contribute
at fixed mean radii and shears. This is one part of the four-dimensional
potential $V_{\rm eff}$. The other bulk fluxes, the wall gauge field and
the Casimir energy also enter. Equation~\eqref{eq:fiducialpoisson}
has fixed the metric and flux profile tied to the OM5 charge. The field
and the metric gradient can both be large close to a plane. How much energy
do they contribute once we include the plane's negative tension?
We can answer this using the static action on the matched profile.
To obtain $V_{\rm eff}$ for
general internal fields, we will also impose the external warp constraint
at fixed internal metric and fixed four-dimensional Planck mass.

Start with the tension term in \eqref{eq:convOMaction}. Each plane
has $\kappa_{11}^2\mu_a=q_a/2$, and its induced volume element carries
a factor $K^{-1}$. Its contribution to the energy is therefore its
signed charge weighted by $1/(2K)$, in gravitational units and per unit
unwarped tangential volume. Each plane has a fixed BPS tension. To see
how much its localization matters for the energy, we split the density
of planes as $\rho=(\rho-1)+1$, keeping the same spatially varying
$K$ in both terms. By \eqref{eq:c0Yresult}, $\dd Y_4=-32q(\rho-1)\nu_5$
and $qNc_0=-32q$, so the tension energy is
\begin{equation}\label{eq-tension-integral}
 \int \frac{-32q\rho}{2K}\,\nu_5
 =\underbrace{\int \frac{\dd Y_4}{2K}}_{\text{change from localizing}}
 +\underbrace{\int\frac{qNc_0}{2K}\,\nu_5}_{\text{energy at mean density}} .
\end{equation}
Concentrating the tension at the planes makes its energy more negative
because $K$ is smaller there and the weight $1/K$ is larger. To find
the size of this change, we integrate the first term by parts with the
regulated sources and use $Y_4=-*_5\dd K$. This gives
\begin{equation}
 \int\frac{\dd Y_4}{2K}
 =\int\frac{\dd K\wedge Y_4}{2K^2}
 =-\frac12\int\frac{|\dd K|_0^2}{K^2}\,\dd V_{5,0},
 \label{eq:fiduciallocalizationenergy}
\end{equation}
where the norm and volume element use the unwarped transverse metric.%
\footnote{The only boundaries are the two interval ends. Since
$Y_4=-*_5\dd K$, only the normal derivative of $K$ contributes to the
pullback of $Y_4$ there. At each end $K$ extends smoothly by even
reflection, so its normal derivative vanishes.}

This extra negative energy cancels two positive contributions, one
from the magnetic field and one from the metric. First consider the
$|G_4|^2/4$ term in the static energy derived from \eqref{eq:convbulk}.
For the transverse flux $Y_4$, the eleven-dimensional volume element
supplies $K^{2/3}$ and raising the four transverse indices supplies
$(K^{-2/3})^4$. Thus, in the same units as the tension integral,
the magnetic energy is
\begin{equation}
 \frac14\int\frac{|Y_4|_0^2}{K^2}\,\dd V_{5,0}
 =\frac14\int\frac{|\dd K|_0^2}{K^2}\,\dd V_{5,0}.
 \label{eq:fiducialmagneticenergy}
\end{equation}
The equality follows because $Y_4=-*_5\dd K$ on the matched profile
and the Hodge star preserves the norm.

The metric supplies the other $+1/4$ times the same integral. We must
include both the external warp gradient and the internal curvature,
since $K$ enters both metrics. To see their combined contribution, write
$u_{\rm w}=e^{2A}$ for the external warp factor in \eqref{eq:Einstein}.
The Einstein--Hilbert contribution to the static energy is
$\tfrac12\int\dd V_7\,u_{\rm w}^2
[-R_7-3|\nabla\log u_{\rm w}|_7^2]$
\cite[Eq.~(3.1)]{Douglas:2009zn}. The external gradient has a negative
sign. On the OM5 profile, however, changing $K$ changes the internal
metric as well. The two fibre metric components scale as $K^{-1/3}$
and the five transverse ones as $K^{2/3}$, while $u_{\rm w}=K^{-1/3}$.
Writing $L=\log K$, the terms with derivatives of $K$ are thus
\begin{equation}
 \underbrace{\tfrac{5}{12}|\dd L|_0^2}_{\text{internal curvature}}
 \ \underbrace{-\tfrac16|\dd L|_0^2}_{\text{external warp gradient}}
 =\frac{|\dd K|_0^2}{4K^2}.
 \label{eq:fiducialmetricenergy}
\end{equation}
In this expression we have integrated a total derivative in $R_7$
over the compact space.\footnote{For a direct check, $\dd V_7=K^{4/3}\dd V_{7,0}$.
The part of $K^{2/3}R_7$ containing derivatives of $K$ is
$-2\Delta_5 L-\tfrac56|\dd L|_0^2$ for the metric
\eqref{eq:Kmetric}. The weights in $\dd V_7\,u_{\rm w}^2 R_7$ cancel
the factor $K^{-2/3}$ in $R_7$. The integral of $\Delta_5 L$ vanishes
for the regulated periodic solution with even reflection at the walls.}
On the matched profile, the change from localizing the tension
\eqref{eq:fiduciallocalizationenergy}, the magnetic energy
\eqref{eq:fiducialmagneticenergy} and the metric contribution
\eqref{eq:fiducialmetricenergy} have coefficients that sum to
$-\tfrac12+\tfrac14+\tfrac14=0$. We can see
the same cancellation by collecting the three terms into a square
before substituting $Y_4=-*_5\dd K$,
\begin{equation}
 \frac{|\dd K|_0^2+|Y_4|_0^2
       +2\langle Y_4,*_5\dd K\rangle_0}{4K^2}
 =\frac{\big|Y_4+*_5\dd K\big|_0^2}{4K^2}.
 \label{eq:fiducialselfsquare}
\end{equation}
On the matched profile $Y_4=-*_5\dd K$, so this square vanishes
throughout the exterior, including near a plane.

Only the mean-density term of \eqref{eq-tension-integral} remains,
with its original $1/K$ weight. It supplies the negative cross term
between the nilmanifold curvature and the sourced flux in the potential
for the mean radii. The resulting square thus includes the surviving
tension exactly once. To identify the coefficients, first set $K=1$.
The nilmanifold is still curved because the $t$ circle is twisted over
the $(x,y)$ torus. Its scalar curvature is already given by
\eqref{eq:generalvolumeR},
\begin{equation}
 R_{7,0}=-\frac12\left(\frac{4F}{XY}\right)^2.
 \label{eq:fiducialnilcurvature}
\end{equation}
Writing $a=4F/(XY)$, the Einstein--Hilbert term therefore contributes
$-R_{7,0}/2=a^2/4$ to the energy density. Geometrically, $a$ is the
coefficient of the curvature two-form in the unwarped orthonormal frame.
Indeed, the fibre form $F(f_4+\gamma\,\dd s)$ has derivative
$F\,\dd f_4=a(X\,\dd x)\wedge(Y\,\dd y)$ at fixed radii and shear.

Next consider the magnetic energy. The $c_0$ component of the $G_4$ flux in \eqref{eq:c0Ysplit}
has legs along $u,v,t,z$. Its component along those four orthonormal
directions is $qc_0/(UVFZ)=-\ell_B$, where $\ell_B=8q/(UVFZ)$.
The $|G_4|^2/4$ term in the static energy from \eqref{eq:convbulk}
therefore contributes $\ell_B^2/4$ from this component.

Finally, divide the remaining tension term $qNc_0\,\nu_5/2$ in
\eqref{eq-tension-integral} by $\dd V_{5,0}=XYUVZ\,\nu_5$ to put it in
the same units. Its density is
\begin{equation}
 \frac{qNc_0}{2XYUVZ}
 =-\frac12\left(\frac{4F}{XY}\right)\left(\frac{8q}{UVFZ}\right)
 =-\frac{a\ell_B}{2}.
 \label{eq:fiducialmeantension}
\end{equation}
This is precisely the cross term. Restoring the common $1/K$ weight
on the matched metric,\footnote{The fibre lengths scale as $K^{-1/6}$
and the transverse lengths as $K^{1/3}$ in \eqref{eq:Kmetric}. Thus
$4F/(XY)$ and $8q/(UVFZ)$ each scale as $K^{-5/6}$. Their squares
times the eleven-dimensional volume weight $K^{2/3}$ scale as $1/K$,
the same weight as the tension in \eqref{eq-tension-integral}.}
the three terms give
\begin{equation}
 \underbrace{\frac{a^2}{4K}}_{\text{nilmanifold curvature}}
 +\underbrace{\frac{\ell_B^2}{4K}}_{\text{sourced flux}}
 \underbrace{-\frac{a\ell_B}{2K}}_{\text{remaining OM5 tension}}
 =\frac{(a-\ell_B)^2}{4K}.
 \label{eq:fiducialcurvaturefluxsquare}
\end{equation}
Under the duality of Sec.~\ref{subsec:fluxes} this square measures
the departure of the corresponding IIB three-form flux from imaginary
self-duality \cite{GiddingsKachruPolchinski,KSTFlux,KachruSchulzTripathyTrivedi}.
For related cancellations with localized sources see
\cite{LocalizedFlux,AndriotSquares}.
At $K=1$, \eqref{eq:fiducialcurvaturefluxsquare} gives $(a-\ell_B)^2/4$ in the homogeneous potential,
up to the common Einstein-frame normalization.\footnote{As a check on
the cross term, at $K=1$ the four planes of area $FW$ give
$4\kappa_{11}^2(-T_5/2)FW/\vol_7=-a\ell_B/2$.}

We can use this to refine our fiducial varying internal field configuration, as follows.  (We stress again that our starting point is not 'smeared'.) Hold the mean radii, shears and other homogeneous angles fixed.
The quantized fluxes through the cycles, with the wall matching of
Sec.~\ref{subsec:HW}, and the total twist $N=4$ of the $t$ circle are
also fixed. We have already found that the component with flux indices
$t,u,v,z$ contributes $(a-\ell_B)^2/4$ to the homogeneous energy. We now
ask how the fields should vary in space. Because the local square is
weighted by $1/K$, a given difference between curvature and flux costs
more energy where $K$ is smaller.

Equation~\eqref{eq-tension-integral} splits the OM5 tension into two terms.
The first, $\int\dd Y_4/(2K)$, gives the cross term in
\eqref{eq:fiducialselfsquare} after integration by parts. The second,
$\int qNc_0\,\nu_5/(2K)$, gives the cross term between curvature and
flux. We can see exactly where it appears when we sum over flux components on the wrapped
directions $t$ and $s$.

Write the part of $G_4$ with one index along the wrapped $(t,s)$ torus
as $e^1\wedge\mathcal X_1+e^2\wedge\mathcal X_2$. Here
$e^1=F(f_4+\gamma\,\dd s)$ and $e^2=W\dd s$ are the orthonormal
one-forms on the torus, and each $\mathcal X_i$ carries the three
transverse indices. In the Bianchi identity these two flux components
contribute $\dd e^1\wedge\mathcal X_1+\dd e^2\wedge\mathcal X_2$
when all five indices are transverse. The integrand of the second tension term in \eqref{eq-tension-integral} on the homogeneous
metric can therefore be written as
\begin{equation}
 \frac{qNc_0\,\nu_5}{2K}
 =\frac{1}{2K}\left(
 \underbrace{\dd e^1\wedge\mathcal X_1}_{qNc_0\,\nu_5}
 +\underbrace{\dd e^2\wedge\mathcal X_2}_{0}\right).
 \label{eq:fiducialtensioncomponents}
\end{equation}
Indeed, $\dd e^1=4F\,\dd x\wedge\dd y$ picks out the $u,v,z$ component
of $\mathcal X_1$, supplied by the $c_0$ flux. This gives the cross
term $-a\ell_B/(2K)$ already included in $(a-\ell_B)^2/(4K)$.
The $s$ circle is untwisted, so $\dd e^2=0$. Flux with an $s$ index,
such as the $p'_3$ flux, still contributes magnetic energy
$|\mathcal X_2|_0^2/(4K)$. On the homogeneous metric the two cross
terms, one in \eqref{eq:fiducialselfsquare} and one in the $i=1$
square, therefore account for the OM5 tension exactly once.

Allowing the flux and circle connections to vary in space, we collect
their energy into the sum
\begin{equation}
 \frac{1}{4K}\sum_{i=1}^2
 \big|\underbrace{\mathcal X_i+*_5\dd e^i}_{\mathcal P_i}\big|_0^2
 =\frac{|\mathcal P|_0^2}{4K},
 \qquad \mathcal P=(\mathcal P_1,\mathcal P_2).
 \label{eq:fiducialwrappedfluxsquares}
\end{equation}
We now let the magnetic flux components $\mathcal X_i$ and the circle
curvatures $\dd e^i$ vary along the long $x$ circle, in response to the varying warp factor.
We do this by adding
periodic corrections to the flux potential and the circle connections,
keeping the flux periods and the total twist fixed. The changes in
$\mathcal P_i=\mathcal X_i+*_5\dd e^i$ have zero mean in $x$. Thus the
average of $\mathcal P$ in the unwarped frame still equals its homogeneous
value $\mathcal P_0$. Using $\avg{K}=1$, we can separate the homogeneous
energy from the energy that depends on the spatial profile,
\begin{equation}
 \left\langle\frac{|\mathcal P|_0^2}{4K}\right\rangle
 =\frac{|\mathcal P_0|_0^2}{4}+
   \left\langle\frac{|\mathcal P-K\mathcal P_0|_0^2}{4K}\right\rangle .
 \label{eq:fiducialweightsquare}
\end{equation}
The terms proportional to $|\dd K|_0^2/K^2$ canceled in
\eqref{eq:fiducialselfsquare}, but the weight $1/K$ here survives.
Does it force us to pay extra energy near a plane, where $K$ is
smaller? The first term on the right of \eqref{eq:fiducialweightsquare}
is the homogeneous energy, including $(a-\ell_B)^2/4$. The second
is the excess above that energy. Since $K>0$, rearranging the
fields at fixed means in this frame can release at most this excess.
It vanishes if $\mathcal P=K\mathcal P_0$ everywhere.

Suppose we keep these fields homogeneous, $\mathcal P=\mathcal P_0$,
while $K=1+h$ varies as required by the planes. The second term in
\eqref{eq:fiducialweightsquare} then costs an extra energy
\begin{equation}
 \frac{|\mathcal P_0|_0^2}{4}\left\langle\frac{h^2}{K}\right\rangle .
 \label{eq:fiducialhomogeneousprofilecost}
\end{equation}
We can see which way the fields are driven. Hold $K$ fixed for the
moment and change $\mathcal P$ by $\epsilon h\mathcal P_0$. This preserves
its mean because $\avg h=0$. The extra energy is multiplied by
$(1-\epsilon)^2$, so even a small positive $\epsilon$ lowers it.
The preferred change is therefore $\delta\mathcal P=h\mathcal P_0$.

For a simple example, divide space into two regions of equal
unwarped volume. Exaggerate the variation of $K$, taking it to be
$1/2$ in the first region and $3/2$ in the second. For one component
$P$ of $\mathcal P$, compare two profiles with the same mean $P_0$,
\begin{equation}
\begin{array}{lccc}
 & P\ \text{at}\ K=1/2 & P\ \text{at}\ K=3/2
 & \langle P^2/(4K)\rangle \\[2pt]
 \text{Uniform } P & P_0 & P_0 & \tfrac43(P_0^2/4)\\[2pt]
 P=K P_0 & P_0/2 & 3P_0/2 & P_0^2/4
\end{array}
\label{eq:omtworegions}
\end{equation}
In the first row we pay a factor of $\avg{1/K}=(2+2/3)/2=4/3$.
In the second, the region where $1/K$ is larger carries less of
the mismatch. The local energy is now $K P_0^2/4$, so it
\emph{decreases} as $K$ decreases. Its average is exactly the
homogeneous energy.

How closely can the flux and metric in our compactification
achieve this while preserving the flux periods and total twist?
We first adjust both fields to the dominant variation of $K$
along $x$, then use the Bianchi identity to compute how $K$
changes in response.

To realize the dominant part of this change, let $f(x)$ be the sum of
the retained long-wavelength harmonics of $h_x(x)$, and let $I'(x)=f(x)$ with
$\avg I=0$. Since $f$ has zero mean, $I$ is periodic. We need to provide two
formulas for the deformation here because $\mathcal P_i=\mathcal X_i+*_5\dd e^i$ contains two
fields. The flux will supply the part with an $x$ leg, and the metric
will supply the rest. To read off their coefficients, split the known
homogeneous three-form into these two parts in the unwarped frame,
\begin{equation}
 (\mathcal P_0)_i=\dd x\wedge\eta_i+*_5(\dd x\wedge\xi_i).
 \label{eq:fiducialprofiledecomposition}
\end{equation}
Here $\eta_i$ and $\xi_i$ are a constant two-form and one-form,
respectively, both orthogonal to $\dd x$. The two adjustments are
\begin{align}
 \text{Flux:}\quad &\delta\mathcal X_i=\dd(I\eta_i)
                         = f\,\dd x\wedge\eta_i,
 \label{eq:fiducialfluxadjustment}\\
 \text{Metric:}\quad &e^i\ \longmapsto\ e^i+I\xi_i,
              \qquad \dd(\delta e^i)= f\,\dd x\wedge\xi_i .
 \label{eq:fiducialmetricadjustment}
\end{align}
Adding the flux change to the dual of the curvature change gives
$\delta\mathcal P_i=f(x)(\mathcal P_0)_i$ as desired. For example,
the $u,v,z$ component $a-\ell_B$ gives the metric adjustment
$\delta e^1=XY(a-\ell_B)I(x)\,\dd y$ along $\dd y$. Both changes
come from periodic potentials with the quotient symmetries, preserving
the flux periods and total twist. In $G_4$ we use the updated circle
one-forms along with the updated flux components.

This in turn back reacts on $K$. The change in $K$ is fixed by the Bianchi identity. The OM5
charges are unchanged, so the new source in the Poisson equation is
just the change in the product of circle curvature and flux. Denoting
this change per unit unwarped transverse volume by $\delta S(x)$, we obtain
\begin{equation}
 \delta S\,\dd V_{5,0}=\delta\!\left(\sum_i\dd e^i\wedge\mathcal X_i\right),
 \qquad \Delta_5\delta K=\delta S,\qquad \avg{\delta K}=0 .
 \label{eq:fiducialpoissonresponse}
\end{equation}
Here $\delta$ means the updated value minus the original one. For each
nonzero $x$ harmonic of physical momentum $k$, this gives
$\delta K_k=-\delta S_k/k^2$. The resulting profile is
$K_*=1+h+\delta K$, with $Y_4=-*_5\dd K_*$. It retains the full
source profile $h$ near each plane. With the radius-$16\lp$ exterior
matching, the rms of $\mathcal P-K_*\mathcal P_0$ is below
$4.0\times10^{-5}|\mathcal P_0|_0$.

The wall magnetic field can lower its energy in the same way, since its
square also carries a $1/K$ weight. We let it follow the corrected
warp profile along $x$ on the wall. If $F_0$ is the homogeneous field,
this gives $F_*=F_0 K_{{\rm wall},x}/\overline K_{\rm wall}$, where
$K_{{\rm wall},x}$ is the wall average of $K_*$ at fixed $x$. Dividing
by the full wall average $\overline K_{\rm wall}$ keeps the mean field
equal to $F_0$. The change has a leg along $\dd x$ and zero mean in
$x$, so it comes from a periodic potential and preserves the wall flux
periods and the matching of Sec.~\ref{subsec:HW}.

For fixed mean fields, source matching and retained harmonics, these are
analytic formulas for the fiducial exterior fields. The original $h$ is
given by the periodic Green function of \eqref{eq:fiducialpoisson},
and the corrections above are given by integration or Fourier series.
Numerical evaluation gives the size of the residual quoted above.
In Sec.~\ref{sec:homogeneous} we use the homogeneous square,
wall magnetic energy and Casimir energy to study stabilization of the mean fields.
In Sec.~\ref{sec:inhomogeneous} we let the internal fields readjust
and solve the external warp constraint at fixed internal fields.

\subsection{Summary of the trial configuration}

We end this section by summarizing the trial configuration we will use in the next sections.

We give the trial fields for the $N=4$ example. The mean lengths,
shears and wall field amplitude $b$ can vary.
The OM5 planes wrap the $t$ and $s$
circles. To describe the five directions perpendicular to them, start
with four circles of unit coordinate period, $x,y,u,v$, and an interval
for $z$. We call this domain the \emph{interval cover},
\begin{equation}\label{eq:trial-interval-cover}
 \widetilde B=(\mathbb R/\mathbb Z)^4\times[0,\tfrac12],
 \qquad p=(x,y,u,v,z).
\end{equation}
The interval comes from identifying $z$ with $-z$ on a circle of period
one. To obtain the physical transverse space, we also identify each point
$p$ with its images under the following maps (first four entries modulo one),
\begin{equation}\label{eq:trial-base-maps}
 \begin{aligned}
 \mathsf A_4 p&=(-x,\,y+\tfrac12,\,-u,\,v,\,z),\\
 \mathsf B_4 p&=(x+\tfrac12,\,-y,\,u,\,-v,\,z),\\
 \mathsf\Omega p&=(x,\,y,\,u+\tfrac12,\,v+\tfrac12,\,\tfrac12-z).
 \end{aligned}
\end{equation}
$\mathsf\Omega$ exchanges the two ends of the interval,
so they represent one physical wall. The two wrapped coordinates $t,s$
give the remaining directions of the seven-dimensional internal space.
Their identifications are given in \eqref{eq:generaldeck} and
\eqref{eq:generalmaps}. The physical transverse space is therefore
$B=\widetilde B/\langle\mathsf A_4,\mathsf B_4,\mathsf\Omega\rangle$.
The unwarped metric on the cover $\widetilde B$ is
\begin{equation}
 \dd s_{5,0}^2=X^2\dd x^2+Y^2\dd y^2+U^2(\dd u+3\alpha\,\dd x)^2
     +V^2(\dd v-3\beta\,\dd y)^2+Z^2\dd z^2 .\label{eq:trial-base-metric}
\end{equation}
It is invariant under each map in \eqref{eq:trial-base-maps} and
therefore defines a metric on the quotient $B$. Throughout this
subsection $*_5$ and $\Delta_5=\nabla^i\nabla_i$ use this unwarped
metric, with orientation $\dd x\wedge\dd y\wedge\dd u\wedge\dd v\wedge\dd z$.
{Write the trial warp factor as $K_*=1+H(x,y,u,v,z)$}, where $H$
has zero average. Outside the OM5 cores the trial
metric and four-form flux are
\begin{align}
 \dd s_{11,*}^2
   &= {K_*}^{-1/3}\bigl[\dd s_4^2+(\hat e^1)^2+(\hat e^2)^2\bigr]
      +{K_*}^{2/3}\dd s_{5,0}^2,\label{eq:trial-exterior-metric}\\
 G_{4,*}
   &= -{*_5}\dd H+\hat e^1\wedge\widehat{\mathcal X}_1
                      +\hat e^2\wedge\widehat{\mathcal X}_2 .\label{eq:trial-bulk-four-form}
\end{align}
Here $\dd s_4^2$ includes the constant scale factor of the four-dimensional
metric. The trial geometry varies in all five transverse directions
through $H(x,y,u,v,z)$, since the OM5 planes are localized in all five.
The one-forms of the underlying wrapped circles are
$e^1=F(\dd t+4x\,\dd y+\gamma\,\dd s)$ and $e^2=W\dd s$.
We allow a component $b$ of the wall gauge field along the twisted circle.
The homogeneous wall connection in $SU(3)_m$ is
\begin{equation}\label{eq:trial-magnetic-potential}
 A_m=2\pi\big[x V_m\,\dd u+H_m(b f_4+\theta_s\,\dd s)\big],
 \qquad H_m=\operatorname{diag}(1,-1,0),
\end{equation}
where $V_m$ is given in \eqref{eq:HWmagneticconnection} and $\theta_s$ is
the Wilson line along $s$. The wall Chern--Simons term adds $16b^2$ to
the coefficient of $\dd x\wedge\dd y\wedge f_4\wedge\dd z$ in $G_4/q$,
with the flux integer $g=79968$ held fixed.
The flux components along the two circles are
\begin{align}
 B_t&=-4\,\dd x\wedge\dd v-4\,\dd y\wedge\dd u
       +(79968+16b^2)\,\dd x\wedge\dd y-8\,\dd u\wedge\dd v,\label{eq:trial-bt}\\
 B_s&=4\,\dd x\wedge\dd v+4\,\dd y\wedge\dd u
       +\lambda_{\rm ex}\,\dd x\wedge\dd y+\tfrac{20}{3}\,\dd u\wedge\dd v,\label{eq:trial-bs}\\
 \mathcal X_1&=\tfrac qF B_t\wedge\dd z,\qquad
 \mathcal X_2=\tfrac qW(B_s-\gamma B_t)\wedge\dd z .\label{eq:trial-wrapped-components}
\end{align}
Minimizing the reference potential over the exact flux at fixed lengths,
shears and $b$ gives $\lambda_{\rm ex}=\lambda_*-\Delta(b)$ by
\eqref{eq:adaptedexactshift} and \eqref{eq:assembledlambda}.
The hats mark the adjustment of the wrapped circles and flux to the OM5
sources. We determine these fields from the density $\rho$, then use them
in a single Poisson equation for $H$. For $p\in\widetilde B$ the
regulated density is
\begin{equation}
 \rho(p)=\frac{XYUVZ}{32\,\mathrm{Vol}_5(B_R)}
 \sum_{a\in\{1/4,\,3/4\}^4\times\{1/4\}}
 \mathbf{1}_{B_R(a)}(p),\qquad R=16\lp,\qquad \avg{\rho}=1 .\label{eq:trial-regulated-density}
\end{equation}
The indicator is one inside the ball of radius $R$ about $a$ and zero
outside, with distances and volumes measured using $\dd s_{5,0}^2$.
The sixteen centers in this sum represent four OM5 planes after the
identifications.

We use $f(x)$ to let the circle curvatures and wrapped flux follow the
long-wavelength variation of the warp profile. This lowers the energy
in \eqref{eq:fiducialweightsquare} while preserving the flux periods
and total twist. At the lengths in \eqref{eq:minimum-numericalpoint},
$X\simeq1.68\times10^6\lp$ is about 200 times as large as the next
largest length, $Y\simeq8.28\times10^3\lp$. The longest waves along $x$
therefore dominate the response to the localized source, since the
Poisson equation weights a wave of momentum $k$ by $1/|k|^2$.

To obtain $f(x)$, first average $\rho$ over $y,u,v,z$ at fixed $x$.
The result repeats after half a turn because each of the eight centers
at $x=1/4$ has a partner at $x=3/4$ with the same $y,u,v,z$.
The map $\mathsf A_4$ makes this average even under $x\mapsto-x$,
so its nonconstant Fourier terms are cosines. Let $q$ be the magnetic
charge unit and set $c=32q/(XYUVZ)$.
To compute the cosine coefficients, we also integrate over $x$.
For a function $g(x,y,u,v,z)$ the brackets mean
\begin{equation}\label{eq:trial-transverse-average}
 \avg{g}
 =\frac{\int_{\widetilde B} g\,\dd V_{5,0}}{\int_{\widetilde B}\dd V_{5,0}}
 =2\int_0^{1/2}\dd z\int_{[0,1]^4}
       g(x,y,u,v,z)\,\dd x\,\dd y\,\dd u\,\dd v .
\end{equation}
The constant volume factor $XYUVZ$ cancels in the ratio. The factor of
two accounts for the length $1/2$ of the $z$ interval, so $\avg{1}=1$.
Applying this average to $\rho\cos(4\pi n x)$ gives the coefficients
used in $f(x)$,
\begin{equation}\label{eq:trial-direct-fit}
 r_n=2\avg{\rho\cos(4\pi n x)},\qquad
 f(x)=-c\sum_{\substack{n\geq1\\ k_n\leq0.10/\lp}}
       \frac{r_n}{k_n^2}\cos(4\pi n x),\qquad k_n=\frac{4\pi n}{X}.
\end{equation}
The Laplacian multiplies the $n$th cosine by $-k_n^2$, so dividing
the source coefficient $c\,r_n$ by $-k_n^2$ gives its contribution
to $f$. The sum keeps wavelengths of at least $20\pi\lp$.%
\footnote{The estimate in \texttt{check\_flux\_square.py} counts the
entire Fourier tail above the cutoff as omitted. It also allows those
coefficients to decrease smoothly to zero.}
We choose $I(x)$ so that $I'(x)=f(x)$ and its average around the circle
is zero, $\int_0^1 I(x)\,\dd x=0$. In the equations below, $i=1,2$
labels the two wrapped-circle one-forms $e^1$ and $e^2$. The first
line determines a two-form $\eta_i$ and a one-form $\xi_i$ for each
circle, both orthogonal to $\dd x$ in the unwarped metric.
The second uses the same $I(x)$ for both.
\begin{align}
 \mathcal X_i+*_5\dd e^i
   &=\dd x\wedge\eta_i+*_5(\dd x\wedge\xi_i),\label{eq:trial-component-split}\\
 \hat e^i&=e^i+I\xi_i,\qquad
 \widehat{\mathcal X}_i=\mathcal X_i+\dd(I\eta_i).
 \label{eq:trial-adjusted-fields}
\end{align}
With the circle curvatures and fluxes fixed, the Bianchi identity gives
the Poisson equation for the full warp profile,
\begin{equation}\label{eq:trial-direct-poisson}
 \Delta_5 H=c\,\rho+
 *_5\!\left(\sum_{i=1}^{2}\dd\hat e^i\wedge\widehat{\mathcal X}_i\right),
 \qquad \avg{H}=0 .
\end{equation}
The first term comes from the OM5 charges. The second is the contribution
from the adjusted circles and fluxes per unit transverse volume. Before
the adjustment it equals $-c$ by \eqref{eq:fiducialtensioncomponents}.
The adjustment preserves its integral, so the full source has zero
average. We take $H$ periodic in $x,y,u,v$ and invariant under the
maps in \eqref{eq:trial-base-maps}. Reflection at the wall gives
$\partial_z H=0$ at $z=0$ and $z=1/2$. These conditions and
$\avg{H}=0$ fix $H$ uniquely. Adding the earlier equations
\eqref{eq:fiducialpoisson} and \eqref{eq:fiducialpoissonresponse} gives
the same equation, so $H=h+\delta K$ in the notation used there.

The trial magnetic field on the wall is
\begin{equation}
 F_{\rm wall,*}=2\pi\,\dd x\wedge(V_m\,\dd u+4bH_m\,\dd y)\,
 \frac{K_{{\rm wall},x}}{\overline K_{\rm wall}} .
 \label{eq:trial-wall-field}
\end{equation}
Use the wall at $z=0$ on the cover. To find the field at a given $x$,
hold $x$ fixed and average ${K_*}=1+H$ over one period of $y,u,v$.
The warp factor is independent of the two other wall coordinates $t,s$.
Averaging once more over $x$ gives the denominator,
\begin{equation}\label{eq:trial-wall-averages}
 K_{{\rm wall},x}(x)=\int_{[0,1]^3} {K_*}(x,y,u,v,0)\,\dd y\,\dd u\,\dd v,
 \qquad
 \overline K_{\rm wall}=\int_0^1 K_{{\rm wall},x}(x)\,\dd x .
\end{equation}
The ratio in \eqref{eq:trial-wall-field} therefore integrates to one over
the $x$ circle. The field can be stronger at some $x$ and weaker at
others, while the flux through one full period of $x$ and $u$ remains
$2\pi V_m$.

	\section{Radial, shear, and axion moduli stabilization}\label{sec:homogeneous}
	
	\subsection{Strategy of stabilization}
	\label{subsec:stabilization-strategy}
	
	Our strategy proceeds in two steps, separating the construction of the local fields
	from the stabilization of the homogeneous sizes and shapes. The starting
	configuration of Sec.~\ref{sec:sourced-fields} already includes the
	leading magnetic and metric profiles required by the localized
	five-planes and the HW boundary data. In this section we will first identify a
	minimum in a simpler reference potential for the homogeneous
	parameters. We then solve the remaining local equations and test
	whether their effect on the potential, including quantum and EFT
	corrections, is small enough to preserve this minimum. 
	
	The ansatz for the 11d metric has the form of a warped compactification to $dS_4$, 
	\begin{equation}
		\dd s_{11}^2=u(y)\,\dd s_{dS_4}^2
		                  +g_{ij}(y)\,\dd y^i\dd y^j,
		\qquad u(y)=e^{2A(y)}>0 \,,
		\label{eq:strategy-metric}
	\end{equation}
	where $\dd s_{dS_4}^2$ is the four-dimensional Einstein-frame metric.\footnote{We emphasize that $u(y)$ is the warp factor, not the internal coordinate that we called $u$ above.} The internal metric $g_{ij}$ includes backreaction from localized sources. For the 11d supergravity action (\ref{eq:convbulk}), the overall normalization of the warp factor is related to the 4d Planck scale via
	\begin{equation}
	I\equiv\frac{1}{\kappa_{11}^2 M_4^2}
		       \int_{\mathcal M_7}\dd^7y\sqrt{g_7}\,u(y)=1 \,.
		\label{eq:strategy-Newton}
	\end{equation}
	The condition $I=1$ fixes the Planck mass throughout field space. The local warp equation fixes the nonconstant part of $u$. Following \cite{Douglas:2009zn}, we obtain the off-shell potential from the constrained functional
\begin{align}
	V[u,C, g,G_4,A_{\rm wall}]
	={}&\frac{1}{2\kappa_{11}^2}
	\int_{\mathcal M_7}\dd^7y\sqrt{g_7}
	\left[-u^2R_7-3|\nabla u|^2
	+\frac12u^2|G_4|^2\right]+\sum_a\mu_a\int_{\Sigma_{a,2}}\dd^2\xi
	\sqrt{\gamma_a}\,u^2\notag\\
	&
	+V_{\rm HW}+V_{\rm Cas}-\frac{M_4^2 C}{2}(I-1) \,.
	\label{eq:V-functional}
\end{align}
For our magnetic wall field, the wall action \eqref{eq:HWtwoDeriv}
and the surface term from integrating the bulk curvature by parts give
\begin{equation}\label{eq:HW-potential}
 V_{\rm HW}=\int_{\partial\mathcal M_7} dS_6\,u^2
 \left(\rho_{\rm w}-\frac{k_6}{\kappa_{11}^2}\right),
 \qquad \rho_{\rm w}=\frac{\tr(F_{ab}F^{ab})}{4\lambda_b^2}.
\end{equation}
Here $dS_6$ is the area element of the internal boundary and $k_6$
the trace of its extrinsic curvature with outward normal $n$.
The four external dimensions contribute $2n(\log u)$ to
$\mathcal K=k_6+2n(\log u)$. This part of $S_{\rm GHY}$ cancels
the bulk surface term (Appendix~\ref{app:GHY}). On the smoothly reflected
starting profiles of Sec.~\ref{sec:sourced-fields}, $k_6=0$, so only
the magnetic energy contributes to the wall term in
\eqref{eq:meanfluxsquares}. We retain the $k_6$ term when varying the
profiles.

Varying $C$ imposes \eqref{eq:strategy-Newton}, and varying $u$ at fixed internal fields gives the local warp equation and its wall condition. We use Douglas's normalization of $C$, for which $C=R_4$ at a stationary compactification. Substituting the normalized solution $u_*[\Phi]$ for each choice of the physical fields $\Phi$ gives the off-shell potential $V_{\rm eff}[\Phi]$.

We first find a minimum of the homogeneous reference potential. After minimizing the exact flux mode as in Sec.~\ref{subsec:reference-potential}, we write $\Phi=(\phi,\chi)$, where $\phi$ denotes the remaining mean fields and $\chi$ the additional internal profile deformations. In Sec.~\ref{sec:inhomogeneous} we solve the warp constraint and relax $\chi$ at fixed $\phi$. The inequalities in \eqref{eq:eftwelltest} allow the minimum to move within a finite neighborhood while testing that its energy stays positive.
	
\subsection{Homogeneous fields and reference potential}\label{subsec:reference-potential}

The homogeneous fields include the metric
\eqref{eq:generalmetric}, the 4-form (\ref{eq:G4total}) with the representative $\lambda_\textrm{ex}$, and the homogeneous wall field
\begin{equation}\label{eq:mean-wall-connection}
A_m=2\pi xV_m\dd u
+2\pi H_m(b f_4+\theta_s\dd s),\qquad
H_m=\operatorname{diag}(1,-1,0).
\end{equation}
Here $b$ is a nonflat gauge field amplitude, while $\theta_s$ is a compact flat Wilson angle.
For each choice of the homogeneous fields, we start with the localized
profiles of Sec.~\ref{sec:sourced-fields}, including the adjustments to the
metric and fluxes due to the $1/K$ weight in the energy. We retain the leading
terms in the energy as our reference potential and study its de Sitter minima.
In Sec.~\ref{sec:inhomogeneous} we estimate the residual localization corrections
to this potential and the change in energy as the profiles relax further.

We choose reference lengths $L^0$ with volume $\vol_{7,\rm ref}=\vol_7(L^0)$ and define
\begin{equation}\label{eq:lengths-log-volume}
	L=(X,Y,U,V,F,W,Z),\qquad
	\sigma=\log\frac{\vol_7(L)}{\vol_{7,\rm ref}}
	       =\sum_i\log\frac{L_i}{L_i^0},\qquad
	M_4^2=\frac{\vol_{7,\rm ref}}{\kappa_{11}^2}.
\end{equation}
Dimensional reduction gives the Einstein frame potential for the homogeneous modes
\begin{equation}
\mathcal V_0(\phi)\equiv\frac{V_{\rm ref}}{M_4^2}=e^{-\sigma}\mathcal E_{\rm ref}.
\label{eq:reference-Einstein}
\end{equation}
	
It is useful to introduce
\be
a=\frac{4F}{XY},\,\ell_B=-\frac{qc_0}{UVFZ}=\frac{8q}{UVFZ},
\label{eq:twist-and-flux}
\ee
and the flux combinations
\be
n_i =p_i-\frac{p'_ip'_3}{c_0},\,
\geff =g+\frac{p'_1p'_2}{c_0} .
\label{eq:meanfluxcombinations}
\ee
Anticipating a bit, in the example studied below we will have the fluxes
\begin{equation}\label{eq:all-six-fluxes}
	(p_1,p_2,p'_1,p'_2,p'_3,g)=(4,4,-4,-4,20/3,79968),\qquad
	n_1=n_2=\frac23,\quad\geff=79966 .
\end{equation}
{Using the wall bundle of Appendix~\ref{app:HWlocal} and the specified OM5 link data, we construct in Appendix~\ref{app:HWglobal}} a single quantized $C$-field realizing all these fluxes together (see \texttt{Sector.md} and \texttt{Exact.md} in \texttt{section5}).
For these values, it will also be convenient to redefine the off-diagonal metric deformations $(\alpha, \beta, \gamma)$ to new fields $(d_x, d_y, d_w)$ that will be stabilized near the origin:
\begin{equation}
	\alpha=\frac16+\frac{X}{3U}d_x,\qquad
	\beta=\frac16-\frac{Y}{3V}d_y,\qquad
	\gamma=-\frac56+\frac{W}{F}d_w.
	\label{eq:assembledangles}
\end{equation}

We first minimize over the exact flux mode at fixed radii, shears and
wall field $b$. In \eqref{eq:G4total}, $\lambda_{\rm ex}$ is the
coefficient of $\dd x\wedge\dd y\wedge\dd s\wedge\dd z$ in $G_4/q$.
To evaluate $|G_4|^2$, it is convenient to use the one-forms
$U'=\dd u+\tfrac12\dd x$, $V'=\dd v-\tfrac12\dd y$ and
$f'=f_4-\tfrac56\dd s$, which diagonalize the metric at
$d_x=d_y=d_w=0$. In this basis other terms in the same four-form
also contribute to the $\dd x\wedge\dd y\wedge\dd s\wedge\dd z$
coefficient. We call their sum with $\lambda_{\rm ex}$ the adapted
coefficient $\lambda_{\rm ad}$.

First set $b=0$. Substituting $f_4=f'+\tfrac56\dd s$ in
\eqref{eq:G4total} adds $\tfrac56 g$ to the coefficient. The other
terms with an explicit $\dd s\wedge\dd z$ now have the factor
$n_1\,\dd x\wedge\dd v+n_2\,\dd y\wedge\dd u$.
Substituting $\dd v=V'+\tfrac12\dd y$ and $\dd u=U'-\tfrac12\dd x$
adds $\tfrac12(n_1+n_2)$, since $\dd y\wedge\dd x=-\dd x\wedge\dd y$. Thus the
shift at $b=0$ is $\tfrac56 g+\tfrac12(n_1+n_2)=66\,640+\tfrac23$.
For general $b$ the wall condition shifts the coefficient of
$\dd x\wedge\dd y\wedge f_4\wedge\dd z$ from $g$ to $g+16b^2$.
Keeping $\lambda_{\rm ex}$ as the full coefficient in the original
basis, we obtain
\begin{equation}
 \lambda_{\rm ad}=\lambda_{\rm ex}+\Delta(b),\qquad
 \Delta(b)=\tfrac56(g+16b^2)+\tfrac12(n_1+n_2).
 \label{eq:adaptedexactshift}
\end{equation}
At general shears, expressing the flux in the orthonormal frame of
\eqref{eq:generalmetric} gives a single square containing this mode,
\begin{equation}\label{eq:reference-square-term}
	\frac{V_\textrm{ref}}{M_4^2}\supset\frac{e^{-\sigma}}4
	\left(\frac{q}{XYWZ}\right)^2
	(\lambda_{\rm ad}-\lambda_*)^2,
\end{equation}
where
\begin{align}
	\lambda_*={}&(\geff+16b^2)d_w\frac WF
	+n_1d_y\frac YV-n_2d_x\frac XU
	-8d_xd_yd_w\frac{XYW}{UVF}.
	\label{eq:assembledlambda}
\end{align}
The coefficient can vary continuously at fixed quantized flux because
$\dd x\wedge\dd y\wedge\dd s\wedge\dd z
=\tfrac14\dd(f_4\wedge\dd s\wedge\dd z)$.
Setting $\lambda_{\rm ad}=\lambda_*$ here is equivalent to setting
$\lambda_{\rm ex}=\lambda_*-\Delta(b)$ in \eqref{eq:G4total} with the
wall contribution included. These two values describe the same $G_4$ and
set the square to zero for every choice of the remaining fields.
The potential after this minimization is therefore identical in both bases.

Substituting these fields in \eqref{eq:V-functional} and retaining the leading
terms in the energy of the matched profiles gives
\begin{align}
\mathcal E_{\rm ref}&= \frac14(a-\ell_B)^2+\frac14\ell_B^2(d_x^2+d_y^2+d_w^2)
+\frac14\left(\frac{qn_1}{XVWZ}-\ell_Bd_wd_x\right)^2+\frac14\left(\frac{qn_2}{YUWZ}+\ell_Bd_wd_y\right)^2 \nonumber\\
&+\frac14 \left(\frac{q(\geff+16b^2)}{XYFZ}-\ell_Bd_xd_y\right)^2+\frac{2q}{Z}
\left[\frac{1}{3(XU)^2}
+\frac{16b^2}{(XY)^2}\right]-D(L,d_w)
\label{eq:meanfluxsquares}
\end{align}
Here the first term proportional to $(a- \ell_B)^2$ comes from the Nil curvature, source-fixed flux and OM5 tension; the following terms containing metric fields and $(n_i, g_\textrm{eff})$ come from $|G_4|^2$; the term with prefactor $2q/Z$ in the second line is the HW contribution. The last term is the bulk Casimir energy density,
\begin{equation}\label{eq:casimir-density}
	D=-\kappa_{11}^2\rho_{\rm Cas}
	 =\frac{256\kappa_{11}^2\Gamma(11/2)}{2\pi^{11/2}}
           \sum_{j\in(\mathbb Z+1/2)^5}|b_j|^{-11}>0\,.
\end{equation}
The winding sum is derived in Sec.~\ref{subsec:Casimir}. After the Weyl rescaling, the Casimir contribution to $\mathcal V_0$ is $-\mathcal D(\phi)$, with $\mathcal D(\phi)=e^{-\sigma}D$.

\subsection{Stabilization and numerical minimum}\label{subsec:reference-minimum}

We first explain the stabilization mechanism, and then we present a numerical example for the $N=4$ twist.

Consider first the metric shears $(d_x,d_y,d_w)$ at fixed radii and
$b=0$. Before adding the Casimir term, the expansion of the reference
potential about zero shear has no linear term. At the radii of the
example below, the quadratic form in the three shears is positive
definite, so zero shear is a local minimum in these directions.
The flux squares also contain terms of fourth order in the shears.
Adding the Casimir energy introduces a term linear in $d_w$.
As $d_w$ shifts, its couplings to $d_x$ and $d_y$ shift their
preferred values as well. All three shifts are small, as we see
in \eqref{eq:minimum-numericalpoint}.

Next, the nonflat wall mode $b$ is stationary at $b=0$. Neglecting the small corrections from the nonzero shear modes,
\begin{equation}
\left.\partial_{b}^2\mathcal E_{\rm ref}\right|_{b=0}
=\frac{64q}{ZX^2Y^2}
 +\frac{16q^2\geff}{(XYFZ)^2}>0 .
\label{eq:minimum-betacurvature}
\end{equation}
On the other hand, the compact Wilson angle $\theta_s$ is flat in the
reference potential.  Two bulk axions are also flat at this order.  One is the zero mode of $C_{yvz}$ and the other is the four-dimensional scalar dual to the zero mode of the two-form $C_{\mu\nu z}$.  In the presence of the wall magnetic flux $F_{xu}$, the wall $U(1)$ gauges the shift of the $C_{xuz}$ zero mode and eats that axion.

Moving to the seven metric lengths, it is useful to introduce a dimensionless radial
coordinate $\rho$ by
\begin{equation}
(X,Y)=\rho^{5/2}(\bar X,\bar Y),\qquad
(U,V,F,W,Z)=\rho(\bar U,\bar V,\bar F,\bar W,\bar Z).
\label{eq:minimum-rhoscaling}
\end{equation}
In terms of this variable $\rho$, and neglecting the metric shears and setting $b=0$, the potential has a 3-term structure
\begin{equation}
\frac{V_{\rm ref}}{M_4^2}
=\frac{\mathcal A}{\rho^{18}}
 -\frac{\mathcal B}{\rho^{21}}
 +\frac{\mathcal C}{\rho^{24}}\,,
\label{eq:minimum-abc}
\end{equation}
where the coefficients at the base lengths are
\begin{align}
\mathcal A&=e^{-\bar\sigma}
 \left[\frac{(\bar a-\bar\ell_B)^2}{4}
                    +\frac{2q}{3\bar Z(\bar X\bar U)^2}\right],\notag\\
\mathcal B&=e^{-\bar\sigma}
 \left[\bar D-\frac{\bar r_1^2+\bar r_2^2}{4}\right],\qquad
\mathcal C=e^{-\bar\sigma}\frac{\bar r_3^2}{4}.
\label{eq:minimum-abccoefficients}
\end{align}
Here overlined variables have been rescaled by $\rho$; for instance $e^{-\sigma}=e^{-\bar\sigma}\rho^{-10}$, and we have used the shorthand notation
\be\label{eq:barred-flux-densities}
\bar r_1=\frac{qn_1}{\bar X \bar V \bar W \bar Z},\qquad
\bar r_2=\frac{qn_2}{\bar Y \bar U \bar W \bar Z},\qquad
\bar r_3=\frac{q g_\textrm{eff} }{\bar X \bar Y \bar F \bar Z}\,.
\ee

Curvature, orientifold tension and magnetic flux contribute to the coefficient $\mathcal A$; the intermediate term proportional to $\mathcal B$ receives contributions from the Casimir energy and the fluxes $n_1, n_2$; and the flux $g_\textrm{eff}$ contributes to $\mathcal C$. All three quantities are positive in the sector of interest. For related three-term potentials and criteria for a positive
minimum see \cite{SilversteinNil,HaqueDS,DanielssonDS,Dong:2010pm}. 

For $x=\rho^{-3}$ the potential is
$x^6(\mathcal A-\mathcal Bx+\mathcal Cx^2)$ and its stationary
points obey
\begin{equation}
6\mathcal A-7\mathcal Bx+8\mathcal Cx^2=0,\qquad
x_+=\frac{7\mathcal B+
       \sqrt{49\mathcal B^2-192\mathcal A\mathcal C}}
                       {16\mathcal C}.
\label{eq:minimum-rhoroot}
\end{equation}
The larger root $x_+$ is the local minimum. It has positive energy
and positive second derivative when
\begin{equation}
\frac14<\frac{\mathcal A\mathcal C}{\mathcal B^2}
                                      <\frac{49}{192}.
\label{eq:minimum-abcwindow}
\end{equation}
The lower endpoint is the zero-energy minimum and the upper
endpoint is where the radial minimum and maximum merge. This
narrow window explains the role of the flux choice.

The numerical example uses a twist parameter $N=4$, and fluxes
\begin{equation}\label{eq:example-mean-fluxes}
	(p_1,p_2,p'_1,p'_2,p'_3,g)=(4,4,-4,-4,20/3,79968),\qquad
	n_1=n_2=\frac23,\quad\geff=79966 .
\end{equation}
We quote the radii to six significant figures so that direct substitution
in $V_{\rm ref}$ reproduces the vacuum energy below. The corrections in
Sec.~\ref{sec:inhomogeneous} can shift the radii and energy while preserving
the minimum and the hierarchies of scales. Solving the eleven stationarity
equations for $V_{\rm ref}$ gives (with more digits in the
\texttt{section5} supplement)
\begin{align}
(X,Y,U,V,F,W,Z)&\simeq(1.68236\times10^6,8276.37,185.307,122.617,\notag\\
&\hspace{3em}1243.52,93.2368,196.492)\ell_{11},\notag\\
(d_x,d_y,d_w)_{\min}&\simeq(8.83\times10^{-8},9.95\times10^{-6},
                                  -6.04\times10^{-4}),\notag\\
b_{\min}&=0.
\label{eq:minimum-numericalpoint}
\end{align}
The solution has a moderate hierarchy between the long internal dimensions $(X, Y)$ and the short ones $(U, V, F, W, Z)$. Also, 
$a/\ell_B\simeq0.99946$ at this extremum. Thus the fraction of the
curvature energy left in the square is $(a-\ell_B)^2/a^2\simeq
2.9\times10^{-7}$. To this order the vacuum energy is
\begin{equation}
\frac{V_{\rm ref,min}}{M_4^4}
\simeq7.02\times10^{-35}>0,\qquad
\frac{H_4}{M_4}
=\sqrt{\frac{V_{\rm ref,min}}{3M_4^4}}
\simeq4.84\times10^{-18}\,,
\label{eq:minimum-invariantenergy}
\end{equation}
where $M_4$ is the reduced four-dimensional Planck mass.

For the Hessian eigenvalues and eigenvectors, we introduce the dimensionless fields
\begin{equation}\label{eq:log-length-displacements}
b_i=\log\frac{L_i}{L_{i,\min}},\qquad
\zeta=(b_X,b_Y,b_U,b_V,b_F,b_W,b_Z,d_x,d_y,d_w,b),
\end{equation}
and normalize the static Hessian by the positive vacuum energy, 
\begin{equation}
H_{AB}=\frac{1}{V_{\rm ref,min}}
 \left.\frac{\partial^2 V_{\rm ref}}
 {\partial\zeta^A\partial\zeta^B}\right|_{\min}.
\label{eq:minimum-Hessianconvention}
\end{equation}
Table~\ref{tab:minimum-modes-lengths}
gives the eigenvalues and length components; Table~\ref{tab:minimum-modes-shears}
gives the remaining components of the same vectors.\footnote{Entries are
rounded, and a displayed zero can represent a very small component.
The Hessian is obtained by centered differences of the gradient,
with logarithmic lengths and shear variables differentiated independently.}

\begin{table}[htbp]
\centering
\begingroup\small\setlength{\tabcolsep}{3pt}
\begin{tabular}{rr*{7}{r}}
\toprule
Mode & Eigenvalue & $b_X$ & $b_Y$ & $b_U$ & $b_V$ & $b_F$ & $b_W$ & $b_Z$\\
\midrule
1 & $16.3$ & $0$ & $0$ & $0$ & $0$ & $0$ & $0$ & $0$\\
2 & $109$ & $0.778$ & $0.253$ & $0.269$ & $0.206$ & $0.173$ & $0.375$ & $0.212$\\
3 & $853$ & $-0.232$ & $0.825$ & $0.184$ & $0.261$ & $0.0545$ & $-0.399$ & $0.0395$\\
4 & $2050$ & $0.0491$ & $-0.178$ & $-0.295$ & $0.878$ & $-0.247$ & $-0.0136$ & $-0.219$\\
5 & $2700$ & $-0.432$ & $0.3$ & $-0.132$ & $0.0329$ & $0.0576$ & $0.825$ & $-0.147$\\
6 & $5920$ & $-0.102$ & $0.0415$ & $-0.334$ & $0.032$ & $-0.318$ & $0.0555$ & $0.878$\\
7 & $7440$ & $-0.176$ & $-0.143$ & $0.753$ & $0.0791$ & $-0.598$ & $0.127$ & $0.0453$\\
8 & $2.40\times10^{6}$ & $0.000161$ & $0.000168$ & $0.000211$ & $-0.000329$ & $-0.000022$ & $-0.000056$ & $0.000335$\\
9 & $2.45\times10^{6}$ & $-0.000221$ & $-0.000221$ & $-0.000277$ & $0.000437$ & $0.000031$ & $0.000084$ & $-0.000444$\\
10 & $2.51\times10^{6}$ & $-0.000155$ & $-0.000148$ & $-0.000186$ & $0.000296$ & $0.000022$ & $0.000064$ & $-0.0003$\\
11 & $2.21\times10^{7}$ & $-0.333$ & $-0.333$ & $0.333$ & $0.334$ & $0.667$ & $-0.000143$ & $0.333$\\
\bottomrule
\end{tabular}
\endgroup
\caption{Eigenvalues of the dimensionless static Hessian
\eqref{eq:minimum-Hessianconvention} and length components of its
unit eigenvectors, in increasing eigenvalue order.}
\label{tab:minimum-modes-lengths}
\end{table}

\begin{table}[htbp]
\centering
\small
\begin{tabular}{rrrrr}
\toprule
Mode & $d_x$ & $d_y$ & $d_w$ & $b$\\
\midrule
1 & $0$ & $0$ & $0$ & $1$\\
2 & $0$ & $-0.000009$ & $0.000384$ & $0$\\
3 & $0$ & $-0.000004$ & $0.000167$ & $0$\\
4 & $0$ & $0.000022$ & $-0.000828$ & $0$\\
5 & $0$ & $-0.000005$ & $-0.000308$ & $0$\\
6 & $0$ & $-0.00001$ & $0.000391$ & $0$\\
7 & $0$ & $-0.000008$ & $0.000187$ & $0$\\
8 & $0.49$ & $0.705$ & $-0.513$ & $0$\\
9 & $0.711$ & $0.0174$ & $0.703$ & $0$\\
10 & $-0.505$ & $0.709$ & $0.492$ & $0$\\
11 & $0$ & $-0.000002$ & $-0.000105$ & $0$\\
\bottomrule
\end{tabular}
\caption{Shear and wall-amplitude components of the same eigenvectors
as in Table~\ref{tab:minimum-modes-lengths}.}
\label{tab:minimum-modes-shears}
\end{table}

All eleven eigenvalues are positive. The softest direction is
exactly the wall amplitude at this order: evenness in $b$
makes its mixed Hessian entries vanish at zero. The next direction
is predominantly a collective change of radii, with especially
large $X$ component. Modes 8--10 are predominantly the three
shears. The stiffest direction is approximately proportional to
\begin{equation}\label{eq:stiff-square-direction}
(-1,-1,1,1,2,0,1;0,0,0,0),
\end{equation}
which changes $\log(a/\ell_B)$ and is resisted by the $(a-\ell_B)^2$ term.

We note that these are static coordinate eigenvalues and eigenvectors, not
canonically normalized mass eigenstates. Physical scalar
masses require the positive kinetic matrix $K_{AB}$ through the
generalized eigenvalue problem
$(\partial_A\partial_B V_{\rm ref})v=m^2 K_{AB}v$.\footnote{%
In several classical de Sitter constructions, a tachyon mixes a change in
the volume of an orientifold's wrapped cycle with other moduli
\cite{DanielssonObstinate,JunghansTachyons}. Here all four OM5 planes
wrap the $(t,s)$ torus of area $FW$. For each unit eigenvector $u_i$
in Table~\ref{tab:minimum-modes-lengths}, let $c_i=u_{i,F}+u_{i,W}$.
A displacement $\delta\zeta=\sum_i x_i u_i$ changes the log area by
$w=\delta\log(FW)=\sum_i c_i x_i$. At fixed $w$, minimizing
$\Delta V_{\rm ref}^{(2)}/V_{\rm ref,min}=\tfrac12\sum_i\lambda_i x_i^2$
gives $x_i\propto c_i/\lambda_i$. Using the unrounded eigenvalues
and components we find $\sum_i c_i^2/\lambda_i\simeq0.00325$, so the
minimum cost is $w^2/(2\sum_i c_i^2/\lambda_i)\simeq\tfrac12(308)\,w^2$.
It stays positive when all other homogeneous fields, including the
total volume, adjust.}

\subsection{Physical scales at the minimum}
\label{subsec:weakfields}

For comparison with eleven-dimensional lengths, choose the reference
volume in \eqref{eq:reference-Einstein} to equal the volume at
\eqref{eq:minimum-numericalpoint}, so that $\sigma=0$ there. Then the reduced four dimensional Planck mass $M_4$ is given by
$M_4^2=XYUVFWZ/(16\kappa_{11}^2)$, which numerically is $M_4\lp\simeq1.93\times10^7$.
The Hubble scale in \eqref{eq:minimum-invariantenergy} and the smallest
nonzero momentum of a bulk bosonic KK wave in the mean metric are
\begin{align}
 H_4/M_4&\simeq4.84\times10^{-18}, & H_4\lp&\simeq9.32\times10^{-11},\label{eq:hubble-units}\\
 k_x/M_4&\simeq1.94\times10^{-13}, & k_x\lp&=2\pi\lp/X\simeq3.73\times10^{-6}.\label{eq:kk-momentum-units}
\end{align}
Thus $k_x/H_4\simeq4.01\times10^4$. The quotient matters here.
For example, the metric fluctuation proportional to
$\sin(2\pi x)(\dd u+3\alpha\dd x)(\dd v-3\beta\dd y)$
survives \eqref{eq:generalmaps} because each glide reverses both the
sine and the polarization. A four-dimensional graviton has a scalar
internal wavefunction. The half-shift of $x$ then requires an even
harmonic for a wave depending only on $x$, and the reflection selects
the cosine. A nonzero momentum in any other direction costs at least
$2\pi/Y$ by \eqref{eq:generalmetric}. Thus the lightest massive spin-two
mode in the mean metric has wavefunction $\cos(4\pi x)$ and mass
$4\pi/X\simeq7.47\times10^{-6}/\lp$. For the internal metric fluctuation,
$k_x$ gives the gradient scale. Its mass also depends on curvature, flux
and mixing.

We estimate the bulk Scherk--Schwarz supersymmetry breaking scale
$M_{\rm SUSY}$ from the lowest momentum available to the gravitino.
Under the simultaneous half-translation in $(u,v,t,s,z)$ a fermion
changes sign (Sec.~\ref{subsec:Casimir}). Thus the sum of its five
Fourier integers must be odd. Nonzero momentum in any of $u,v,z$ costs
at least $2\pi/Z\simeq0.032/\lp$. To look for a lighter mode, set these
three momenta to zero and minimize the contribution from $t,s$ in
\eqref{eq:generalmetric},
\begin{equation}\label{eq:ts-momentum}
 k_{ts}^2=(2\pi)^2\left[\frac{n_t^2}{F^2}
                  +\frac{(n_s-\gamma n_t)^2}{W^2}\right]
 \qquad (n_t+n_s\ \text{odd}).
\end{equation}
At \eqref{eq:minimum-numericalpoint}, $\gamma\simeq-0.833$ and
the minimum occurs at $(n_t,n_s)=\pm(5,-4)$. This mode survives the
quotient.\footnote{For $n_t=5$ the Nil fibration gives a Landau problem
on the $(x,y)$ base. The lowest level adds only
$2\pi |Nn_t|/(XY)\simeq9.0\times10^{-9}/\lp^2$ to the squared momentum.
For example, take a wave in this level with $y$ Fourier integers divisible
by $20=|Nn_t|$. Both glides reverse $n_t$, and only $\mathsf B$ shifts
the $y$ integers by $10$ modulo $20$. The four images are therefore
distinct and their sum survives with a spinor invariant under $\widehat{\mathsf A}$,
$\widehat{\mathsf B}$ and $\widehat{\mathsf P}$ of Sec.~\ref{subsec:Casimir}.}
We thus find
\begin{equation}\label{eq:susy-scale}
 M_{\rm SUSY}\simeq\frac{0.0277}{\lp}
 \simeq1.44\times10^{-9}M_4
 \simeq7.4\times10^3\,k_x
 \simeq3.0\times10^8\,H_4 .
\end{equation}
This geometric estimate of the gravitino mass neglects the spin
connection, flux couplings and localized backreaction.

To estimate the masses associated with the seven lengths, vary their
logarithms $b_i$ at fixed $(\alpha,\beta,\gamma,b)$ in $V_{\rm ref}$.
The Einstein kinetic term gives $K_{ij}/M_4^2=\delta_{ij}+1/2$.
Using $V_{\rm ref,min}=3H_4^2M_4^2$ in the generalized eigenvalue
problem above gives $m/H_4\simeq(9.55,49,78,89,133,149,7.67\times10^3)$
in this seven-dimensional subspace.

How large are the fields \emph{before} their energies nearly cancel?
For the derivative expansion the relevant quantities are the local
curvatures and flux densities. A large flux integer can give a small
field strength when spread over a large cycle.

At \eqref{eq:minimum-numericalpoint}, in the orthonormal frame of
the mean metric, we find
\begin{align}
 \text{de Sitter scalar curvature}\qquad
 &\lp^2 R_4=12(H_4\lp)^2\simeq1.04\times10^{-19},\notag\\
 \text{Nil scalar curvature}\qquad
 &\lp^2 R_{7,0}=-\tfrac12(\lp a)^2\simeq-6.38\times10^{-14},\notag\\
 \text{Bulk four-form}\qquad
 &\lp\,|G_{4,\rm hom}|\simeq3.58\times10^{-7},\notag\\
 \text{Wall magnetic field}\qquad
 &\lp^2(F_m)_{\hat x\hat u}=\frac{2\pi\lp^2}{XU}\,V_m
   \simeq 2.02\times10^{-8}\,V_m .
 \label{eq:weakfieldscales}
\end{align}
The three principal sectional curvatures of the nilmanifold are
$(-3,1,1)a^2/4$, or $(-9.57,3.19,3.19)\times10^{-14}/\lp^2$.

To see what sets the bulk field strength, recall from
\eqref{eq:M5fluxunit} that one unit of M5 magnetic flux is
$q=(2\pi)^3\lp^3$. The largest component of $G_{4,\rm hom}$ has
magnitude $\ell_B=8q/(UVFZ)\simeq3.57\times10^{-7}/\lp$.
The component along $x,y$, the twisted fibre and $z$ illustrates
why a much larger flux number can give a smaller field. In the basis
adapted to the metric, its flux coefficient is the combination
$\geff=g+p'_1p'_2/c_0=79\,966$ defined in \eqref{eq:meanfluxcombinations}.
Converting to the orthonormal frame divides by $XYFZ$, which includes
both long directions. At $b=0$ this component is
$q\geff/(XYFZ)-\ell_B d_xd_y\simeq5.83\times10^{-9}/\lp$.
To obtain $|G_{4,\rm hom}|^2/4$, sum the bulk terms in
\eqref{eq:meanfluxsquares} with $(a-\ell_B)^2$ replaced by
$\ell_B^2$. This removes the curvature and tension contributions
and retains the flux energy. For the wall field, expressing
$2\pi V_m\dd x\wedge\dd u$ from \eqref{eq:HWmagneticconnection}
in the orthonormal frame gives the factor $2\pi/(XU)$ in
\eqref{eq:weakfieldscales}, with $V_m=\operatorname{diag}(1,1,-2)/3$.

Near an OM5 the largest local gradients come from its own field.
For example, at the matching radius $r=16\lp$ the pole
$K_{\rm pole}=-\pi\lp^3/r^3$ in \eqref{eq:fiducialmonopole} gives
$\lp|\partial_r K_{\rm pole}|\simeq1.4\times10^{-4}$ and
$\lp^2|\partial_r^2 K_{\rm pole}|\simeq3.6\times10^{-5}$.
These set the local scales of the transverse flux and the curvature
due to the pole, respectively, and decrease rapidly with distance.
Inside the matching surface we use the OM5 charge and tension and
estimate the response to the weak field from the rest of the
compactification (Sec.~\ref{sec:eftchange}).

These scales help us estimate higher dimension operators evaluated on
the background. When we vary the fields, derivatives can also act on
KK fluctuations. We therefore estimate residual forces and the Hessian
in the next section. At the end of that section we use the scales in
\eqref{eq:weakfieldscales} to quantify the sensitivity of the volume
barrier to individual Wilson coefficients.

\section{Stability in all EFT field directions}\label{sec:inhomogeneous}

Our homogeneous fields $\phi$ include the radii, shears and angles, as well as axions extended by monodromy.
Could the compactification lower its energy if the fields
readjusted across the internal space and the mean radii, shears, and axions shifted as well?

\begingroup\interlinepenalty=10000
We first establish stability in the two-derivative bulk and wall theory with
the leading Casimir energy evaluated on the mean geometry. In
\S\ref{subsec:residual-hessian} we allow the mean fields and all allowed
scalar and pseudoscalar Kaluza--Klein modes through proper momentum
$0.12/\ell_{11}$ to vary together, imposing the warp-factor constraint
throughout. We bound the residual forces from above and the coupled Hessian
from below.
In \S\S\ref{subsec:two-step}--\ref{sec:eftchange} and
Appendix~\ref{app:eftnumbers} we use a complementary method,
two-step minimization, to show that the positive minimum persists
under the stated assumptions on source matching and response and
the EFT power counting specified there.
{Once we establish a stable minimum in the profile directions
at each fixed value of the mean fields, we can test whether the positive
minimum persists by comparing energies across the well, without having to
bound the full corrected Hessian.}
In the process, we estimate residual effects of shorter wavelengths,
higher-dimension interactions and subleading quantum effects.
\par\endgroup

{Two straightforward estimates help explain the robustness of
the minimum. In \S\ref{subsubsec:basic-profile-estimates} we compare residual
and restoring forces to see why the internal fields readjust very little,
even at the longest KK wavelengths. In \S\ref{sec:WilsonBarrier} we estimate
how little individual higher-dimension operators change the barrier toward
larger volume for order-one Wilson coefficients. These estimates agree with
the more detailed calculations.}

The supplement provides Python code for both stability calculations.

\subsection{Residual force and Hessian calculation up to 12\% of $1/\ell_{11}$}\label{subsec:residual-hessian}

\subsubsection{Basic estimates}\label{subsubsec:basic-profile-estimates}

Before proceeding to our full calculation, we start with basic order of magnitude estimates to assess the residual forces and Hessian in our problem.  We have strong hierarchies of scales in our explicit model, including lowest KK masses large compared to the internal and external curvature  
(see the table in the Introduction and Sec.~\ref{subsec:weakfields} for the lowest KK scales).
Mixing among KK modes and residual forces on them is limited by the weakness of the variation of our internal fields in bulk away from the sources.  Nearby the sources,
at fixed mean fields $\phi$, the fiducial profiles of Sec.~\ref{sec:sourced-fields}
already describe to very good approximation how the internal metric and fluxes
vary. That is, they solve the equations of motion to good approximation, nearly eliminating residual forces. 

\emph{Why expect gradient energy to dominate?}
For a neutral wave of momentum $k$, gradients contribute $k^2$
to the mass squared. The twist $a$ and flux density $\ell_B$ in
\eqref{eq:twist-and-flux} can shift it by terms of order $ak$ and
$\ell_B k$. At the minimum, even for the lowest nonzero momentum $k_x=2\pi/X$,
\begin{equation}\label{eq:flux-to-lightest-momentum}
 \frac{\ell_B}{k_x}\simeq\frac{a}{k_x}=\frac{2F}{\pi Y}\simeq 0.096 .
\end{equation}
So even here we expect corrections of order ten percent from these terms,
with smaller fractions for shorter waves.

\emph{What limits mixing and forces in the bulk?}
Consider neutral KK waves along $x$. A uniform force does no net work
on a wave of zero mean. Only the component of the force at the wave's
own momentum $Q$ can drive it. Likewise, two waves of different momenta
are orthogonal. Their mixing in the gradient energy picks out the
variation of its coefficient at the \emph{difference} of their momenta.

Along $x$ the OM5 charge repeats every half period, so its longest
wave has momentum $Q=2k_x$. This wave sees the charge of the planes
without resolving their cores. The coefficient $32q/(XYUVZ)$ in the Poisson
equation \eqref{eq:fiducialpoisson} is the magnitude of the mean OM5
charge density. The integrated Bianchi identity \eqref{eq:c0Yresult}
fixes $c_0=-8$, so by \eqref{eq:twist-and-flux} this coefficient equals
$a\ell_B$. The Poisson equation divides the source at momentum $Q$
by $Q^2$, so the longest wave gives the largest response.
Writing $h_Q$ for the Fourier coefficient of $K-1$ at this momentum,
we find to leading order
\begin{equation}\label{eq:leading-source-amplitude}
 |h_Q|\simeq\frac{a}{Q}\frac{\ell_B}{Q}\simeq 0.0023 .
\end{equation}
For example, the gradient energy of a fluctuation of $K$ carries a
factor $1/K^2$. To first order in $K-1$, its coefficient at $Q$ is
$-2h_Q$. Thus the mixing from this term is only about half a percent
of the geometric mean of the two diagonal gradient terms.

\emph{How large a force remains on a KK wave?}
The $ak$ correction to the mass squared comes from a quadratic term.
The force comes from the term \emph{linear} in the wave amplitude.

Which terms can give such a force? A square that vanishes on the
starting fields has zero first variation. In particular,
$Y_4+*_5\dd K=0$ pointwise, so the square \eqref{eq:fiducialselfsquare}
gives no force. On the profiles of Sec.~\ref{sec:sourced-fields},
the nonzero squares in the leading classical energy fall into two
groups. One is the bulk term $\avg{|\mathcal P|_0^2/(4K)}$ in
\eqref{eq:fiducialwrappedfluxsquares}, which combines the wrapped
flux and circle curvature. The other is the magnetic energy on the
wall. We focus here on the bulk term and include both in the full
calculation.

We start with one component of $\mathcal P$ to see how the same
term can drive a flux wave and a metric wave. We then estimate the
energy in the mismatch for all components together. Take the flux
component $P$ along $x,y$, the twisted fiber and $z$ in the unwarped
orthonormal frame (Sec.~\ref{subsec:weakfields}). At the minimum
its square accounts for about half the sum of the positive bulk terms in
\eqref{eq:meanfluxsquares}. Varying it gives
\begin{equation}\label{eq:flux-energy-variation}
 \delta\avg{\frac{P^2}{4K}}=\frac12\avg{\frac{P}{K}\,\delta P}
 \qquad (K\ \text{fixed}).
\end{equation}
Here the brackets denote a spatial average. Along $x$, the profiles of
Sec.~\ref{sec:sourced-fields} give $P\simeq K P_0$, where $P_0$ is the
mean flux density. For a flux wave of zero mean at fixed metric,
$P_0\avg{\delta P}=0$. Only the small variation of $P/K$ drives the wave.

A metric wave can feel a force even if $P=K P_0$ exactly.
Stretching the fiber by a fraction $\epsilon(x)$ at fixed flux dilutes
the field by $\delta P=-P\,\epsilon(x)$. The same cross term is then
\begin{equation}\label{eq:warp-mean-cancellation}
 -\frac{P_0^2}{2}\avg{K\epsilon}
 =-\frac{P_0^2}{2}\avg{(K-1)\epsilon},
 \qquad \avg{\epsilon}=0 .
\end{equation}
The wave can lower the energy by stretching the fiber where the field
is stronger and shrinking it where the field is weaker. For a wave at $Q$,
only the harmonic of $K-1$ at $Q$ contributes to
this average, giving a force of order $P_0^2|h_Q|$ on its amplitude.
The longest driven wave also costs the least gradient energy. With
$P_0\simeq 5.8\times10^{-9}/\lp$ and $Q=2k_x\simeq 7.5\times10^{-6}/\lp$
from Sec.~\ref{subsec:weakfields}, balancing this force against the
gradient restoring force ($Q^2$ times the amplitude) gives a fractional shift of order
\begin{equation}\label{eq:kk-response-estimate}
 \frac{P_0^2|h_Q|}{Q^2}\sim (8\times10^{-4})^2(2\times10^{-3})\sim10^{-9}.
\end{equation}

\emph{How much energy can the KK waves release together?}
Our fiducial configuration in Sec.~\ref{sec:sourced-fields} already solves the equations of motion to good approximation.
We kept the full $h$ in $K$, but adjusted the wrapped flux and circle
curvature to follow only its long waves along $x$. The main mismatch
is $h-h_x$, the variation about the average at fixed $x$. We can
bound its root-mean-square (rms) size by hand.  As we will see shortly, the effect of this will be suppressed since the directions other than $x$ have higher KK scale.

First we bound the mean squared gradient of $h$. Using
$a\ell_B=32q/(XYUVZ)$ from \eqref{eq:twist-and-flux}, the Poisson
equation \eqref{eq:fiducialpoisson} reads
$\Delta_5 h=a\ell_B(\rho-1)$. Multiply by $h$ and average.
The uniform part of the source drops out because $\avg{h}=0$, so
\begin{equation}\label{eq:profile-laplacian-pairing}
 \avg{h\Delta_5 h}=a\ell_B\bigl(\avg{\rho h}-\avg{h}\bigr)
 =a\ell_B\avg{\rho h}.
\end{equation}
To integrate by parts, write
$\nabla\cdot(h\nabla h)=|\nabla h|^2+h\Delta_5 h$.
The surface terms on opposite faces of the periodic cover cancel,
so the divergence averages to zero. This gives
\begin{equation}\label{eq:profile-dirichlet-energy}
 \avg{|\nabla h|^2}=-a\ell_B\avg{\rho h}.
\end{equation}
For the regulated profile, $K=1+h>0$, so $-h<1$. Since the source
density $\rho$ is nonnegative, $-\avg{\rho h}\le\avg{\rho}=1$.
Thus $\avg{|\nabla h|^2}\le a\ell_B$.

How does this limit the amplitude of $h-h_x$? Recall that $h_x(x)$
is the average of $h$ over $y,u,v,z$ at fixed $x$. Subtracting it
removes all Fourier modes that vary only along $x$. The sources
repeat every half period along $y$, and the $u,v,z$ periods are
shorter still. Thus the longest remaining wavelength is $Y/2$,
giving $|k|\ge 2\pi/(Y/2)=4\pi/Y$.

For each Fourier mode the mean squared gradient is $|k|^2$ times
the mean squared amplitude. Different modes are orthogonal, so
their contributions add. Hence
\begin{equation}\label{eq:transverse-profile-gap}
 (4\pi/Y)^2\avg{(h-h_x)^2}
 \le\avg{|\nabla(h-h_x)|^2}\le\avg{|\nabla h|^2}.
\end{equation}
The last step restores the $x$-only modes, each of which adds a
nonnegative contribution. The source limits the total mean squared
gradient, and even the longest waves in $h-h_x$ have a large
gradient per unit amplitude. Their combined rms amplitude must
therefore be small.

Combining the two bounds and taking the square root gives
\begin{equation}\label{eq:transverse-profile-rms}
 \sqrt{\avg{(h-h_x)^2}}\le r\equiv\frac{Y}{4\pi}\sqrt{a\ell_B}
 \simeq\frac{F}{\pi X}\simeq\frac{1244}{\pi(1.68\times10^6)}\simeq 2.4\times10^{-4}.
\end{equation}
Here we used $\ell_B\simeq a=4F/(XY)$ at the minimum, so $Y$
cancels and we need only $F$ and $X$ from \eqref{eq:minimum-numericalpoint}.

\emph{How much energy is in this mismatch?}

There are two terms that are nonzero in our fiducial background in section 3 and can contribute residual forces in the potential, a bulk term and a wall term.
We start with the bulk term.
Recall that $\mathcal P$ combines the wrapped flux and circle curvature,
and $\mathcal P_0$ is its mean. By \eqref{eq:fiducialweightsquare},
at fixed means in the reference metric the energy in this term is
\begin{equation}\label{eq:profile-excess-energy}
 \frac{|\mathcal P_0|_0^2}{4}+E_{\rm excess},
 \qquad E_{\rm excess}=\avg{\frac{|\mathcal P-K\mathcal P_0|_0^2}{4K}} .
\end{equation}
Even if all the KK waves together eliminated the mismatch completely,
they could release only $E_{\rm excess}$ from this term.
To leading order $K=1+h$ and $\mathcal P\simeq(1+h_x)\mathcal P_0$,
so $\mathcal P-K\mathcal P_0\simeq-(h-h_x)\mathcal P_0$. The energy
available to release is quadratic in $h-h_x$. Since $K$ is close to one,
\begin{equation}\label{eq:fractional-profile-excess}
 \frac{E_{\rm excess}}{|\mathcal P_0|_0^2/4}
 \simeq\avg{(h-h_x)^2}\le r^2\simeq 6\times10^{-8}.
\end{equation}
The denominator is just the bulk part of the positive energy
$E_+$ in \eqref{eq:meanfluxsquares}. Including the wall energy in
the denominator makes the fraction smaller still.

\emph{How much magnetic energy can the wall gauge field release?}
We next consider the wall gauge field energy, the term proportional
to $2q/Z$ in \eqref{eq:meanfluxsquares}. Locally the magnetic energy
is proportional to $|F|^2/K$. Where $K$ is larger, it costs less
energy to carry the same flux. At fixed geometry and mean flux,
the energy would be lowest if $F$ were proportional to $K$ everywhere
on the wall.

In \eqref{eq:trial-wall-field}--\eqref{eq:trial-wall-averages} we
already made $F$ proportional to the average of $K$ on the wall
at each $x$. So the field follows the long waves $h_x$ and the
correction $\delta K(x)$. What remains is just the part of $h-h_x$
that varies along $y,u,v$ on the wall. As in the bulk, the energy
cost is quadratic in this mismatch. Indeed, expanding $|F|^2/K$
about the preferred field gives no linear term after averaging,
since $F/K$ there is constant and the flux change has zero mean.

We bounded the rms of $h-h_x$ in the bulk by $r$. How much larger
could it be on the wall? Averaging along $z$ can only reduce the rms.
The rms difference between this average and the wall value is at
most the interval length $Z/2$ times the rms gradient. This follows
by integrating the normal derivative and applying Cauchy--Schwarz.
Keeping only the part that varies in $y,u,v$ can only reduce the
rms further. Thus the rms mismatch on the wall is at most
\begin{equation}\label{eq:wall-profile-rms}
 r+\frac Z2\sqrt{a\ell_B}
 =r\left(1+\frac{2\pi Z}{Y}\right)\simeq 1.15\,r .
\end{equation}
Since $K$ is close to one, even erasing the entire mismatch would
release at most about $(1.15\,r)^2\simeq 8\times10^{-8}$ of the
wall magnetic energy. Together the bulk and wall mismatches can release
less than about $10^{-7}E_+$ at fixed geometry.

\emph{What if the metric also varies?}
So far we have asked how much energy the fluxes could release at
fixed geometry; to complete our task we now estimate the residual forces on the metric.  Let an internal length stretch in some places
along $x$ and shrink in others, keeping its mean fixed. Where the
flux is stronger, stretching a direction it threads saves more
energy. So even a flux that follows $K$ perfectly can drive a
metric wave. How large is the force, and how far can it move the
metric?

Consider again stretching the twisted circle at fixed flux.
Here $\epsilon(x)$ is the fractional change
in the fiber length. At fixed flux the field strength falls by
the same fraction, so the fractional change in its square is
$-2\epsilon(x)$. Recall that the field strength $P$ follows
$K$ along $x$, with $P\simeq K P_0$ for mean field $P_0$.
Thus the energy density $P^2/(4K)$ is proportional to $K$.
Averaging over the other transverse directions at fixed $x$
gives $(P_0^2/4)(1+h_x)$ to leading order, since $h_x$ is
the corresponding average of $h\simeq K-1$. The uniform part does no work since
$\avg{\epsilon}=0$. The linear change in energy is therefore
\begin{equation}\label{eq:long-mode-linear-drive}
 -2\,\frac{P_0^2}{4}\avg{h_x\epsilon},
\end{equation}
where the brackets average over $x$. The force comes only from
the small variation $h_x$, whose root mean square over $x$ is
$h_{x,\rm rms}\simeq 0.0034$
(Sec.~\ref{sec:sourced-fields}).%
\footnote{The large uniform twist $a$ also does no work on a
zero-mean stretch when the wrapped flux and circle curvature
combination $\mathcal P$ follows $K$. By
\eqref{eq:fiducialmetricadjustment}, the twist varies along $x$
by only $h_x(a-\ell_B)$ to leading order, where $\ell_B$ is the
magnetic flux density in \eqref{eq:twist-and-flux}.}

For a generous estimate, let all the positive bulk and wall terms
in \eqref{eq:meanfluxsquares}, whose sum is $E_+$, pull as hard
per unit energy as in this example. For any shape of the wave,
$|\avg{h_x\epsilon}|\le h_{x,\rm rms}\,\epsilon_{\rm rms}$ by
Cauchy--Schwarz. The force is minus the slope of the energy with respect to
the wave amplitude. Using the rms stretch $\epsilon_{\rm rms}$ as the
amplitude, we therefore estimate a force of order
$2E_+ h_{x,\rm rms}$.

Even the longest wave driven by this force is stiff. The sources
repeat twice around the circle of length $X$, so this wave has
momentum $Q=4\pi/X$. Its gradient energy gives a restoring force
of order $Q^2\epsilon_{\rm rms}$. Shorter waves cost more.
At the minimum $E_+\simeq 2.6\times10^{-17}/\lp^2$ and
$Q\simeq 7.5\times10^{-6}/\lp$, where $\lp$ is the
eleven-dimensional Planck length. Balancing the two forces gives
\begin{equation}\label{eq:long-mode-rms-response}
 \epsilon_{\rm rms}\sim \frac{2E_+}{Q^2}\,h_{x,\rm rms}
 \simeq (9\times10^{-7})(0.0034)\simeq 3\times10^{-9}.
\end{equation}
The energy drop is of order force times stretch. As a fraction
of $E_+$ this gives $2h_{x,\rm rms}\epsilon_{\rm rms}\sim
2\times10^{-11}$. The extra small factor $E_+/Q^2$ explains why
this estimate is even smaller than the one from the flux mismatches.

Both estimates are well below the fraction $\sim10^{-3}$ of $E_+$
left positive after the Casimir subtraction. In the full calculation
we check the restoring forces when the fields vary together, including
the wall terms and the response of the external warp factor.

\emph{What about the large gradients near the OM5 planes?}
For waves independent of the wrapped directions $t,s$, the Bianchi
identity and integration by parts turn the localized OM5 tension into
cross terms in the bulk squares \eqref{eq:fiducialselfsquare} and
\eqref{eq:fiducialwrappedfluxsquares}, as shown in
Sec.~\ref{sec:sourced-fields} starting from \eqref{eq-tension-integral}.
This identity holds for every allowed field configuration in this sector.
It includes terms involving the spatial gradient of the external warp factor and
a boundary term at the Ho\v{r}ava--Witten wall. After solving the warp constraint for each configuration,
we can differentiate the resulting energy without adding a separate OM5 tension term.
On the starting profiles the magnetic flux and the gradient of $K$
cancel pointwise in \eqref{eq:fiducialselfsquare}, even near the planes.
This square therefore gives zero residual force.
The other bulk square \eqref{eq:fiducialwrappedfluxsquares} still feels
the variation of $K$ near each plane through its $1/K$ weight.
At fixed geometry, the energy available from this term is limited by
the mean squared mismatch estimated above, however rapidly $K$ varies.

\begingroup
\emph{Why should still shorter waves adjust so little?}
Outside the source cores, the fields of
Sec.~\ref{sec:sourced-fields} are weak and slowly varying.
The starting profiles already incorporate the strong local fields
of the five-planes. As we go to shorter wavelengths, the gradient
restoring force grows as the momentum squared. We therefore expect
little further readjustment above the momentum $0.12/\lp$ reached
in our direct calculation.

One feature of the Ho\v{r}ava--Witten wall deserves a closer look.
However weak its stress, a delta function at the wall contains
arbitrarily high momenta perpendicular to it. What does the
resulting bulk field look like?

Let $\zeta=Zz$ denote distance normal to the wall in the reference
metric, and let $\epsilon$ be a metric strain. For a locally uniform
wall stress, the leading profile reflected across the wall has the
form
\begin{equation}
 \epsilon(\zeta)\simeq\epsilon(0)+s\,|\zeta|,\qquad
 \partial_\zeta^2\epsilon\simeq 2s\,\delta(\zeta).
 \label{eq:HW-normal-slope}
\end{equation}
\emph{The delta function records a jump between two small slopes.}
A distance $d$ into the bulk, the strain has changed by only $sd$
to this order. The short normal harmonics reproduce the jump in
slope. Their amplitudes fall as the inverse normal momentum squared,
so even their gradient energies sum as $\sum_{n\geq1}1/n^2$.

How much energy can the wall save by inducing such a strain?
At the minimum \eqref{eq:minimum-numericalpoint}, $b=0$, and the
wall magnetic term in \eqref{eq:meanfluxsquares} is
\begin{equation}\label{eq:HW-mean-energy}
 \mathcal E_{\rm HW}=\frac{2q}{3Z(XU)^2}
 \simeq \frac{8.7\times10^{-18}}{\lp^2}.
\end{equation}
Here $q=(2\pi)^3\lp^3$, $X\simeq1.68\times10^6\lp$,
$U\simeq185\lp$ and the interval length is $L_z=Z/2\simeq98\lp$.

Hold the mean strain $\bar\epsilon$ fixed and write
$\epsilon_w=\epsilon(0)-\bar\epsilon$. The magnetic energy can
change by order $\mathcal E_{\rm HW}\epsilon_w$. Producing this
strain at the wall costs at least order $\epsilon_w^2/L_z^2$
in gradient energy. Indeed, averaging
$\epsilon(0)-\epsilon(\zeta)$ over the interval and applying
Cauchy--Schwarz gives
\begin{equation}
 \begin{aligned}
 |\epsilon_w|^2
 &=\left|\int_0^{L_z}
       \left(1-\frac{\zeta}{L_z}\right)
       \partial_\zeta\epsilon\,\mathrm d\zeta\right|^2\\
 &\leq \frac{L_z^2}{3}
       \avg{|\partial_\zeta\epsilon|^2}_{\zeta}.
 \end{aligned}
 \label{eq:HW-normal-strain-bound}
\end{equation}
The same bound holds at the other end. It allows all the normal
harmonics to add coherently. Balancing the linear gain against
the quadratic cost, we estimate the fractional energy saving
from this normal strain, up to factors of order one, as
\begin{equation}\label{eq:HW-normal-energy-change}
 \frac{|\Delta\mathcal E|}{\mathcal E_{\rm HW}}
 \lesssim \mathcal E_{\rm HW}L_z^2
 \simeq (8.7\times10^{-18})(98)^2
 \simeq 8\times10^{-14}.
\end{equation}

For this estimate we allowed the \emph{full magnetic stress} to
drive the strain. In the actual calculation we evaluate the bulk
and wall actions together on the starting profiles, including
the fitted magnetic field \eqref{eq:trial-wall-field}. Any response
already present in these profiles, including its short normal
harmonics, is thereby counted once. Only the residual force can
drive further adjustment at fixed mean fields.
\par\endgroup

Altogether these relatively simple estimates reveal a strongly positive Hessian with weak residual forces, including for the KK modes in our model, built from the previous sections' results.
We now proceed to a direct analysis of the Hessian for all the modes together, confirming this result with use of AI coding tools. 

\subsubsection{Full calculation}

We compute the residual forces and bound the Hessian for arbitrary
simultaneous variations of the lowest modes $\phi$ and the additional
fields $\chi$. We include every allowed scalar and pseudoscalar KK
mode with \emph{total} proper momentum $|k|\le 0.12/\lp$, measured
using the mean metric. We vary these modes about the localized profiles
of Sec.~\ref{sec:sourced-fields}. Internal gradients cost energy, and
approximate momentum conservation away from localized sources limits
the mixing of modes. We include the effects of the sources explicitly
along the lines of \cite{BraneEFT}.

For the fluxes specified above, we find a positive minimum overall near the $\phi$ minimum derived above in
\eqref{eq:minimum-numericalpoint}. The readjustment changes the energy
by less than one part in a million of the \emph{positive trial energy}
of the starting profiles. Here we use the two-derivative bulk and wall
action and the homogeneous Casimir energy of Sec.~\ref{subsec:Casimir}.

The leading Casimir energy depends on the lengths of the winding paths.
Around the homogeneous geometry, the first-order change in these winding
contributions from a mean-zero metric perturbation averages to zero.
Spatial variation of the geometry does affect the Casimir energy at
higher order, and can exert a force on the KK modes in the already
inhomogeneous starting configuration. In Sec.~\ref{sec:eftchange} and
Appendix~\ref{app:eftnumbers} we estimate these effects, including the
first and second variations of the loop energy. Their inclusion at
EFT accuracy preserves the positive minimum.

We keep this mode space fixed as the fields move. Shorter 
wavelengths are already in place in the OM5 profiles of
Sec.~\ref{sec:sourced-fields}, with a common regulator for charge
and tension.

\paragraph{What drives the readjustment?}
For one mode with energy $E_0-ft+{\kappa}t^2/2$, a force $f$ shifts the
minimum by $f/{\kappa}$ and lowers the energy by $f^2/(2{\kappa})$ if ${\kappa}>0$.
We need the analogue for coupled fields whose Hessian changes as
they move.

Consider a term $\frac14\|S\|^2$ in the energy. Along a variation of
amplitude $t$, write $S=S_0+tS_1+t^2 S_2+\cdots$. Its slope and
curvature at $t=0$ are
\begin{equation}\label{eq:square-slope-curvature}
 \tfrac12\langle S_0,S_1\rangle,\qquad
 \tfrac12\|S_1\|^2+\langle S_0,S_2\rangle .
\end{equation}
Two terms from Sec.~\ref{sec:sourced-fields} illustrate independent Hessian and force contributions that can arise.
In the metric ansatz of that section, omitting a common prefactor, they are
\begin{equation}\label{eq:two-profile-squares}
 \left\langle\frac{|Y_4+*_5\dd K|_0^2}{4K^2}\right\rangle,
 \qquad
 \left\langle\frac{|\mathcal P|_0^2}{4K}\right\rangle,
 \qquad \mathcal P_i=\mathcal X_i+*_5\dd e^i .
\end{equation}
In the first term, $Y_4=-*_5\dd K$ pointwise on the starting profiles
\eqref{eq:fiducialselfsquare}. Thus $S_0=0$ and this term gives no
residual force in any direction. It contributes $\tfrac12\|S_1\|^2$
to the Hessian along any variation that changes the square's argument
to first order. For instance, varying $K$ by $t\eta$ at fixed $Y_4$
and fixed unwarped metric gives a curvature
$\tfrac12\avg{|\dd\eta|_0^2/K^2}$ at $t=0$.

The second term combines the wrapped flux and circle curvature.
At fixed means, its excess above the homogeneous energy is
$\avg{|\mathcal P-K\mathcal P_0|_0^2/(4K)}$ by
\eqref{eq:fiducialweightsquare}. The starting profiles we defined have already adjusted the fields
along $x$ to reduce this mismatch, as described above. What remains, together with the
wall magnetic stress, drives further readjustment.

\paragraph{Forces and curvatures.}
Let $E(\xi,\chi,p)$ be the Einstein-frame energy in units of
$M_4^2D_\star$ \emph{before} solving for the external warp factor perturbation $p$.
Here $D_\star=2.58348\times10^{-17}\lp^{-2}$ is a fixed Casimir scale.
Let $\xi$ denote displacements of the eleven mean fields in
\eqref{eq:minimum-Hessianconvention} and of the exact flux amplitude
$\lambda_{\rm ad}-\lambda_*$ that we minimized over in
Sec.~\ref{subsec:reference-potential}. The matched profiles in our configuration will track
these changes. We adopt a normalization convention rescaling the mean fields so that the homogeneous
Hessian of $E$ at the starting point is nearly the identity.

At fixed means, vary the internal metric, three-form and wall
connection by independent waves $\chi$ (KK modes). Allow also a factor $1+p$
in the external metric, with the warp factor perturbation $p$ being of zero mean.
The cutoff $|k|\le 0.12/\lp$ selects the modes by their total proper
momentum. At a given field amplitude, shorter waves cost more gradient
energy. To keep track of this $|k|^2$ dependence in the Hessian bounds,
we use the following coordinates. For a real Fourier mode of unit rms
and nonzero momentum $k$ in the mean metric, write its field
amplitude as $a_k$ and use
\begin{equation}\label{eq:scaled-kk-amplitudes}
 \tilde a_k=\frac{|k|}{u_0 k_0}\,a_k,\qquad
 k_0=\frac{2\pi}{X_*},\qquad u_0\simeq 0.00136 ,
\end{equation}
where $X_*=1.68235529\times10^6\lp$ is the $x$ length at the
trial point we use here, given to more digits than in
\eqref{eq:minimum-numericalpoint}. Thus the mean squared
gradient $|k|^2 a_k^2=(u_0 k_0)^2 \tilde a_k^2$ has a common coefficient
in these coordinates.\footnote{In the supplement
\texttt{Stability12}, \texttt{notes/Fields.md} specifies the
polarizations and gradient norm, including the wall measure.
We set $u_0=\sqrt{D_\star}X^0/(2\pi)$.
Here $X^0=1.681871\times10^6\lp$ is the fixed reference length
of the $x$ circle used to normalize the internal volume.
Thus $u_0 k_0=\sqrt{D_\star}\,X^0/X_*$.
\texttt{code/check.py} recomputes the bounds below, including the
winding sum, from the rounded center in \texttt{code/winding.py}.}

We differentiate the full energy, including the Einstein-frame volume
factor. When varying the wall connection we also vary the bulk flux
it induces. Even in directions where the net force vanishes, we check
the curvature and the mixing with other modes.

Write $v=(\xi,\chi)$ for the physical fields and use subscripts for
derivatives. At each $v$ we solve the warp constraint for $p_*(v)$.
In the mode space and approximation used here,
\begin{equation}\label{eq:warp-stationarity}
 E_p(v,p_*(v))=0,\qquad
 \frac{V_{\rm eff}(v)}{M_4^2D_\star}=E(v,p_*(v)).
\end{equation}
Here $D_\star E=\mathcal F$, the trial functional defined just before \eqref{eq:eftwarp} below.
When we differentiate with respect to $v$, the term proportional to
$\partial_v p_*$ vanishes by the warp equation. Hence we can find
a stationary point of $V_{\rm eff}$ by solving $E_\xi=E_\chi=E_p=0$
simultaneously.

To bound the distance to that point, we use $G=(E_v,-E_p)$.
Changing the sign leaves the zero unchanged. The warp gradient term
$-3|\nabla u|^2=-3u^2|\nabla u/u|^2$ in \eqref{eq:V-functional} gives the negative quadratic term in $p$ displayed in \eqref{eq:warpgradquadratic}.
As we check below, it dominates the other contributions to $E_{pp}$ throughout the region tested, so $E_{pp}$ is negative definite and $p_*(v)$ locally maximizes $E$ at fixed $v$.
The Jacobian of $G$ with respect to $(v,p)$ is
\begin{equation}\label{eq:signed-gradient-jacobian}
 DG=\begin{pmatrix} E_{vv} & E_{vp}\\ -E_{pv} & -E_{pp}\end{pmatrix}.
\end{equation}
For a displacement ${\delta\mathbf z}=(\delta v,\delta p)$, the mixed terms in
${\delta\mathbf z}^T(DG){\delta\mathbf z}$ are $\delta v^T E_{vp}\delta p-\delta p^T E_{pv}\delta v$.
The two scalars are equal since $E_{pv}=E_{vp}^T$ by symmetry of
the Hessian of $E$. They enter with opposite signs because we used
$-E_p$ in $G$. Hence
\begin{equation}\label{eq:signed-gradient-cancellation}
 {\delta\mathbf z}^T(DG){\delta\mathbf z}=\delta v^T E_{vv}\delta v-\delta p^T E_{pp}\delta p .
\end{equation}
Thus positive curvature in $v$ and negative curvature in $p$ both
increase the component of $G$ along ${\delta\mathbf z}$ as we move in that direction.

The sources drive only waves independent of the fibres, even under
half-period translations of the base, with wall fields along the two
commuting generators. In this sector set $r_1=\|\xi\|$ and
$r_2=\|(\chi,p)\|$, both zero at the start. We define a vector $j$ which gives upper bounds on the
residual forces (tadpoles) at the start,
$\|E_\xi\|\le j_1$ and $\|(E_\chi,E_p)\|\le j_2$.

We define a matrix we call the comparison matrix $M$, which summarizes Hessian bounds that hold
throughout the neighborhood tested below. Its diagonal entries
bound the curvature from below in each group, using $-E_{pp}$ for
the warp modes as in ${\delta\mathbf z}^T(DG){\delta\mathbf z}$. The magnitude $|M_{12}|$ bounds
the mixing between the two groups from above. We take $M_{12}=M_{21}<0$
to allow for the largest possible reduction in curvature. We find
\begin{equation}
 j=\begin{pmatrix}4.10\times10^{-7}\\ 2.36\times10^{-5}\end{pmatrix},
 \qquad M=\begin{pmatrix}0.979&-0.052\\-0.052&0.315\end{pmatrix}.
 \label{eq:kk-direct-bounds}
\end{equation}
For $j_1$, differentiating the classical energy and the winding sum
gives a slope norm below $3.24\times10^{-7}$ including the tail.
We round this up to $4\times10^{-7}$ and allow $7.32\times10^{-9}$
for the change due to the source profiles. For $j_2$, we differentiate with respect to
the rescaled KK amplitudes $\tilde a_k=|k|a_k/(u_0 k_0)$. The chain rule gives
$\partial E/\partial \tilde a_k=(u_0 k_0/|k|)\,\partial E/\partial a_k$.
Using the Fourier coefficients
of the matched profiles gives norm bounds of
$(22.709,\,5.334,\,3.542)\times10^{-6}$ from waves along $x$ alone,
the remaining $x,y$ waves, and those also varying along $u,v,z$,
respectively. These groups are orthogonal, so their bounds add in quadrature.

We must also control the Hessian as the fields move. We do so throughout $r_1\le10^{-4}$,
$u_0 r_2\le1.05\times10^{-7}$ by bounding the higher Taylor terms
in absolute value. For $M_{11}$, the homogeneous curvature exceeds
$0.98$ and localization and wave displacement lower it by at most
$0.000077$. For $M_{12}$, the mixed derivative has norm below
$0.000552$ at zero wave amplitude and changes by less than $0.05071$.

For $M_{22}$, the linearized squares and metric gradients contribute at least
$0.35668$ in gradient units to the KK Hessian $E_{\chi\chi}$ at fixed $\xi$ and $p$. The residual pairings
$\langle S_0,S_2\rangle$, metric divergence and Einstein normalization
cost at most $0.03833$ together. Motion within the stated region costs
another $0.00093$ at most. The conversion factor to our units,
$e^{-\sigma}(2\pi u_0/X)^2/D_\star$, exceeds $0.995$, giving
$0.995(0.35668-0.03833-0.00093)>0.315$. Since $-E_{pp}$ exceeds $2.98$ per unit warp variation, we can use
$0.315$ for the combined group. These estimates apply to arbitrary
superpositions of the waves.

\paragraph{Where do the fields settle?}
For one mode, the shift $|f|/{\kappa}$ is bounded above by the largest
allowed tadpole divided by the smallest restoring curvature.
Here the shift of either group can exert an additional force on the
other. Since the Hessian bounds hold all along the displacement, from \eqref{eq:kk-direct-bounds}
the shifts $r=(r_1,r_2)^T$ at the nearby stationary point satisfy\footnote{To see
that such a point exists, take a ball in each group with radii
$R=1.01 M^{-1}j$, both within the tested region. Integrating $DG$
from the origin gives a radial component of $G$ in group $i$ of at
least $(Mr-j)_i$ for $r_i>0$. At $r_i=R_i$ this is at least
$(MR-j)_i>0$. A step along $-G$ followed by projection onto the
two balls therefore has an interior fixed point by Brouwer's theorem,
where $G=0$.}
\begin{equation}\label{eq:coupled-shift-inequalities}
 r_1\le\frac{j_1+0.052\,r_2}{0.979},\qquad
 r_2\le\frac{j_2+0.052\,r_1}{0.315}.
\end{equation}
Equivalently, $Mr\le j$ componentwise.
Since $M^{-1}$ has nonnegative entries,
\begin{equation}\label{eq:coupled-shift-bound}
 r\le M^{-1}j<
 \begin{pmatrix}4.44\times10^{-6}\\7.57\times10^{-5}\end{pmatrix}.
\end{equation}
Converting from $\xi$ back to the seven log lengths gives
$|\delta\log L_i|\le 2.38\,\|\xi\|=2.38\,r_1$ by Cauchy--Schwarz.
Of the seven corresponding rows of the conversion matrix
(\texttt{code/scales371.txt}), the row for $X$ has the largest norm,
$2.37444$ to five decimal places, which we round up to $2.38$.
Thus each length changes by less than $0.0011\%$.

The mixing is too weak to overturn either positive curvature,
$0.052^2<0.979\times0.315$. Thus the physical Hessian is positive
at fixed $p$ in this sector. Solving the warp equation can only increase
it~\cite{Douglas:2009zn}. Differentiating $E_p(v,p_*(v))=0$ gives
$\partial_v p_*=-E_{pp}^{-1}E_{pv}$, so
\begin{equation}\label{eq:reduced-hessian}
 \frac{\partial_v^2 V_{\rm eff}}{M_4^2D_\star}
 = E_{vv}-E_{vp}E_{pp}^{-1}E_{pv}
\end{equation}
at $p=p_*(v)$. The correction $-E_{vp}E_{pp}^{-1}E_{pv}$ is positive semidefinite since $E_{pp}<0$.

We compare the minimum with the trial value $E(0,0)$ on the starting
profiles. Solving for $p$ can raise the energy, and relaxing $v$ can
lower it. At the solution, with $p_*=p_*(v_*)$,
$E(v_*,0)\le E_*\equiv E(v_*,p_*)\le E(0,p_*)$. Varying $v$ alone bounds the
drop, and varying $p$ alone bounds the rise. Completing the square gives
\begin{equation}
 |E_*-E(0,0)|\le \max_{r\ge0}\bigl(j^Tr-\tfrac12 r^TMr\bigr)
 =\tfrac12 j^TM^{-1}j<8.94\times10^{-10}.
 \label{eq:kk-direct-energy}
\end{equation}
At the start the homogeneous classical squares give $0.9993348175$ and the computed winding
sum subtracts $0.9983279761$. The omitted windings and the
profile correction change this difference by less than
$4.4\times10^{-9}$ in total. This gives $E(0,0)\simeq1.01\times10^{-3}$, more
than a million times the maximum shift in \eqref{eq:kk-direct-energy}.

\paragraph{Stability in the remaining directions.}
Symmetry and the gauge trace forbid a force on the remaining modes
and mixing with the driven sector. We still have to check their
curvatures \emph{at the shifted point}. For the other neutral waves,
including fibre momentum, the gradient terms dominate the mixed
metric, flux and wall terms. For charged wall fields the quotient
projects out the lowest magnetic states with the polarization that
could destabilize them. The allowed states have positive curvature
even including the induced bulk flux. The scalar dual to a massive
external three-form contributes a positive square. Pages~9--10 of
\texttt{Stability12/Review.pdf} give these checks. After removing
gauge directions, only angles that preserve the field strengths
remain flat at this order.

This establishes a positive local minimum of the potential with the stated
momentum cutoff.
\begingroup
The results of this calculation are quite self-consistent. Starting with
fields already adjusted to the localized sources, we find small residual
forces and comparatively large restoring forces, so that the fields readjust
very little. Moreover, the dominance of gradient energy over these tiny
destabilizing effects of curvature and flux becomes increasingly pronounced
at shorter wavelengths. As we raise the momentum cutoff, admitting
successively more independent field variations, we find very little change
in the smallest positive curvature of the effective potential.

\paragraph*{Dependence on the momentum cutoff.}
\label{subsubsec:kk-cutoff-check}
How sensitive is the stability of the minimum to the number of Kaluza--Klein
modes that we allow to vary independently? In a separate check of the
two-derivative theory with the Casimir energy evaluated on the mean geometry,
we vary the momentum cutoff at fixed flux and zero flat Wilson angle.
At every cutoff we retain the full profiles sourced by the localized objects
and allow the fields to readjust to a new stationary point.
In a common field normalization, the smallest positive eigenvalue of the
Hessian of the constrained potential varies by less than $78$ parts per
million over the entire range $0.01\leq k_{\max}\lp\leq0.183$.
See \texttt{section5/cutoff/even\_u/Reader.md} in the supplementary material.
The small residual forces, strong restoring forces, weak
dependence on the momentum cutoff, and weak curvatures in our model give us reason to expect the minimum to be
robust. 

We now give a complementary argument for stability, including an analysis of shorter wavelength modes, higher dimension interactions and subleading quantum corrections.
The idea is to exploit the finite extent of the potential well we found in §4. To establish that a positive minimum persists, we need only control how much the energy changes across this well as we allow the internal fields to readjust and include the additional interactions. This gives us considerable latitude in estimating their effects.
\par\endgroup

\subsection{A complementary stability argument by two-step minimization}\label{subsec:two-step}

\begin{figure}[htbp]
 \centering\includegraphics[width=\linewidth]{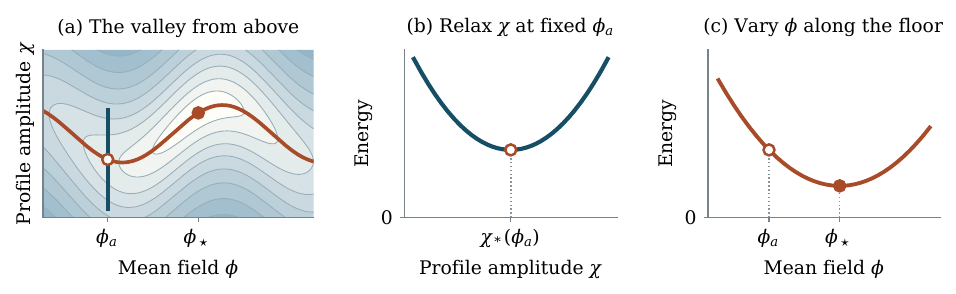}
 \caption{Schematic of the two minimizations after solving the warp
 constraint. (a) We represent the mean fields by one coordinate $\phi$
 and the profile amplitudes by one coordinate $\chi$. Each contour has
 constant energy, with darker shading at higher energy. Along the
 vertical blue line we hold $\phi=\phi_a$ fixed and vary $\chi$.
 (b) The blue curve plots the energy $V_{\rm eff}(\phi_a,\chi)$ of
 these profiles, with the warp constraint solved for each $\chi$.
 The open circle marks the minimum at fixed $\phi_a$.
 Finding the minimum at each $\phi$ traces the valley floor
 $\chi_*(\phi)$ in (a).
 (c) We plot the \emph{energy} along that curve. The open circle is the
 same configuration in all three panels. The filled circle is the
 lowest point along the floor and hence a local minimum in the combined
 field space.}
 \label{fig:relaxationvalley}
\end{figure}

We minimize the energy in two steps at fixed quantized flux, as illustrated
in Fig.~\ref{fig:relaxationvalley}. First hold the mean fields $\phi$ fixed.
At these values we start with the profiles of Sec.~\ref{sec:sourced-fields},
which already match the localized OM5 sources. Let $\chi$ denote the
amplitudes of further deformations of the internal metric, bulk flux and
wall gauge field over the compact space. For example, a Kaluza--Klein
mode of the wall gauge field can redistribute $F_{xu}$ along $x$ at
fixed total flux. For each allowed $(\phi,\chi)$
we solve the external warp constraint to obtain $V_{\rm eff}(\phi,\chi)$.
We will show that the residual forces on the starting profiles are small
and that the energy curves upward steeply enough in every combination
of profile directions to give a nearby local minimum $\chi_*(\phi)$. As we
change $\phi$, the preferred profiles $\chi_*(\phi)$ can change as well.
Together these minima trace out the floor of a valley in field space.

Next we vary $\phi$ along the valley floor. We show that the energy
there stays positive throughout our chosen neighborhood of mean fields
and that each boundary point has a lower-energy competitor within the
region. The lowest point on the floor therefore lies in the interior
and has positive energy. Why is it a minimum even when $\phi$ and $\chi$
vary together? Suppose we start at the lowest point on the valley floor
and change both $\phi$ and $\chi$ slightly. At the new $\phi$, the first
minimization tells us that every nearby profile has energy at least as
high as the floor there. The second minimization tells us that the floor
there is at least as high as our starting point. Thus the combined
displacement cannot lower the energy. This is why we estimate the
\emph{stiffness} across the valley, while a comparison of \emph{energy
values} suffices along its floor.

We use the homogeneous potential to answer a preliminary question.
At each choice of the \emph{mean fields} in this neighborhood, how far
could the relaxed energy lie above or below the homogeneous-potential value there
while preserving the well? Figure~\ref{fig:om5well} shows the same
test along two directions through one central trial configuration.
In the left panel we vary the softest combination of the seven lengths
and three shears in the reference metric Hessian, holding the wall
field fixed. In the right panel we
hold the metric fixed and vary $b$, the Wilson-line scalar from the
$t$ component of the HW wall gauge potential. In both panels the solid
curve is the homogeneous potential. The shaded band allows its value
to shift up or down by $\epsilon$, equal to $405$ parts per million
(ppm) of the magnitude of the leading Casimir energy at each point.

Why does such a small fraction matter? There are two successive
cancellations. First, the curvature energy, the sourced flux energy
and the OM5 tension combine into a nearly vanishing square. Second,
the positive energy left in that square, together with the other flux
and wall energies, nearly balances the negative Casimir energy. At
the homogeneous minimum the net positive energy is only about $1{,}000$
ppm of the Casimir magnitude. This sets the scale for the positivity
test. For stability we compare the \emph{rise} in energy from an
interior trial point to the boundary of our chosen neighborhood.
Close to the minimum this rise is quadratic in the displacement and
can be small along a soft direction. Only the \emph{difference} between
the corrections at the two points affects this rise. The $405$ ppm
allowance suffices for both tests even if the corrections have opposite
signs.

Read both panels the same way. The bottom of the band stays above zero.
At either endpoint the bottom of the band (a dot) is above the top
of the band at the central trial (the dashed line). Even if the
endpoint energy falls and the trial energy rises by their respective
allowances, the trial still costs less. These are two slices for
illustration. Below we make the comparison on the boundary of the
whole neighborhood, allowing the metric and $b$ to vary together and
the compact angles to range over their full periods.

We then test whether the energy along the valley floor fits within
this allowance. Including EFT corrections, we estimate that it differs from the
homogeneous value \emph{at the same mean fields} by at most $279$ parts
per million throughout the neighborhood, under the source matching and
power counting specified below. Both steps use one fixed flux sector.
In the notation of \eqref{eq:generalflux} it is $N=4$, $p'_3=20/3$ and
$(p_1,p_2,p'_1,p'_2,g)=(4,4,-4,-4,79968)$.\footnote{If a correction
shifted the minimum slightly below zero while preserving the well,
one could try raising the vacuum energy by increasing $g$. For example,
the allowed step $g\to g+8$ raises the homogeneous potential at the
original fitted fields by about $66$ ppm of the local Casimir magnitude.
One would then have to locate the minimum and check its stability in
the new flux sector. Here both tests succeed at the original $g$.}

\subsection{How much can the energy change without losing the minimum?}\label{sec:well}

The mean fields $\phi$ include the seven lengths and the
three shears of \eqref{eq:generalmetric}, the wall scalar $b$, and the
remaining physical periodic angles. To see why varying $b$ costs energy,
start with the reference potential $A_m=2\pi x V_m\,\dd u$ of
\eqref{eq:HWmagneticconnection}. A homogeneous potential along the $t$
circle uses $f_4=\dd t+4x\,\dd y$, since the identification
$(x,t)\mapsto(x+1,t-4y)$ keeps this one-form invariant.
Writing $\theta_s$ for the Wilson line component along $s$, we obtain
\begin{equation}\label{eq:wall-angle-potential}
 \frac{A_m}{2\pi}
 =x V_m\,\dd u+H_m\bigl[b(\dd t+4x\,\dd y)+\theta_s\,\dd s\bigr],
 \qquad H_m=\operatorname{diag}(1,-1,0).
\end{equation}
Going once around $t$ gives a unit $H_m$ charge the phase $e^{2\pi i b}$.
The same coefficient $b$ gives $(A_m)_y=8\pi b x H_m$. Since $V_m$ and
$H_m$ commute, the wall field strength is $F_m=\dd A_m$ in this gauge.
Thus $(F_m)_{xy}=\partial_x(A_m)_y=8\pi b H_m$. The constant $s$
component $\theta_s$ drops out of this derivative.\footnote{In the
basis used for the bulk flux in \eqref{eq:HWpairedflux}, the same
one-form reads $b(f_4-\tfrac56\dd s)+(\theta_s+\tfrac56 b)\dd s$.
The choice of basis only changes how we write the $s$ component.}
The wall magnetic energy therefore grows as $b^2$ on our fixed flux
branch even as the phase repeats. This is the
Wilson-line realization of axion monodromy
\cite[Sec.~3]{MarchesanoShiuUranga2014}.\footnote{For the original
twisted-torus and axion monodromy constructions see
\cite{SilversteinWestphal2008,McAllisterSilversteinWestphal2010}.}
We include the accompanying change in bulk flux required by
\eqref{eq:HWwallperiod} when varying $b$. The Wilson angle along
the closed form $\dd s$ ranges over its full circle.

Write $\mathcal V_0(\phi)$ for the homogeneous potential divided by the
fixed four-dimensional Planck mass squared $M_4^2$. To express the
Casimir energy in the same units, before the four-dimensional Weyl rescaling let
$D=\kappa_{11}^2|\rho_{\rm Cas}|$, with $\rho_{\rm Cas}$ given by
\eqref{eq:CasDensityDerivation}. Its contribution to $\mathcal V_0$ is
$-\mathcal D(\phi)$, where
$\mathcal D=(\vol_{7,\rm ref}/\vol_7)D$ and $\vol_{7,\rm ref}$ is the
fixed reference volume that defines $M_4$. One part per million (ppm)
below means $10^{-6}\mathcal D(\phi)$ at the geometry being tested.

The homogeneous potential has positive curvature in the ten metric
directions and the $b$ direction at its stationary point. To allow for a shift of
that point we compare \emph{energies} over a finite neighborhood.
Enclose the stationary point in a cylinder in the ten metric directions,
with its long axis along the softest metric direction, and allow
$-0.35\le b\le0.35$. Suppose for the moment that after spatial
readjustment the potential differs from $\mathcal V_0(\phi)$ by at most
$\epsilon(\phi)$. The two comparisons described above then read
\begin{align}
 &\mathcal V_0(\phi)-\epsilon(\phi)>0
       &&\text{throughout the neighborhood},\notag\\
 &\mathcal V_0(\phi_{\rm edge})-\epsilon(\phi_{\rm edge})
       >\mathcal V_0(\phi_{\rm trial})+\epsilon(\phi_{\rm trial})
       &&\text{for each boundary point}.
 \label{eq:eftwelltest}
\end{align}
The first keeps the vacuum energy positive wherever the minimum moves.
The second exhibits an allowed configuration of lower energy than any
candidate minimum on the boundary of our region of field space. Opposite signs of the two errors
cover the case in which the correction lowers the boundary and raises
the trial. The periodic angles have no boundary to test.

\begin{figure}[htbp]
 \centering\includegraphics[width=\linewidth]{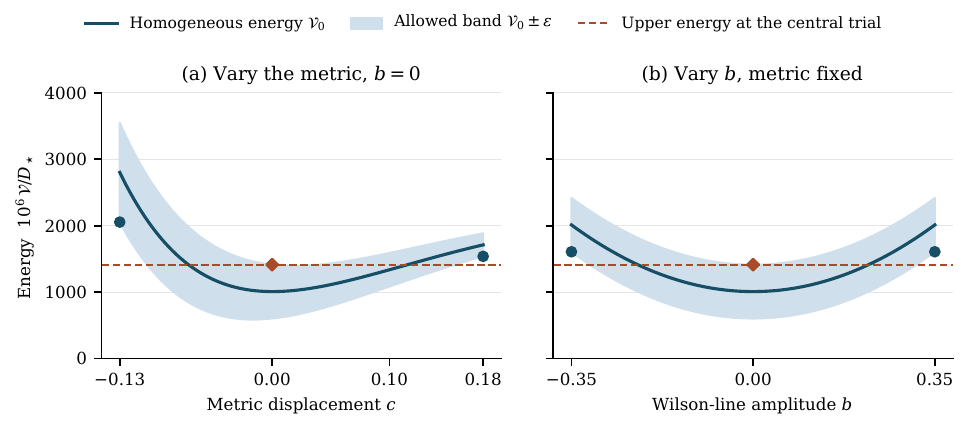}
 \caption{Two slices through the same trial configuration. Both show the
 energy in the fixed unit $10^{-6}D_\star$, with
 $D_\star=2.58348\times10^{-17}\lp^{-2}$. The band is the homogeneous
 energy plus or minus $\epsilon=405\times10^{-6}\mathcal D$, where
 $\mathcal D$ is the magnitude of the leading Casimir term at that
 geometry. The dashed line is the upper edge of the band at the trial
 (diamond). Compare it with the lower edge at each endpoint (dots).
 Left, both dots ($2054$ and $1538$) exceed the trial line ($1412$).
 Right, the metric is fixed, so $\epsilon$ is constant. Either endpoint
 at $b=\pm0.35$ is about $1005$ ppm above $b=0$ before corrections.
 Lowering the endpoint by $405$ ppm and raising the trial by $405$ ppm
 still leaves the dot above the line by about $1005-405-405=195$ ppm
 of the same local Casimir energy.}
 \label{fig:om5well}
\end{figure}

Both comparisons hold for $\epsilon(\phi)=405\times10^{-6}\mathcal D(\phi)$.
On the metric boundary one can use the same trial near the center for
every point. This check uses the explicit homogeneous potential. One
sums the short windings of \eqref{eq:images}, bounds the omitted tail
using the number of windings of a given length, and bounds the potential
between evaluation points by Taylor expansion with a remainder over the
full transverse ball.\footnote{In coordinates given by the reference
metric Hessian, the soft displacement ranges from $-0.13$ to $0.18$.
The other nine displacements, weighted by the square roots of their
reference curvatures, lie in a ball of radius $0.050$. The calculation
uses 79 expansion centers on the soft axis and 29,765 winding
representatives of multiplicity 16. To reproduce the two comparisons
run \texttt{python run\_checks.py well} in the accompanying
\texttt{section5} directory.} For every allowed choice of radii
and shears, we compare $b=\pm0.35$ with $b=0$ at those same radii and
shears. The wall magnetic energy alone is at least $924$ ppm higher at
either endpoint than at $b=0$. The induced bulk flux
adds a nonnegative contribution to this gap. Both configurations have
the same $\mathcal D$, so even opposite corrections of $405$ ppm each
leave the boundary at least $924-810=114$ ppm above the $b=0$ trial.
Figure~\ref{fig:om5well} illustrates both comparisons. We next determine
how much of this allowance the spatial fields and EFT corrections use.

\subsection{Solving the warp constraint and allowing the physical fields to relax}

At each choice of $\phi$ start with the fields of Sec.~\ref{sec:sourced-fields}.
The OM5 charge and tension already determine the near field
$Y_4=-*_5\dd K_*$. Thus the combination $Y_4+*_5\dd K_*$ in
\eqref{eq:fiducialselfsquare} vanishes even close to a plane.
The adjustments of the flux and the metric along $x$ leave only the
small residual in \eqref{eq:fiducialweightsquare}. Denote further
physical changes of the internal metric, three-form and wall connection
by $\chi$. They obey the Bianchi identity, the boundary condition relating
$C_3$ to the gauge and spin connections on the wall, and the fixed
flux periods, with gauge redundancies removed. In particular a
wall variation includes its accompanying bulk three-form variation.
For each choice of the internal fields $\chi$ at fixed mean fields $\phi$,
we solve the warp-factor constraint again. Evaluating the energy at that
solution gives $V_{\rm eff}(\phi,\chi)$, following Douglas~\cite{Douglas:2009zn}.
For related treatments of constraints and moduli in warped
compactifications see \cite{GiddingsMaharana,DouglasTorroba,FreyVolume}.

To derive the constraint, hold the internal fields fixed and multiply the external
metric by $1+p(y)$. The constant rescaling is absorbed into the definition
of the four-dimensional metric. The nonconstant $p$ can vary independently
of $K_*$, whose variation also changes the internal metric.
Let $I$ be the coefficient of the four-dimensional Einstein term relative
to its fixed reference value. By \eqref{eq:Einstein},
$I=(\kappa_{11}^2M_4^2)^{-1}\int\dd^7y\sqrt{g_7}\,e^{2A}$, including
the factor $1+p$ in $e^{2A}$. If $\mathcal E$ is the static energy in units of
$M_4^2$ before the final Weyl rescaling, then
$\mathcal F(\phi,\chi,p)\equiv\mathcal E/I^2$ is the Einstein-frame
energy in the same units for a trial warp profile $p$. Requiring
$\mathcal F$ to be stationary as we vary $p$ at fixed $\phi,\chi$
gives the warp constraint
\begin{equation}
  \delta_p\mathcal E-\frac{2\mathcal E}{I}\,\delta_p I=0
  \qquad\text{for every allowed mean-zero variation of }p .
  \label{eq:eftwarp}
\end{equation}
At the HW wall, varying the bulk warp gradient in \eqref{eq:V-functional}
and the wall potential \eqref{eq:GHYpotential} at fixed internal metric
gives the two-derivative boundary condition \eqref{eq:GHYwarpwall},
\begin{equation}\label{eq:normal-warp-condition}
 3n(\log u)+2k_6=2\kappa_{11}^2\rho_{\rm w}.
\end{equation}
At a stationary internal profile the metric must also satisfy the tangential
wall equation \eqref{eq:GHYwall}. Solving the warp constraint with the wall
and source conditions gives
$p_*(\phi,\chi)$. We substitute this warp profile into both $\mathcal E$
and $I$ to obtain $V_{\rm eff}$ for the chosen internal fields
\cite{Douglas:2009zn,DeLuca:2021pej}. We then hold $\phi$ fixed and
minimize $V_{\rm eff}$ over profiles near the matched configuration
$\chi=0$. In the units used for our energy comparison, the two steps are
\begin{align}
 \frac{V_{\rm eff}(\phi,\chi)}{M_4^2}
   &= \left.\frac{\mathcal E}{I^2}\right|_{p=p_*(\phi,\chi)},\notag\\
 \mathcal V_{\rm rel}(\phi)
   &= \min_{\chi\ {\rm near}\ 0}\frac{V_{\rm eff}(\phi,\chi)}{M_4^2}.
 \label{eq:eftrelaxed}
\end{align}
To show that the minimum in \eqref{eq:eftrelaxed} lies near the matched
fields, we need the force driving them away and the energy cost of moving
them. Consider first the flux--curvature square in \eqref{eq:fiducialweightsquare}.
Section~\ref{sec:sourced-fields} fitted the combination $\mathcal P_*$ of
flux and circle curvature to $K_*\mathcal P_0$, where $\mathcal P_0$ is
its fixed mean. Call the remaining mismatch $e=\mathcal P_*-K_*\mathcal P_0$.
Hold $K_*$ and the reference metric fixed for this example. Choose any
allowed zero-mean profile $\eta$ and vary its amplitude $s$, so that
$\mathcal P=\mathcal P_*+s\eta$. The change in the square is exactly
\begin{equation}\label{eq:square-energy-expansion}
 \Delta E_{\rm sq}
 =s\,\underbrace{\avg{\frac{e\cdot\eta}{2K_*}}}_{\text{slope }J}
 +s^2\,\underbrace{\avg{\frac{|\eta|^2}{4K_*}}}_{\text{restoring coefficient }Q}.
\end{equation}
The slope is proportional to the small mismatch. The restoring
coefficient stays positive even for a perfect fit.
To compare shapes of the same size, take $\avg{|\eta|^2}=|\mathcal P_0|^2$.
To bound $e$, recall that the fit in Sec.~\ref{sec:sourced-fields}
gives $\mathcal P_*=(1+f(x))\mathcal P_0$, where $f(x)$ contains the
retained harmonics of $h_x$. The full matched profile is
$K_*=1+h+\delta K$. Thus $e=(f-h-\delta K)\mathcal P_0$ measures
how much of the spatial variation of $K_*$ the fit misses. With
matching radius $16\lp$, numerical evaluation of bounds from the
periodic Poisson solution gives, for every allowed choice of mean
fields,\footnote{The rms bounds on $h-h_x$ (variation along the
shorter directions), $h_x-f$ (omitted $x$ harmonics) and $\delta K$
(the Bianchi correction) are $3.895\times10^{-5}$, $1.61\times10^{-9}$
and $3.44\times10^{-7}$, respectively. The first two have disjoint
Fourier modes, so we add their mean squares, take the square root and
add the rms bound on $\delta K$. For the range of $K_*$ we use
pointwise bounds on $h$ from the periodic Green function and on
$\delta K$ from its Fourier series. The accompanying script
\texttt{check\_flux\_square.py} evaluates both bounds over the trial
region using \texttt{check\_warp\_overlap.py}.}
\begin{equation}
 \frac{\sqrt{\avg{|e|^2}}}{|\mathcal P_0|}<3.93\times10^{-5},
 \qquad 0.987<K_*<1.005 .
 \label{eq:eftprofilebounds}
\end{equation}
Cauchy--Schwarz in the linear term and the upper bound on $K_*$ in the
quadratic term then give $|J|<2.0\times10^{-5}|\mathcal P_0|^2$ and
$Q>0.248|\mathcal P_0|^2$ for every such $\eta$.

For the full energy we vary the internal metric, flux and wall field
together, respecting their constraints. For example, a metric variation
changes both $\mathcal P$ and the norm in its square. We add the first
variations along the same displacement to bound the residual force.
The gradient and flux squares give a positive quadratic cost. From its
lower bound we subtract the most that mixing between fields could lower
that cost. We check these bounds over
the allowed displacements so they still apply as the fields relax.

The external warp $p$ readjusts with each displacement. Its contribution
through $\dd p_*/\dd s$ to the first derivative of the energy vanishes
because $\partial_p\mathcal F=0$ at $p_*$. Its response does enter the
second derivative. For example, let $s$ be one physical displacement
and $p$ one warp displacement from the stationary warp profile at $s=0$.
Write their quadratic energy as
$\tfrac12 A_s s^2+Bsp-\tfrac12 C p^2$. Here $C>0$ because the energy
has a local maximum in the warp direction. Solving the constraint gives
$p=Bs/C$, so the physical curvature becomes $A_s+B^2/C$.
For a general profile we bound this response using the mixed variations
and the curvature in the warp directions, as in
Appendix~\ref{app:warpresponse} \cite{Douglas:2009zn,DeLuca:2021pej}.
If the initial slope in any unit physical direction has magnitude at most
$J_{\max}$ and the quadratic cost along it is at least $Q_{\min}s^2$,
then completing the square bounds the possible energy release by
$J_{\max}^2/(4Q_{\min})$ for $Q_{\min}>0$.

For an ordinary bulk wave the cost comes from its gradient. Even on the
longest circle, with $k=2\pi/X$, one has $D/k^2<2.4\times10^{-6}$
throughout the neighborhood. A smooth Casimir force of order $D$ on
a mode of stiffness of order $k^2$ can therefore release energy of
order $D^2/k^2$. Shorter waves are stiffer. Along a translation-invariant
direction, modes of different momenta do not mix at linear order.
A slowly varying background mixes two modes only through its Fourier
component at their momentum difference, which is small for widely
separated momenta. Likewise, a force drives a mode only through its
Fourier component at that mode's momentum.

A localized plane can supply large momenta, so we also bound the overlap
of a perturbation with its near field. With the bulk geometry matched to
the source at radius $16\lp$, any mean-zero metric perturbation $\psi$
in this sector obeys $\|\psi\,\nabla K_*\|_2\le0.039\|\nabla\psi\|_2$,
with root-mean-square norms over the internal space in the reference
metric.\footnote{Write \eqref{eq:fiducialpoisson} as
$\Delta_5 h=c(\rho-1)$, with $c=32q/(XYUVZ)>0$. The regulated density
satisfies $\rho\ge0$, so $\Delta_5h\ge-c$. To estimate the overlap, set
$w=h-\min h$ and $v=\max h-\min h$, so $0\le w\le v$ and $\nabla w=\nabla h$.
Multiply the Poisson equation by $w\psi^2$ and integrate by parts on the
periodic cover. Using $\Delta_5h\ge-c$ for the source term and
Cauchy--Schwarz for the term in which a derivative hits $\psi$ gives
\begin{equation}\label{eq:warp-gradient-estimate}
 \|\psi\nabla h\|_2^2
 \le vc\,\|\psi\|_2^2+2v\,\|\psi\nabla h\|_2\,\|\nabla\psi\|_2 .
\end{equation}
Since $\psi$ has no constant mode, its smallest allowed momentum is at
least $k=2\pi/X$, so $k\|\psi\|_2\le\|\nabla\psi\|_2$. Solving the
quadratic for $\|\psi\nabla h\|_2/\|\nabla\psi\|_2$ gives the upper
bound $v+\sqrt{v^2+vc/k^2}$. For the radius-$16\lp$ profile throughout
the neighborhood of mean fields,
$v<0.017173$ and $c/k^2\le(0.10104)^2$ give a bound below $0.03886$.
The correction from $1+h$ to $K_*$ adds less than $0.000004$ to this
coefficient. The accompanying Python script \texttt{check\_warp\_overlap.py}
reproduces these bounds from the reference geometry and the periodic
Poisson solution.} This estimate also covers a perturbation concentrated near a plane. In estimating
the response of the source itself we subtract its known monopole.
The field incident from the rest of the compactification has tidal
curvature of order a few $10^{-7}\lp^{-2}$. We also allow for the tide
that a perturbation can deliver to the plane as it moves.

One wall mode deserves separate attention. It is a charged fluctuation
of the $E_8$ wall gauge potential. In the background $F_{xu}$,
alignment of its spin with the magnetic field
can lower its squared mass by $2B$ \cite{NielsenOlesen}, where
$B>0$ includes the charge.
The lowest magnetic orbit would supply only $+B$. For the potentially
unstable polarization, however, the two lowest wavefunctions on the
unfolded magnetic torus are even under the quotient inversion, whereas
the polarization is odd. The covariant transverse gauge condition also
requires its covariant lowering derivative to be orthogonal to those
lowest wavefunctions. Together these restrictions raise the orbital
cost to at least $7B_{\min}$, where $B_{\min}$ is at least $0.99$ times
the homogeneous field strength seen by this charge. The spin term
then leaves a positive cost. Neutral modes carrying momentum along
$(t,s)$ also have a gap from their fibre gradients.

\subsection{Size of the change and the resulting minimum}
\label{sec:eftchange}

{
Section~\ref{subsec:residual-hessian} established a nearby positive minimum for
the leading action at the stated momentum cutoff, including the leading internal field variations of Sec \ref{sec:sourced-fields}.
{
For the two-derivative bulk and wall action with homogeneous Casimir
energy, we bounded the residual forces and the Hessian directly,
allowing the mean fields and KK modes with total proper momentum
$|k|\le 0.12/\lp$ to vary together. In the sector with residual
forces, the mixing is well below what it would take to overcome the
positive curvatures in \eqref{eq:kk-direct-bounds}. We also checked the
curvatures of the unforced modes at the shifted minimum. Only the
physical angles that preserve the field strengths remain flat at this order.

Here we use a complementary energy comparison that allows the minimum
to move as we include further corrections. Starting from the profiles
already matched to the sources in
\S\ref{sec:sourced-fields}, we estimate the classical energy omitted from
the reference potential, the effects of local interactions on the HW wall
and of the OM5 response to the surrounding fields, and the corrections
from loops and higher-dimension operators. We then ask how far the
profiles relax with these effects included and whether the resulting
potential for the mean fields still has a positive minimum.}

Fix the mean fields $\phi$ anywhere in the neighborhood of
\eqref{eq:eftwelltest}. The argument has two parts. First,
{let $\chi$ denote the displacement of the internal
profiles from the matched configuration of Sec.~\ref{sec:sourced-fields}.
For each trial $\chi$ we solve the external warp constraint for
$p_*(\phi,\chi)$ and substitute it back into the potential to obtain
$V_{\rm eff}(\phi,\chi)$, as in \eqref{eq:eftrelaxed}. At $\chi=0$ we
estimate the energy and bound the magnitude of the residual forces. We
bound the stiffness from below throughout the allowed range of $\chi$.
Together these bounds
suffice to establish a nearby local minimum $\chi_*(\phi)$ in the
profile directions and give us a conservative estimate for how far the
energy can fall as the profiles relax.} See panel (b) of
Fig.~\ref{fig:relaxationvalley}.

Second, we follow the energy at these minima as $\phi$ varies. This gives
the valley floor {$\mathcal V_{\rm rel}(\phi)
=V_{\rm eff}(\phi,\chi_*(\phi))/M_4^2$} in panel (c).
{Under the stated matching and EFT assumptions, we
estimate the magnitude of the change from $\mathcal V_0(\phi)$ at each
$\phi$ by adding the contributions in absolute value. The sum is at most
$279$ ppm of the local Casimir magnitude $\mathcal D(\phi)$.

What does the comparison with $405$ ppm tell us?
Section~\ref{sec:well} shows that even with a downward correction of
this size the energy stays positive throughout the neighborhood.
Moreover, every boundary point still costs more energy than an interior
trial point, even if the correction lowers the boundary energy and
raises the trial energy by the full allowance at each point
(see \eqref{eq:eftwelltest}). Only the \emph{difference} of the two
corrections changes this energy gap. Staying within the $405$ ppm
band is thus \emph{sufficient} for a positive minimum at fixed flux.
A larger correction can also preserve the minimum and its positive energy.

The difference between $405$ and $279$ ppm measures the room left in
this conservative energy comparison. It does not measure how close a
stabilized mode is to losing its restoring force or how much an
individual Wilson coefficient can vary. Given the
small curvatures and field strengths, we expect little sensitivity to
order-one changes in these coefficients. In Sec.~\ref{sec:WilsonBarrier}
we test this directly for individual operators in the reference potential.
For example, raising the wall coefficient $c_w$ from zero to one at
$M_{\rm UV}=0.50/\lp$ lowers the volume barrier by only $0.0047\%$.}

We also use the tighter $279$ ppm estimate to bound the vacuum energy
and Hubble scale while allowing the position of the minimum to shift.
{The positive minimum at $g=79968$ requires no flux
adjustment. If a larger downward correction left the minimum slightly
below zero, increasing $g$ in steps of eight could restore positivity.
The well would have to persist and the rise in its energy, including
the change in the corrections between sectors, would have to exceed
the deficit. We illustrate these steps for the reference potential
at the end of this subsection.}
\par}

Table~\ref{tab:eftwellchanges} gives the result of the full analysis
that follows. Each entry estimates the magnitude of a contribution in
units of $10^{-6}\mathcal D(\phi)$. We use analytic inequalities
and numerical sums over the explicit geometry to obtain conservative estimates valid
throughout the region. For unresolved short-distance physics we use
the matching and power-counting inputs described below.

\begin{center}
\begin{minipage}{\linewidth}
 \centering
 \begin{tabular}{@{}p{0.77\linewidth}r@{}}
 \toprule
 Contribution at fixed mean fields $\phi$ & Estimate (ppm)\\
 \midrule
 \multicolumn{2}{@{}l}{\emph{Corrections on the matched profiles}}\\
 Classical energy beyond the terms retained in $\mathcal V_0$ & $0.30$\\
 Local HW wall interactions and OM5 tidal response & $25+4$\\
 Bulk and wall one-loop corrections beyond the leading Casimir term & $90+23$\\
 Higher loops, local operators and thresholds, Einstein normalization and other small terms & $69+11+1$\\
 \midrule
 \multicolumn{2}{@{}l}{\emph{Profile adjustment and corrections evaluated as the fields relax}}\\
 Response of shorter waves & $19.76$\\
 Response of longer waves, including the warp constraint & $27$\\
 Low four-dimensional momentum part of the bulk and wall loops & $7$\\
 Including the remaining modes with fibre momentum or wall charge & $1.50$\\
 \midrule
 \textbf{Total estimated magnitude, rounded up} & $\mathbf{279}$\\
 Tolerance from the homogeneous well & $405$\\
 \bottomrule
 \end{tabular}
 \captionof{table}{Summary of the full estimate of
 $|\mathcal V_{\rm rel}(\phi)-\mathcal V_0(\phi)|$ in ppm of
 $\mathcal D(\phi)$. The first group gives corrections on the matched
 starting profiles. The second includes their relaxation, the warp
 response and the loop energy at very low four-dimensional momentum.
 The total applies at every $\phi$ in the trial region.}
 \label{tab:eftwellchanges}
\end{minipage}
\end{center}

\paragraph{At fixed $\phi$, how close is the starting energy to $\mathcal V_0(\phi)$?}
Our goal is to follow the profiles from $\chi=0$ to the valley floor
$\chi_*(\phi)$ and compare the energy there with $\mathcal V_0(\phi)$.
Why first look at $\chi=0$? The $405$ ppm band is centered on
$\mathcal V_0(\phi)$, which keeps the \emph{leading} terms in the energy
of the matched configuration of Sec.~\ref{sec:sourced-fields}. Even if the profiles were already at
their minimum, we would still need to account for the terms omitted
from that formula. We evaluate the first group of corrections in
Table~\ref{tab:eftwellchanges} on the matched configuration of
Sec.~\ref{sec:sourced-fields}. This starting configuration already
includes the spatially varying warp factor sourced by the localized
OM5 planes. Here $\chi=0$ and $p=0$ mean zero displacement from
that configuration in the internal fields and the external warp
factor, respectively. The second group accounts for the further
change when we solve for the external warp $p_*(\phi,\chi)$ at each
trial $\chi$ and minimize the resulting $V_{\rm eff}(\phi,\chi)$
over $\chi$.

The first row asks how much classical energy we omitted at $\chi=0$.
We can read one such contribution directly from
\eqref{eq:fiducialweightsquare}. Of the two terms on its right-hand
side, we kept the mean flux--curvature energy $|\mathcal P_0|^2/4$
in $\mathcal V_0$. The second term, $\avg{|e|^2/(4K_*)}$, is already
present on the matched fields because the fitted combination
$\mathcal P_*$ differs slightly from $K_*\mathcal P_0$. This energy
cost is quadratic in the mismatch $e=\mathcal P_*-K_*\mathcal P_0$
and is tiny compared with the retained term.\footnote{Using the
numerical bounds in \eqref{eq:eftprofilebounds}, the ratio is
$\avg{|e|^2/(4K_*)}/(|\mathcal P_0|^2/4)
<(3.93\times10^{-5})^2/0.987<1.57\times10^{-9}$.}
The square in \eqref{eq:fiducialselfsquare} vanishes exactly on
these fields because $Y_4=-*_5\dd K_*$. Adding the absolute bounds
on the bulk and wall remainders gives a total below $0.00523$~ppm
of the local Casimir magnitude $\mathcal D(\phi)$ at every $\phi$ in
the trial region.\footnote{The accompanying Python script
\texttt{check\_classical\_remainder.py} evaluates analytic bounds
using the matched profiles of Sec.~\ref{sec:sourced-fields} at
$\chi=p=0$. In local Casimir units it finds at most $0.003416$~ppm
from the bulk and $0.001811$~ppm from the wall, including the
normalization that preserves its magnetic flux.}
Table~\ref{tab:eftwellchanges} retains the conservative $0.30$~ppm
allowance, which also covers the regulator changes we test next.

\paragraph{Does the OM5 matching radius matter?}
By Gauss' law, any spherically symmetric distribution of the same
magnetic charge gives the same exterior monopole field. The BPS
relation fixes the corresponding tension. We therefore need no
model of how charge or tension is distributed inside the quantum
core.

Why, then, did we choose a uniform ball of radius $16\lp$ in
Sec.~\ref{sec:sourced-fields}? {For the classical energy
integrals, we regulate the charge and tension of each OM5 only within
a transverse ball centered on that fixed plane. We retain the spatially
varying exterior fields.} The $0.00523$~ppm bound above
uses this choice. Since the integrals contain $1/K$, we check
how much the result depends on the regulator. We keep the total
charge and tension fixed, vary the radius from $7\lp$ to $16\lp$
and allow the radial weight to be more concentrated near the center.%
\footnote{The script \texttt{check\_source\_profiles.py} evaluates
both bounds below throughout the trial region. The radial weights
are nonnegative, integrate to one and peak at most $63/8$ times
their average over the ball. The same weight multiplies the charge
and the tension.}

\emph{Does the omitted energy still fit within the allowance in
Table~\ref{tab:eftwellchanges}?}
For each choice of regulator we let the flux, circle curvature and wall
magnetic field follow $K$ as in Sec.~\ref{sec:sourced-fields}.
To bound the bulk excess in \eqref{eq:fiducialweightsquare}, we
use the periodic Poisson solution to bound the mean square mismatch
$\avg{|e|^2}$ from above and $K_*$ from below. On the wall we
also account for the normalization that preserves the magnetic flux.
Numerically evaluating these bounds, we find at most $0.0416$~ppm
from the bulk and $0.0206$~ppm from the wall, in absolute value.
Their sum is below $0.063$~ppm of $\mathcal D(\phi)$ at every
$\phi$ in the trial region. Thus the $0.30$~ppm allowance covers
the full range of regulators tested.

\emph{How much does the energy change when we vary the regulator alone?}
Subtracting $0.00523$ from $0.063$ would only compare two upper
bounds. Instead, start with the fields fitted for the uniform
$16\lp$ ball. Keep the circle connections, the flux with one index
along the wrapped $(t,s)$ torus and the wall gauge field fixed.
Change the regulator and solve the Bianchi identity again
for $K$, updating $Y_4=-*_5\dd K$ as well. The square in
\eqref{eq:fiducialselfsquare} still vanishes. In the bulk square
of \eqref{eq:fiducialweightsquare} and in the wall magnetic
energy, only the weight $1/K$ changes.

Why is the effect so small? By Gauss' law, outside the larger ball
two spherical sources of equal charge give the same radial field.
There $K$ changes only by the constant needed to keep $\avg{K}=1$.
Inside, $K$ can change appreciably, but the balls occupy very little
volume and $K$ stays well above zero. Together these facts bound
the change in the two energies by $0.000029$~ppm.%
\footnote{Write $\delta K=K_{\rm new}-K_{\rm old}$. Resolving each
radial distribution into concentric shells gives
$\avg{|\delta K|}<8.70\times10^{-12}$, as derived in the script.
Both profiles satisfy $K>0.82$. We use
$|1/K_{\rm new}-1/K_{\rm old}|=|\delta K|/(K_{\rm new}K_{\rm old})$
in the two energy integrals. At the wall only the constant shift
contributes.}

\paragraph{How do the sources respond to the surrounding fields?}
The next row concerns the local energy at the sources. On the HW wall
we insert the induced metric and flux into local interactions such as
the curvature-squared term \cite{MossCurvature} ($25$ ppm in all). At each frozen OM5 we subtract
its known monopole to identify the weak field incident from the rest of
the compactification. The $4$ ppm estimates the tidal response of the
near field, including the calculable exterior and the matched core.

How can a frozen plane respond? In the supersymmetric reference
problem a bare OM5 has no independent position or massless tensor
multiplet \cite{DasguptaMukhi,WittenFive,OM5BPSIndex}. Even at
fixed position, its energy can depend on the applied curvature and
flux.\footnote{A familiar example is a star. Its gravitational mass
already includes its binding energy \cite{BaumannFluid}. Two stars
of the same mass can nevertheless respond differently to the same
external tide \cite{GoldbergerRothsteinEFT}.}
We follow the brane EFT of Michel, Mintun, Polchinski, Puhm and
Saad \cite[Sec.~2]{BraneEFT}. We compute the exterior response
and encode the short-distance response in local interactions on
the plane. In principle one could fix their coefficients by matching
a low-energy scattering amplitude. For the $4$~ppm EFT estimate we assume
coefficients of ordinary microscopic size and no additional light
localized mode. {See Appendix~\ref{app:om5probes} for evidence from brane probes.} Varying the regulator in the preceding check does
not determine these response coefficients.
Equation~\eqref{eq:omtidalresponse} in Appendix~\ref{app:eftnumbers}
illustrates how the same interaction affects the energy, the force
and the stiffness.

These estimates concern
the energy on the starting configuration. The change in the force on
the wall gauge field when the bulk metric moves, for example, enters
the coupled relaxation calculation below.

\paragraph{Loop energy on the same starting fields.}
The leading Casimir sum in $\mathcal V_0$ uses the mean geometry.
Already at $\chi=0$, the OM5 warp profile changes the proper lengths
entering that sum. A short winding samples an almost constant $K=1+h$ along its
path. For a winding $b_j$ in \eqref{eq:images}, the fraction of its
unwarped squared length transverse to the OM5 is
$\nu=[(Uj_u)^2+(Vj_v)^2+(Zj_z)^2]/|b_j|^2$. The warped length squared is the
unwarped value times $K^{-1/3}(1+\nu h)$. Including the volume element,
its contribution to the energy in \eqref{eq:CasDensityDerivation} is multiplied by
\begin{equation}\label{eq:warped-winding-expansion}
 K^{5/2}(1+\nu h)^{-11/2}
 =1+\tfrac12(5-11\nu)h+\tfrac18(15-110\nu+143\nu^2)h^2+O(h^3).
\end{equation}
The linear term averages to zero because $\avg{h}=0$. At the homogeneous minimum we insert
$\avg{h_x^2}\simeq(0.00337)^2$ from
Sec.~\ref{sec:sourced-fields} and sum the quadratic term with the
winding weights $|b_j|^{-11}$. This gives a signed change of $-4.47$ ppm
from the long $x$ profile. To cover the whole neighborhood, we bound
the quadratic coefficient for each winding over the allowed radii
and shears, and sum with the corresponding weights. The magnitude
of the weighted coefficient is below $0.77$. The Poisson profile
has rms below $0.00376$ there, giving a quadratic correction of at most
$10^6(0.77)(0.00376)^2<11$ ppm. Including higher powers and the
variation of the fields along the winding paths gives about $19$ ppm
for this part of the loop. The $90$ ppm bulk estimate also includes
spin transport and the change in propagation due to reflection at the
HW wall.\footnote{The accompanying \texttt{check\_loop\_ingredients.py}
evaluates the signed shift at the fitted geometry.
\texttt{check\_geometry.py} checks the $0.77$ bound over the whole
region. In the uniform
estimate the spin and source contributions are about $20$ ppm and
the reflection and local wall interactions in the bulk loop about
$49$ ppm. Together with $19$ ppm these motivate the rounded $90$ ppm.}
The same quadratic term illustrates why we also differentiate the
loop energy. Varying $\avg{h^2}$ gives $2\avg{h\,\delta h}$, which
can be nonzero even for mean-zero $\delta h$. The variation with respect
to the internal metric gives the Casimir \emph{pressure}, the internal
stress in the metric equations.

For the wall loop we sum over the polarizations of the $E_8$ multiplet
before estimating the size. Consider a winding that closes by a
translation with periodic fermions. If parallel transport rotates one
plane by $\theta$, the vector, ghosts and gaugino give the combination
\begin{equation}\label{eq:wall-character-sum}
 \underbrace{8+2\cos\theta}_{\rm vector}
 -\underbrace{2}_{\rm ghosts}
 -\underbrace{8\cos(\theta/2)}_{\rm gaugino}
 =4[1-\cos(\theta/2)]^2 .
\end{equation}
The spinor sees the half-angle. The constant and quadratic terms cancel,
so the common rotation first contributes at fourth order. A scalar
curvature and flux coupling that differs between the polarizations
survives this cancellation. The normal Einstein equation lets us
express it in terms quadratic in the wall extrinsic curvature and
tangential flux, both small on the matched geometry. We retain the
induced boundary terms when varying the energy
(Appendix~\ref{app:eftnumbers}). Integrating the surviving terms over
winding paths, including paths with rotated identifications, and
estimating the remaining wall couplings gives the $23$ ppm wall row.

The higher-loop estimate ($69$ ppm) combines diagrams involving the
wall ($35$ ppm) and purely bulk diagrams ($34$ ppm). Local operators
and threshold corrections give a further $11$ ppm, and the Einstein
normalization and other small terms $1$ ppm. For these estimates and
the source terms we need physical input at short distances. After
absorbing the linear wall reflection phase into the interval length,
we take the phase for proper normal momentum $p_n$ to be
$\delta(p_n)=(\pi/4)\lp^3p_n^3+O(p_n^7)$. The cubic coefficient
and the vanishing fifth-order coefficient are matching inputs. For
local higher-derivative interactions the first check is the weakness
of the curvature and field strengths in Sec.~\ref{subsec:weakfields}.
For examples of known bulk and boundary couplings see
\cite{GreenOneLoop,MossCurvature,GreenRudra}.

To estimate unknown couplings we allow a suppression scale $M_{\rm UV}$
below $\lp^{-1}$, using $0.50/\lp$ on the wall and $0.75/\lp$ in the
bulk. To motivate these choices, consider the proper momentum $k$ at
which loop corrections become of order one. With the conventions of
Sec.~\ref{subsec:ingredients}, the dimensionless couplings are
$\kappa_{11}^2 k^9$ for gravity and $\lambda_b^2 k^6$ for Yang--Mills.
We divide by $L_D=(4\pi)^{D/2}\Gamma(D/2)$ for a loop in $D$ dimensions
and include the multiplicities. This gives the estimates
\begin{align}
 \text{bulk supergravity}\qquad
 &\left(\frac{L_{11}}{256\,\kappa_{11}^2}\right)^{1/9}
 \simeq\frac{0.83}{\lp},\label{eq:bulk-loop-scale}\\
 \text{wall contribution to gravity}\qquad
 &\left(\frac{L_{10}}{16\cdot248\,\kappa_{11}^2}\right)^{1/9}
 \simeq\frac{0.49}{\lp},\label{eq:wall-gravity-loop-scale}\\
 \text{wall Yang--Mills}\qquad
 &\left(\frac{L_{10}}{16\cdot30\,\lambda_b^2}\right)^{1/6}
 \simeq\frac{0.52}{\lp}.\label{eq:wall-gauge-loop-scale}
\end{align}
Here we count all $256$ bulk supergravity states and $16$ wall states
per $E_8$ generator. Gravity couples to all $248$ generators, while
the Yang--Mills loop carries the adjoint group factor $30$ in our
trace convention \eqref{eq:HWCSloc}.

Higher dimension operators can also arise at tree level, for example
from the exchange of a massive field. For the stability analysis in this
section we adopt standard Wilsonian EFT power counting, taking the full
coefficients, including any such contributions, to be of order one or
smaller in these units on normalized states. We assume ordinary source
response and no additional light pole or enhanced spectral weight.
{We apply this power counting also to the forces and to the change
in restoring forces as the profiles relax. The quantitative
estimates sufficient for the joint test are given in Appendix~\ref{app:eftnumbers}.
Weak curvatures and field strengths give considerable latitude
in the sizes of individual coefficients. In Sec.~\ref{sec:WilsonBarrier} we quantify this by varying}
individual Wilson coefficients and calculating the resulting change in
the volume barrier. For the representative operators for which we follow
the minimum to its disappearance, this requires coefficients many orders
of magnitude larger than unity in this approximation.

\paragraph{From the matched profiles to the valley floor at fixed $\phi$.}
The first group of rows totals $223.30$ ppm. So far we have estimated
the corrections with the fields held at their matched values. We now
let $\chi$ vary, solving the warp constraint for each trial profile
as in \eqref{eq:eftrelaxed}. How close to $\chi=0$ is the minimum
of $V_{\rm eff}(\phi,\chi)$, and how much energy can the fields
release in reaching it? A small correction to the starting energy
can still exert a force. We therefore take the first and second
variations of the same terms, as we did for the flux--curvature
square above. The first variation tells us how strongly the fields
are driven away from $\chi=0$. The second tells us how quickly the
restoring force grows as they move.
First consider profiles independent of $(t,s)$ and neutral under the
background wall generators $V_m,H_m$. We measure the size of a bulk
variation by its metric gradients and linearized flux squares, and
that of a wall variation by its covariant gradient. In these units
the leading quadratic cost is of order one. We resolve waves up to
proper momenta of about $0.12/\lp$. A longer wave can excite shorter
waves at a source. We estimate their response using the matched source
conditions and include the resulting changes in both the forces and
the stiffness of the longer waves.

For the longer waves we need a \emph{lower bound} on the stiffness
that holds for every allowed profile, including any superposition of
waves. Consider first a variation of the physical bulk fields alone.
We normalize its size so that the leading positive gradient and flux
squares give a quadratic coefficient of one. How much can the other
terms in the two-derivative energy reduce this coefficient? We bound the losses by
expanding the squares and using the linearized Bianchi identity.
The accompanying code evaluates the resulting inequalities on
the geometry of our trial region. Including how much the stiffness
can change as the profiles relax, we obtain a conservative lower
estimate of $0.936$ throughout the tested region
(Appendix~\ref{app:eftnumbers}, \eqref{eq:eftclassicalstiffness}).
For the loop and source corrections, $0.133$ is our estimated
\emph{upper bound} on the further reduction. Subtracting it gives a
lower bound of $0.803$ at the stated EFT accuracy. Accounting for how
much the shorter waves can soften the longer ones gives the lower
bound $0.608$.

We now allow the bulk and wall fields to move together. Let $s$ and
$r$ be their respective sizes in the gradient norms above, in units
of $10^{-3}\sqrt D$. We combine lower bounds on their separate
stiffnesses with an upper bound on the magnitude of their coupling.
Their quadratic cost in ppm is then bounded from below by
\begin{equation}\label{eq:reduced-stiffness-estimate}
 0.608\,s^2+0.707\,r^2-2(0.178)\,s r
 \ \gtrsim\ 0.47(s^2+r^2).
\end{equation}
The number $0.47$ is the smaller eigenvalue of the bounding matrix,
rounded down. Each of $s$ and $r$ measures an entire profile, and we
have given their coupling its most unfavorable sign. The estimate
therefore guarantees positive stiffness for every mixture in this
sector. The energy retains negative curvature in the independent
external warp, so solving its constraint contributes to the physical
stiffness with the positive sign derived above.

We also need the profiles to settle within the range where we have
checked the stiffness. {For example, we vary the long-wavelength
gauge field on the fixed HW boundary up to}
$r=1.60$. The classical restoring force is at least $2(0.847)r$.
In this comparison we include all the corrections to the wall force,
including the force induced as the bulk moves, on the driving side
of the equation. Their sum with the classical residual gives a drive
of at most about $1.74$ throughout the tested range. The restoring
force therefore wins by $r=1.03$, well inside that range. The
corresponding estimate for the bulk including warp is $5.82$, inside
its tested range of $6.70$. Appendix~\ref{app:eftnumbers} shows how
we obtain the forces and why these estimates give a nearby stationary
solution at each $\phi$.

\begingroup
In \S\ref{subsec:residual-hessian} we included the residual
forces and the coupled Hessian of the allowed profiles through
$|k|\lp=0.12$. The result was stable as we raised the cutoff
{(see the cutoff check in \S\ref{subsubsec:kk-cutoff-check})}.
Extending the calculation to shorter waves poses the same
physical question. How much can the fields lower the energy
by readjusting together?

There are two reasons to expect little further relaxation.
First, the starting profiles already include the fields sourced
by the HW walls and OM5 planes. Only the residual forces drive
a readjustment. Second, the gradient energy of a packet of
short metric waves with amplitudes $\delta g_k$ grows as
$\sum_k |k|^2|\delta g_k|^2$. Choosing the phases
to concentrate the packet at a source does nothing to reduce
this cost. Section~\ref{subsubsec:basic-profile-estimates} estimates
how strongly short waves can interact with the sources.
Section~\ref{sec:WilsonBarrier} gives a complementary test of
sensitivity to higher-dimension operators along the volume barrier. We assume
stable local source physics, with no additional light localized
mode or anomalously large response.

These checks motivate the quantitative response estimates in
Appendix~\ref{app:eftnumbers}. For the joint test we assume
separate uniform lower bounds on the short-wave restoring cost in the
original and added neutral sectors in
\eqref{eq:eft-packet-floor} and \eqref{eq:eft-added-packet-floor}.
The $0.47$ in
\eqref{eq:reduced-stiffness-estimate} measures cost per squared
long-wave displacement after the shorter waves adjust. In
\eqref{eq:eftextendedcost} we count the displacements of both
bands in the original and added sectors. Under
the stated EFT estimates, every physical mixture in the
enlarged $V_m$-neutral sector retains positive stiffness.
The same estimate bounds how far the profiles move when we
include the remaining neutral fields.
\par\endgroup

For a field charged
under $V_m$, charge conservation forbids a linear force on the neutral
background. Its quadratic energy is the relevant test. The
$7B_{\min}$ orbital cost discussed above keeps the potentially
dangerous wall polarization stable even with its negative spin
coupling and the estimated corrections. The $1.50$ ppm covers the
additional change in the stationary energy on including these sectors.
This establishes the transverse minimum in Fig.~\ref{fig:relaxationvalley}(b)
at the stated EFT accuracy.

\paragraph{How much does the energy change on reaching the floor?}
At the matched starting configuration we used the external warp of
Sec.~\ref{sec:sourced-fields} ($p=0$). Imposing the constraint at
$\chi=0$ can raise the energy, since the energy is locally concave
in $p$.   From there, moving from $\chi=0$ to $\chi_*(\phi)$ can only
lower $V_{\rm eff}$, with the constraint imposed throughout. In the
second group of rows we bound the net energy change from these two
adjustments together.
For the shorter internal waves the force and their estimated response give
$19.76$ ppm. For the longer waves we use the $J^2/(4Q)$ estimate
derived above. To bound a possible decrease, first displace the
physical fields with the external warp held fixed. Imposing warp
stationarity can only raise the energy from there. To bound a possible
increase, let the warp adjust with the physical fields held at their
starting values. Relaxing the physical fields can only lower this
value. These two comparisons give an estimated decrease of at most
$26.46$ ppm and an increase of at most $15.20$ ppm. They bound the
two ends of a single interval, so $27$ ppm covers the absolute change.
Appendix~\ref{app:eftnumbers} gives the calculation for both groups of waves.
The $7$ ppm entry covers the part of the bulk and wall loops with
very low \emph{four-dimensional} momentum. We keep these light
fields in the EFT and estimate their loop energy as the profiles
relax, counting it separately from the $90$ and $23$ ppm.

Adding the entries in Table~\ref{tab:eftwellchanges} and rounding up
gives, at every $\phi$ in the neighborhood,
\begin{equation}\label{eq-satisfies-bound}
 \bigl|\mathcal V_{\rm rel}(\phi)-\mathcal V_0(\phi)\bigr|
 \ \lesssim\ 279\times10^{-6}\mathcal D(\phi)
 \ <\ \epsilon(\phi)=405\times10^{-6}\mathcal D(\phi).
\end{equation}
The energy along the valley floor therefore stays inside the band
illustrated in Fig.~\ref{fig:om5well}. The $126$ ppm of unused
tolerance measures the room left in this sufficient test. The relaxed
energy is continuous on the closed neighborhood times the compact
angle space, so it attains a minimum. By \eqref{eq:eftwelltest} that
minimum is positive and lies in the interior. At every nearby $\phi$
the profiles already minimize the energy locally, so a simultaneous
change of the mean fields and profiles cannot lower it. Periodic
directions protected by a shift symmetry can remain flat.
{With the kinetic estimates of Appendix~\ref{app:eftnumbers}, the physical fluctuations have
positive kinetic energy. The lightest massive spin-two mode in
the mean geometry has mass $4\pi/X$ (\S\ref{subsec:weakfields}).
We assume that after relaxation the tower
retains its large gap above the de Sitter bound}
$m^2=2H_4^2$ \cite{Higuchi}, with $3H_4^2=V_{\rm eff}/M_4^2$ at the minimum
(Appendix~\ref{app:eftnumbers}). This gives a metastable de Sitter
minimum at the stated EFT accuracy.

\paragraph{Vacuum energy and Hubble scale.}
At the minimum of $V_{\rm ref}$, our allowance of $279$ ppm of the
magnitude of the Casimir energy amounts to about $28\%$ of the net
vacuum energy. How far can the vacuum energy change when we also allow
the minimum to move?

By \eqref{eq-satisfies-bound}, the energy $V_{\min}/M_4^2$ at the corrected
minimum is at least the smallest value of
$\mathcal V_0(\phi)-279\times10^{-6}\mathcal D(\phi)$ in the neighborhood
of Sec.~\ref{sec:well}. We bound this expression throughout that region
by the same method used there. For an upper bound it suffices to evaluate
$\mathcal V_0(\phi)+279\times10^{-6}\mathcal D(\phi)$ at the central
trial point, since minimizing over $\phi$ can only lower the energy.
Using $3M_4^2H_4^2=V_{\min}$, we find
\begin{equation}\label{eq:corrected-vacuum-ranges}
 4.2\times10^{-35}\ \lesssim\ \frac{V_{\min}}{M_4^4}\ \lesssim\ 9\times10^{-35},
 \qquad
 3.7\times10^{-18}\ \lesssim\ \frac{H_4}{M_4}\ \lesssim\ 5.5\times10^{-18}.
\end{equation}
These conservative ranges allow for either sign of the corrections under
the EFT assumptions above. See \texttt{Methods.md} and
\texttt{check\_finite\_well.py} in the \texttt{section5} supplement for the
derivation and numerical check.

{
The quantized bulk fluxes provide several ways to vary the vacuum energy at
fixed twist $N=4$, HW wall bundle, and OM5 charges. Appendix~\ref{app:HWglobal}
constructs independent shifts by eight in each of the six bulk flux
coefficients. As a simple example, we vary $g$ while holding the other five
coefficients fixed and minimize the reference potential over the eleven
stabilized mean fields at each step. Starting from the displayed minimum at
$g=79968$, one step to $g=79976$ raises $V_{\mathrm{ref,min}}/M_4^4$ by $4.55
\times 10^{-36}$. Following the same sequence toward smaller $g$, the
consecutive values $g=79856$ and $g=79864$ give $V_{\mathrm{ref,min}}/M_4^4 =
-1.15 \times 10^{-36}$ and $+4.42 \times 10^{-36}$, respectively. The local
spacing at this crossing is therefore $5.57 \times 10^{-36}$ in Planck units.
The homogeneous Hessian remains positive in all eleven stabilized directions on
both sides. These examples illustrate how a change of flux could compensate a
small downward shift of the vacuum energy if the corrected well persists in a
neighboring sector. For the displayed sector at $g=79968$, the analysis above
already establishes a positive minimum at fixed flux under the stated EFT
assumptions.
\par}

\subsection{Insensitivity of the volume barrier to higher dimension operators}
\label{sec:WilsonBarrier}

In Sec.~\ref{sec:eftchange} we used the known low energy couplings,
the stated matching conditions at the sources, and coefficients of order
one for the remaining higher dimension operators. How much latitude do
we have in the latter assumption? We first find the lowest barrier in
the reference potential at fixed flux. We then calculate how much
individual interactions change its height, keeping track of which
coefficients are already fixed. For two examples we follow the minimum
until it disappears. In both cases this takes a coefficient many orders
of magnitude larger than one. The supplementary package
\texttt{VolumeBarrier} gives the derivations and Python checks for the numbers
in this subsection.

\paragraph{The lowest barrier at fixed flux.}
Consider any continuous path in the mean fields $\phi$ from the
minimum $m$ of $V_{\rm ref}$ in \eqref{eq:minimum-numericalpoint}
to a point of lower energy. The barrier height along the path is the
largest rise above $V_{\rm ref}(m)$, in the same four-dimensional
Einstein frame throughout. We hold the flux integers fixed and
minimize over the exact part of the flux as in
Sec.~\ref{subsec:reference-potential}.

To locate the saddle, we first set $b=0$ and increase the volume,
following the local minimum in the six independent length ratios
and the three shears at each volume. At the nearby maximum along
this path we find a saddle $s$ with one unstable direction and
\begin{equation}\label{eq:volume-barrier-ratios}
 \frac{\vol_7(s)}{\vol_7(m)}\simeq 2.19,\qquad
 B_0\equiv V_{\rm ref}(s)-V_{\rm ref}(m)\simeq 1.02\,V_{\rm ref}(m).
\end{equation}
Holding the barred lengths and shears fixed in \eqref{eq:minimum-rhoscaling} would
give a barrier about three times as high.

Could some other path give a lower barrier? We enclose $m$ in a
cylinder in the seven log lengths and three shears, with $s$ on
one end face. Its axis joins the numerical estimates of $m$ and $s$.
We allow arbitrary $b$. Throughout the cylinder
$\geff UV/(8XY)>d_xd_y$, so increasing $b^2$ raises both
the last flux square in \eqref{eq:meanfluxsquares} and the wall
magnetic energy. The periodic angles are flat in $V_{\rm ref}$.
It therefore suffices to check the lower bounds at $b=0$.

We find $V_{\rm ref}\ge V_{\rm ref}(m)$ throughout the cylinder
and $V_{\rm ref}\ge V_{\rm ref}(s)$ everywhere on its boundary.
On the face through $s$ we obtain a positive definite quadratic
lower bound on $V_{\rm ref}-V_{\rm ref}(s)$ in the nine transverse
displacements from $s$. Thus every path to lower energy must leave
the cylinder and reach at least $V_{\rm ref}(s)$ as it crosses the boundary.

We attain this bound at $b=0$. Along a short line segment through
$s$ parallel to the cylinder axis, the energy falls on both sides
of $s$. We can join one end to $m$ and continue from the other to
energies below $V_{\rm ref}(m)$ and on to arbitrarily large volume
without exceeding $V_{\rm ref}(s)$.
Hence $B_0$ is the lowest barrier in $V_{\rm ref}$ at fixed flux.

For these comparisons we use fourth-order Taylor expansions over
successive slices of the cylinder and along the path, bounding both the Taylor
remainders and the contribution from the tail of the Casimir winding sum. The derivation and numerical
check (\texttt{check\_escape.py}) are in the \texttt{LowestBarrier}
folder of the \texttt{VolumeBarrier} supplement.

\paragraph{Change in the barrier.}
We now add a term $c_i U_i$ to the potential, follow the same minimum
and saddle as they move, and denote their energy difference by $B$.
To first order we only need the values of $U_i$ at the original
points. Their displacements multiply derivatives of $V_{\rm ref}$
which vanish there. Thus the fractional change per unit Wilson
coefficient is
\begin{equation}
 S_i\equiv\left.\frac{1}{B_0}\frac{\partial B}{\partial c_i}\right|_{c=0}
 =\frac{U_i(s)-U_i(m)}{B_0},\qquad
 \frac{B-B_0}{B_0}=\sum_i c_i S_i+O(c^2).
 \label{eq:WilsonSlope}
\end{equation}
For positive $c_i$, a negative $S_i$ means that the barrier falls.

\begingroup
\paragraph{Further relaxation near the localized sources.}
We expect little additional lowering of the energy from short
wavelength modes near the OM5 planes and HW wall. The starting
configuration already incorporates the fields sourced by these
objects, short wavelength modes have large gradient energies,
and we assume no additional light degrees of freedom localized
at the sources.

It is interesting, however, that even if further local readjustments
lowered the energy appreciably, they could actually \emph{deepen
the well}. To see this, consider the volume dependence of such a
localized contribution. In the four-dimensional Einstein frame,
the energy released per unit proper volume along a source enters
the potential multiplied by its wrapped volume divided by
$\vol_7^2$. For the codimension-five OM5 planes and the
codimension-one HW wall these geometric factors are respectively
proportional to
\begin{equation*}
  \frac{FW}{\vol_7^2},
  \qquad
  \frac{1}{Z\,\vol_7}.
\end{equation*}
Both decrease substantially as we move from the minimum toward
the saddle at larger volume.

For illustration, consider an energy reduction per unit proper
volume approximately constant over this range of moduli for the
OM5 planes, or proportional to the magnetic energy density on
the HW wall. Denoting by $E_{\mathrm{saved}}$ the net energy saved, including the
cost of readjusting the surrounding fields, we then have
respectively
\begin{equation*}
  E_{\mathrm{saved}}^{\mathrm{OM5}}\propto\frac{FW}{\vol_7^2},
  \qquad
  E_{\mathrm{saved}}^{\mathrm{HW}}\propto\frac{1}{\vol_7 Z(XU)^2}.
\end{equation*}
We are considering here the response to the ambient fields in
the compactification, keeping the tension of the isolated
supersymmetric OM5 fixed.

Recall the two balances of Sec.~\ref{subsec:intro-mechanism}.
At fixed shape, both corrections contribute negatively at the
middle power $L^{-12}$ in \eqref{eq:intro-om5-square}.
When we vary the shape along with the volume as in
\eqref{eq:intro-casimir-balance}, both instead reduce the
first positive term in \eqref{eq:minimum-abc},
\begin{equation*}
  \frac{V_{\rm ref}}{M_4^2}
  =\frac{\mathcal A}{\rho^{18}}
  -\frac{\mathcal B}{\rho^{21}}
  +\frac{\mathcal C}{\rho^{24}}.
\end{equation*}
The negative middle term thereby gains in relative importance.
Indeed, reducing $\mathcal A$ moves us toward the lower end of
the window \eqref{eq:minimum-abcwindow},
\begin{equation*}
  \frac14<
  \frac{\mathcal A\mathcal C}{\mathcal B^2}
  <\frac{49}{192},
\end{equation*}
where the vacuum energy vanishes, and away from the upper end,
where the minimum and maximum merge.

We can check this directly allowing the shape to relax.
By \eqref{eq:WilsonSlope}, at fixed flux and to first order
in the correction,
\begin{equation*}
  \delta V_{\min}=-E_{\mathrm{saved}}(m),
  \qquad
  \delta B=E_{\mathrm{saved}}(m)-E_{\mathrm{saved}}(s).
\end{equation*}
Evaluating the two examples at our minimum and saddle gives
$E_{\mathrm{saved}}(s)/E_{\mathrm{saved}}(m)\simeq 0.25$ and $0.21$, respectively. Thus in both
examples the barrier rises by roughly three quarters of the
amount by which the vacuum energy falls.

More generally, the energy released per unit proper volume
along the source can itself depend on the ambient fields.
The geometric dilution of a localized contribution favors a
deepening of the well, an effect which can be further enhanced
as the ambient fields weaken at larger volume. In
Sec.~\ref{sec:eftchange} we allow for the full estimated lowering
of the vacuum energy without relying on any accompanying increase
in the barrier.
\par\endgroup

\paragraph{Simple estimates.}
Why start with four powers of curvature in the bulk? Although the
compactification breaks supersymmetry, a local interaction in the
smooth eleven-dimensional bulk must respect the 32 supercharges of
the underlying theory. In particular, a short distance process confined
to a bulk patch cannot detect the change in fermion boundary conditions
around a cycle. Up to field redefinitions there is no independent bulk
$R^2$ or $R^3$ correction. The leading local correction has eight derivatives
and includes $R^4$ and related flux terms
\cite{Metsaev11D,WangYinSupervertices,GreenOneLoop}. Here $R^4$ stands
for contractions of four Riemann tensors.

Let us estimate the change in the barrier for unit coefficients. In
units with $\lp=1$, $B_0/M_4^2\simeq2.64\times10^{-20}$. At the minimum
the inverse curvature radius $a=4F/(XY)$ and the smooth flux $|G_4|$
are both about $3.6\times10^{-7}$ (Sec.~\ref{subsec:weakfields}).
A typical curvature component is of order $a^2$. Thus four powers of
curvature or eight powers of flux give the same suppression, $a^8$.
With $M_{\rm UV}=0.75$ in the bulk and the normalization
\eqref{eq:WilsonNormalization} below, we get, up to factors from
contracting indices,
\begin{equation}\label{eq:bulk-operator-scaling}
 \frac{|U_i(m)|}{B_0}\sim
 \frac{a^8}{4M_{\rm UV}^6(B_0/M_4^2)}\sim10^{-32}.
\end{equation}

On the HW wall the local theory has only 16 supercharges. Here
curvature squared \emph{does} occur, with a coefficient fixed by
anomaly cancellation and supersymmetry
\cite{HWBoundary1996,MossCurvature,GreenRudra}. We include its effects
in Sec.~\ref{sec:eftchange} and examine them separately below.
At the same derivative order consider four powers of the normal flux
$\mathcal H=\iota_n G_4$, again of order $a$ in the mean geometry.
The wall area per unit internal volume is $4/Z$, with $Z\simeq196$.
Thus for $|\mathcal H|^4$, taking $M_{\rm UV}=0.50$ on the wall, we get
\begin{equation}\label{eq:wall-operator-scaling}
 \frac{|U_i(m)|}{B_0}\sim
 \frac{a^4}{Z M_{\rm UV}^3(B_0/M_4^2)}\sim 2.5\times10^{-8}.
\end{equation}
These corrections are several times smaller at the saddle, so by
\eqref{eq:WilsonSlope} the estimates also give the order of magnitude
of the fractional change in the barrier.

The Casimir energy depends on the amplitude for a bulk wave to travel
around a cycle. When the wave reflects along the way, this amplitude
includes a factor for the reflection. In Sec.~\ref{sec:eftchange}
we absorbed the part of the reflection phase linear in normal momentum
into the interval length. We fixed the cubic term by matching and took
the fifth-order term to vanish.
To estimate the first unknown term, consider the eight-derivative
wall interaction $Q$ in \eqref{eq:WilsonWall} below.

Send a graviton of unit amplitude normally towards a flat wall at $z=0$.
For a polarization even under reflection write the incident and reflected waves,
suppressing their common time dependence, as
\begin{equation}\label{eq:reflected-wave}
 y(z)=e^{-ikz}+A e^{ikz},\qquad y(0)=1+A,\qquad y'(0)=ik(A-1).
\end{equation}
Here $z$ measures proper distance into the bulk and $k$ is the normal
momentum. The boundary condition follows by varying the action with
respect to the value of $y$ at the wall. Integrating the bulk gradient
term by parts gives a surface term proportional to $y'(0)$. For free
reflection this must vanish. The reflected amplitude is then $A=1$,
so the normal derivatives of the incident and reflected waves cancel.

To isolate the effect of $Q$, turn on just this interaction with unit coefficient. It contains two curvatures
and four more derivatives. Each curvature can supply two derivatives
of $y$, even when the background is flat. These derivatives run
along the wall, including time. At normal incidence the wave oscillates
with frequency $k$, so each time derivative gives a factor of $k$.
Varying this part of the wall action thus gives a term of order $k^8 y(0)/M_{\rm UV}^7$ in
the boundary condition. The two contributions must balance, so
\begin{equation}\label{eq:reflection-scaling}
 k|A-1|\sim \frac{k^8}{M_{\rm UV}^7}|1+A|,
 \qquad |A-1|\sim (k/M_{\rm UV})^7 .
\end{equation}
The last step uses $|1+A|\simeq2$ and drops numerical factors.

For an order of magnitude, take the wavelength to be the length of a
short winding, $L\simeq187$. Then $k\sim2\pi/L\simeq0.034$.
With one reflection we therefore expect a fractional change in the
Casimir energy of order $(0.034/0.50)^7\sim10^{-8}$. At the minimum
the Casimir energy is about $10^3$ times the barrier height in magnitude,
so the corresponding fraction of the barrier is of order $10^{-5}$.
We recover these estimates more systematically in the remainder of this section.

\paragraph{Normalization.}
As in Sec.~\ref{sec:eftchange}, $M_{\rm UV}$ denotes the mass scale
suppressing higher dimension operators. For our numerical estimates we use
$M_{\rm UV}=0.75/\lp$ in the bulk and $0.50/\lp$ on the HW wall.
For comparison we give results at $M_{\rm UV}=1/\lp$, the scale we also
use for the OM5 estimate.
We factor out $M_{\rm UV}^{-p}$ so that the Wilson coefficient $c_i$ is dimensionless.
For a local scalar $\mathcal O_i$ of dimension $d$ in inverse lengths
we add to the Lorentzian action
\begin{equation}
 -\frac{c_i}{4\kappa_{11}^2 M_{\rm UV}^{p}}\int
 \dd^{D}x\,\sqrt{-g_D}\,\mathcal O_i,\qquad
 p=d+9-D=
 \begin{cases}
 d-2 &\text{in the bulk},\\
 d-1 &\text{on the HW wall},\\
 d+3 &\text{on an OM5}.
 \end{cases}
 \label{eq:WilsonNormalization}
\end{equation}
Here $g_D$ is the metric on the bulk, wall or plane of spacetime dimension $D$.
A derivative or $G_4$ counts one, a curvature or gauge field strength
counts two, and a squared form norm includes the inverse factorial.
A unit coefficient here multiplies the particular contraction shown.
Symmetry and matching can relate several such coefficients, in which
case we must use the corresponding sum in \eqref{eq:WilsonSlope}.

The table gives examples. We evaluate each interaction on the background
except in the last row, where we compute its effect on the Casimir
energy. On the wall $\mathcal R$ denotes intrinsic curvature,
$\mathcal H=\iota_n G_4$ with unit normal $n$, and
$I=\tr(F_{ab}F^{ab})/4$. We define $Q$ in \eqref{eq:WilsonWall} below.
The last column uses $M_{\rm UV}=0.75/\lp$ in the bulk and $0.50/\lp$
on the wall. It follows from the preceding column by multiplying by
$(M_{\rm UV}\lp)^{-p}$.

\begin{center}
\begin{tabular}{@{}llcrr@{}}
\toprule
 & Interaction & $p$ & $S_i$ at $1/\lp$ & $S_i$ at the scales above\\
\midrule
Smooth bulk & $(R_{ABCD}R^{ABCD})^2$ & 6 & $-1.82\times10^{-32}$ & $-1.02\times10^{-31}$\\
 & $|G_4|^8$ & 6 & $-2.42\times10^{-33}$ & $-1.36\times10^{-32}$\\
 & $(|\nabla G_4|^2)^2$ & 6 & $-6.03\times10^{-34}$ & $-3.39\times10^{-33}$\\
\midrule
HW wall & $\mathcal R_{abcd}\mathcal H^{ab}{}_{e}\mathcal H^{cde}$ & 3 & $+1.10\times10^{-7}$ & $+8.80\times10^{-7}$\\
 & $|\mathcal H|^4$ & 3 & $-2.79\times10^{-9}$ & $-2.24\times10^{-8}$\\
 & $\mathcal R I$ & 5 & $+2.97\times10^{-12}$ & $+9.51\times10^{-11}$\\
 & $I^2$ & 7 & $-1.27\times10^{-14}$ & $-1.62\times10^{-12}$\\
 & $Q$ on the background & 7 & $+4.58\times10^{-13}$ & $+5.87\times10^{-11}$\\
 & $Q$ in the winding sum & 7 & $-3.66\times10^{-7}$ & $-4.69\times10^{-5}$\\
\bottomrule
\end{tabular}
\end{center}

\paragraph{Weak bulk fields.}
Consider the curvature term in the first row, at the leading higher
derivative order in the bulk, $d=8$.
With $a=4F/(XY)$ as in \eqref{eq:twist-and-flux}, the sectional
curvatures of the mean geometry in Sec.~\ref{subsec:weakfields} give
$R_{ABCD}R^{ABCD}=11a^4/4$, neglecting the much smaller external curvature. The Einstein frame factor in
\eqref{eq:reference-Einstein} then gives
\begin{equation}\label{eq:bulk-wilson-energy}
 \frac{U_i}{M_4^2}=\frac{e^{-\sigma}}{4M_{\rm UV}^6}
       \left(\frac{11}{4}a^4\right)^2.
\end{equation}
At $M_{\rm UV}=0.75/\lp$, $a/M_{\rm UV}$ is about $4.8\times10^{-7}$
at the minimum and decreases toward the saddle. Substitution at the
two endpoints gives $U_i(m)/B_0\simeq1.07\times10^{-31}$ and
$U_i(s)/B_0\simeq4.34\times10^{-33}$, whose difference gives the tabulated result.
The other smooth bulk examples illustrate the corresponding suppression
by the weak flux and its gradient. Near a localized source we must
estimate the fields separately.

\paragraph{Local interactions on the HW wall.}
On the wall we include the periodic OM5-sourced profile $K$, the nil twist,
the mean applied fluxes and the wall magnetic field. We approximate
the transverse lattice as rectangular and the external space as flat.

To obtain the contribution $c_i U_i$ to the four-dimensional potential,
first impose the Einstein frame normalization \eqref{eq:strategy-Newton}
of Sec.~\ref{subsec:stabilization-strategy}. In the metric
\eqref{eq:trial-exterior-metric} the internal volume element carries
$K^{4/3}$ and $K$ has unit mean in the unwarped metric. Hence the warp
factor is $u=e^{-\sigma}K^{-1/3}$, with
$e^\sigma=\vol_7/\vol_{7,\rm ref}$ and
$M_4^2=\vol_{7,\rm ref}/\kappa_{11}^2$.

The constant rescaling of the four-dimensional metric contributes
$e^{-2\sigma}$ to the wall volume element. The six wall directions
parallel to the OM5 and the four transverse to it contribute
$(K^{-1/3})^{6/2}(K^{2/3})^{4/2}=K^{1/3}$.
In the mean metric the single physical wall has internal area
$A_6=XYUVFW/4$. Dividing by $\vol_7$ in \eqref{eq:generalvolumeR} gives
$A_6/\vol_7=4/Z$, where $Z$ is the circumference of the covering $z$ circle.
Thus for a wall operator of dimension $d$, \eqref{eq:WilsonNormalization}
gives $p=d-1$ and
\begin{equation}\label{eq:wall-wilson-energy}
 \frac{U_i}{M_4^2}
 =\frac{e^{-2\sigma}A_6}{4\vol_{7,\rm ref}M_{\rm UV}^p}
       \left\langle K^{1/3}\mathcal O_i\right\rangle_{\rm wall}
 =\frac{e^{-\sigma}}{Z M_{\rm UV}^p}
       \left\langle K^{1/3}\mathcal O_i\right\rangle_{\rm wall}.
\end{equation}
The four in $A_6/\vol_7$ cancels the $1/4$ in the action, leaving the
same Einstein frame factor $e^{-\sigma}$ as in \eqref{eq:reference-Einstein}
of Sec.~\ref{subsec:reference-potential}. We evaluate $\mathcal O_i$ on
the spatially varying fields and average with the mean wall measure.

Let us go through the lowest orders. On a curved wall the leading
normal Einstein equation relates the two-derivative
combination $\mathcal R+|\mathcal H|^2/2$ to extrinsic curvature and
tangential flux. We retain the induced boundary and contact terms when
using this relation, as explained in Appendix~\ref{app:eftnumbers}.

The coefficient of the gauge kinetic term is fixed. For the Cartan
field used here the cubic gauge invariant vanishes. The table above
includes examples with two and four gauge field strengths beyond the
kinetic term.

At four derivatives we must consider curvature squared together with
the flux terms. To compare four, six and eight derivatives in the same
notation, let $P=-D^aD_a$ act along the wall and take
\begin{equation}
 Q_j=\mathcal R_{abcd}P^j\mathcal R^{abcd}
 -\frac{2}{3!}(D_a\mathcal H_{bcd})P^j(D^a\mathcal H^{bcd}),
 \qquad j=0,1,2,\qquad Q=Q_2 .
 \label{eq:WilsonWall}
\end{equation}
We choose the relative coefficient to give the common change in reflection of the
metric and form polarizations required by the 16 supercharges at a flat
wall, after removing their geometric parities. We use these particular
contractions to evaluate the effect on the curved background. Matching
flat reflection fixes the quadratic coupling and leaves room for
additional terms with more fields.

The nearby planes dominate the separate curvature and flux terms.
For example, the contributions of an OM5 plane and its mirror to $K$
add at the wall. By \eqref{eq:fiducialmonopole} their sum is
$-2\pi\lp^3/(r^2+(Z/4)^2)^{3/2}$, where $r$ measures distance along
the wall from the projection of the plane.

Why do the curvature and flux contributions in \eqref{eq:WilsonWall}
nearly cancel on this background? The OM5 sources both fields, with
their relative strengths fixed by the solution in Sec.~\ref{sec:sourced-fields}.
Keep just the
linear field of the planes, $K=1+h$. For a Fourier mode $h_k$ on the
wall the metric strains transverse to $k$ are $2h_k/3$ in three
directions and $-h_k/3$ in six. The curvature square thus contributes
$[3(2/3)^2+6(1/3)^2]|k|^4|h_k|^2=2|k|^4|h_k|^2$.
In the four wall directions transverse to the planes, $\mathcal H$
is the Hodge dual of $\dd h$ up to sign. Thus $|D\mathcal H|^2$
contributes $|k|^4|h_k|^2$. The two terms in $Q_j$ cancel mode by
mode, since $P^j$ multiplies both by $|k|^{2j}$.

The table gives $S_i$ per unit coefficient at $M_{\rm UV}=1/\lp$.
For the direct effect on the background we restore the nonlinear
profile, twist and applied fluxes. We give the result for the curvature
term alone and then for the sum with its flux partner. The last column
gives the separate effect of reflection on the Casimir energy, derived
below.
\begin{center}
\begin{tabular}{@{}ccrrr@{}}
\toprule
 & $d$ & Curvature alone & Curvature plus flux & Winding \\
\midrule
$Q_0$ & 4 & $-2.67\times10^{-3}$ & $-1.73\times10^{-9}$ & $+3.77\times10^{-2}$\\
$Q_1$ & 6 & $-7.79\times10^{-6}$ & $+4.67\times10^{-11}$ & $+7.11\times10^{-5}$\\
$Q_2$ & 8 & $-5.70\times10^{-8}$ & $+4.58\times10^{-13}$ & $-3.66\times10^{-7}$\\
\bottomrule
\end{tabular}
\end{center}
For example, in the first row the curvature term contributes about
$-2.67\times10^{-3}$ and the flux term about $+2.67\times10^{-3}$.
Their sum, calculated before rounding, is only $-1.73\times10^{-9}$. The cancellation concerns the background. A
graviton incident on the wall can probe the curvature term even
when the background fields vanish. The first two winding entries tell
us what would change if we varied the matching inputs. Of the three,
only the seventh-order phase remains undetermined.

We can also estimate many contractions at once. Replace each tensor
by its norm, integrate the product, and add the positive results
at $m$ and $s$ in units of $B_0$. This bounds $|S_i|$ for any
contraction bounded pointwise by that product of norms. For example,
take intrinsic wall
terms with at least three factors of curvature, $\mathcal H$, or
their covariant derivatives. After integrating by parts as detailed
in the supplement, the largest such direct estimates per term at
$M_{\rm UV}=0.50/\lp$ are $2.4\times10^{-6}$, $2.4\times10^{-8}$
and $4.4\times10^{-10}$ at $d=4,6,8$, respectively.

\paragraph{Frozen OM5 planes.}
We keep the charge and tension fixed and subtract the plane's own pole
before evaluating the incident field. For an isolated flat plane with
16 supercharges and no localized massless multiplet, there is no
independent two-derivative elastic response once the exchanges fixed
by these data are removed. In brief, supersymmetry relates scattering
of tangent and normal graviton polarizations. An intrinsic Einstein
term would affect only the former in forward scattering. The argument,
including the form polarizations, is given in the supplement. For
related orientifold couplings see \cite{OPlaneScattering,OPlaneNSNS}.

We therefore test four-derivative tidal interactions, as in
\eqref{eq:omtidalresponse}. For a contraction bounded by the squared
norm of the regular Riemann tensor, adding the estimates at the minimum
and saddle gives $|S_i|\lesssim 5.44\times10^{-10}+6.61\times10^{-11}$
at $M_{\rm UV}=1/\lp$. The microscopic tidal coefficient is unknown.

\paragraph{Reflection and the Casimir energy.}
We now derive the winding column of the preceding table. Write ${c_j^{\rm wall}}$ for the coefficient of
$Q_j$ in \eqref{eq:WilsonNormalization} and $c_w={c_2^{\rm wall}}$. For a transverse
traceless graviton at a flat wall the two linearized curvatures supply
four tangent derivatives. Each $P$ supplies two more. Dividing the
quadratic wall term by the bulk kinetic coefficient
$1/(8\kappa_{11}^2)$ gives the Euclidean boundary insertion
$2{c_j^{\rm wall}}(-\Delta_\parallel)^{2+j}/M_{\rm UV}^{3+2j}$.

For a Lorentzian wave of proper normal momentum $p_n$ (called $k$ above),
$D^aD_a y=p_n^2 y$ by the bulk wave equation. With $z$ increasing
into the bulk, the boundary condition for this insertion alone is
\begin{equation}\label{eq:reflection-boundary-condition}
 y'(0)=\frac{2(-1)^j {c_j^{\rm wall}} p_n^{4+2j}}{M_{\rm UV}^{3+2j}}y(0).
\end{equation}
Putting $A=e^{2i\delta}$ in the expression for $y$ above
gives $y'(0)/y(0)=-p_n\tan\delta$. Thus to first order
\begin{equation}\label{eq:wall-phase-shift}
 \Delta\delta=-2(-1)^j {c_j^{\rm wall}}(p_n/M_{\rm UV})^{3+2j}.
\end{equation}
In the convention $M_{\rm UV}=1/\lp$ the matched cubic phase
$(\pi/4)(p_n\lp)^3$ corresponds to ${c_0^{\rm wall}}=-\pi/8$ in this amplitude.
We set the fifth-order coefficient to zero by matching. This still
allows six-derivative interactions that start at cubic order in the
fields and hence do not change the linear reflection at a flat wall.
The first free analytic coefficient in the phase is then at seventh
order. A unit coefficient of $(p_n/M_{\rm UV})^7$ corresponds to
$c_w=-1/2$ in the action.

We use the common change in reflection for the bulk supermultiplet.
For $Q=Q_2$, insert its quadratic interaction once in the winding sum
\eqref{eq:CasDensityDerivation}. Differentiating the heat kernel
brings down a factor of proper time $\tau$, canceling the $1/\tau$
in the log determinant. For the translations indexed by $\nu$ in
\eqref{eq:images} we get
\begin{equation}
 \left.\frac{\partial\rho_{\rm Cas}}{\partial c_w}\right|_0
 =\frac{256\cdot8}{Z M_{\rm UV}^7}
   \sum_\nu\int_0^\infty\dd\tau\,
   (-\Delta_{b_\parallel})^4
   \frac{\exp[-(|b_\parallel|^2+Z^2\nu_z^2)/(4\tau)]}{(4\pi\tau)^{11/2}}
   \bigg|_{b_\parallel=b_{\nu,\parallel}} .
 \label{eq:WilsonWinding}
\end{equation}
The Laplacian acts in all ten Euclidean tangent directions before
we substitute the displacement. The factor $256$ is the same spin
sum as before. The $1/2$ in the determinant cancels the $2$ in the
insertion, leaving the wall area per volume $4/Z$ times two equal
images at the wall. Crucially, the derivatives leave the exponential
suppression at short proper time intact. The wave still has to
traverse the winding length.

For $Q_j$ the insertion is proportional to
$(-\Delta_\parallel)^{2+j}/M_{\rm UV}^{3+2j}$.
We convert each
density to $U_j/M_4^2$ by multiplying by $e^{-\sigma}\kappa_{11}^2$.
Taking the difference as in \eqref{eq:WilsonSlope} gives the winding
column above.

Consider first the \emph{already matched} curvature-squared interaction.
Multiplying its winding entry by $-\pi/8$ gives
$\Delta B/B_0\simeq-0.0148$. Keeping up to three insertions of the
cubic phase in the translation sum and solving again for the minimum
and saddle gives a $1.48\%$ reduction in the barrier. This quantifies
one of the reflection effects included in the loop estimate of
Sec.~\ref{sec:eftchange}. The percentages here refer to $B_0$, whereas
the ppm in Table~\ref{tab:eftwellchanges} refer to $\mathcal D(\phi)$.

Now consider the \emph{unknown} seventh-order coefficient. Denote the
winding contribution per unit $c_w$ by $U_w$. At
$M_{\rm UV}=0.50/\lp$, the single insertion in \eqref{eq:WilsonWinding}
gives
\begin{equation}\label{eq:wall-winding-endpoints}
 \frac{U_w(m)}{B_0}\simeq5.27\times10^{-5},\qquad
 \frac{U_w(s)}{B_0}\simeq5.88\times10^{-6}.
\end{equation}
Thus for $c_w=1$ both energies rise. The minimum rises more, lowering
the barrier by about $0.0047\%$. Including the cubic phase shifts this
slope only slightly, from $-4.69\times10^{-5}$ to $-4.65\times10^{-5}$
in units of the original barrier. In this last comparison we also
include the term with one insertion of each phase.

\begingroup
\paragraph{Higher derivatives acting on the fluctuations.}
The weak curvatures and field strengths found in
Secs.~\ref{sec:setup}--\ref{sec:homogeneous} give us a wide margin
against higher-derivative corrections evaluated on the background.
For stability there is a further question. The second variation of
a curvature-squared interaction contains $(\delta\mathcal R)^2$
even at zero background curvature. Could the derivatives acting on
a short wave make this term large?

For the intrinsic curvature of the Ho\v{r}ava--Witten wall, the
derivatives act \emph{along the wall}. The localized wall stress
produces a jump in the \emph{normal} slope of the bulk metric,
as in \eqref{eq:HW-normal-slope}. Resolving that jump with ever
shorter normal harmonics does nothing to increase the tangential
derivatives. Moreover, a uniform wall conserves tangential
momentum. A short wave coupled to a long one therefore shares
its small tangential momentum, however large the normal momentum.

We can check the size of the effect without choosing a normal
wavelength. Consider a transverse traceless metric strain of
tangential momentum $p_\parallel$ and normal profile
$\epsilon(\zeta)$, where $\zeta=Zz$ and $0\leq\zeta\leq L_z=Z/2$.
For $Q_0$ in \eqref{eq:WilsonWall}, the matched reflection phase
fixes the magnitude of the four-derivative wall coefficient,
in units of the bulk gradient coefficient, to $\pi\lp^3/4$.
To leading order in the weak background fields, we therefore have
\begin{equation}
 \begin{aligned}
 \frac{|\delta\mathcal E_{\rm wall}^{(2)}|}
      {\mathcal E_{\rm grad}}
 &=\frac{\pi\lp^3}{4}\,
   \frac{p_\parallel^4
         \bigl(|\epsilon(0)|^2+|\epsilon(L_z)|^2\bigr)}
        {\displaystyle\int_0^{L_z}
         \bigl(|\partial_\zeta\epsilon|^2
               +p_\parallel^2|\epsilon|^2\bigr)\,\mathrm d\zeta}\\
 &\leq \frac{\pi\lp^3}{4}
       \left(p_\parallel^3+\frac{2p_\parallel^2}{L_z}\right).
 \end{aligned}
 \label{eq:HW-intrinsic-gradient-bound}
\end{equation}
To check the inequality, integrate the derivative of
$(2\zeta/L_z-1)|\epsilon|^2$ across the interval. This gives the
sum of the two endpoint values of $|\epsilon|^2$. In the integral
use $|2\zeta/L_z-1|\leq1$ and
\begin{equation}\label{eq:wall-normal-derivative-bound}
 2p_\parallel|\epsilon\,\partial_\zeta\epsilon|
 \leq |\partial_\zeta\epsilon|^2+p_\parallel^2|\epsilon|^2 .
\end{equation}

For $L_z\simeq98\lp$ and $p_\parallel\lp\leq0.12$, the right-hand
side of \eqref{eq:HW-intrinsic-gradient-bound} is at most
\begin{equation}\label{eq:cubic-reflection-estimate}
 \frac{\pi}{4}
 \left(0.12^3+\frac{2(0.12)^2}{98}\right)
 \simeq 0.0016 .
\end{equation}
Thus even with the adverse sign this interaction can remove at most
about $0.16\%$ of the gradient energy in this polarization.
As in \eqref{eq:HW-normal-strain-bound}, the estimate allows
coherent superpositions of arbitrarily short normal wavelengths
within the EFT.

How much does the actual wall depart from uniformity?
For strains varying along the four wall directions transverse to
the five-planes, the wall measure supplies $K_*^{1/3}$ and the
four derivatives on the strains supply $K_*^{-4/3}$. Their product
is $1/K_*$. By \eqref{eq:eftprofilebounds},
\begin{equation}\label{eq:inverse-trial-warp}
 \frac{1}{K_*}=1.0041+\delta w,\qquad |\delta w|<0.0091 .
\end{equation}
Only this small varying part of the weight can transfer tangential
momentum. Its maximum magnitude bounds its effect even on a
coherent wave packet.

Additional wall interactions must be consistent with local
supersymmetry and the matched reflection amplitude. In this
polarization the first unfixed quadratic term in the analytic
reflection expansion, represented by $Q_2$ in \eqref{eq:WilsonWall},
carries four more tangential derivatives than $Q_0$. For ordinary
EFT coefficients this gives further suppression at small
$p_\parallel$.

These estimates explain the wide margin for the intrinsic wall
interaction. Appendix~\ref{app:eftnumbers} treats the combined
response of the fields. The resulting energy shift is already
included in the comparison of Sec.~\ref{sec:eftchange}.
\par\endgroup

\paragraph{How large a coefficient would eliminate the minimum?}
We increase one coefficient at a time in $V_{\rm ref}+c_i U_i$ and
solve again for the minimum and the saddle. As they approach each
other the barrier decreases. At their merger the gradient vanishes
and the Hessian has one zero eigenvalue. Equivalently, after minimizing
over the length ratios and shears, both the first and second derivatives
with respect to log volume vanish. We check that the transverse Hessian
remains positive, including the $b$ direction.

Here are the results in the action convention
\eqref{eq:WilsonNormalization}. The third column gives the fractional
change at unit coefficient. The last column gives the coefficient at
which the minimum disappears in this approximation.
\begin{center}
\begin{tabular}{@{}lccc@{}}
\toprule
Contribution & $M_{\rm UV}\lp$ & $\Delta B/B_0$ at $c_i=1$ & $c_i$ at merger\\
\midrule
$(R_{ABCD}R^{ABCD})^2$ on the smooth bulk
 & $0.75$ & $-1.02\times10^{-31}$ & $2.36\times10^{31}$\\
$Q$ in the winding sum
 & $0.50$ & $-4.69\times10^{-5}$ & $3.69\times10^4$\\
\bottomrule
\end{tabular}
\end{center}
For example, at $c_w=1$ the volume at the minimum increases by a
fraction $7.1\times10^{-6}$. The second derivative with respect to
log volume, allowing the shape to adjust, decreases by a fraction
$2.8\times10^{-5}$ at the shifted minimum. A $1\%$ reduction in the
barrier takes $c_w\simeq214$, and a $10\%$ reduction takes
$c_w\simeq2190$.

We can equivalently set the coefficient to one and vary the suppression
scale of that operator alone. For the wall term the merger then occurs
at $M_{\rm UV}\lp\simeq0.50/(3.69\times10^4)^{1/7}\simeq0.11$.
In this comparison we keep the spectrum and all other couplings fixed.
The merger values illustrate how far one must extrapolate the individual
corrections to lose this minimum. For instance, at the wall merger the
seventh-order contribution to the reflection phase is already of order
one at $p_n\lp=0.10$. A physical prediction there would require the
momentum dependence of the reflection amplitude and repeated scattering
beyond the single insertion in \eqref{eq:WilsonWinding}.

In \texttt{VolumeBarrier}, \texttt{LowerOrders.md} explains which
couplings enter at each order and\linebreak \texttt{check\_lower\_orders.py}
reproduces the comparison above. The \texttt{survey} folder gives
the supersymmetry arguments and estimates for many more operators
through $d=8$.
For the stability of the minimum under simultaneous variations,
including localization and relaxation throughout the well, we use
Sec.~\ref{sec:eftchange} and Appendix~\ref{app:eftnumbers}.

\section{Future directions}\label{sec:future-directions}

Putting together ingredients from diverse parts of the literature on string/M theory compactification has given us a particularly explicit top down four-dimensional de Sitter model, with a robust weakly curved local minimum.  

The model includes an $E_8$ wall that could naturally host a particle physics sector.  There is a basic difficulty in 
combining straightforward de Sitter stabilization such as the present model with realistic particle phenomenology, since the Standard Model loop corrections to the cosmological constant would need to be explicitly tuned away.  (In a model like our present model, as analyzed in the bulk of this paper, curvature scales, field strengths, and interactions are weak enough to avoid having destabilizing quantum corrections.)  Nonetheless, with powerful enough methods it might be possible to prove tunability of the cosmological constant via a sector that one can dial independently of the Standard Model (as argued in~\cite{BoussoPolchinski}). 

Still, it is interesting to explore features of particle physics in concert with explicit de Sitter moduli stabilization.  In early attempts to realize the Standard Model in M theory compactifications related to the present model, we found de Sitter minima of the leading potential with unbroken $SU(3)_c\times SU(2)_L$, massless hypercharge and three net chiral families on the wall.  The example for which we have the most detailed stability estimates has extra charged matter.  For two other choices of wall bundle and quantized flux, we find three chiral families of quarks and leptons with no charged mirror zero modes, though extra abelian gauge fields remain.  The leading potential also stabilizes the position of a mobile M5-brane in both cases.  In one case the minimum survives our estimates of the corrections to the force on the brane, but we have yet to bound these corrections.  
The large internal volume of the wall makes the gauge couplings unrealistically weak, and electroweak symmetry remains unbroken.  

Incorporating inflation would also be interesting.  Two bulk axions and the wall Wilson line $\theta_s$ are flat directions of the leading potential.  Charged fields winding around the internal cycles can generate a periodic potential for $\theta_s$ at one loop~\cite{ExtranaturalInflation}, and it would be interesting to determine whether it is shallow enough for slow roll.

In the way described in section 1.2, AI played a key role in generating and rigorously analyzing this model (along with a family of similar models with varying twist and particle physics content).  A natural research target is to explicitly map out more of the landscape, something that will likely accelerate with modern AI's capability to reason, search, and compute rapidly.    It will be interesting to see if more generic topologies can be handled similarly explicitly, to help characterize typical phenomenology within the landscape as well as elucidating microphysical aspects of de Sitter quantum gravity.        

\smallskip
\noindent {\bf Acknowledgements}
We are grateful to the community of human researchers that has constructively developed de Sitter model building over many years.  We are grateful to the AI research community for its years of work developing AI models that can advance the subject, such as the frontier OpenAI model instrumental to the present work as described in Sec. \S1.2. (ES also thanks OpenAI for the opportunity to contribute to this effort).   We particularly thank Dan Roberts for useful discussions, insight and leadership on AI and physics.  We are grateful to Boris Alekseev, Seb Bubeck, Ven Chandrasekaran,  Nathaniel Craig, Alex Lupsasca, Henry Maxfield,  Geoff Penington, XiaoLiang Qi, Greg Valiant, Zak Weiler, and Sho Yaida for helpful discussions and facilitation of these results.  GBDL and GT thank OpenAI for academic subscriptions. ES and GBDL thank Surya Ganguli and the Simons Collaboration on the Physics of Learning and Neural Computation for stimulating interactions and meetings.  Part of this work was carried out while GT was a Hanna Visiting Professor at Stanford University which he thanks for the support. GT is supported by CONICET (PIP grant 11220200101008CO), CNEA, Instituto Balseiro, Universidad Nacional de Cuyo, and a Simons Foundation targeted grant to institutions. GBDL's work was partly funded by France 2030,
reference ANR-23-IACL-0006.

\appendix
\section{Checks on the wall Chern--Simons period}
\label{app:HWperiodchecks}

The direct calculation in Sec.~\ref{subsec:HW} uses the physical flat
connection. Sections~\ref{app:HWlocal} and~\ref{app:HWmatrix} give its
boundary and matrix details. Section~\ref{app:HWauxcheck} obtains the
same period with an auxiliary connection, and Sec.~\ref{app:HWsmall}
checks the remaining integer spacing of the flux.
{Section~\ref{app:HWlocal} also constructs the bundle on the full wall.
Section~\ref{app:HWglobal} matches it to one quantized $C$-field with all six fluxes.}

\subsection[The wall condition, the full gauge bundle and the generic torus]{The wall condition, the full gauge bundle and the generic torus}
\label{app:HWlocal}

\paragraph{The local condition and the covering-space description.}
The exterior derivative of \eqref{eq:HWwallperiod} constrains the
four-form evaluated on four vectors tangent to the wall,
\begin{equation}
 \left.G_4/q\right|_{\rm wall}
 =\frac{\tr(F\wedge F)}{16\pi^2}-\tfrac12\,\dd\omega_3^{\rm grav}.
 \label{eq:HWwallcurvature}
\end{equation}
Here $\omega_3^{\rm grav}$ is the gravitational Chern--Simons form.
The two terms measured by $B$ each contain $\dd z$ and have zero
pullback for every value of $p'_3$. On the internal wall the field
\eqref{eq:HWmagneticconnection} has just one area form, so
$\tr(F\wedge F)=0$. In local coordinates $u+3\alpha x$, $v-3\beta y$,
$t+\gamma s$, the homogeneous metric \eqref{eq:generalmetric} is a
product of the curved three-manifold and three flat directions. Its
curvature has legs only on the three-manifold, so $\tr(R\wedge R)=0$
as well.

On the covering space, a gauge instanton
on the wall carries magnetic five-brane charge, so the general HW
Bianchi identity has a wall source \cite[Sec.~2]{HWBoundary1996}.
To see its form, work in a patch near $z=0$ and write
$Q_3=\omega_3(A)-\tfrac12\omega_3^{\rm grav}$. By
\eqref{eq:HWwallcurvature}, the tangential $G_4/q$ approaches
$+\dd Q_3$ from the interval side. Reflection gives $-\dd Q_3$ on the
other side. The jump supplies the factor of two. With
$\delta_1=\delta(z)\,\dd z$, we have
$\dd(G_4/q)=2\delta_1\wedge\dd Q_3$.
\par A field of the form $\dd c$ alone could never give this source:
$\dd^2c=0$ even if $c$ jumps. What four-form does have the required
derivative? Since $\delta_1$ is a closed one-form,
$\dd(-2\delta_1\wedge Q_3)=2\delta_1\wedge\dd Q_3$.
Subtracting this particular solution leaves a closed four-form, which
we can write locally as $\dd c$. Thus
$G_4/q=\dd c-2\delta_1\wedge Q_3$ \cite[Eq.~(3.6)]{BilalOrbifold2000}.
In a gauge where the reflected potential $c=C_3/q$ jumps from
$-Q_3$ to $+Q_3$, its derivative contributes $+2\delta_1\wedge Q_3$.
The two delta functions cancel in the physical $G_4$. For our homogeneous
wall fields the internal part of $\dd Q_3$ vanishes. The wall
period in \eqref{eq:HWwallperiod} can still be nonzero.

The endpoint signs in \eqref{eq:HWwallperiod} can also be checked on the
covering cylinder. The endpoint exchange reverses the boundary
orientation and the sign of $C_3$, so the two contributions add.
Dividing by two gives the period on a single wall torus.
A strip $0\le z\le\epsilon$ contributes $-4\epsilon/3$ on the chosen
flux branch, tending to zero as the strip shrinks.

\paragraph{The Levi--Civita connection on $\Sigma$.}
First move along $u$. In \eqref{eq:generalmetric}, the only term containing
$\dd u$ is $U^2(\dd u+3\alpha\,\dd x)^2$. Thus the metric entries with
a $u$ index are constants ($g_{uu}=U^2$, $g_{ux}=3\alpha U^2$, and the
rest are zero). Also, no metric entry depends on $u$. For any coordinate
indices $I,J$, the Levi--Civita formula therefore gives
\begin{equation}\label{eq:transverse-connection}
 2g_{IK}\Gamma^K{}_{uJ}
 =\partial_u g_{IJ}+\partial_J g_{Iu}-\partial_I g_{uJ}=0 .
\end{equation}
The same argument works along $v$, whose only metric term is
$V^2(\dd v-3\beta\,\dd y)^2$. The orthonormal frame in
\eqref{eq:generalmetric} is also independent of $u,v$. Hence every
frame vector is parallel along these two circles, even with the shears.
Only motion along the third circle, $t=s=\sigma$, can rotate the frame.
Write that rotation per unit $\sigma$ as a matrix $M$. The connection
restricted to $\Sigma$ is therefore $\omega_\Sigma=M\,\dd\sigma$.
Substitution gives
\begin{equation}\label{eq:gravitational-CS-restriction}
 \left.\omega_3^{\rm grav}\right|_\Sigma \ \propto\
 \mathrm{Tr}\!\left(\omega_\Sigma\wedge\dd\omega_\Sigma
+\tfrac23\,\omega_\Sigma\wedge\omega_\Sigma\wedge\omega_\Sigma\right)=0 .
\end{equation}
Indeed, $\dd\omega_\Sigma=\dd M\wedge\dd\sigma$, so the first term
contains $\dd\sigma$ twice and the second contains it three times.
Both vanish for any $M$, including the value set by the shear $\gamma$.
The frame is single-valued around the three circles, which close by
translations. There is therefore no patch term, and the gravitational
period is zero.

\paragraph{Magnetic Wilson lines and the cut description.}
For a one-dimensional example, consider a $U(1)$ field on a circle of unit period, with
coordinate $\xi$ and $A=\theta\,\dd\xi$ for constant $\theta$. Here $A$
itself is the Chern--Simons one-form up to normalization. Its period is
$(2\pi)^{-1}\oint A=\theta/(2\pi)\bmod 1$, which we can measure by the
phase $W=\exp(i\oint A)=e^{i\theta}$ acquired by a unit charge going once
around the circle. If we cut the circle open, we can gauge $A$ to zero
on the interval. The same phase is then recovered by identifying the gauge
fibers at the two ends.

On our three-torus a flat connection is likewise determined, up to gauge,
by its {Wilson lines around $u,v,\sigma$}.
Flatness means the transport around a loop depends only on how
many times it winds around each circle. Once we know the three Wilson
lines, we know the flat connection whose Chern--Simons period we seek.
Consider first the magnetic $SU(3)_m$ factor restricted to $\Sigma$.
Transport from $u=0$ to $u=1$ using $A_m$ gives
$\exp(2\pi i xV_m)$. The wall bundle identifies the ends by
$\psi(1)=k_u\psi(0)$, so comparison back in the starting fibre gives
${W_u^{m}}=k_u^{-1}\exp(2\pi i xV_m)$.

For our magnetic bundle in the $SU(3)_m$ part of $E_8$, the transition matrices around $u,v,\sigma$
are all diagonal in the same basis as $V_m$.\footnote{The prescribed
matrices are $k_u=\operatorname{diag}(i,-i,1)$,
$k_v=k_t=\operatorname{diag}(-1,-1,1)$ and $k_s=\mathbf 1$.
The diagonal circle goes once around both $t$ and $s$, so
$k_\sigma=k_t k_s=k_t$.}
Thus all three transports multiply each gauge component by a phase.
As in the circle example, write ${W_j^{m}}=e^{iH_j}$ with $H_j$ constant
and diagonal for $j=u,v,\sigma$. The single periodic potential
$A=H_u\,\dd u+H_v\,\dd v+H_\sigma\,\dd\sigma$ reproduces all three
Wilson lines. We can now use \eqref{eq:HWCSloc} directly.
The coefficients are constant, so $\dd A=0$. They commute, so
$A\wedge A=0$ as well. Both terms in the integrand vanish everywhere
in this periodic gauge, with no patch term to add.
The magnetic $SU(3)_m$ contribution to the period on $\Sigma$ is zero.

In the $E_6$ sector the constant face identifications on the cut cube
are $(D,D,D)$, $(S,S,S)$ and ${g_s}$. A parallel basis gives $A=0$
inside this cube, with zero local CS density. In this description the
global period is carried by the gluing. Alternatively, the basis change
$k(\sigma)=e^{2\pi i\sigma Q}$ in the first factor gives the local
potential $(2\pi Q\,\dd\sigma,0,0)$. The $u$ identification is
unchanged and the $v$ identification becomes $(kSk^{-1},S,S)$.
It is periodic since $k(1)=\zeta\mathbf1$. Both descriptions give the
same Wilson lines. At fixed wall bundle, \eqref{eq:HWwallperiod} fixes
the membrane period on $\Sigma$, so it supplies no independent
continuous axion.

\begingroup
\paragraph{The gauge bundle on the full wall.}
The wall gauge field enters the construction in two ways. Its magnetic curvature
contributes to the energy, and its Chern--Simons periods enter the quantization of
the bulk flux. We first show that the magnetic and flat fields fit together into
one $E_8$ connection everywhere on the wall. We then compute its integral
degree-four characteristic class, which we need in Sec.~\ref{app:HWglobal} to match
the bulk $C$-field.

\paragraph{The wall identifications.}
The involution $\Omega$ exchanges the two ends of the $z$ interval. We can
therefore specify the bundle on the quotient of $z=0$ and transport it by $\Omega$
to $z=1/2$. There is one physical wall.

Write $X,Y,U,V,T,W$ for the unit translations in $x,y,u,v,t,s$, respectively. The
translation $X$ also takes $t$ to $t-4y$, preserving $f_4=dt+4x\,dy$. At twist four
the two additional identifications are
\begin{equation}\label{eq:wall-glide-maps}
\begin{aligned}
 A(x,y,u,v,t,s)&=(-x,y+\tfrac12,-u,v,1-t,\tfrac12-s),\\
 B(x,y,u,v,t,s)&=(x+\tfrac12,-y,u,-v,2y-t,-s).
\end{aligned}
\end{equation}
We compose maps from right to left. In particular,
\begin{equation}\label{eq:wall-glide-squares}
 A^2=Y,\qquad B^2=X,\qquad (AB)^2=TW.
\end{equation}
Thus a gauge transformation for each of $A,B,U,V,T,W$ also specifies the transformations for $X,Y$.

\paragraph{How the central phases cancel.}
We use the subgroups
\begin{equation}\label{eq:flat-subgroup}
 H=\frac{SU(3)^3}{\mathbb Z_3^{\rm diag}}\subset E_6,
 \qquad
 \frac{SU(3)_m\times E_6}{\mathbb Z_3}\subset E_8 .
\end{equation}
The two quotients play different roles. Put $\zeta=e^{2\pi i/3}$, with scalar
matrices understood, and let
\begin{equation}\label{eq:flat-central-generator}
 Z_6=(1,\zeta,\zeta^{-1})\in H .
\end{equation}
The three pieces of the $\mathbf{27}$ of $E_6$ are
\begin{equation}\label{eq:branching-flat-factors}
 (1,3,\bar3),\qquad(\bar3,1,3),\qquad(3,\bar3,1).
\end{equation}
On each, $Z_6$ acts by $\zeta^{-1}$. Consequently $(\zeta,Z_6)$ acts trivially on
$(\mathbf3,\mathbf{27})$, its conjugate and the two adjoints that together make up
the $\mathbf{248}$ of $E_8$. It generates the kernel of the map
$SU(3)_m\times E_6\to E_8$.

In the magnetic factor define
\begin{equation}\label{eq:magnetic-generators}
 V_m=\tfrac13\operatorname{diag}(1,1,-2),\quad
 k=\operatorname{diag}(i,-i,1),\quad
 c=k^2=\operatorname{diag}(-1,-1,1),\quad
 J_m=i\sigma_2\oplus1 .
\end{equation}
In each of the three flat factors use
\begin{equation}\label{eq:clock-shift-actions}
 De_j=\zeta^j e_j,\qquad Se_j=e_{j+1},\qquad Je_j=-e_{-j},
 \qquad j\in\mathbb Z/3,
\end{equation}
and put $g_s=(\zeta^{-1},1,1)$. We also use an element $\tau\in E_6$ of order two
whose conjugation acts by
\begin{equation}\label{eq:flat-involution}
 (g_1,g_2,g_3)\longmapsto(\bar g_1,\bar g_3,\bar g_2).
\end{equation}
To see why this action is available in $E_6$, observe that it preserves the $E_6$
roots in the three $SU(3)$ factors and exchanges the weights of $(3,3,3)$ with
their conjugates. It fixes $Z_6$, whereas the nontrivial outer automorphism of
$E_6$ inverts its center. The action is therefore inner. A representative
implementing it squares to an element centralizing $H$. Since $H$ contains a
maximal torus, this element lies in the center of $H$ and has order dividing three.
Cubing the representative gives the required involution.

The transition functions for our choice of wall field are
\begin{equation}\label{eq:wall-transition-table}
\begin{array}{c|c|c}
 & SU(3)_m & E_6\\ \hline
 U & k & (D,D,D)\\
 V & c & (S,S,S)\\
 T & c & 1\\
 W & 1 & g_s\\
 A & J_m & g_s^{-1}\tau\\
 B & e^{\pi i uV_m}J_m k & (J,SJ,S^{-1}J)\tau
\end{array}
\end{equation}
The $u$-dependent factor in the last row compensates the change of
$A_m=2\pi xV_m\,du$ under $x\mapsto x+1/2$. When composing two motions, we evaluate
the second gauge transformation at the point reached after the first.

There are two potentially nontrivial commutators.
\begin{itemize}
\item For $U,V$, the relation $DS=\zeta SD$ gives the triple $(\zeta,\zeta,\zeta)$.
This is already the identity in $H$.
\item For $B,U$, compare $B(u+1)U$ with $UB(u)$. In the magnetic factor their ratio is
  \begin{equation}\label{eq:magnetic-central-phase}
  e^{\pi iV_m}k^{-2}=\zeta^{-1}\mathbf1 .
  \end{equation}
In the flat factor it is $(1,\zeta^{-1},\zeta)=Z_6^{-1}$. The combined ratio
$(\zeta^{-1},Z_6^{-1})$ is the identity in $E_8$.

\end{itemize}
The second cancellation is why it matters to glue the magnetic and flat fields together.

For completeness, the squares of the lifted $A,B,AB$ are
\begin{equation}\label{eq:lifted-glide-squares}
 (c,1),\qquad
 \big(e^{2\pi i uV_m}c,(1,S^2,S^{-2})\big),\qquad
 (c,g_s),
\end{equation}
as required for $Y,X,TW$. Conjugation by $A$ inverts $U$ and preserves $V$, while
$B$ preserves $U$ and inverts $V$. Both invert $T,W$. The remaining relations in
the twisted circle fibration are
\begin{equation}\label{eq:wall-base-conjugations}
 AXA^{-1}=T^{-2}X^{-1},\qquad
 BYB^{-1}=T^2Y^{-1},\qquad [X,Y]=T^{-4}.
\end{equation}
The table obeys these relations since $c^2=1$. These checks suffice on the whole
wall. Using the relations, every motion reduces to unit translations followed by
one of $1,A,B,AB$. The four possibilities have distinct linear actions, and the
translation powers are fixed by the resulting coordinate shifts.

We have thus constructed a single $E_8$ bundle and connection on the full quotient
wall. The additional potential
\begin{equation}\label{eq:wall-connection-deformation}
 2\pi H_m(bf_4+\theta_s\,ds),\qquad H_m=\operatorname{diag}(1,-1,0),
\end{equation}
also descends. Each glide reverses $f_4,ds$ and conjugates $H_m$ to $-H_m$.

\paragraph{The integral gauge class.}
Let $a_{E_8}$ denote the wall characteristic class represented over the reals by
$\operatorname{tr}(F\wedge F)/(16\pi^2)$. At the reference connection,
$F_m=2\pi V_m\,dx\wedge du$, so this four-form vanishes. We must still check for a
torsion class, which a curvature integral cannot detect.

We give the details because the same order-four group will enter the bulk
construction. Let $M$ be the quotient in $x,y,t$, and let $E$ be the sign of the
$s$ circle, negative under both glides. With ordinary integer coefficients the
glide relations give
\begin{equation}\label{eq:base-integral-homology}
 H_1(M;\mathbb Z)=(\mathbb Z/4)^2.
\end{equation}
Indeed, on abelianizing, $T=2(A+B)$, $2T=0$ and $4A=4B=0$. With coefficients that
change sign under either glide, the cycles are generated by $d=A-B$ and $T$. Here
$d$ is the chain traced by $AB$, since the first glide reverses the coefficient of
the second. The relations become
\begin{equation}\label{eq:base-twisted-homology}
 2d=T,\qquad 2T=0,\qquad H_1(M;\mathbb Z_E)=\mathbb Z/4 .
\end{equation}

Adding the $s$ circle kills the element of order two in the dual group
$H^2(M;\mathbb Z_E)$. To see this, the half-shift in $A$ defines a circle Euler
class killed by two. It is nonzero. If the circle translations lifted consistently
to real translations $a,b,t_0$ for $A,B,T$, the relations would give
\begin{equation}\label{eq:base-order-two-class}
 t_0=2(a-b),\qquad 2t_0=0 ,
\end{equation}
impossible for $a=1/2,\ b=0\bmod1$. The circle Gysin sequence identifies the kernel
of pullback in degree two with the subgroup generated by this Euler class.

Now pass to the cover that triples $u,v,s$, using $WA$ in place of $A$. This cover
detects $a_{E_8}$. Indeed, the wall has no odd-order torsion, as one sees by
transfer to the fourfold cover before the glides. There it is a product of a
three-torus with a circle bundle of Euler number four over a two-torus. Pullback
followed by transfer on the tripled cover multiplies the class by $27$, which is
invertible on its possible two-primary torsion.

On this cover the two gauge factors lift separately. The flat factor pulls back
from $M$, so its degree-four class vanishes by dimension. The magnetic bundle is an
upper rank-two block $P$ together with $(\det P)^{-1}$. In our trace convention its
class is
\begin{equation}\label{eq:magnetic-degree-four-class}
 c_1(P)^2-c_2(P).
\end{equation}
The normalization follows from $\operatorname{Tr}_{248}/30=2\operatorname{Tr}_{3}$
on the magnetic $SU(3)$.

First omit the sign $c$ around $v$, calling the resulting block $P_0$. It lives on
$M$ with the tripled $u$ circle added. This closed nonorientable four-manifold has
top integral cohomology $\mathbb Z/2$, detected by reduction modulo two. The
determinant is trivial at $u=0$, so its reduced first Chern class has the form
$\alpha j_u$, with $\alpha$ a degree-one base class and $j_u$ the mod-two fibre
generator chosen to vanish on the zero section. Every degree-one mod-two class on
$M$ lifts modulo four by the calculation of $H_1(M;\mathbb Z)$ above. Its square
therefore vanishes. This proves $c_1(P_0)^2=0$.

To show $c_2(P_0)=0$, we construct a nowhere-zero section. Cut the tripled circle
at $u=\pm3/2$ and change frame by $e^{-2\pi ixuV_m}$. Over the cut interval the
block now pulls back from $M$, with end identification
\begin{equation}\label{eq:block-end-transition}
 R(x)=e^{-2\pi ix}\operatorname{diag}(-i,i).
\end{equation}
The only possible obstruction to interpolating a section across the cut occurs
where $R$ has eigenvalue $-1$. In $M$ this locus is the Klein bottle represented by
$x=1/4$. There the other eigenvalue is $+1$, and its eigenline is trivial. Indeed,
writing $C_*=TXAB$ on $M$, we have $C_*^2=T$ and $C_*YC_*^{-1}=T^2Y^{-1}$. The
torsion generator of the Klein bottle is $Y-T$. Both $Y$ and $T$ act by $-1$ on the
line, giving trivial holonomy on this generator.

Choose a unit section in the positive eigenline there and extend it to a unit
section $b_0$ over $M$. Such an extension exists because the unit sphere of the
block is $S^3$ and the base has dimension three. From the middle of the cut
interval interpolate to $(b_0+R^{\pm1}b_0)/2$ at its two ends. These sections glue,
the glide interchanges the two interpolations, and neither passes through zero.
This proves the claim.

Finally restore $c$ around $v$. This tensors $P_0$ with a flat sign line of Chern
class $\ell$, where $2\ell=0$. The same single-circle argument gives $\ell^2=0$.
The only remaining term is $\ell\,c_1(P_0)$, up to sign. It vanishes on either zero
section. Since both circles have sections, the two circle Gysin sequences identify
this remaining component by integration over $u,v$. It lies in
$H^2(M;\mathbb Z_E)=\mathbb Z/4$ and is killed by two. We have just seen that
precisely this subgroup vanishes on adding the $s$ circle. Thus
\begin{equation}\label{eq:wall-integral-class}
 \boxed{a_{E_8}=0\quad\text{in integral cohomology on the full wall}.}
\end{equation}
The connection can still have nonzero Chern--Simons periods, as the following
subsections demonstrate.
See also \texttt{Sector.md}, \S\S1--2, in the \texttt{section5} supplement.
\par\endgroup

\subsection{Evaluating the flat-connection trace}
\label{app:HWmatrix}

We evaluate the trace in \eqref{eq:HWflatCSU} using $\Pi^2=\Pi$. Differentiating
\eqref{eq:HWflatU} along $\sigma$ gives $L_\sigma=2\pi i T$.
Along $u$ or $v$, the derivative acts only on $\Pi$. Writing
$w=e^{-2\pi i\sigma}$, we have
$L_j=(w-1)(\mathbf1-\Pi+w^{-1}\Pi)\partial_j\Pi$ for $j=u,v$.
Since $\Pi(\partial_j\Pi)\Pi=0$, each derivative of $\Pi$ takes a
vector from the chosen line into its complement or back. In the
product of two derivatives the two phase factors therefore give
$(w-1)^2/w=-4\sin^2(\pi\sigma)$. This leaves
\begin{equation}\label{eq:wall-trace-projector}
 \Tr_{\bf3}\!\big(L_\sigma[L_u,L_v]\big)
 =8\pi i\sin^2(\pi\sigma)\,
       \Tr_{\bf3}\!\big(\Pi[\partial_u\Pi,\partial_v\Pi]\big).
\end{equation}
Substituting $\Pi=nn^\dagger$ and using $n^\dagger n=1$ expresses the
last trace in terms of the unit vector itself,
\begin{equation}\label{eq:projector-commutator}
 \Tr_{\bf3}\!\big(\Pi[\partial_u\Pi,\partial_v\Pi]\big)
 =\partial_u(n^\dagger\partial_v n)-\partial_v(n^\dagger\partial_u n).
\end{equation}

\paragraph{A periodic frame for the direct integral.}
The matrix $U$ in \eqref{eq:HWflatU} gives a potential that is periodic
along $\sigma$ and is conjugated by a constant matrix at each $u,v$
face. We explain why \eqref{eq:HWflatCSU} equals the ordinary integral
in a single periodic frame. Embed the matrix as $U_H=(U,1,1)$ in
$E_6$ and denote the two edge identifications by
$D_H=(D,D,D)$ and $S_H=(S,S,S)$. Their commutator is the diagonal
central element divided out in $H$, so they commute in $E_6$. A
commuting pair in the compact simply connected group $E_6$ lies in a
common maximal torus. We can therefore choose commuting Hermitian
generators $X_D,X_S$ with $e^{iX_D}=D_H$, $e^{iX_S}=S_H$.
Set $K=e^{i(uX_D+vX_S)}$ and $\widetilde U=K^{-1}U_H$.
Upon crossing a $u$ face, $\widetilde U$ is multiplied on the
\emph{right} by the constant $D_H^{-1}$. The corresponding right
multipliers along $v$ and $\sigma$ are $S_H^{-1}$ and
$(\zeta\mathbf1,1,1)$. Each such constant cancels out of
$\widetilde A=-i(\dd\widetilde U)\widetilde U^{-1}$, which is
therefore smooth and periodic in all three directions.

Why can we use the smaller matrix $U$ in the main text? For a product
of group matrices the trace of the cubed one-form in
\eqref{eq:HWflatCSU} is the sum of the two separate traces plus an
exact three-form. Here the $K^{-1}$ term vanishes because it has legs
only along $u,v$. The mixed term is proportional to the exterior
derivative of $\tr(K\,\dd K^{-1}\wedge\dd U_H\,U_H^{-1})$.
This two-form is periodic since $X_D$ and $X_S$ commute with the two
edge identifications and the trace is invariant under conjugation.
Its derivative integrates to zero on the torus. This proves the equality
of the two integrals \cite[Eqs.~(34)--(37)]{SelivanovSmilga}.

\subsection{An independent four-dimensional check}
\label{app:HWauxcheck}
We can also recover \eqref{eq:HWthird} by deforming the connection on
the $uv$ torus and evaluating $\tr(\mathcal F\wedge\mathcal F)$
along an auxiliary interval. Throughout this check the three factors
refer to $H=SU(3)^3/\mathbb Z_3^{\rm diag}$ and the physical
$\sigma$ transition is ${g_s}=(\zeta^{-1}\mathbf1,1,1)$.

What stays fixed when we change the connection? The $uv$ bundle
specifies how the gauge fibres are glued. A connection on that bundle
specifies how to transport a state from point to point. For example,
we can change the potential inside a small disk in the $uv$ square,
leaving it untouched near the edges. This can change the curvature
inside the disk with exactly the same edge gluing. In the calculation
below we use a curved auxiliary connection and check explicitly that
it has the same $uv$ bundle type as the physical flat connection.

We also keep the central $\sigma$ transition ${g_s}$ fixed. This ensures
that a deformation of the $uv$ connection, taken independent of
$\sigma$, respects the gluing along that circle. The variation of the
period is proportional to $\int_\Sigma\tr(\delta A\wedge F)$.
Its integrand needs three differentials, but has only $\dd u,\dd v$
available, so it vanishes throughout the deformation. The individual
$u,v$ Wilson lines can change while this period stays fixed.

For this calculation choose an auxiliary connection with curvature
$2\pi Q\,\dd u\wedge\dd v$ in each factor. Its two Wilson lines are
particularly simple if for each loop we use a gauge periodic along
that circle. With the coordinate periods equal to one, we obtain
\begin{align}
 \mathcal A^{(v)}=2\pi Qu\,\dd v
 &\qquad\Longrightarrow\qquad
 W_v^{\rm aux}(u)=\exp\!\left(i\int_0^1 2\pi Qu\,\dd v\right)
                 =e^{2\pi iQu},\label{eq:auxiliary-v-holonomy}\\
 \mathcal A^{(u)}=-2\pi Qv\,\dd u
 &\qquad\Longrightarrow\qquad
 W_u^{\rm aux}(v)=\exp\!\left(-i\int_0^1 2\pi Qv\,\dd u\right)
                 =e^{-2\pi iQv}.\label{eq:auxiliary-u-holonomy}
\end{align}
These are two gauges for the same auxiliary connection. On the square
their potentials differ by $\dd(2\pi Quv)$. To check the bundle, use
the first gauge. Under $u\to u+1$ its potential changes by
$\dd(2\pi Qv)$, so the $u$ edges glue by $g_u(v)=e^{2\pi iQv}$.
Going once around $v$ changes this gluing by precisely the phase of
the physical clock and shift,
\begin{equation}\label{eq:auxiliary-face-phase}
 g_u(1)g_u(0)^{-1}=e^{2\pi iQ}=\zeta\,\mathbf 1=DSD^{-1}S^{-1}.
\end{equation}
This checks the bundle type. On a two-torus an $H$ bundle is classified
by the element of $\pi_1(H)=\mathbb Z_3$ obtained by lifting its edge
identifications to $SU(3)^3$ and comparing them at the corner. The
displayed equality gives the same element in the two descriptions.
The auxiliary curvature thus lets us compute the physical period
without adding any $E_6$ magnetic energy to the model.

To evaluate the period, choose the first gauge and turn on the
$\sigma$ Wilson line over an auxiliary interval $0\le r\le1$.
In the first factor take
\begin{equation}\label{eq:auxiliary-interpolation}
 \mathcal A(r)=2\pi Qu\,\dd v+2\pi r aQ\,\dd\sigma .
\end{equation}
The other two factors retain only the first term. At $r=0$ the
connection comes from the $uv$ torus and its three-dimensional CS
period is zero. At $r=1$, integration around $\sigma$ gives the
prescribed ${W_\sigma^{(1)}}(a)=e^{2\pi iaQ}$.

We can now integrate $\dd\omega_3$ between $r=0$ and $r=1$ to get the
period difference, including the face gluing \cite[Sec.~3.2]{DFMThreeForm}.
Only the first factor contributes. There
$\mathcal F=\dd\mathcal A=2\pi Q(\dd u\wedge\dd v+a\,\dd r\wedge\dd\sigma)$.
In $\mathcal F\wedge\mathcal F$ the cross term occurs twice, with the
same sign for the orientation $\dd r\wedge\dd u\wedge\dd v\wedge\dd\sigma$.
Using $\tr=2\Tr_{\bf3}$ and unit coordinate ranges gives
\begin{align}
 {\rm CS}(a)-{\rm CS}(0)
 &\equiv \frac{1}{8\pi^2}\int_{[0,1]\times\Sigma}
          \Tr_{\bf3}(\mathcal F\wedge\mathcal F)
 =\frac{2(2\pi)^2}{8\pi^2}\,a\,\Tr_{\bf3}(Q^2)
 =\frac{2a}{3}\pmod{1},\notag\\
 {\rm CS}_{E_8}(A;\Sigma)\big|_{a=1}
 &\equiv \frac23\equiv-\frac13\pmod{1}.
 \label{eq:HWauxthird}
\end{align}
Here $\Tr_{\bf3}(Q^2)=(1+1+4)/9=2/3$.\footnote{At $r=1$ the local
form has $A\wedge\dd A=(2\pi)^2aQ^2\,\dd\sigma\wedge\dd u\wedge\dd v$
and $A\wedge A=0$. Integrating on one cube alone would give $a/3$
and omit the contribution from gluing the $u$ faces in this gauge.}

\subsection{The smaller cycle and the integral flux step}
\label{app:HWsmall}

At $x=y=1/4$ let $h_{\rm small}$ denote the gauge period on the
mapping torus ${\Sigma_{\rm small}}$ given by $(u,v,\sigma)\sim(-u,-v,\sigma+1/2)$.
Doubling the
smaller cycle gives $2h_{\rm small}=-1/3\bmod 1$, which leaves two
possible phases. To distinguish them, triple the $u$ period. The
$E_6$ connection then comes from a two-dimensional Klein bottle, so
has zero invariant. Including the transport in \eqref{eq:HWmagneticconnection}
at $x=1/4$, the two magnetic holonomies are
$\operatorname{diag}(-1,1,-1)$ and $\operatorname{diag}(-1,-1,1)$.
The corresponding diagonal generators $(1,0,-1)$ and $(1,-1,0)$
have inner product one. Sweeping either fibre cycle around the
$\sigma$ circle bounds twice that cycle and intersects the other once,
so their mutual linking number is $1/2$ modulo one, with zero
self-linking. The magnetic invariant on the cover is therefore
$3h_{\rm small}\equiv1/2\pmod 1$. Together these equations give
$h_{\rm small}=-1/6\bmod 1$. The bulk comparison on this cycle uses
the prescribed five-plane link data when its source intersections are
excised. These product data give zero additional three-period, and the
half-translation pairs the caps in the mod-two gravitational shift.

One can also exhibit the integral flux change that takes $m_3$ to $m_3+1$.
At generic $z$ take the quotient cycle along $x,y,t$ generated by
$u=v=0$ and the two labels $s=0,1/2$. A unit flux dual to this cycle
increases $p'_3$ by eight. To check the normalization, pair
the flux change with $\dd x\wedge\dd y\wedge f_4$. This three-form
integrates to $1/2$ on the cycle. On the seven-dimensional quotient,
an eight-unit change of the coefficient of
$\dd u\wedge\dd v\wedge\dd s\wedge\dd z$ gives the same pairing,
$8/16=1/2$, using \eqref{eq:generalvolumeR} for the quotient factor.

\begingroup
\subsection{One global \texorpdfstring{$C$}{C}-field realizing all six fluxes}
\label{app:HWglobal}

The two wall periods in Secs.~\ref{app:HWmatrix}--\ref{app:HWsmall} constrain $p'_3$. We must also show that \emph{one quantized $C$-field realizes all six fluxes}
in \eqref{eq:all-six-fluxes}. On each OM5$^-$ link $\mathbb{RP}^4\times T^2_{t,s}$ we prescribe
$\int_{\mathbb{RP}^4}G_4/q=-1/2$ and no additional discrete $C$-field holonomy involving either circle.

We first construct a flux class on the exterior of the four planes with these link data and the required gravitational shift.
At the wall the integral classes must agree, including their torsion. The key cancellation comes from the two exceptional circles
of the $(x,y,t)$ quotient. With the orientation signs of the $s$ circle included, they represent $1$ and $3$ in $\mathbb Z/4$.
Their sum therefore bounds an integral two-chain. Taking the $s$ circle over this chain gives the three-chain needed to complete
the matching at the wall. The degree-four $E_8$ gauge class also vanishes integrally by Sec.~\ref{app:HWlocal}. Since $\tr(F\wedge F)=0$ at the reference
connection, one closed three-form on the wall represents all its Chern--Simons periods. We extend this form into the bulk near the wall.

In the order of \eqref{eq:all-six-fluxes}, this gives $(0,0,0,0,-4/3,4)$ modulo eight. The $4$ in $g$ comes from the wall.
Adding the flux dual to a closed bulk three-cycle shifts the first four entries by $4$ modulo eight and leaves $p'_3$ unchanged.
The chain that closes the cycle contributes another $4$ to $g$ modulo eight, so $g=0$ modulo eight. Six further integral fluxes
shift the entries independently by multiples of eight while preserving the wall and link data. We thus obtain $(4,4,-4,-4,20/3,79968)$
simultaneously.

\paragraph{Boundary data and the gravitational shift.}
Excise a small tube around each plane and denote the exterior by $D$. The $C$-field
changes sign under orientation reversal. Write $L$ for this sign system. The
shifted quantization law gives an integral four-cocycle $\widetilde c$ with
coefficients in $L$, whose real class is $2[G_4/q]$ and whose reduction modulo two
is identified with $w_4(TD)$. At the lower wall the Ho\v{r}ava--Witten condition
reads
\begin{equation}\label{eq:shifted-wall-class}
 \frac{\widetilde c+\lambda}{2}=a_{E_8},
 \qquad \lambda=\frac{p_1(TD|_{\rm wall})}{2}.
\end{equation}
Here $p_1(TD|_{\rm wall})$ is the first Pontryagin class. To take this half-sum we
use representatives agreeing modulo two. This retains the order-two information
that would be lost by checking only the doubled equation. The corresponding
differential condition fixes the wall holonomies as well as the curvature. See
\cite[Sec.~4]{OM5FreedHopkins} and \cite[Sec.~12]{DFMThreeForm}.

On each link $\mathbb{RP}^4\times T^2_{t,s}$ we prescribe the product OM5$^{-}$ field, with
\begin{equation}\label{eq:OM5-link-period}
 \int_{\mathbb{RP}^4}G_4/q=-\tfrac12
\end{equation}
in the orientation outward from the source. The twisted integral group in degree
four is $\mathbb Z\oplus(\mathbb Z/2)^2$. The free part measures the magnetic
charge. The two torsion choices each involve a torus circle, and the product
prescription sets both to zero. These link data and the wall boundary law are the
physical inputs to the construction.

\paragraph{Matching the integral classes.}
We describe the cocycles by their dual geometric loci. This lets us use the same
loci for the gravitational shift and the doubled flux and keep track of their
signs.

The pairs $(dx,du),(dy,dv),(f_4,ds)$ have signs $U_1,V_1,E=U_1V_1$, respectively,
where $U_1$ reverses under $A$ and $V_1$ under $B$. These six directions form a
spin bundle. The remaining line, along $z$, has sign $L$. The six-dimensional spin
class reduces to $w_4(TD)$ and comes from the $x,y$ quotient with its two order-two
cone points. In degree four only the cone stabilizers contribute. At each cone four
directions reverse, giving the nonzero fourth class of the stabilizer.

A convenient integral representative $\Lambda$ of the spin class is the cone Thom
class times the Euler class of the $u,v$ sign plane. Indeed, at each cone both
factors restrict to the Euler class of a plane on which the stabilizer acts by
minus one. Their product generates degree four there. Represent the second factor
by the zeros of
\begin{equation}\label{eq:transverse-section}
 (\sin4\pi u,\sin4\pi v).
\end{equation}
These are the quarter-period pairs. Over each zero carry the $t,s$ fibre along the
$z$ interval. At a cone the identification inverts $u,v$ and shifts both $t,s$ by
half a period. The endpoint exchange $\Omega$ also shifts $u,v$ by half a period.
Together these identifications give the following components at each cone, with
labels $4u,4v\bmod4$.

\begin{center}
\begin{tabular}{lclc}
\toprule
Labels & Components & Ends & Sign in $\Lambda$ \\
\midrule
Both odd & 2 & Wall to OM5 link, full fibre & $+$ \\
One odd & 2 & Wall to wall, full fibre & $-$ \\
Both even & 2 & Wall to wall, quotient half-fibre & $+$ \\
\bottomrule
\end{tabular}
\end{center}

Use the same loci for $\widetilde c$, now with the orientation sign $L$. The
mod-two representatives then agree point by point. On each wall-to-link component
take the positive sign at the wall. This gives doubled magnetic charge $-1$ at the
link, independently of $t,s$. On a wall-to-wall component the two twisted endpoint
signs are opposite.

It remains to show that the wall two-cycle dual to
\begin{equation}\label{eq:wall-matching-class}
 b_{\rm wall}=\frac{\widetilde c|_{\rm wall}+\Lambda}{2}
\end{equation}
bounds an \emph{integral} three-chain. At each cone the odd--odd ends give two
positive full fibres and the mixed ends give two negative ones. Move them to
$u=v=0$ along paths at fixed cone, sweeping the full parametrized fibre. At the
destination each covers the quotient fibre twice, and their signed sum cancels.

For the even--even ends choose the positive end at $(u,v)=(0,0)$ and $(0,1/2)$, one
per pair, at both cones. For each fixed label there remains one quotient torus at
each cone. Project these tori to their exceptional circles in $M$. With the sign
$E$ of the $s$ fibre included, the circles represent
\begin{equation}\label{eq:exceptional-circle-classes}
 AB=d,\qquad TXAB=T+d=3d
 \quad\text{in }H_1(M;\mathbb Z_E)=\mathbb Z/4 .
\end{equation}
Their sum therefore bounds an integral two-chain with coefficients in $E$. Taking
the whole $s$ circle over that chain cancels the coefficient sign and gives an
ordinary integral three-chain bounding the two tori, each once.

This completes the wall chain, denoted by $H$. Consequently $b_{\rm wall}=0$ in
integral cohomology, in agreement with $a_{E_8}=0$ from Sec.~\ref{app:HWlocal}. The
cancellation $d+3d=0$ is the step that matches the torsion data.

\paragraph{A common starting point for the six periods.}
We label the sector at zero continuous wall amplitudes using the flat frame
connection. In the following table juxtaposition denotes a wedge product,
lower-case coordinate letters denote their differentials, $w=ds$, and $f=f_4$.

\begin{center}
\begin{tabular}{ccc}
\toprule
Coefficient & Triple multiplying $dz$ in $G_4/q$ & Complementary test form \\
\midrule
$p_1$ & $xvw$ & $yuf$ \\
$p_2$ & $yuw$ & $xvf$ \\
$p'_1$ & $xvf$ & $yuw$ \\
$p'_2$ & $yuf$ & $xvw$ \\
$p'_3$ & $uvw$ & $xyf$ \\
$g$ & $xyf$ & $uvw$ \\
\bottomrule
\end{tabular}
\end{center}

Each pairing gives the indicated coefficient times $\pm1/16$, the coordinate volume
of the quotient. The transverse Poisson field, the fixed $-8uvf\,dz$ required by
the magnetic charges, and the exact $xyw\,dz$ term give zero in all six pairings.
The tests span real third cohomology. Indeed, glide invariance requires one leg
from each of the three pairs above. Of the eight possible triples, $uvf$ is not
closed and $xyw=d(fw)/4$ is exact. Removing the codimension-five planes leaves
third cohomology unchanged. We use these tests to measure flux changes \emph{after}
constructing them integrally.

Temporarily subtract the gauge Chern--Simons character from the wall data. The
construction above then gives a representative with all six pairings zero. Here are
the details of this choice, since an unspecified wall trivialization could shift
the periods.

Each bulk locus used for $\widetilde c$ carries the full $t,s$ fibre at fixed
$x,y,u,v$, so all six tests vanish on it. They also vanish on $H$. The first fibre
sweeps have only one transverse tangent. On the remaining sweeps $u,v$ are fixed,
and $xyf$ pulls back from a two-chain.

More explicitly, let $I$ be the signed dual of $H$, so $dI=b_{\rm wall}$. Write the
flat spin character as $(\Lambda,h_\lambda,0)$, with $dh_\lambda=-\Lambda$. In the
representation $G_4/q=\widetilde c/2+dh_C$, choose the real three-cochain $h_C$ with
\begin{equation}\label{eq:wall-cochain-value}
 h_C|_{\rm wall}=-I-\tfrac12h_\lambda .
\end{equation}
Its derivative cancels the tangential flux, and adding half the spin character
leaves the integral trivialization $-I$. The spin representative and the homotopy
to the sine section can both be chosen before adding $t,s$. On the cover before the
glides their real primitive therefore uses only $x,y,u,v$. Averaging over the
glides leaves no degree-three ambiguity on this transverse torus, since invariance
would require an even number of legs from each of $(x,u),(y,v)$. Its pairing with
every test vanishes by degree. Extending the wall correction into a collar thus
adds zero to all six pairings.

At each link the point representative can likewise be replaced by the transverse
angular charge form with the same period. The smooth remainder has a primitive
obtained by radial contraction to the source torus. This primitive vanishes with
the tube radius, so the boundary correction to each pairing tends to zero. This
justifies the volume normalization above while retaining the product link data.

\paragraph{Restoring the wall gauge field.}
At the reference connection the gauge character has zero curvature and, by
Sec.~\ref{app:HWlocal}, zero integral characteristic class. It therefore lifts to
\emph{one closed real three-form} $\alpha$ on the wall, defined up to integral
periods. This follows from the coefficient sequence
$\mathbb Z\to\mathbb R\to\mathbb R/\mathbb Z$, since the obstruction to the lift is
precisely the integral characteristic class.

Add $d(\chi\alpha)$ in a wall collar, with $\chi=1$ at the wall and zero farther
in. The wall and bulk coordinate volumes are $1/4$ and $1/16$. With $dz$ last, each
coefficient changes by four times the corresponding coefficient of $\alpha$. The
wall cycles below have volume $1/2$ and isolate one coefficient each. Thus the
change modulo eight is eight times the gauge Chern--Simons period modulo one.

\begin{itemize}
\item \emph{The four mixed periods vanish.} Use the $yus,yut$ cycles divided by $A$
at $x=v=0$, fixing $t=1/2,s=1/4$, respectively. Use the $xvs,xvt$ cycles divided by
$B$ at $y=u=0$, fixing $t=0,s=0$, respectively. The restricted connections are
flat. On the first pair turn off the $U$ holonomy, and on the second turn off $V$.
In the magnetic block use the diagonal path
$\operatorname{diag}(e^{i\theta},e^{-i\theta},1)$. In the flat factors turn off $D$
along $\operatorname{diag}(1,e^{i\theta},e^{-i\theta})$, or $S$ along real
rotations about $(1,1,1)$. The corresponding glide inverts each path and the
remaining fibre holonomy commutes with it. These deformations preserve flatness on
each cycle, so the Chern--Simons invariant stays constant. At the endpoint the
connection comes from a surface, giving zero three-period.
\item \emph{The fractional period is $-1/6$.} On the smaller cycle at
$x=y=1/4,\ t=s$, only $uvw$ survives. As computed in
Secs.~\ref{app:HWmatrix}--\ref{app:HWsmall}, doubling gives $2h_{\rm small}=-1/3$
and tripling gives $3h_{\rm small}=1/2\bmod1$. Together they give
$h_{\rm small}=-1/6\bmod1$, hence $p'_3=-4/3\bmod8$.
\item \emph{The $x,y,t$ period is $1/2$.} At $u=v=s=0$ take the quotient by $B$ and
the unit deck motions. The flat $E_6$ factor comes from the base circle. In the
magnetic block the fibre generators $Y,T$ both act by $c$. Diagonalizing the base
holonomy splits the block into a line and its inverse, with phase $1/2$ in turns on
each fibre generator. The instanton polynomial is the square of the line's first
Chern class.

\end{itemize}
For the last calculation the fibre monodromy and intersection matrices are
\begin{equation}\label{eq:flux-monodromy-pairing}
 M_B=\begin{pmatrix}-1&0\\2&-1\end{pmatrix},\qquad
 J_2=\begin{pmatrix}0&1\\-1&0\end{pmatrix}.
\end{equation}
The fibre torsion group is $(\mathbb Z/2)^2$. To bound a fibre vector $a$
rationally, sweep $(M_B-1)^{-1}a$ around the base. Intersecting with a displaced
fibre gives the linking matrix
\begin{equation}\label{eq:torsion-pairing-matrix}
 (M_B-1)^{-T}J_2=
 \begin{pmatrix}1/2&-1/2\\1/2&0\end{pmatrix}\pmod1 .
\end{equation}
The first row reproduces the two line phases, so $Y$ is dual to the line's first
Chern class. The flat Chern--Simons square is its self-linking, $1/2$. Thus the
wall contributes $4\bmod8$ to $g$.

Because all six periods came from the same $\alpha$, we have obtained simultaneously
\begin{equation}\label{eq:initial-six-periods}
 (p_1,p_2,p'_1,p'_2,p'_3,g)
 \equiv(0,0,0,0,-4/3,4)\pmod8 .
\end{equation}

\paragraph{Closing a bulk cycle and reaching the desired fluxes.}
At $z=1/4$, the half-translation makes
\begin{equation}\label{eq:half-diagonal-vector}
 d'=\tfrac12(e_u+e_v+e_t+e_s)
\end{equation}
a period of the fibre. Starting at $x=y=0$, sweep the two-torus $e_u\wedge d'$
along $y$ to $1/2$, and $e_v\wedge d'$ along $x$ to $1/2$. Both paths miss the
planes. Return the ends by $A^{-1},B^{-1}$. The two changes in fibre homology are
$-e_u\wedge e_v$ and $+e_u\wedge e_v$, so their sum can be closed by an integral
three-chain in the starting fibre.

Each mixed test integrates to $\pm1/4$ on the sweeps, and $xyf$ integrates to zero.
Adding the integral flux dual to the closed cycle therefore changes all four mixed
coefficients by $4\bmod8$ and leaves $p'_3$ unchanged.

\emph{The closing chain also changes $g$.} To compute this contribution, project
off $t$ and use unit-period coordinates
\begin{equation}\label{eq:closing-chain-coordinates}
 a=u-s,\qquad b=v-s,\qquad r=2s,\qquad
 du\wedge dv\wedge ds=\tfrac12\,da\wedge db\wedge dr .
\end{equation}
The starting tori project to $b=0$ and $a=0$. The returned tori are the graphs
\begin{equation}\label{eq:closing-chain-edges}
 b=\tfrac12-r,\qquad a=-r\pmod1 .
\end{equation}
Fill each graph from zero to its indicated height for $0\le r\le1$. The strips have
opposite orientations, and their seams at $r=0,1$ cancel. Up to overall sign their
volume is
\begin{equation}\label{eq:closing-chain-integral}
 \frac12\int_0^1\big[(\tfrac12-r)-(-r)\big]\,dr=\frac14 .
\end{equation}
Any other integral filling differs by a closed cycle whose volume is a multiple of
$1/2$. Hence $\Delta g=4\bmod8$, canceling the wall contribution. The half-shift of
$s$ in $A$ is essential to this result.

Finally, we can shift each entry independently by eight. Take the four mixed
half-cycles and the $x,y,t$ half-cycle above at a generic interior $z$, and the
cycle $e_u\wedge e_v\wedge d'$ in a middle fibre away from the planes. Each pairs
with just one complementary test, with magnitude $1/2$. Their integral relative
duals therefore give steps of $16/2=8$ and preserve all wall and link data.

We may thus choose the representative $(4,4,4,4,-4/3,0)$ and add
\begin{equation}\label{eq:six-period-shifts}
 8(0,0,-1,-1,1,9996).
\end{equation}
This gives
\begin{equation}\label{eq:simultaneous-six-fluxes}
 \boxed{(p_1,p_2,p'_1,p'_2,p'_3,g)
       =(4,4,-4,-4,20/3,79968)}
\end{equation}
in a single shifted $C$-field on the exterior.

These numbers label relative periods in the reference frame. Changing to the
Levi--Civita connection changes the gravitational Chern--Simons term and the bulk
representative by compensating transgressions. The local four-form can change while
the quantized sector stays fixed.

Further details and arithmetic checks are in \texttt{Sector.md}, \S\S1--2,
and \texttt{Exact.md}, \S\S1--5, in the \texttt{section5} supplement.
Appendix~\ref{app:lean-wall} describes the additional Lean checks on the two wall cycles.
\par\endgroup

\section{Eliminating the external warp variation at fixed internal fields}
\label{app:warpresponse}

At fixed mean fields $\phi$, the Poisson equation of
Sec.~\ref{sec:sourced-fields} gives the source-induced profile $K_*$
of the fiducial geometry. For each choice of further internal
deformations $\chi$, \eqref{eq:eftwarp} determines the independent
external warp variation $p_*(\phi,\chi)$. Its substitution in
$\mathcal E/I^2$ gives $V_{\rm eff}(\phi,\chi)/M_4^2$.

For prescribed stresses at two derivatives, the constraint is linear
in the total external warp multiplier $u_{\rm w}=e^{2A}$. In Douglas's
conventions it reads $L_{\rm D}u_{\rm w}=-C/6$, where
$L_{\rm D}=-\nabla_7^2+R_7/3+T^{(4)}/6$, $R_7$ is the internal scalar
curvature, and $T^{(4)}$ is the external trace of the matter stress
tensor. When this operator with the source and wall conditions has
an inverse, let $g=L_{\rm D}^{-1}1$ be its response to a constant
unit source. Fixing the four-dimensional Planck mass gives
\begin{equation}\label{eq:normalized-warp-field}
 u_{\rm w}(y)=\frac{\kappa_{11}^2 M_4^2\,g(y)}
                         {\int \dd V_7\,g},\qquad
 C=-\frac{6\kappa_{11}^2 M_4^2}{\int\dd V_7\,g},\qquad
 V_{\rm eff}=\frac{M_4^2 C}{4}.
\end{equation}
These expressions follow from $\int\dd V_7\,u_{\rm w}=\kappa_{11}^2M_4^2$
and the four-dimensional Einstein equation \cite[Eqs.~(2.33), (2.38),
(2.40)--(2.41)]{Douglas:2009zn}. Including the dependence of the
quantum energy on the warp profile requires varying that energy as well.

To see how much energy solving the constraint can add, expand
$\mathcal F=\mathcal E/I^2$ in $p$ at fixed $(\phi,\chi)$.
Let $J$ be its first derivative at $p=0$, and let $L$ be minus its
second derivative there. Both act on the allowed mean-zero warp modes
with the matched boundary conditions. In a basis orthonormal in the
warp gradient norm, the quadratic approximation is
\begin{equation}\label{eq:quadratic-warp-functional}
 \mathcal F^{(2)}(p)=\mathcal F(0)+J^T p-\tfrac12 p^T Lp .
\end{equation}
Why is $L$ positive? Write $u_{\rm w}=u_0(1+p)$, where $u_0$
already includes the warping sourced by the planes. At fixed internal
metric the term $-3u_{\rm w}^2|\nabla\log u_{\rm w}|^2
=-3|\nabla u_{\rm w}|^2$ in \eqref{eq:V-functional} contributes
\begin{equation}
 -\frac{3}{2\kappa_{11}^2 M_4^2}
 \int \dd V_7\,|\nabla(u_0 p)|^2
 \label{eq:warpgradquadratic}
\end{equation}
to the part of $\mathcal E$ quadratic in $p$. This gives the leading
negative sign. The other energy terms and the normalization $I^{-2}$
also depend on $p$. The bounds in Appendix~\ref{app:eftnumbers},
including the EFT estimates in Table~\ref{tab:eftderivatives}, show
that the full quadratic coefficient stays negative throughout the
range considered. Thus $L>0$ on the allowed warp modes.

The constraint therefore selects a local maximum at fixed $(\phi,\chi)$.
To quadratic order it reads $Lp=J$, giving
\begin{equation}\label{eq:stationary-warp-correction}
 p_*^{(2)}=L^{-1}J,\qquad
 \frac{V_{\rm eff}^{(2)}(\phi,\chi)}{M_4^2}
     =\mathcal F(0)+\tfrac12 J^T L^{-1}J .
\end{equation}
At this solution the linear term $J^T p$ is twice the magnitude of
the negative quadratic term. Thus going from $p=0$ to $p_*$ raises
the energy unless $J=0$, in which case $p=0$ already solves the
constraint.

The energy comparison needs only an upper bound on this increase. If the
curvature of $-\mathcal F$ stays above $\lambda>0$ over the allowed
displacements, integration along the segment from $0$ to $p$ gives
$\mathcal F(p)-\mathcal F(0)\le J^T p-\lambda\|p\|^2/2$.
Completing the square bounds the increase at $p_*$ by
$\|J\|^2/(2\lambda)$. This last step also applies to the nonlinear
functional under the stated curvature bound. Section~\ref{sec:inhomogeneous}
uses force and curvature estimates of this kind, including the couplings
to the physical fields, to bound the change throughout the well.

\section{Checking the profile and energy estimates}
\label{app:eftnumbers}

At fixed mean fields $\phi$, how much can the energy change as we
impose the warp constraint and let the profiles relax? To obtain the
$27$ ppm bound for the longer waves in Table~\ref{tab:eftwellchanges},
we need to know what drives the fields away from the matched
configuration of Sec.~\ref{sec:sourced-fields} and what resists that
motion. Both follow by expanding the energy in the \emph{same}
displacement $\delta\chi$. We start with a simple example of how
to bound the energy drop without finding the displacement that
lowers it the most.

\emph{Following the calculation.} The accompanying Python files
work from the fluxes and metric of Sec.~\ref{sec:homogeneous}.
Run \texttt{python run\_checks.py} for all the checks, or add
\texttt{classical} to start with the example below. As we go, we
distinguish quantities computed on the fields, bounds on their
variations, and estimates of interactions whose coefficients we do
not know. To follow the calculations without running Python, open
\texttt{Start-here.html} in a browser. It includes the derivations
and inputs in \texttt{Methods.md}, the code and a sample run.

\paragraph{A toy action for a metric and a flux perturbation.}
Let $\delta\chi=(\psi,c)$ consist of a local shear $\psi(x)$ and a
change $c(x)$ in a component of the three-form potential $C_3$.
Use distance along the circle as $x$ in the toy action. Both fields
are periodic. The shear has zero mean and the change
$\partial_x c$ in the flux integrates to zero. Keep the matched
profile $K_*(x)$ fixed for this example.

Recall the small mismatch $e_*=\mathcal P_*-K_*\mathcal P_0$ left
after fitting the flux and circle curvature in
Sec.~\ref{sec:sourced-fields}. Model one component of it by a scalar
and let it change by $\delta e=\partial_x c+\lambda\psi$, where the
constant $\lambda$ models the effect of the shear on the mismatch.
The potential energy in our toy action is
\begin{subequations}
\begin{equation}
 E_{\rm toy}[\psi,c]=
 \avg{\tfrac12(\partial_x\psi)^2+\frac{(e_*+\delta e)^2}{4K_*}} .
 \label{eq:efttoyenergy}
\end{equation}
Brackets denote the spatial average. Subtract the energy at $\psi=c=0$
and expand the square. The first and second derivatives of the energy,
the tadpole $J$ and Hessian $H$, enter as
\begin{equation}
 \Delta E_{\rm toy}
 =\underbrace{\avg{\frac{e_*\,\delta e}{2K_*}}}_{J\cdot\delta\chi}
 +\underbrace{\avg{\tfrac12(\partial_x\psi)^2
                   +\frac{(\delta e)^2}{4K_*}}}
             _{\tfrac12\,\delta\chi^T H\,\delta\chi} .
 \label{eq:efttoyexpansion}
\end{equation}
The contractions include integration over $x$. The small starting
mismatch suppresses the tadpole. Even for $e_*=0$, the quadratic
cost remains.

Since only $\partial_x c$ enters, we can set the mean of $c$ to zero.
On the remaining profiles $H$ is positive definite. The toy energy
is exactly quadratic, so its minimum occurs at $\delta\chi=-H^{-1}J$,
where $\Delta E_{\rm toy}=-\tfrac12 J^T H^{-1}J$.

How can we bound this energy drop without inverting $H$?
We bound the tadpole and the quadratic cost for the same displacement
using a simpler sum of squares,
\begin{equation}
 \mathcal C_{\rm toy}[\delta\chi]=
 \avg{\tfrac12(\partial_x\psi)^2+\tfrac14(\partial_x c+\lambda\psi)^2} .
 \label{eq:efttoycost}
\end{equation}
Here we have set the weight $1/K_*$ in the quadratic term to one,
since $K_*$ is close to one. The metric and flux still mix. If the flux
adjusts so that $\delta e=0$, the shear gradient still costs energy.

For the tadpole, use Cauchy--Schwarz in \eqref{eq:efttoyexpansion}
and observe that $\avg{(\delta e)^2}/4\le\mathcal C_{\rm toy}$.
For the Hessian, take $0<K_*<1.005$ pointwise, as in
\eqref{eq:eftprofilebounds} at matching radius $16\lp$. With
$\|\cdot\|_2$ denoting the root mean square (rms), this gives
\begin{equation}
 |J\cdot\delta\chi|\le\|e_*/K_*\|_2\,\sqrt{\mathcal C_{\rm toy}},
 \qquad
 \tfrac12\,\delta\chi^T H\,\delta\chi\ge\frac{\mathcal C_{\rm toy}}{1.005} .
 \label{eq:efttoybounds}
\end{equation}
To see how $\mathcal C_{\rm toy}$ drops out, choose any nonzero
profile $\delta\chi$ and vary its amplitude $\tau$. Minimizing
$\tau\,J\cdot\delta\chi+\tfrac12 \tau^2\,\delta\chi^T H\,\delta\chi$
over $\tau$ gives an energy drop of
$(J\cdot\delta\chi)^2/(2\,\delta\chi^T H\,\delta\chi)$.
By \eqref{eq:efttoybounds}, the numerator is at most
$\|e_*/K_*\|_2^2\,\mathcal C_{\rm toy}$ and the denominator is at
least $4\,\mathcal C_{\rm toy}/1.005$. The common factor cancels
for each profile. Hence even the largest possible drop satisfies
\begin{equation}
 E_{\rm toy}[0,0]-\min_{\psi,c} E_{\rm toy}[\psi,c]
 =\tfrac12 J^T H^{-1}J
 \le \frac{1.005}{4}\,\|e_*/K_*\|_2^2 .
 \label{eq:efttoydrop}
\end{equation}
\end{subequations}
This lowering of the potential as massive fields readjust is the
effect that can flatten an inflaton potential \cite{DongFlatten}.
Here we bound the drop to check that the well survives.

\paragraph{The classical bulk tadpole and Hessian.}
We now apply the same method to the metric and flux profiles of the
compactification. For each displacement we bound the initial slope
and the restoring stiffness. Since the energy is no longer exactly
quadratic, we need the lower bound on the stiffness all along the
displacement.

Which energy do we differentiate? In the toy model $K_*(x)$ was a
prescribed weight. Here $K$ can vary with the internal metric, and
at each choice of internal profiles $\chi$ we must solve the constraint
for the independent change $p$ in the external warp factor.
The starting fields $(\chi,p)=(0,0)$ already include the warp profile
sourced by the OM5 planes in Sec.~\ref{sec:sourced-fields}.

To bound how far the energy can fall, we can hold $p=0$ as $\chi$
varies. At fixed $\phi$ and $\chi$, solving the constraint locally
\emph{maximizes} the trial energy $\mathcal F$ over $p$
(Appendix~\ref{app:warpresponse}). Hence at every nearby $\chi$,
$\mathcal F(\phi,\chi,0)\le V_{\rm eff}(\phi,\chi)/M_4^2$.
Minimizing both sides over $\chi$ gives a lower bound on the energy
at the valley floor. For an upper bound, solve the constraint at
$\chi=0$, since relaxing the profiles can only lower $V_{\rm eff}$.
Thus
\begin{subequations}
\begin{equation}
 \min_\chi \mathcal F(\phi,\chi,0)
 \ \le\ \mathcal V_{\rm rel}(\phi)
 =\min_\chi \frac{V_{\rm eff}(\phi,\chi)}{M_4^2}
 \ \le\ \frac{V_{\rm eff}(\phi,0)}{M_4^2}.
 \label{eq:eftwarpcomparison}
\end{equation}
How far below the matched energy $\mathcal F(\phi,0,0)$ can we go
by varying $\chi$ at $p=0$? By \eqref{eq:eftwarpcomparison}, the
fully relaxed energy can fall no farther below that same starting value.
We begin with the two-derivative energy, varying the bulk metric and
flux while holding the wall connection fixed.

Consider first neutral profiles independent of $t$ and $s$. Such a
profile can still vary slowly or rapidly along $x$, for example.
Within this sector we bound the initial slope and stiffness of the
longer waves in \eqref{eq:eftclassicalstiffness}, then estimate how
both change as the shorter waves adjust. We treat modes with nonzero
momentum along $t$ or $s$ separately in Sec.~\ref{sec:eftchange}
and at the end of this appendix under
\hyperlink{eft:extension}{\emph{Extending the stability test}}.

Take any allowed displacement $\delta\chi$ in this bulk sector.
Write $\delta$ and $\delta^2$ for first and second variations along
the straight line in the independent field variables with this
displacement. The linear energy change is $\delta E=J\cdot\delta\chi$
and the quadratic change is $\tfrac12\delta^2 E
=\tfrac12\delta\chi^T H\,\delta\chi$. We use the energy per $M_4^2$
with the common factor $\vol_{7,\rm ref}/\vol_7$ removed at fixed $\phi$.

Start with the flux--curvature energy
$E_{\mathcal P}=\avg{|\mathcal P|^2/(4K)}$ in
\eqref{eq:fiducialwrappedfluxsquares}. Along the line, $K$ varies
linearly. The combination $\mathcal P$ depends nonlinearly on the
metric, including the frame in which we take its components, so
$\delta^2\mathcal P$ can be nonzero. Differentiating at the matched
fields gives
\begin{align}
 \delta E_{\mathcal P}
 &=\avg{\frac{\mathcal P_*\cdot\delta\mathcal P}{2K_*}
       -\frac{|\mathcal P_*|^2\delta K}{4K_*^2}},
 \label{eq:eftactualbulkslope}\\
 \tfrac12\delta^2 E_{\mathcal P}
 &=\frac14\avg{\frac{1}{K_*}\left|\delta\mathcal P
              -\frac{\mathcal P_*}{K_*}\delta K\right|^2}
   +\frac14\avg{\frac{\mathcal P_*\cdot\delta^2\mathcal P}{K_*}} .
 \label{eq:eftactualbulksquare}
\end{align}
\end{subequations}
As in the toy model, the Hessian contains a positive square.
The last term, from the nonlinear dependence of $\mathcal P$ on
the fields, can have either sign.

\paragraph{Bounding the classical bulk tadpole.}
To see what sources the tadpole, substitute
$\mathcal P_*=K_*\mathcal P_0+e_*$ in \eqref{eq:eftactualbulkslope}.
Here $\mathcal P_0$ is the homogeneous value at the chosen $\phi$,
so $\delta e=\delta\mathcal P-\mathcal P_0\,\delta K$.
Since $\avg{K}=1$ stays fixed, $\avg{\delta K}=0$. This leaves
\begin{equation}
 \delta E_{\mathcal P}
 =\avg{\frac{e_*\cdot\delta e}{2K_*}
       -\frac{|e_*|^2\delta K}{4K_*^2}}
  +\frac12\mathcal P_0\cdot\avg{\delta\mathcal P} .
 \label{eq:eftclassicalslopesplit}
\end{equation}
The first term has the form of the toy tadpole. The second comes
from varying the weight $1/K$. Both vanish for a perfect fit
($e_*=0$) at the starting point.

What about the last term? Our fit in Sec.~\ref{sec:sourced-fields}
preserved $\avg{\mathcal P_*}=\mathcal P_0$. We now ask whether a
further step can change that average along $\mathcal P_0$. First
consider the part of $\delta\mathcal P$ obtained by expressing the
changes in flux and circle curvature in the \emph{fixed} frame of
the mean metric. At fixed flux periods, twist and wall data, this
part gives zero when averaged against $\mathcal P_0$.\footnote{The
flux variation is $\dd\delta C_3$, where we can choose $\delta C_3$ to
have zero pullback to the wall. The pairing with $\mathcal P_0$ in the fixed frame is
the integral of $\dd\delta C_3$ wedged with a closed three-form.
Closure uses the choice $\lambda_{\rm ad}=\lambda_*$
in \eqref{eq:assembledlambda}. Integration by parts thus gives zero.
The curvature variation integrates to zero at fixed twist.}

The fixed frame is just a way to isolate this cancellation. In the
actual energy we take components in the local orthonormal frame and
use the local Hodge star in $\mathcal P_i=\mathcal X_i+*_5\dd e^i$.
The frame already varies in space on the matched fields, and both
the frame and the star respond to a metric variation. Thus the last
term can contribute to the tadpole at the matched fields. We bound this
contribution separately from the two terms involving $e_*$.

For the OM5 square in \eqref{eq:fiducialselfsquare} the entire slope
is zero, since $Y_4+*_5\dd K_*=0$ on the matched fields.

We now bound the magnitude of the first term of
\eqref{eq:eftclassicalslopesplit} for an arbitrary displacement.
As in the toy model, Cauchy--Schwarz separates it into two factors,
\begin{subequations}
\begin{equation}
 \left|\avg{\frac{e_*\cdot\delta e}{2K_*}}\right|
 \le
 \underbrace{\left\|\frac{e_*}{K_*}\right\|_2}_{\text{matched fields}}
 \ \underbrace{\frac{\|\delta e\|_2}{2}}_{\text{trial displacement}} .
 \label{eq:eftclassicalmismatchslope}
\end{equation}
For a given displacement we could evaluate the overlap on the left
directly. The bound allows even a $\delta e$ that lines up with
$e_*/K_*$ everywhere.

\emph{The first factor is fixed by the matched fields.}
At matching radius $16\lp$, numerical evaluation of bounds from the
periodic Poisson solution gives $\|e_*\|_2/|\mathcal P_0|<3.4\times10^{-5}$
and $K_*>0.987$ throughout the mean-field region.\footnote{For this slightly sharper
version of \eqref{eq:eftprofilebounds}, multiply
$\Delta_5 h=c(\rho-1)$ by $h$ and integrate by parts. Since
$\avg h=0$, $\rho\ge0$ and $\avg\rho=1$,
$\|\nabla h\|_2^2=-c\avg{h\rho}\le c(-\min h)$.
Use this in place of $c(\max h-\min h)$ to bound the harmonics
varying along the shorter directions. The omitted pure-$x$ harmonics
and Bianchi correction enter as in \eqref{eq:eftprofilebounds}.}
The homogeneous potential gives $|\mathcal P_0|<1.763\sqrt D$ there,
where $D$ is the magnitude of the leading Casimir term at the chosen
$\phi$. Bounding $\|e_*/K_*\|_2$ by $\|e_*\|_2/\min K_*$, we obtain
an upper bound of $(3.4\times10^{-5})(1.763)\sqrt D/0.987
<6.08\times10^{-5}\sqrt D$ on the first factor.
The script \texttt{check\_classical\_forces.py} computes the Poisson
bounds. The script \texttt{check\_geometry.py} verifies the
homogeneous bound over the same region.

\emph{The second factor is bounded by the leading positive squares.}
As in \eqref{eq:efttoycost}, we collect these squares into a single
quadratic form $\mathcal C_{\rm ref}[\delta\chi]$ for the same
displacement. In the positive square of \eqref{eq:eftactualbulksquare},
for example, we take the leading values $1$ and $\mathcal P_0$ of
the coefficients $1/K_*$ and $\mathcal P_*/K_*$. This gives
$\|\delta e\|_2^2/4$. To see how this fits into the sum, let us
identify the fields in the other squares.

The first two squares measure spatial gradients of metric
perturbations. Factor $K^{2/3}$ out of the transverse metric and
$K^{-1/3}$ out of the metric parallel to the OM5. In the mean frame
write the remaining unit-determinant metric factors as
$\exp(2b_\perp)$ and $\exp(2b_\parallel)$, respectively.
Thus $\delta b_\perp$ changes the shape of the $(x,y,u,v,z)$ metric.
$\delta b_\parallel$ changes the $(t,s)$ metric, with a compensating
common rescaling of the four external directions to keep the parallel
determinant fixed. The gradient $\nabla_0$ differentiates these
perturbations along $(x,y,u,v,z)$ in the unwarped mean frame.

The remaining squares group the internal $G_4$ components by the
number of indices along the wrapped $(t,s)$ torus. With zero such
indices, we vary $Y_4+*_5\dd K$ from \eqref{eq:fiducialselfsquare},
including the change of the transverse Hodge star with the metric.
With one, we vary the mismatch $e$ in
\eqref{eq:fiducialweightsquare}, including the changes of flux,
circle curvature and orthonormal frame in $\delta\mathcal P_i$.
With two, we vary the transverse two-form $\mathcal Z_2$ multiplying
$e^1\wedge e^2$ in $G_4$. It vanishes on the matched fields.

Using rms norms in the unwarped mean frame, we obtain
\begin{equation}
\begin{aligned}
 \mathcal C_{\rm ref}[\delta\chi]
 &=\tfrac12\|\nabla_0\delta b_\perp\|_2^2
   +\tfrac12\|\nabla_0\delta b_\parallel\|_2^2\\
 &\quad +\tfrac14\|\delta(Y_4+*_5\dd K)\|_2^2
   +\tfrac14\underbrace{\sum_{i=1}^2
       \|\delta\mathcal P_i-(\mathcal P_0)_i\,\delta K\|_2^2}
       _{\|\delta e\|_2^2}
   +\tfrac14\|\delta\mathcal Z_2\|_2^2 .
\end{aligned}
\label{eq:eftbulkstepnorm}
\end{equation}
\end{subequations}
We take the variations at the matched fields, subject to the
linearized Bianchi identity and fixed flux periods, with gauge
directions removed. Here $\delta e$ is the change in the mismatch
\emph{between configurations}. No spatial derivative acts on $e$.
Since its square contributes to the sum with coefficient $1/4$,
$\|\delta e\|_2/2\le\sqrt{\mathcal C_{\rm ref}}$ for every allowed
$\delta\chi$.

To express the result in the energy units of
Table~\ref{tab:eftwellchanges}, let $E_{\rm ppm}=10^{-6}D(\phi)$
be one ppm of the leading Casimir magnitude at these mean fields
($10^{-6}\mathcal D$ with the common Weyl factor restored).
Multiplying the two bounds in \eqref{eq:eftclassicalmismatchslope} gives
\begin{equation}\label{eq:force-overlap-estimate}
 \left|\avg{\frac{e_*\cdot\delta e}{2K_*}}\right|
 \le 6.08\times10^{-5}\sqrt D\,\sqrt{\mathcal C_{\rm ref}}
 \le 0.061\,\sqrt{E_{\rm ppm}\,\mathcal C_{\rm ref}} .
\end{equation}
Thus, for example, if the leading squares sum to one ppm of $D$,
this part of the tadpole contributes at most $0.061$ ppm in magnitude.

All the remaining bounds on the linear bulk energy change carry
the same factor $\sqrt{E_{\rm ppm}\,\mathcal C_{\rm ref}}$.
We give the coefficients of this factor. To finish bounding
$\delta E_{\mathcal P}$, consider the other two terms of
\eqref{eq:eftclassicalslopesplit}.
\begin{itemize}
 \item The second term contains two powers of the starting mismatch
 $e_*$. Using its peak and rms values and the Bianchi bound on
 $\|\delta K\|_2$ gives a coefficient below $0.000003$.
 We use $0.066$ for the first two terms
 together.
 \item The last term comes from the local frame and Hodge star as
 explained above. Using the change in the circle one-forms in
 \eqref{eq:fiducialmetricadjustment} and the rms variation of the
 fitted flux and curvature gives a coefficient below $0.045$.
 We round up to $0.050$.
\end{itemize}

Two other terms exert a force on the bulk metric. The wall magnetic
energy varies with the induced metric (wall stress). Also, varying
the Einstein-frame factor $I^{-2}$ gives a fractional change
$-2\delta I/I$, as in \eqref{eq:eftwarp}. To bound these contributions we
integrate the corresponding weights against the test perturbation.
For a weight $w$ and a bulk wave $\psi$ of mean zero, the constant
part drops out. With $k=2\pi/X$ the momentum gap, we have
\begin{equation}
 |\avg{w\psi}|=|\avg{(w-\avg w)\psi}|
 \le \|w-\avg w\|_2\,\|\nabla\psi\|_2/k .
 \label{eq:eftclassicalforceoverlap}
\end{equation}
The Poisson profile bounds the variation of the weight.
Equation~\eqref{eq:eftbulkstepnorm} and the Bianchi identity bound
the gradient of the wave.
On the wall we also bound the wave's wall mean, which can be nonzero.
Adding the bounds on the absolute contributions at radius $16\lp$,
we obtain the coefficient for the bulk tadpole,
\begin{equation}
 \underbrace{0.066+0.050}_{\text{flux and curvature}}
 +\underbrace{0.020}_{\text{wall stress}}
 +\underbrace{0.021}_{I^{-2}}=0.157 .
 \label{eq:eftclassicalforcesparts}
\end{equation}
The sum is conservative even if the largest contributions come from
different directions. We have included the stress of the fixed wall
field on the varying bulk metric. We will allow the wall gauge field
itself to move after completing the bulk estimate.

\paragraph{Bounding the classical bulk Hessian.}
How much of $\mathcal C_{\rm ref}[\delta\chi]$ is guaranteed to
survive in the actual quadratic energy? Return to the first term
of \eqref{eq:eftactualbulksquare}. Using
$\mathcal P_*/K_*=\mathcal P_0+e_*/K_*$ we can compare it directly
with the corresponding square in \eqref{eq:eftbulkstepnorm},
\begin{equation}
 \underbrace{\tfrac14\avg{|\delta e|^2}}_{\text{leading square}}
 \qquad
 \underbrace{\tfrac14\avg{\frac{1}{K_*}
    \left|\delta e-\frac{e_*}{K_*}\delta K\right|^2}}
             _{\text{square in the classical Hessian}} .
 \label{eq:eftreferencebulksquare}
\end{equation}
For $\delta K=0$ the toy argument applies directly. The second
square is at least $1/1.005$ times the first. When $K$ varies too,
$\delta e$ can be partly canceled by $(e_*/K_*)\delta K$.
To limit this cancellation we use the other positive squares and
the linearized Bianchi identity to bound $\delta K$. We thus
compare the \emph{total} classical quadratic cost of the step
to the \emph{sum} $\mathcal C_{\rm ref}[\delta\chi]$.
For the longer neutral bulk waves, we bound how far this
ratio can fall below one in three steps.
\begin{enumerate}
 \item At the matched fields, restoring the spatially varying weights
 in the squares and including the mismatch correction illustrated
 above can lower the ratio by at most about $0.014$.
 \item The term involving $\delta^2\mathcal P$ in
 \eqref{eq:eftactualbulksquare} can lower it by at most about $0.0175$.
 \item We need the bound to hold as the profiles move toward their
 minimum. Keeping the reference cost fixed, we bound how much the
 classical quadratic coefficient can change throughout the tested
 displacements. For example, we bound the change in a metric factor
 multiplying a squared gradient pointwise and multiply by the mean
 squared gradient. The estimated further loss is at most $0.0285$.
\end{enumerate}
Subtracting all three upper estimates gives
$1-0.014-0.0175-0.0285=0.940$, even if different waves give the
largest losses in different terms. Including the smaller effects of
the metric dependence of the wall energy and of the Einstein
normalization gives the conservative lower estimate $0.936$.

\emph{How can we check these losses?}
The first two require bounds on the change in $K$ and on the
changes in flux and circle curvature, even when the latter nearly
cancel each other in $\delta\mathcal P$. The linearized Bianchi
identity relates those changes. For example, it gives
$\|\nabla_0\delta K\|_2\lesssim2.033\sqrt{\mathcal C_{\rm ref}}$.
Since $\delta K$ has zero mean, dividing by the smallest nonzero
wave number $k=2\pi/X$ bounds $\|\delta K\|_2$.
Parts~4 and~5 of \texttt{Methods.md} give the two inequalities
for these norms and show how they limit each loss. The script
\texttt{check\_stiffness.py} evaluates them using the profile
bounds above.
At matching radius $16\lp$ it gives losses below $0.01283$
and $0.01546$, respectively.

For the third loss we need to know how much the Hessian can change
\emph{between} the starting fields and the edge of the allowed
displacements. Expand the metric factors and inverse powers of $K$
in the energy. Bound the absolute values of the coefficients by
using the largest allowed field amplitudes and rms gradients.
Take two derivatives of this series and subtract those same
derivatives at zero displacement. Only cubic and higher terms
in the energy contribute to the difference. Since the bounding
series has nonnegative coefficients, evaluating the difference
at the largest amplitudes bounds it everywhere inside.
In \texttt{check\_motion.py} we keep the four contributions
to \eqref{eq:eftbulkstepnorm} separate (combining the two metric
gradients). For the bulk half-Hessian the largest eigenvalue of
the resulting bound is below $0.02525$ at $16\lp$. The code
differentiates the stated bounding series. Its coefficients,
including the bounds that convert rms gradients to peak amplitudes,
are analytic inputs. We use $0.0285$ in the estimate above.

\paragraph{The two bounds together.}
Let $J_{\rm cl}$ and $H_{\rm cl}$ denote the first and second
derivatives of the two-derivative energy $E_{\rm cl}$ with respect
to the bulk profiles. Write $\chi=0$ for the matched profiles and
keep $\phi$, $p=0$ and the wall connection fixed. For any allowed
displacement $\delta\chi$ in this sector, put
$\mathcal C_{\rm ref}=\mathcal C_{\rm ref}[\delta\chi]$ as in
\eqref{eq:eftbulkstepnorm}. At matching radius $16\lp$ we obtain
the two bounds of the form illustrated in \eqref{eq:efttoybounds},
\begin{equation}
 \underbrace{|J_{\rm cl}(0)\cdot\delta\chi|
       \lesssim 0.157\,\sqrt{E_{\rm ppm}\,\mathcal C_{\rm ref}}}
       _{\text{tadpole at the matched fields}}
 \qquad
 \underbrace{\tfrac12\,\delta\chi^T H_{\rm cl}(\chi)\,\delta\chi
       \gtrsim 0.936\,\mathcal C_{\rm ref}}
       _{\text{stiffness throughout the tested range}} .
 \label{eq:eftclassicalstiffness}
\end{equation}
On the right we bound the Hessian at every point $\chi$ along the step,
keeping the displacement $\delta\chi$ and its leading cost fixed.
By Taylor's theorem the finite energy change is the initial linear
term plus half the Hessian contracted twice with $\delta\chi$ at
some intermediate point. This is why we need the stiffness bound
all along the step.

\emph{How far can the energy fall?} In any allowed bulk direction,
a \emph{unit step} is the displacement for which the reference cost
\eqref{eq:eftbulkstepnorm} equals $E_{\rm ppm}=10^{-6}D(\phi)$.
This choice just sets the scale of the signed amplitude $\tau$.
We need not evaluate the energy at $\tau=1$. For a displacement
$\delta\chi$ of amplitude $\tau$, we have
$\mathcal C_{\rm ref}[\delta\chi]=\tau^2 E_{\rm ppm}$, and
$s=|\tau|$ measures the displacement in these units
(Sec.~\ref{sec:eftchange}). Allowing for either sign of the tadpole
term, we obtain from \eqref{eq:eftclassicalstiffness}
\begin{equation}
 \frac{E_{\rm cl}(\delta\chi)-E_{\rm cl}(0)}{E_{\rm ppm}}
 \ \gtrsim\ -0.157\,|\tau|+0.936\,\tau^2
 \ \ge\ -\frac{0.157^2}{4(0.936)} .
 \label{eq:eftclassicalbulkchange}
\end{equation}
In the last inequality we minimize the \emph{quadratic lower bound}
over $\tau$. This limits the classical energy drop in any of these
bulk directions to about $0.0066$ ppm within the tested range,
without having to find the actual tadpole shift.
The choice of units for $\tau$ drops out.\footnote{For a bound
$-J|\tau|+Q\tau^2$, using $\tau'=2\tau$ halves $J$ and quarters $Q$,
leaving $J^2/(4Q)$ unchanged. Changing the relative weights of the
fields in the sum of squares can affect how tight the bounds are.}

The $27$ ppm estimate in Table~\ref{tab:eftwellchanges} uses the
same reasoning with the warp response, wall field variations and
EFT corrections included. We carry the \emph{force and stiffness}
bounds into that calculation and recompute the energy drop.
The $0.0066$ ppm thus illustrates the classical bulk estimate and
is not added separately to the table.

\paragraph{Bounding the warp response and the motion of the wall fields.}
We now ask how much more the energy can fall when we let the
wall gauge field move, and how much it can rise when we impose
the warp constraint. These are the two sides of
\eqref{eq:eftwarpcomparison}. For each we need the initial
slope and the stiffness throughout the displacement range.

Using the unit step defined just before \eqref{eq:eftclassicalbulkchange},
we measure a bulk displacement by $s=\sqrt{\mathcal C_{\rm ref}/E_{\rm ppm}}$,
with $\mathcal C_{\rm ref}$ given by \eqref{eq:eftbulkstepnorm}.
For the independent warp variation $p$ and a change $\delta A$ in
the wall connection, we use the analogous measures
\begin{equation}\label{eq:warp-amplitude-norm}
 s_p=\frac{\|\nabla_0 p\|_2}{\sqrt{E_{\rm ppm}}},\qquad
 r=\sqrt{\frac{2g_b}{Z}}\,
     \frac{\|\nabla_A\delta A\|_{2,\rm wall}}{\sqrt{E_{\rm ppm}}}.
\end{equation}
Here $\nabla_A$ uses the background connection and the wall norm
is the rms on the wall. We keep the mean fields fixed and remove
gauge directions. In these units, with energy in ppm of $D(\phi)$,
$Q$ denotes the quadratic coefficient, half the second derivative
along a unit step.

\emph{The warp.} The slope in $p$ vanishes at the constrained solution.
To bound the energy increase we need the slope at the matched
fields $(\chi,p)=(0,0)$. Varying the weight $(1+p)^2$ of the
bulk and wall squares and the Einstein normalization $I^{-2}$
gives respective bounds of $0.021$ and $0.015$ per unit $s_p$.\footnote{At matching radius $16\lp$, the bulk
flux--curvature energy density in units of $|\mathcal P_0|^2/4$
is $(1+f(x))^2/K_*$, with $f$ the fit of Sec.~\ref{sec:sourced-fields}.
The rms departures of this weight and its wall counterpart from
unity are bounded by $0.0046$. The variation of $I$ pairs the
mean-zero $p$ with $K_*-1$, whose rms is below $0.00376$.}
The magnitude of the classical warp slope is thus bounded by $0.036$.
The external warp gradient gives $Q=-3/2$ to leading order
at fixed internal metric (Sec.~\ref{sec:sourced-fields}).
Including the other classical terms, we use $Q\lesssim-1.484$
throughout the tested range. This negative sign makes the
stationary warp a local maximum at fixed internal fields.

\emph{The wall gauge field.}
A single step $\delta A$ changes both the wall magnetic field
and the bulk flux required by the wall condition.
\begin{itemize}
 \item On the wall, the first variation pairs $\delta F$ with
 $F_*/K_*$. At fixed flux periods the constant part gives zero.
 The remainder is small because the fitted magnetic field $F_*$
 follows the wall average of $K_*$ at each $x$. The resulting
 slope is below $0.020$ at matching radius $16\lp$. We round up to $0.026$.\footnote{The magnetic square
 includes the wall term obtained from the Bianchi identity in the
 tension integral. It uses the anti-self-dual part of $F$ in the
 four wall directions transverse to the OM5. The Poisson sum bounds
 the rms departure of $K_*$ from its wall average at fixed $x$ by
 $3.31\times10^{-6}$. We also include the change of frame in
 \eqref{eq:fiducialmetricadjustment}.}
 \item In the bulk, \eqref{eq:HWwallperiod} requires
 $\delta C_3|_{\rm wall}=2g_b\,\tr(\delta A\wedge F_*)$
 up to an exact form. We extend this change into the bulk and
 insert the induced $\delta G_4$ in \eqref{eq:eftactualbulkslope}
 at fixed metric. Its overlap with the background gives a slope
 below $0.040$.\footnote{For a unit wall step we bound the
 rms induced flux by $0.00354\sqrt{E_{\rm ppm}}$. The spatial average of its projection
 along the homogeneous $\mathcal P_0$ vanishes before the fit of
 Sec.~\ref{sec:sourced-fields} and is at most $0.010$ times this
 bound after the fit. Pairing with $\mathcal P_*/(2K_*)=
 (\mathcal P_0+e_*/K_*)/2$ gives a slope bounded by
 $(10^3/2)(1.763)(0.00354)(0.010+3.4\times10^{-5}/0.987)<0.040$.}
\end{itemize}
The wall magnetic square and the accompanying bulk flux give
$Q\gtrsim0.892$ at the matched fields. Allowing for a reduction
of up to $0.0441$ as the fields move gives $Q\gtrsim0.847$.

For a joint bulk and warp step of size $\sqrt{s^2+s_p^2}$,
Cauchy--Schwarz combines the two slopes in quadrature. The two
wall contributions act on the \emph{same} $\delta A$, so we use
their sum. Rounding up gives the classical slope
bounds we will use,
\begin{equation}\label{eq:short-mode-slope-estimates}
 \begin{aligned}
 \text{Bulk including warp}\quad &\sqrt{0.157^2+0.036^2}<0.162<0.20,\\
 \text{Wall}\quad &0.026+0.040=0.066<0.07 .
 \end{aligned}
\end{equation}
The script \texttt{check\_classical\_forces.py} evaluates the
Poisson and frame bounds at $16\lp$ over the mean-field region
and combines them with the bounds on trial fields, wall values
and induced flux listed in \texttt{Methods.md}. The radius test
in Sec.~\ref{sec:eftchange} concerns the classical starting energy.
For variations of the fields the same change of regulator can be
made by solving the Poisson equation for the change in $K$ in the
varied transverse metric. If the change in $K$ is $\eta$, we
change $Y_4$ by $-*_5\dd\eta$ in that same metric.
This preserves the transverse square. The numerical force and
stiffness checks here use $16\lp$.

\paragraph{Corrections to the slopes and stiffnesses.}
A correction can be small at the matched fields and still vary
rapidly as the fields move. Table~\ref{tab:eftwellchanges} gives
energy estimates. Here we need estimates of the first and second
variations of the same interactions. Table~\ref{tab:eftderivatives} summarizes them.
Long and short refer to \emph{internal} momenta below and above
about $0.12/\lp$ within the same $(t,s)$-independent sector.
\begin{center}
\begin{minipage}{\linewidth}
 \centering
 \small
 \setlength{\tabcolsep}{3.5pt}
 \begin{tabular}{@{}lrrrrrrr@{}}
 \toprule
 &\multicolumn{2}{c}{Long-wave slope}
 &\multicolumn{2}{c}{Short-wave slope}
 &\multicolumn{3}{c}{Quadratic loss}\\
 \cmidrule(lr){2-3}\cmidrule(lr){4-5}\cmidrule(l){6-8}
 Contribution & Bulk & Wall & Bulk & Wall & Bulk & Wall & Mixed\\
 \midrule
 Local HW interactions &1.000&.045&1.260&.060&.035&.012&.009\\
 OM5 tidal response &.150&.042&.220&.023&.026&.003&.007\\
 Bulk one loop &1.440&.056&1.300&.031&.020&.007&.008\\
 Wall one loop &.560&.380&1.290&.200&.015&.016&.015\\
 Higher loops &1.150&.490&.770&.160&.026&.028&.022\\
 Local operators and thresholds &.190&.030&.760&.030&.007&.004&.003\\
 Low 4d loop momenta &.170&.110&.190&.012&.002&.022&.004\\
 Normalization and other &.014&.012&.016&.013&.002&.002&.002\\
 \midrule
 Combined estimate &4.674&1.165&5.806&.529&.133&.094&.070\\
 \bottomrule
 \end{tabular}
 \captionof{table}{{Rounded EFT estimates of upper bounds} on the magnitudes of the extra slopes and
 adverse changes in the quadratic coefficients, in ppm per unit
 step and per unit step squared, respectively. The bulk slopes
 include $p$. The last three columns concern the longer waves with
 the shorter waves held fixed. The bulk loss can reduce either the
 physical stiffness or the magnitude of the negative warp curvature.
 The mixed loss bounds the change in the bulk--wall coupling.
 The low four-dimensional momentum row covers both bulk and
 wall loops, evaluated at stationary profiles.}
 \label{tab:eftderivatives}
\end{minipage}
\end{center}

\emph{Wall loop.}
Changing a metric or gauge profile changes the lengths of winding
paths or the transport of fields around them. We vary the loop
energy once for the slope and twice for the quadratic coefficient,
keeping the cancellations among polarizations described in
Sec.~\ref{sec:eftchange}.\footnote{One surviving scalar coupling
is $-R_T-|i_nG_4|^2/2$, where $R_T$ is the intrinsic wall scalar
curvature and $i_n$ contracts with the unit normal. It equals
$K^{\rm ext}_{ab}K_{\rm ext}^{ab}-(\operatorname{tr}K^{\rm ext})^2
-|G_{4,T}|^2/2$ up to the leading normal Einstein equation.
Here $K^{\rm ext}$ is the extrinsic curvature and $G_{4,T}$ the
tangential flux. To use this identity for trial profiles, we make
a field redefinition in the loop functional and retain the induced
boundary and contact terms.}
For the leading translation and rotation contributions,
\texttt{wall\_recipe.py} numerically integrates the heat-kernel
estimates. It gives about $8.12$ ppm for the energy and $0.280$
and $0.160$ for the long-wave bulk and wall slopes. Including
the other interactions and the estimated uncertainty gives
$23$ ppm in Table~\ref{tab:eftwellchanges} and the slopes
$0.56$ and $0.38$ in Table~\ref{tab:eftderivatives}.

{For a force we vary the gauge field once. In the same example
the short-wave slope is about $0.024+2.525\,p_A$, where $p_A$
bounds the peak of one variation at unit gradient norm in
the supplement's normalization. The broad peak $0.100$ used
to test two variations gives $0.277$. For the original short
gauge waves, Cauchy--Schwarz and the sum of $1/|k|^2$ over
the allowed momenta give $p_A<0.032$, hence a slope below
$0.105$. Throughout the profile range, we assume that the
same peak bound applies with the path and color weights of
a single insertion and that the remaining contributions to
the slope fit within $0.095$. This gives
the $0.200$ entry. We retain the broader test for the Hessian
(\texttt{Physical.md}, \texttt{check\_short\_packets.py}).}

\emph{OM5 tidal response.}
Does the $4$~ppm estimate for the energy shift on the matched fields
(Table~\ref{tab:eftwellchanges}) also bound the change in stiffness?
To see why we need a separate check, consider one component $\mathcal T$
of the incident tide, for example a second derivative of the regular
part of $K$ at the plane. Let $\mathcal T_*$ be its value on the
matched fields and $\delta\mathcal T$ its linear change under a bulk
perturbation. A local interaction with response coefficient $c_{\rm T}$
illustrates the point \cite[Sec.~2]{BraneEFT},
\begin{equation}
 \tfrac12 c_{\rm T}(\mathcal T_*+\delta\mathcal T)^2
 =\underbrace{\tfrac12 c_{\rm T}\mathcal T_*^2}_{\text{starting energy}}
 +\underbrace{c_{\rm T}\mathcal T_*\,\delta\mathcal T}_{\text{tadpole}}
 +\underbrace{\tfrac12 c_{\rm T}(\delta\mathcal T)^2}_{\text{quadratic energy}} .
 \label{eq:omtidalresponse}
\end{equation}
A weak background tide suppresses the first two terms. The last
depends only on the tide \emph{produced by the perturbation}.
The classical squares of Sec.~\ref{sec:sourced-fields} do not
fix the sign of $c_{\rm T}$.%
\footnote{Duality determines certain gravitational Wess--Zumino
couplings, including one for an OM5 wrapped on a two-torus
\cite{OM5Curvature,OM5WrappedCurvature}. For examples of how
scattering and duality constrain other local orientifold couplings
see \cite{OPlaneScattering,OPlaneNSNS}. These results leave the
tidal energy coefficient in \eqref{eq:omtidalresponse} undetermined.}
To bound how much stiffness we could
lose, we therefore ask how large $|\delta\mathcal T|$ can be for
a unit bulk step. We count the Fourier modes that can add
coherently at the plane. The mode count follows from the geometry.
The coefficients of the local interactions are EFT estimates
from source matching and power counting. Including the flux
response, we estimate a loss of about $0.001$ in the bulk
quadratic coefficient at resolution $0.12/\lp$ and about $0.018$
when shorter waves reaching the plane are included. We use $0.026$
in the table. The file \texttt{check\_sources.py} computes the
mode count and shows separately which estimates of the local
couplings and of short-wave amplification give these two losses.

\emph{Higher loops.}
Of the estimated $69$~ppm in energy, $35$ comes from diagrams with wall
lines and $34$ from bulk diagrams alone. To estimate the forces and
stiffnesses, we vary the propagators and interaction vertices once and
twice, respectively. For example, reflected bulk propagation contributes
about $13$~ppm. For a unit long-wave bulk displacement in the
normalization of Table~\ref{tab:eftderivatives}, summing the fractional
changes of the three propagators gives an estimated weight of $0.0147$.
One insertion then gives a slope of order $13(0.0147)\simeq0.19$, and
two give a quadratic coefficient of order $13(0.0147)^2/2\simeq0.0014$.
Including the other diagrams and allowing for uncertainty in the power
counting, we estimate a total long-wave bulk slope of $0.62+0.53=1.15$
and a loss of stiffness of $0.018+0.008=0.026$, with the wall diagrams
listed first. For shorter waves we count the momentum carried by the
perturbations explicitly, since a wall vertex can absorb normal momentum.
A reader supplied in the supplementary materials gives the corresponding
estimates for all columns of Table~\ref{tab:eftderivatives} and tests
their sensitivity (see \texttt{Higher.md} and \texttt{Boundary.md}).

The script \texttt{force\_and\_stiffness\_inputs.py} sums the EFT
estimates in Table~\ref{tab:eftderivatives}. The bulk loss of $0.133$ leaves
a physical coefficient of at least $0.936-0.133=0.803$ and
a warp coefficient of at most $-(1.484-0.133)=-1.351$.
For the wall we have at least $0.847-0.094=0.753$.
For bulk--wall mixing, the classical bound on the magnitude of
the coupling is $0.014$. This covers mixing from the wall
stress and the induced bulk flux, including the change in the
coupling over the displacement range.
Including corrections gives $0.014+0.070=0.084$.

\paragraph{How much can the shorter waves readjust?}
At fixed longer waves we estimate the stationary response of the
shorter waves perturbatively, using the matched source conditions.
We set aside
the loop energy from low \emph{four-dimensional} momenta until
we have found the stationary profiles. Keeping that row in the sums of Table~\ref{tab:eftderivatives}
only enlarges our estimates of forces and losses of stiffness.

Adding the classical slopes to the short-wave columns gives
$5.806+0.20=6.006$ for bulk including warp and
$0.529+0.07=0.599$ for the wall. We also include the forces
exerted by the longer waves anywhere in their tested ranges.
Balancing the drive against the restoring force gives displacement
estimates of $4.695$ and $0.5683$.\footnote{For a drive $J$ and
a cost $Qs^2$, the stationary displacement is $J/(2Q)$. The bulk and
wall estimates before rounding are, respectively,
\begin{equation}\label{eq:short-mode-displacement-check}
 \begin{aligned}
 &(6.006/2+0.174\cdot6.70+0.028\cdot1.60+0.014\cdot0.85)/0.90,\\
 &(0.599/2+0.0035\cdot6.70+0.037\cdot1.60+0.014\cdot7.00)/0.845 .
 \end{aligned}
\end{equation}
Each product is a coupling times a displacement limit. These
limits for bulk including warp and for the wall are $6.70,1.60$
for longer waves and $7.00,0.85$ for shorter waves. The denominators
are the leading short-wave restoring coefficients. The products in the numerators use couplings
averaged along the longer-wave displacement at zero short-wave amplitude.}
Interactions not yet included explicitly, such as repeated scattering
at the HW wall or the response of an OM5 core to incident fields,
could increase these displacements. Even allowing a $34\%$ increase
based on EFT power counting, both stay inside their tested limits,
\begin{equation}
 \begin{aligned}
  \text{Bulk including warp}\qquad &1.34\times 4.695  < 6.30  < 7.00,\\
  \text{Wall}\qquad                &1.34\times 0.5683 < 0.762 < 0.85 .
 \end{aligned}
 \label{eq:eftshortwavedisplacements}
\end{equation}

{Before rounding, the higher-loop gauge slopes for long and
short waves are $0.491$ and $0.163$, respectively. Using them gives a short gauge displacement
below $0.764$ and leaves the energy bounds below unchanged.
As a check, increase the one-loop short gauge slope from $0.200$
to $0.280$ in the units of Table~\ref{tab:eftderivatives}. To compute the initial force on the short waves
we vary only the long fields. Averaging the classical couplings
along this path gives upper estimates $0.0020$ and $0.0212$
in place of $0.0035$ and $0.037$ in
\eqref{eq:short-mode-displacement-check}. The full Hessian
estimates are unchanged. Even with this larger slope and the
$0.014$ allowance for subsequent motion in
\eqref{eq:eft-joint-radius}, the short gauge displacement
is below $0.786$. The short-wave allowance goes from $19.76$
to $19.81$ ppm, and the total still rounds to $279$ ppm.
In the separate $10\%$ sensitivity test with this larger slope
the displacement is below $0.846$ against a limit of $0.85$,
and the total rounds to $314$ ppm. This test varies the original
interaction and response estimates as specified in
\texttt{Assumptions.md}, keeping the short-wave floors,
added-sector inputs and charged and kinetic estimates fixed
(\texttt{check\_joint\_estimates.py}).}

\begingroup
It is useful to distinguish how much energy the short waves
save from how far they move. For example, let a long amplitude
$x$ couple to short physical amplitudes $y$ through
\begin{equation}\label{eq:eft-packet-drive}
  y^TQy+2x\,a^Ty .
\end{equation}
For positive $Q$, completing the square gives
\begin{equation}\label{eq:eft-packet-saving}
  y_*=-xQ^{-1}a,\qquad
  -\Delta V=x^2a^TQ^{-1}a=y_*^TQy_* .
\end{equation}
The energy saving thus measures the displacement weighted by
its restoring cost. If $Q\geq qI$ in the reference gradient
norm, then $q\|y_*\|^2\leq-\Delta V$.

Equation~\eqref{eq:eftshortwavedisplacements} estimates the
motion under the specified residual forces, allowing a $34\%$
increase over the leading response. We use this estimate
throughout the tested range of long profiles and as the forces
are turned on. For the energy and long-wave stiffness estimates
below, we use $\Lambda_{\rm short}=1.80/0.83$ to bound the inverse stiffness
between the particular forces and couplings entering those
estimates. Here $0.83$ is the leading coupled stiffness scale
with the warp equation reversed in sign. The factor $1.80$
allows for corrections to propagation and repeated scattering
from the sources.

We expect successively shorter waves to respond less to
comparable forces, owing to their increasing gradient cost.
The separate cutoff check reported in Sec.~\ref{subsubsec:kk-cutoff-check}
bounds the variation of the smallest positive curvature. To bound their
motion when additional fields vary, we also need to know what
it costs to excite an arbitrary combination of short waves.
We state that input explicitly below.
\par\endgroup

With the longer waves at their matched values, the
$J^2/(4Q)$ estimate of \eqref{eq:efttoydrop} bounds the magnitude
of the short-wave energy shift in ppm by
\begin{equation}
 \frac{{\Lambda_{\rm short}}}{4}\bigl(6.006^2+0.599^2\bigr)
 = 19.7516\ldots <19.76 .
 \label{eq:eftshortenergy}
\end{equation}

\paragraph{Do the longer waves still have positive stiffness?}
For a short physical wave of amplitude ${s_{\rm short}}$ coupled to a longer
wave of amplitude $s$, minimizing
$Q {s_{\rm short}}^2+2a s {s_{\rm short}}$ over ${s_{\rm short}}$ lowers the coefficient of $s^2$
by $a^2/Q$. How large can this loss be for a mixture of waves?

Each matrix entry below bounds a coupling such as $|a|$ between
longer waves (rows) and shorter waves (columns). In both, the
order is bulk including warp, then wall. Here we need couplings
throughout the displacement range. Their estimates by interaction
are listed in \texttt{force\_and\_stiffness\_inputs.py}.
\begin{equation}
 \underbrace{\begin{pmatrix}.120&.0044\\.0153&.059\end{pmatrix}}_{\rm classical}
 +\underbrace{\begin{pmatrix}.170&.071\\.071&.057\end{pmatrix}}_{\rm corrections}
 =\begin{pmatrix}.290&.0754\\.0863&.116\end{pmatrix}.
 \label{eq:eftlongshort}
\end{equation}
The Euclidean lengths $a_B$ and $a_A$ of the two rows of the sum
bound the coupling to any unit combination of shorter waves.
Using ${\Lambda_{\rm short}}$ for $1/Q$ in the example, we subtract the largest
loss from each restoring coefficient and add the largest possible
increase to the magnitude of the mixing,
\begin{equation}
 \begin{aligned}
 \text{Physical bulk}\qquad &0.803-{\Lambda_{\rm short}} a_B^2 \simeq 0.6083,\\
 \text{Wall}\qquad          &0.753-{\Lambda_{\rm short}} a_A^2 \simeq 0.7077,\\
 \text{Mixing magnitude}\qquad &0.084+{\Lambda_{\rm short}} a_B a_A \simeq 0.1780 .
 \end{aligned}
 \label{eq:eftreducedcosts}
\end{equation}
Rounding the diagonal coefficients down and the mixing magnitude up,
we bound the quadratic energy in ppm from below by
\begin{equation}
 0.6082\,s^2+0.7076\,r^2-2(0.1780)\,sr
 \ \gtrsim\ 0.47(s^2+r^2).
 \label{eq:eftreducedpositive}
\end{equation}
The smaller eigenvalue is $0.4731$ to four decimal places
($0.4732$ before rounding the entries). The warp coefficient remains negative, with magnitude at least
about $1.351-{\Lambda_{\rm short}} a_B^2\simeq1.156$. Solving the warp constraint
therefore adds a positive semidefinite term to the physical Hessian
(Sec.~\ref{sec:inhomogeneous}). The lower bound in
\eqref{eq:eftreducedpositive} holds for the constrained energy.

\paragraph{Is the stationary point inside the tested range?}
Positive stiffness alone does not tell us how far the longer waves
move. To bound their displacement we include the largest force
the shorter waves could exert anywhere in the ranges
\eqref{eq:eftshortwavedisplacements}. For example, the term
$2a s {s_{\rm short}}$ exerts a force of magnitude $2|a {s_{\rm short}}|$ on $s$. There is
no further term from $\dd {s_{\rm short}}/\dd s$ in the first derivative of
the energy, since ${s_{\rm short}}$ is stationary.

Let $J_B$ bound the drive on the longer bulk and warp waves
with the longer wall waves held at zero displacement. We add to
the initial slopes the forces from the first row of
\eqref{eq:eftlongshort}. For the wall, let $J_A$ include the
drive even from the displaced longer bulk waves. The wall slope
estimate $1.165$ in Table~\ref{tab:eftderivatives} already covers
the corrections as the fields move. We therefore add only the
\emph{classical} couplings to the wall force. This gives
\begin{equation}
 \begin{aligned}
 J_B &=0.20+4.674+2(0.290\cdot7.00+0.0754\cdot0.85)
       \simeq9.0622,\\
 J_A &=0.07+1.165+2(0.014\cdot6.70+0.0153\cdot7.00+0.059\cdot0.85)
       \simeq1.7371 .
 \end{aligned}
 \label{eq:eftlongforces}
\end{equation}

In this force balance the effect of the shorter waves is already
on the driving side. We therefore use the restoring coefficients
with the shorter waves held fixed. For bulk and warp together
we use the smaller of $0.803$ and $1.351$, and add to $J_B$
the largest force $2(0.084)(1.60)$ from the longer wall waves.
For the wall we use the classical $0.847$, since the change in
the wall force from all the corrections is already in $J_A$.
Dividing the maximum drive by twice the restoring coefficient
bounds the displacements at stationarity,
\begin{equation}
 \begin{aligned}
 \text{Bulk including warp}\qquad
 &\frac{J_B+2(0.084)(1.60)}{2(0.803)} < 5.82 < 6.70,\\
 \text{Wall}\qquad
 &\frac{J_A}{2(0.847)} < 1.03 < 1.60 .
 \end{aligned}
 \label{eq:eftlongdisplacements}
\end{equation}

At either displacement limit the restoring force exceeds the
drive. A step downhill in the physical fields and uphill in
$p$ therefore points inward. At finite EFT resolution this
gives an interior stationary point for the longer waves.\footnote{Project the
step onto the product of the two closed displacement balls.
This continuous map has a fixed point by Brouwer's theorem.
The inward force excludes a boundary fixed point, and in the
interior the step must vanish. Reversing the sign of the warp
equation cancels the mixed warp--physical derivatives in the
symmetric part of the linearization. The physical and sign-reversed warp
blocks are both positive. The linearization is therefore invertible
and the solution depends smoothly on $\phi$.}
By \eqref{eq:eftreducedpositive}, after imposing the warp
constraint we have a local minimum in the physical profiles.

\paragraph{How much does the energy change?}
Equation~\eqref{eq:eftshortenergy} bounds the energy shift from
adjusting the shorter waves alone. To bound the further change,
apply \eqref{eq:eftwarpcomparison} to the longer waves, keeping
the shorter waves stationary throughout.
\begin{itemize}
 \item \emph{Possible decrease.} Keep the long-wave part of
 $p$ at zero. Move the bulk profiles first and the wall profiles
 second. Along the first step the longer wall waves have yet to
 move, so $J_B$ suffices. Along the second, $J_A$ already allows
 for the displaced bulk fields. Imposing the remaining warp
 constraint can only raise the energy.
 \item \emph{Possible increase.} Keep the longer physical
 profiles at their matched values and solve for the long-wave
 part of $p$. The slope bound $J_B$ also covers a pure warp
 variation. Relaxing the physical profiles can only lower this
 constrained energy.
\end{itemize}
Why can we use coefficients larger than the $0.47$ in
\eqref{eq:eftreducedpositive}? There we tested every mixture of
fields. Here we bound the energy along each step separately.
For example, on the first bulk step the energy slope in ppm
is at least $2(0.803)s-J_B$, since $J_B$ already includes the
largest adverse force from the shorter waves. Integrating from
zero to $s$ gives a lower bound $0.803\,s^2-J_B s$ on the change.
Completing the square on each step gives, in ppm,
\begin{equation}
 \begin{aligned}
 \text{Decrease}\quad &\lesssim
 \frac{J_B^2}{4(0.803)}+\frac{J_A^2}{4(0.847)}\simeq26.46,\\
 \text{Increase}\quad &\lesssim\frac{J_B^2}{4(1.351)}\simeq15.20 .
 \end{aligned}
 \label{eq:eftlongenergy}
\end{equation}
These are the two ends of one interval. Rounding up the larger
magnitude gives the single $27$ ppm entry in
Table~\ref{tab:eftwellchanges}.

\emph{Loops at low four-dimensional momentum.}
We now turn on these bulk and wall loop terms continuously.
Their derivative bounds in Table~\ref{tab:eftderivatives} keep
the solution stable and inside the tested ranges. At stationarity
the first variations in $\chi$ and $p$ vanish, so the derivative
of the energy with respect to the strength of the interaction
comes entirely from the explicit loop term. Integrating along
this family of solutions gives the separate $7$ ppm estimate.
We count this energy only once in Table~\ref{tab:eftwellchanges}.

\paragraph{Extending the stability test.}
\hypertarget{eft:extension}{So far} the profiles have been independent
of $t$ and $s$ and neutral under both wall generators $V_m$ and $H_m$.
Can the remaining modes destabilize this minimum?

First add the remaining modes neutral under $V_m$. These include
waves with momentum along $t$ or $s$, with a gap of order
$0.011/\lp$, and wall fields charged under $H_m$. Approximate
conservation of torus momentum and of $H_m$ charge suppresses
their tadpoles. Violations require propagation around paths
of length at least about $3800\lp$ or semiclassically suppressed
effects.

\begingroup
\paragraph{Restoring cost of a short-wave packet.}
At fixed longer profiles, consider the original neutral sector
in the band $0.12<|k|\lp\leq0.36$. Write $G=u^2+v^2$ for the
reference quadratic cost, with $u^2$ the bulk gradient and flux
contribution and $v^2$ the wall gauge contribution. For example,
the integrated gradient cost of a metric perturbation contains
$\sum_k |k|^2|\delta g_k|^2$. Choosing the phases to concentrate the
wave at a source leaves this sum unchanged. The question is
how much the interactions there can subtract from it.

The weak ambient fields help explain the small residual forces.
For the stiffness there is one more check. Expanding a tidal
interaction proportional to $\mathcal T^2$, with $\mathcal T$ the incident tide, gives a force
proportional to $\mathcal T\,\delta\mathcal T$, but also a
quadratic term proportional to $(\delta\mathcal T)^2$.
The latter retains the derivative suppression and the small
overlap with the OM5, even when the incident waves add
coherently. It requires no background tide. Likewise, two
short waves can carry opposite tangential momenta at a wall.
We therefore estimate their quadratic interactions directly.

Here is a scale check over the well. In units of $u^2$, start
with the bulk restoring coefficient $0.90$. Allow adverse
contributions of $0.106$ from the HW interactions, $0.063$
from the regular OM5 response and $0.230$ from loops. This
leaves
\begin{equation}\label{eq:eft-packet-bulk}
  0.90-0.106-0.063-0.230=0.501 .
\end{equation}
The HW estimate includes $0.023$ from the leading matched
interactions and $0.083$ from higher derivatives. The OM5
estimate includes $0.039$ from the tide and a further $0.024$
allowance for incident flux. These source estimates use the
matched coefficients and allow a factor
$(|k|\lp/0.50)^2$ for each additional pair of derivatives.
We reserve a further $0.001$ in each of the bulk and wall coefficients for induced flux.
After the wall losses and the bulk--wall mixing estimated in
\texttt{Short-packets.md}, the comparison is
\begin{equation}\label{eq:eft-packet-estimate}
  Q_{\rm est}\geq
  0.500u^2-0.120uv+0.770v^2
  \geq 0.487\,G .
\end{equation}
The last inequality follows by subtracting $0.487\,G$ and
checking that $0.013\times0.283>0.060^2$.

\emph{Quantitative EFT assumption.}
For the full original short-wave sector, before adding the
mixing corrections below, we assume throughout the tested
region that
\begin{equation}\label{eq:eft-packet-floor}
  Q_{\rm short}\geq 0.28\,G
\end{equation}
for every physical packet, and a negative quadratic cost of
magnitude at least $0.28u^2$ for a pure warp variation in
its bulk norm. This leaves
room for a further adverse contribution of $0.207\,G$
beyond the estimates just given. The main uncertainties are
source interactions involving other polarizations or normal
derivatives, and the loop response to two short variations.
Local supersymmetry, the absence of an additional light
source mode and the weak perturbation of the matched sources
motivate this assumption. They do not fix the numerical
fraction $0.28$.

For the added $V_m$-neutral sector, let $u^2$ and $v^2$
denote its bulk and wall reference costs. Before including
the mixing corrections below, we assume that every short
physical packet in this sector has quadratic cost at least
\begin{equation}\label{eq:eft-added-packet-floor}
  \frac{0.765}{1.82}\,u^2+\frac{0.890}{1.64}\,v^2 .
\end{equation}
For a pure short-wave warp variation in this sector, we
assume the same bulk bound on the magnitude of its negative
quadratic energy. We apply both sectors' bounds and the
mixing estimates in the same reference norms throughout
the tested region.

Why a separate estimate here? Approximate momentum conservation
suppresses the force on a single wave with nonzero fibre momentum.
Two waves with opposite momenta can still couple in the Hessian.
The frame and flux estimates in part~8 of the supplement give
classical bulk and wall coefficients of at least $0.765$ and
$0.890$, respectively. Thus \eqref{eq:eft-added-packet-floor}
asks that we retain about $55\%$ and $61\%$ of these costs in
the combined short-wave form. The gradient energy and weak
interactions with the matched sources motivate this estimate.
We assume it for all allowed polarizations and superpositions,
including their bulk--wall mixing. We also use the
long--short couplings of part~8 of the supplement and the
losses in \eqref{eq:eftextendedcost} as EFT estimates throughout
the readjustment at each choice of mean fields and angles.

\paragraph{Letting all the neutral fields readjust.}
Let $X$ and $Y$ be the reference norms of the original and
added variations, respectively, each including long and short
waves. For the joint estimate these norms include the
independent warp. $Q_{\rm joint}$ is half the symmetric
quadratic form of the stationarity equations' Jacobian after
reversing the warp rows. Using the short-wave bound above, the couplings in
\eqref{eq:eftlongshort} and the corresponding EFT estimates
for the added sector, the separate quadratic costs are at
least $0.110X^2$ and $0.115Y^2$. Allowing for the estimated
changes within and between the two sectors gives
\begin{equation}
\begin{aligned}
  Q_{\rm joint}
  &\geq (0.110-0.034)X^2-2(0.037)XY
           +(0.115-0.053)Y^2\\
  &\geq 0.030(X^2+Y^2).
\end{aligned}
\label{eq:eftextendedcost}
\end{equation}
The last check is $0.046\times0.032>0.037^2$.
Part~8 of \texttt{Methods.md} gives the separate comparison
matrices and the mixing estimates checked by
\texttt{check\_extra\_modes.py}. One sufficient input to its
flux mixing estimate is that the flux weights relative to the
reference norm lie in $[0.96,1.12]$ throughout the tested
region. Reversing the warp equation cancels the physical--warp cross
terms in the symmetric form
\eqref{eq:signed-gradient-cancellation}. Eliminating the warp
then preserves the physical lower bound
\eqref{eq:reduced-hessian}.

To check the motion, turn on the residual force of the added
fields with strength $0\leq\lambda\leq1$. Let $\delta$ be the
displacement of all the profiles from the original stationary
solution. If $J$ is the residual first derivative there, subtract
$(1-\lambda)J\cdot\delta$ from the full energy. This changes
the initial drive while leaving the Hessian at each point
unchanged. We now use $10^{-6}\sqrt{D(\phi)}$ for displacement
and the corresponding dual units for force, a thousand times
smaller than in \eqref{eq:warp-amplitude-norm}. The common Weyl
factor cancels in the energy ratio. Differentiating
the stationarity equations gives
\begin{equation}\label{eq:eft-joint-motion}
  \left\|\frac{d\delta}{d\lambda}\right\|
  \leq \frac{\sqrt{0.23^2+0.71^2}}{2(0.030)}
  <12.44 .
\end{equation}
The factor of two converts the quadratic coefficient to a
Hessian. Here $0.71$ bounds the residual force on the pair
of wall components $12$ and $21$ (root $12$), and $0.23$
bounds the force on all the other added neutral fields
together. The original profiles are stationary at $\lambda=0$
and are free to readjust as $\lambda$ increases.

One can see the margin directly at the tested radius of
$14$. With the warp equation reversed in sign, integrating
the Hessian bound along a straight displacement from the
starting solution gives a radial restoring force of at least
\begin{equation}\label{eq:eft-joint-radius}
  2(0.030)(14)=0.84 .
\end{equation}
Even at full strength, the residual force has norm at most
$\sqrt{0.23^2+0.71^2}<0.747$.

We hold the profile labels fixed locally. If a proper momentum
crosses a band edge, we assume equivalent descriptions on the
overlap, at fixed flux and with the same gauge identifications.
A mode eliminated on one side contributes its stationary
energy there, including its variations with the other fields.
Our estimates cover the modes on these overlaps.
With this smooth matching, the invertible
signed Jacobian gives local continuation. Since $\delta(0)=0$,
the displacement bound keeps the solution inside the
tested radius of $14$ all the way to $\lambda=1$. This single estimate includes the
further motion of the original short waves as the added
fields settle. At stationarity only the explicit derivative
$J\cdot\delta(\lambda)$ contributes to the change in energy.
Integrating with $\|\delta(\lambda)\|\leq12.44\lambda$ gives
at most $\tfrac12(0.747)(12.44)\,10^{-12}D(\phi)$ in magnitude,
below $5\times10^{-6}$ ppm of $D(\phi)$, well within
the $1.50$ ppm allowance.
\par\endgroup

Charge conservation forbids a tadpole for fields charged under
$V_m$ on this background. For the potentially unstable wall
vector, the projections and gauge condition raise its orbital
energy above the magnitude of the negative spin contribution
(Sec.~\ref{sec:inhomogeneous}). Including all the additional
modes changes the stationary energy by at most an estimated
$1.50$ ppm.

{At the nominal stationary profiles of the original sector, the long
and short changes of the boundary gauge field are orthogonal
in the reference gradient norm. Their combined size is at most
$\sqrt{1.03^2+0.85^2}<1.35$. We assume the orbital, spin and
boundary stress estimates apply to the \emph{sum} of the charged
waves for every allowed superposition. For the dangerous polarization this gives a classical
coefficient above $0.437$ per unit squared covariant gradient.
We estimate the loss from interactions and subsequent neutral
readjustment on the same projected waves at less than $0.315$,
leaving more than $0.122$
(\texttt{Methods.md}, part~8, and \texttt{check\_geometry.py}).}

\emph{Kinetic energy.} A restoring force implies stability only
if the fields have positive kinetic energy. After imposing the
constraints on the velocities and removing gauge directions, the
potentially negative gravitational term is proportional to the
square of the trace of the metric velocity. The positive metric
terms already control this trace. Together with the positive
electric terms of the form and gauge fields, they leave at least
$0.55$ times the leading positive kinetic form for the longer
waves. The derivation from the trace inequality and the estimated
losses from interactions and mixing with shorter waves are given
in \texttt{Methods.md} and \texttt{check\_extra\_modes.py}.
{We use these estimates for the physical velocities at low
four-dimensional frequency, including the induced velocities of
eliminated profiles and the boundary terms. On this constrained
space the kinetic form stays positive at the stated EFT accuracy.}
Here we assume unitary short-distance physics with no additional
light state.

\paragraph{Comparison with the homogeneous well.}
For the corrections on the matched profiles, the upper estimates
in Table~\ref{tab:eftwellchanges} sum to $223.30$ ppm at each $\phi$.
Adding the estimates for short waves, long waves, low
four-dimensional loop momenta and the remaining modes gives
\begin{equation}
 \frac{|\mathcal V_{\rm rel}(\phi)-\mathcal V_0(\phi)|}
      {10^{-6}\mathcal D(\phi)}
 \ \lesssim\ 223.30+19.76+27+7+1.50 < 279 .
 \label{eq:eftappendixsum}
\end{equation}
The script \texttt{check\_relaxation.py} reproduces the
short- and long-wave bounds and the rounded total from the
stated inputs.

\begingroup
Using the separate inverse-stiffness estimate in
\eqref{eq:eftshortenergy} gives the total allowance of
$279$ ppm. Even using only the $0.28$ restoring coefficient
for the short-wave energy estimate, keeping all other inputs
(including the long-wave stiffness estimate) fixed, gives a total below
$292$ ppm, still within the sufficient allowance of $405$ ppm.
\par\endgroup

Since $279<405$, the energy along the valley floor
stays positive and every boundary point has a lower-energy
competitor, by \eqref{eq:eftwelltest}. Minimizing over $\phi$
therefore gives a positive interior minimum at the stated EFT
accuracy.

\newpage
{%
\section{The gravitational boundary term at the Ho\v{r}ava--Witten wall}
\label{app:GHY}

\subsection{Varying the wall metric}

We vary the induced metric $h_{ab}$ freely, including its four-dimensional
components. With $n$ the outward unit normal, let
$\mathcal K_{ab}=\tfrac12(\mathcal L_n h)_{ab}$ and
$\mathcal K=h^{ab}\mathcal K_{ab}$. The Gibbons--Hawking--York term in
\eqref{eq:HWtwoDeriv} cancels the normal derivatives of the metric
variation in the Einstein--Hilbert action. Adding the variation of
the wall gauge action leaves~\cite{MossBoundary}
\begin{equation}\label{eq:boundary-action-variation}
 \left.\delta S\right|_{\partial M_{11}}
 =\frac{1}{2\kappa_{11}^2}\int_{\partial M_{11}}d^{10}x\,\sqrt{-h}\,
 \bigl(\mathcal K_{ab}-\mathcal K h_{ab}
       -\kappa_{11}^2 T^{\rm YM}_{ab}\bigr)\,\delta h^{ab}.
\end{equation}
Here $T^{\rm YM}_{ab}$ is the $E_8$ stress tensor. Since $\delta h^{ab}$
is arbitrary, the two-derivative wall equation is
\begin{equation}
 \mathcal K_{ab}-\mathcal K h_{ab}=\kappa_{11}^2 T^{\rm YM}_{ab}.
 \label{eq:GHYwall}
\end{equation}
We use the interval coupling $\kappa_{11}^2$. On the reflected cover
the jump in extrinsic curvature is twice the one-sided value in
magnitude, and the coupling is $\kappa_{\rm up}^2=2\kappa_{11}^2$~\cite{MossBoundary,ConradM}. The further quotient by
$\mathsf\Omega$ in \eqref{eq:generalmaps} identifies the two ends
with outward normals mapped to outward normals. Their equal
contributions count once on the physical wall. We treat the
wall curvature-squared interaction~\cite{MossCurvature} separately
in Secs.~\ref{sec:eftchange} and~\ref{sec:WilsonBarrier}.

\subsection{The four-dimensional graviton}

Equation~\eqref{eq:GHYwall} relates the metric at the wall to its
normal derivative. To see what it fixes for the graviton, write
the external metric as $u(y)[g^{(4)}_{\mu\nu}(x)+\gamma_{\mu\nu}(x,y)]$,
where $u$ is the warp factor and $\gamma_{\mu\nu}$ is transverse
and traceless in four dimensions. With $n(f)=n^i\partial_i f$,
\begin{equation}\label{eq:boundary-extrinsic-curvature}
 \mathcal K_{\mu\nu}=\tfrac12 n(\log u)\,h_{\mu\nu}
                       +\tfrac12 u\,n(\gamma_{\mu\nu}).
\end{equation}
For the internal magnetic field, $T^{\rm YM}_{\mu\nu}=-\rho_{\rm w}h_{\mu\nu}$,
where $\rho_{\rm w}=\tr(F_{ab}F^{ab})/(4\lambda_b^2)$.
Varying only $\gamma_{\mu\nu}$ leaves $\rho_{\rm w}$ and the trace
$\mathcal K$ unchanged to first order. The terms proportional to
$h_{\mu\nu}$ cancel by the background wall equation, leaving the
Neumann condition
\begin{equation}\label{eq:wall-internal-volume-derivative}
 n(\gamma_{\mu\nu})=0\qquad\text{at the wall}.
\end{equation}
The value of $\gamma_{\mu\nu}$ at the wall is free. In particular,
the massless graviton with constant internal wavefunction satisfies
this condition.

\newpage
\subsection{The warp constraint at the wall}

For $ds_{11}^2=u\,ds_4^2+ds_7^2$, the curvature and wall trace are
\begin{equation}\label{eq:warped-scalar-curvature}
 R_{11}=u^{-1}R_4+R_7-4u^{-1}\Delta_7u-u^{-2}|\nabla u|^2,
 \qquad \mathcal K=k_6+2n(\log u),
\end{equation}
where $k_6$ is the trace of the internal boundary's extrinsic curvature.
The volume element supplies $u^2$. Integrating $-4u\Delta_7 u$ by
parts leaves a net $+3|\nabla u|^2$ in the bulk action and
$-4u\,n(u)$ at the wall. In the same units the Gibbons--Hawking--York
term is $2u^2\mathcal K=2u^2 k_6+4u\,n(u)$. The normal derivatives
of $u$ cancel. Reversing the sign for the potential and including
the magnetic energy gives
\begin{equation}
 V_{\rm HW}=\int_{\partial\mathcal M_7}dS_6\,u^2
       \left(\rho_{\rm w}-\frac{k_6}{\kappa_{11}^2}\right),
 \label{eq:GHYpotential}
\end{equation}
with $dS_6$ the internal area element.

At fixed internal fields the bulk gradient term contributes
$-3n(u)\,\delta u/\kappa_{11}^2$ per unit wall area. The constraint
fixing the four-dimensional Planck mass involves only a volume
integral and gives no surface term. Adding $\delta V_{\rm HW}$ gives
\begin{equation}
 3n(\log u)+2k_6=2\kappa_{11}^2\rho_{\rm w}.
 \label{eq:GHYwarpwall}
\end{equation}
As a check, the external components of \eqref{eq:GHYwall} read
\begin{equation}\label{eq:external-junction-trace}
 -\bigl[\tfrac32 n(\log u)+k_6\bigr]h_{\mu\nu}
 =-\kappa_{11}^2\rho_{\rm w}h_{\mu\nu},
\end{equation}
which gives the same condition.
We impose \eqref{eq:GHYwarpwall} whenever we solve for $u$ at fixed
internal fields.

\subsection{From the starting profile to the stationary solution}

The smoothly reflected starting metric of Sec.~\ref{sec:sourced-fields}
has $k_6=n(u)=0$. Thus the gravitational term in
\eqref{eq:GHYpotential} vanishes there, but its variation matters.
The magnetic stress requires one-sided slopes at the wall.
At stationarity the internal components of \eqref{eq:GHYwall} also
hold. For a field on a single magnetic two-plane, the mixed stress
tensor has two eigenvalues $+\rho_{\rm w}$ and eight $-\rho_{\rm w}$.
Taking the ten-dimensional trace therefore gives
$-9\mathcal K=\kappa_{11}^2 T^{{\rm YM}\,a}{}_{a}
=-6\kappa_{11}^2\rho_{\rm w}$. Together with \eqref{eq:GHYwarpwall}
this fixes
\begin{equation}\label{eq:normal-warp-and-trace}
 n(\log u)=-\tfrac23\kappa_{11}^2\rho_{\rm w},\qquad
 k_6=2\kappa_{11}^2\rho_{\rm w}.
\end{equation}
The \texttt{section5} supplement includes a symbolic check of the
endpoint signs and magnetic stress in \texttt{check\_endpoint.py}.
\par}

\clearpage
\section{What do brane probes tell us about the OM5 core?}
\label{app:om5probes}

In Sec.~\ref{sec:sourced-fields} we used the charge and tension of
an OM5$^-$ to determine its exterior monopole field. Extrapolating
that field inward would give $K<0$. We can see what goes wrong
with the extrapolation by asking how much energy it takes to move
a probe. We can also ask whether the plane carries a light degree
of freedom that we should have included in the stabilization
analysis. These are two different tests.

\paragraph{The kinetic energy of a probe.}
Reduce on a circle along the plane and let a D0-brane move towards
the resulting O4$^-$. Its classical kinetic energy is proportional
to $K$ times its transverse speed squared. As the probe approaches
the plane, strings between the probe and its image become light.
One can no longer treat the probe position as the only relevant
variable \cite{D0ShortDistances,OM5Probe}. In the supersymmetric
toroidal example of \cite{OM5Probe}, the dual probe has positive
kinetic energy. This resolves the sign problem for that observable.
It leaves the microscopic geometry of an isolated OM5 undetermined.

\paragraph{Does the plane bind a new state?}
A state bound to the plane must have a normalizable wavefunction
in the transverse directions. A D0 that can travel arbitrarily
far from the plane also contributes to a count of states unless
one separates out the continuum. For one D0, the supersymmetric
index with this subtraction, together with the symmetry of the
ground states, gives no bound state at threshold
\cite{D0Index,D0Invariance,D0Continuum}. The protected spectrum
for the bare O4$^-$ is accounted for by bulk states surviving
the projection \cite{OM5BPSIndex}. Adding mobile M5-branes at
the OM5 introduces tensor multiplets \cite{WittenFive,OM5TypeD}.
Our planes are bare. These results support the field content we use,
but do not give a mass bound on unprotected excitations.

\paragraph{When does a probe also give the spacetime metric?}
A useful example is the D2 probe of an O6$^-$ in massless type IIA.
Monopole instantons correct its kinetic term and give the smooth
Atiyah--Hitchin metric \cite{O6Probe,O6Instantons}. Here the same
metric describes the local eleven-dimensional geometry
\cite{O6Sen}. For compact examples see \cite{O6K3Gluing,TorusCYDuals}.
With Romans mass the behavior depends on the branch of solutions
\cite{O6MassiveLocal,O6MassiveRevisit}. A related three-dimensional
gauge theory illustrates how a Chern--Simons term can smooth the
probe metric \cite{O6CSToy}.

Other probes reveal different physics. The Seiberg--Witten
solution \cite{SWPure,SWMatter} on a D3 probe detects the splitting
of an O7$^-$ into two seven-branes \cite{O7Sen,O7Probe}. For a D1
near an O5$^-$ the probe coordinates themselves break down
\cite{O5Probe,O5Marolf}. A D4 near an O8$^-$ can encounter new
massless states, depending on the D8-brane content
\cite{O8Probe,O8MorrisonSeiberg}. Even the F-theory lift of an O3
can retain a terminal singularity \cite{O3Terminal}. Wrapped
branes can also redistribute as one approaches the would-be
singularity \cite{Enhancon,WrappedSevenBranes}.
{The enhan\c{c}on offers an analogy for the OM5 probe problem,
since the exact Seiberg--Witten metric on the Coulomb branch remains positive
definite even where its perturbative approximation would give negative kinetic
energy \cite[Sec.~2]{PolchinskiN2Duals}.}

For our calculation we need no continuation of $K$ through the
core. Once the monopole is fixed, the remaining question is how
strongly the frozen plane responds to the weak fields of the rest
of the compactification. Equation~\eqref{eq:omtidalresponse} in
Appendix~\ref{app:eftnumbers} shows how this response enters
the energy and its first two variations.

\clearpage
\section{What Lean checks for the wall gauge field}
\label{app:lean-wall}

The Ho\v{r}ava--Witten wall is the ten-dimensional boundary of the
eleven-dimensional spacetime. A gauge field with symmetry group $E_8$
lives on this boundary. In the interior, or \emph{bulk}, there is a
three-form potential $C_3$ with four-form field strength $G_4$. Locally,
away from magnetic sources, $G_4=\dd C_3$. Once we choose the gauge field
on the wall, which values of the bulk flux can we use in the volume
potential? To answer this we will evaluate one phase in two ways.

\paragraph{What does a membrane measure?}
A charged particle traveling around a closed path acquires
a quantum phase from the electromagnetic potential integrated along its
path. In M-theory an M2-brane, or membrane, has two spatial dimensions.
As it moves, it traces out a three-dimensional history, called its
worldvolume. In a Euclidean amplitude this worldvolume can wrap a closed
three-dimensional surface $\Sigma$ in the internal space. We use the
membrane as a probe and ask what phase its coupling to $C_3$ contributes
to that amplitude.

The paper measures $G_4$ flux in units of $q$. To fix this unit, imagine
surrounding a single M5-brane, an object with five spatial dimensions,
by a four-dimensional sphere in its transverse space. The outward flux
of $G_4$ through that sphere is $q$. This is what one unit of magnetic
five-brane charge means. In these conventions a minimally charged membrane
has electric coupling $2\pi/q$ to $C_3$. Its phase is therefore
\begin{equation}\label{eq:membrane-holonomy}
 a_\Sigma=\int_\Sigma C_3/q,\qquad
 \text{membrane phase from }C_3=\exp(2\pi i\,a_\Sigma).
\end{equation}
Increasing $a_\Sigma$ by one gives a full $2\pi$ turn and leaves the
phase unchanged. Thus $-1/3$ and $2/3$ describe the same measurement.

\paragraph{Where do we measure the flux?}
Choose a point $(x,y)$ at which the quotient makes no further
identification within the wall fiber. At this point $u$ and $v$ each run
around a circle. For the third circle let $t$ and $s$ go around
together, writing $t=s=\sigma$. These three circles, each of coordinate period one, form the wall
torus $\Sigma$, oriented by $\dd u\wedge\dd v\wedge\dd\sigma$.
Now carry a copy of this torus along the transverse interval $z$.
The copies together fill a four-dimensional region $B$. The
identification in \eqref{eq:HWchain} exchanges the two ends of the
interval, so their wall tori describe one physical boundary torus.

Stokes' theorem, with this orientation and the endpoint identification,
relates the flux through $B$ to the period of $C_3$ on $\Sigma$. The HW
boundary condition \eqref{eq:HWwallperiod} expresses that period in terms
of the gauge field and geometry on the wall,
\begin{equation}\label{eq:swept-flux-period}
 \int_B G_4/q\ \equiv\ \int_\Sigma C_3/q\ \equiv\
 {\rm CS}_{E_8}(A;\Sigma)-\tfrac12{\rm CS}_{\rm grav}(\omega;\Sigma)
 \pmod 1 .
\end{equation}
Here $A$ tells us how to parallel transport an internal gauge vector
along the wall. The connection $\omega$ tells us how the metric parallel
transports a tangent vector. Their Chern--Simons periods, denoted by
$\mathrm{CS}$, are numbers computed from these connections over the whole
torus. For the reference metric the gravitational term vanishes. In a
single-valued frame $\omega$ has only a $\dd\sigma$ component, so its
Chern--Simons three-form vanishes (Appendix~\ref{app:HWlocal}).
The remaining task on this torus is to calculate the gauge period.

\clearpage
\paragraph{Which gauge field lives on the torus?}
The chosen $E_8$ connection has a magnetic $SU(3)_m$ part and a flat
$E_6$ part. We use the paper's reference values $b=\theta_s=0$.
The magnetic field has curvature along $x$ and $u$. Since $x$ is held
fixed on $\Sigma$, its restriction here can be described by constant
diagonal potentials and gives zero Chern--Simons period. The $E_6$
part has zero curvature everywhere. To see how it can give a period,
cut the torus open into a cube. In a parallel frame its potential is
zero inside the cube. When a vector crosses a face and returns through
the opposite face, we must still specify how to compare the two frames.

To write the face identifications with small matrices, use the subgroup
$SU(3)^3/\mathbb Z_3^{\rm diag}\subset E_6$. It lets us specify each
identification by giving one $3$-by-$3$ matrix in each of three copies of $SU(3)$. In each copy use basis vectors $e_0,e_1,e_2$ and
put $\zeta=e^{2\pi i/3}$. The clock $D$ gives $e_j$ the phase $\zeta^j$,
and the shift $S$ sends $e_0$ to $e_1$, $e_1$ to $e_2$, and $e_2$ back
to $e_0$. The wall background uses
\begin{equation}
 g_u=(D,D,D),\qquad g_v=(S,S,S),\qquad {W_\sigma^{\rm flat}}=(\zeta {\bf1},{\bf1},{\bf1}).
 \label{eq:lean-wall-gluing}
\end{equation}
The first two triples identify opposite faces. Around a $uv$ square,
the clock and shift leave the same phase $\zeta{\bf1}$ in each copy.
The quotient identifies this triple with the identity, so the faces fit
at the corner. The third matrix is the return of a vector transported
around $\sigma$, the inverse of the face identification in that direction.

\begin{thm}[The gauge period on the generic wall torus]
\label{thm:lean-wall}
Let $V$ be the transport of Sec.~\ref{subsec:HW} in the periodic frame
of Appendix~\ref{app:HWmatrix}, and let $\rho$ be the $27$-dimensional
representation. At the same values of the other two coordinates,
\begin{equation}\label{eq:flat-frame-relations}
 V_{u=1}\,\rho(g_u)=V_{u=0},\quad
 V_{v=1}\,\rho(g_v)=V_{v=0},\quad
 V_{\sigma=1}=V_{\sigma=0}\,\rho({W_\sigma^{\rm flat}}).
\end{equation}
The potential $\mathcal A=-i(\dd V)V^{-1}$ agrees on opposite faces in
this frame. Its Chern--Simons integral is
\begin{equation}
 \frac{1}{48\pi^2}\int_\Sigma\Tr_{\bf27}
 \left(\mathcal A\wedge\dd\mathcal A
       -\frac{2i}{3}\mathcal A\wedge\mathcal A\wedge\mathcal A\right)
 =-\frac13 .
 \label{eq:lean-wall-integral}
\end{equation}
\end{thm}
The statement \nolinkurl{generic_wall_background} ties the face
identifications to the potential under the integral. Working in a
periodic frame lets us integrate directly over the unit cube.

\paragraph{Where does the fraction enter?}
In the explicit transport, follow the vector that the shift carries from
$e_0$ to $e_1$ as $v$ runs from zero to one. Its $e_1$ component picks
up the clock phase $e^{2\pi i u/3}$. The squared amplitude ${\sin^2 f(v)}$ in
that component goes from zero to one. The trace in \eqref{eq:HWthird}
then gives
\begin{equation}\label{eq:flat-period-integral}
 -\frac23\int_0^1\dd u\int_0^1 {\partial_v\!\left(\sin^2 f(v)\right)}\,\dd v
                 \int_0^1\sin^2(\pi\sigma)\,\dd\sigma
 =-\frac23\cdot1\cdot1\cdot\frac12=-\frac13 .
\end{equation}

\paragraph{Why does the trace in the $27$ give the wall normalization?}
The HW prescription takes the trace in the $248$-dimensional adjoint
representation of $E_8$. For generators $X,Y$ in the specified $E_6$
subgroup, the trace conversion is
\begin{equation}\label{eq:normalized-adjoint-trace}
 \frac1{30}\Tr_{\bf248}(XY)=\frac13\Tr_{\bf27}(XY).
\end{equation}
\clearpage
\paragraph{How do we check the trace conversion?}
For each pair of diagonal generators, multiply their eigenvalues and sum
the products. The normalized sums agree for all $6\times6$ pairs. Any
single generator of compact $E_6$ can be diagonalized by conjugation.
The traces thus agree on squares and, by expanding $(X+Y)^2$, on every
pair $X,Y$. This covers the cubic term, which pairs a component of the
potential with the commutator of the other two. For the wall transport,
\nolinkurl{generic_wall_trace_reduction} compares the periodic integral
with the normalized adjoint trace on the cut cube, using the explicit
change of frame.

\paragraph{What does the smaller cycle tell us?}
At $x=y=1/4$ the identification
$(u,v,\sigma)\sim(-u,-v,\sigma+1/2)$ pairs points on the same torus.
Call the resulting cycle ${\Sigma_{\rm small}}$. The full torus covers ${\Sigma_{\rm small}}$ twice, so its period is twice the
period ${h_{\rm small}}$ on ${\Sigma_{\rm small}}$. Both ${h_{\rm small}}=-1/6$ and ${h_{\rm small}}=1/3$ satisfy $2{h_{\rm small}}\equiv-1/3$ modulo one. To distinguish
them, let $u$ go around three times. On this cover the flat connection
is pulled back from a two-dimensional Klein bottle and contributes zero
to the three-dimensional period. The magnetic gauge field contributes
half a turn through its face identifications
(Appendix~\ref{app:HWsmall}). Thus $3{h_{\rm small}}\equiv1/2$ modulo one, which selects $-1/6$. Using brackets
for values modulo one gives
\begin{equation}
 C_{\rm wall}[\Sigma]=[-1/3],\qquad C_{\rm wall}[{\Sigma_{\rm small}}]=[-1/6].
 \label{eq:lean-wall-periods}
\end{equation}

The gravitational period on ${\Sigma_{\rm small}}$ vanishes in the reference geometry.
The bulk has four fixed five-planes, where the quotient reflects five
transverse directions. Each carries magnetic
charge $-q/2$. Gauss' law \eqref{eq:c0Yresult} fixes one coefficient
of the surrounding flux at $c_0=-8$. We can now determine the allowed values of the other coefficient, $p'_3$.
The flux through the sweep of the torus is $(-8+p'_3)/4$. Sweeping ${\Sigma_{\rm small}}$
gives half as much, $(-8+p'_3)/8$. Each must match the corresponding wall
period modulo one.
The first permits $p'_3=20/3+4m$ for any integer $m$. The second
requires $m$ to be even, giving
\begin{equation}
 p'_3=\frac{20}{3}+8m_3,\qquad m_3\in\mathbb Z .
 \label{eq:lean-wall-flux}
\end{equation}
The volume-stabilization calculation uses $m_3=0$, hence $p'_3=20/3$.

\paragraph{What remains a physical input?}
Applying the generic result to the physical wall uses the identification
of these matrices and their frame with the stated compact $E_6$ connection
inside $E_8$. For simply connected $E_6$, the normalized trace then fixes the integral
level. For the two cycles, \nolinkurl{compatible_wall} takes as inputs
the generic-torus period formula and the restrictions of the level-one
$E_8$ class to the flat and magnetic factors and to the three magnetic
line bundles.

Global existence is a separate step. Given the Ho\v{r}ava--Witten
boundary condition and the specified OM5 link data, we construct one
shifted, quantized $C$-field on the exterior of the four planes that
realizes all six fluxes in \eqref{eq:all-six-fluxes}. See
{Appendix~\ref{app:HWglobal}} and the \texttt{section5} supplement
(\texttt{Sector.md}, \S2, and \texttt{Exact.md}, \S\S1--5).

\paragraph{Checking the proof.}
{\interlinepenalty=10000\relax
The independent integer calculation reproduced all 36 normalized trace
entries. Lean~4.35.0 checked \nolinkurl{generic_wall_background} and
\nolinkurl{generic_wall_trace_reduction}, including the signed
Chern--Simons integral $-1/3$ and its agreement with the restricted
adjoint trace. For the explicit wall class and $c_0=-8$,
\nolinkurl{OM5.BundleSection24.integral_wall} proves the two periods
$[-1/3]$ and $[-1/6]$ and the joint condition
$p'_3=20/3+8m$, $m\in\mathbb Z$.
All 13 audited declarations reported only the standard Lean axioms
\texttt{propext}, \texttt{Classical.choice}, and \texttt{Quot.sound}.
\par}
\clearpage

\begingroup
\let\r\OMringaccent
\bibliography{dS}{}
\endgroup
\bibliographystyle{utphys}

\end{document}